\documentclass[11pt]{article}
\usepackage{amsmath,amssymb,amsfonts,amsthm}
\usepackage[totalwidth=17cm,totalheight=24cm]{geometry}
\usepackage{float}
\usepackage{tikz-cd}
\usepackage[
  colorlinks=true,
  allcolors=blue,
  linktoc=all,
  bookmarksopen=true,
  bookmarksnumbered=true
]{hyperref}
\hypersetup{
  pdftitle={Twisted Dirac Zero Modes on the Canonical Bundle of CP1 x CP2 and the Fermions of One Generation},
  pdfauthor={Kirill Krasnov}
}

\newcommand{\CP}{\mathbb{CP}}
\newcommand{\C}{\mathbb C}
\newcommand{\Z}{\mathbb Z}
\newcommand{\R}{\mathbb R}

\newcommand{\im}{{\rm i}\,}

\newtheorem{lemma}{Lemma}[section]
  \newtheorem{proposition}[lemma]{Proposition} 
    \newtheorem{theorem}[lemma]{Theorem}
   \newtheorem{corollary}[lemma]{Corollary}
   \newtheorem{conjecture}[lemma]{Conjecture}
   \theoremstyle{remark}\newtheorem{remark}[lemma]{Remark}

\title{Twisted Dirac Zero Modes on the Canonical Bundle of
$\CP^1\times\CP^2$ and the Fermions of One Generation}
\author{Kirill Krasnov\\
School of Mathematical Sciences, University of Nottingham, NG7 2RD, UK}
\date{}

\begin{document}

\maketitle

\begin{abstract}
We show that fermions of one generation can be realised as twisted Dirac zero modes on the complete Calabi--Yau eight-manifold
$K_{\CP^1\times\CP^2}$. The motivation is Kaluza--Klein: massless
four-dimensional fermions are zero modes of the internal Dirac
operator. Among the explicitly known complete cohomogeneity-one manifolds of
special holonomy, $K_{\CP^1\times\CP^2}$ is the only one whose isometry group,
${\rm SU}(3)\times{\rm U}(2)$, is the Standard Model gauge group up to a
finite quotient. We twist the Dirac operator on $K_{\CP^1\times\CP^2}$ by equivariant line bundles determined by
two integers $(k,l)$.  For every twist, with an invariant connection of harmonic
curvature, we determine the complete $L^2$ kernel and identify every
zero mode with a cohomology class on the zero section
$\CP^1\times\CP^2$.  The representations of ${\rm SU}(3)$ and
${\rm SU}(2)$ that occur in the Standard Model, the exterior powers of
$\C^3$ and $\C^2$, are also cohomology groups of line bundles on
$\CP^2$ and $\CP^1$, by the Borel--Weil theorem and Serre duality.
This is why the fermions of a generation can be realised as zero modes. A
 central-character selection rule shows that no
single twist gives more than one type of Standard Model multiplet, so
several twists are needed. We show that for fourteen twists the kernel is a single cell of the ${\rm Spin}(10)$
spinor $\Lambda^\bullet(\C^3\oplus\C^2)$, and together these twists
realise every cell.  A chirality rule then selects one generation, including a right-handed
neutrino, with its Standard Model hypercharges.  The fields that couple
different twists give the Higgs: the off-diagonal part of a connection
on a sum of twisting bundles is a doublet of hypercharge $-\tfrac12$, and its Serre dual is a scalar doublet.  
\end{abstract}

\setcounter{tocdepth}{2}
\tableofcontents

\section{Introduction}
\label{sec:intro}

There are two motivations for this study, one coming from physics, one from mathematics. We start with the physics one. 

\subsection{Physics motivations}
\label{sec:intro-motivation}

In a Kaluza--Klein reduction on an internal Riemannian manifold $M$,
continuous isometries of $M$ become gauge symmetries of the
lower-dimensional theory, and massless fermions arise as zero modes of
the internal Dirac operator \cite{Witten:1981}.  The gauge
representations of these fermions are the representations of the
isometry group carried by the kernel of the Dirac operator.  It is
therefore natural to look for internal geometries whose isometry group
is closely related to the Standard Model gauge group
$G_{\rm SM}={\rm SU}(3)\times{\rm SU}(2)\times{\rm U}(1)$, and to
compute the kernel together with its full representation content.
Related motivations occur in the programme of geometric models of
matter \cite{Atiyah:2011fn} and in recent applications of
gravitational instantons to generalised global symmetries
\cite{Anber:2025}.

Witten observed that seven is the minimal dimension in which
$G_{\rm SM}$ can be realised as an isometry group, with
$\CP^2\times\CP^1\times S^1$ as the elementary model
\cite{Witten:1981}.  An odd-dimensional internal space has no spinor
chirality, so eight is the first even internal dimension in which the
same symmetry requirement can be combined with a chiral Dirac problem. This motivates us to consider an eight-dimensional
internal manifold and its Dirac operator. Eight internal dimensions also fit the splitting
\begin{equation}
 (11,1)=(8,0)+(3,1).
 \label{eq:intro-signature-splitting}
\end{equation}
Under ${\rm Spin}(8)\times{\rm Spin}(3,1)$ a Weyl spinor of
${\rm Spin}(11,1)$ decomposes as
\begin{equation}
 S^{11,1}_+\cong
 \bigl(S^8_+\otimes S^{3,1}_+\bigr)\oplus
 \bigl(S^8_-\otimes S^{3,1}_-\bigr),
 \label{eq:intro-Weyl-decomposition}
\end{equation}
so the two internal chiralities are correlated with the two
four-dimensional chiralities.
On a product $M_8\times M_{3,1}$ the twelve-dimensional Dirac operator
is $D_{12}=D_8\,\widehat\otimes\,\mathrm{Id}+\mathrm{Id}\,\widehat\otimes\,D_{3,1}$.  Non-zero eigenvalues of $D_8$ become
four-dimensional masses, while the kernel of $D_8$ gives the massless
fermions.  Zero modes of positive internal chirality give left-handed
four-dimensional fermions, and zero modes of negative internal
chirality right-handed ones.  Their gauge representations are
determined by the action of the isometry group on the kernel.

On a compact spin manifold this scenario is obstructed.  The
Atiyah--Hirzebruch theorem shows that the $\widehat A$-genus vanishes
in the presence of a non-trivial action of a compact connected Lie
group \cite{AtiyahHirzebruch:1970}.  If the scalar curvature is
positive, the untwisted kernel itself vanishes.  Both statements can
change when the Dirac operator is coupled to a gauge connection, and
the standard twisted Dirac operators on $\CP^1$ and $\CP^2$ are well-known to 
have kernels of a single chirality; see
Appendices~\ref{app:sec:s2} and~\ref{app:sec:cp2-coordinate-equivariant} for a review.

\paragraph{Previous work on $\CP^1\times\CP^2$.}
The twisted Dirac operator on $\CP^1\times\CP^2$ has been considered
before, with exactly these motivations.  The mechanism by which a
background gauge field on the internal space produces chiral fermions
in four dimensions was developed by Randjbar-Daemi, Salam and Strathdee
for monopoles on $S^2$ and instantons \cite{RandjbarDaemi:1983,RSS:1983chir},
and by Witten \cite{Witten:1985kk}.  Watamura found compactifications of
ten-dimensional Einstein--Maxwell theory on $\CP^2\times S^2$, with
gauge symmetry ${\rm SU}(3)\times{\rm SU}(2)\times{\rm U}(1)$ from the
isometries, a spin$^c$ structure on $\CP^2$ and chiral colour triplets
\cite{Watamura:1983,Watamura:1984}.  The most complete attempt is that
of Dvali, Randjbar-Daemi and Tabbash \cite{DRT:2002}, who considered a
ten-dimensional ${\rm U}(6)$ gauge theory on $\R^{3,1}\times\CP^1\times\CP^2$
with an abelian background: a monopole on $\CP^1$ and a multiple of the
Kähler connection on $\CP^2$, with different charges for the six
components of the fermion.  Each component is then a spinor twisted by
its own line bundle on $\CP^1\times\CP^2$, which is also the situation of the
present paper, see below.
With a suitable choice of the charges they obtained the multiplets of
one generation, $Q_L,u_R,d_R,L,e_R$, together with an extra right-handed
singlet, with ${\rm SU}(3)$ and ${\rm SU}(2)$ the isometries of the two
factors.  They also identified the Higgs doublet as the component of the
gauge field along $\CP^1$ between two blocks whose monopole charges
differ by three, an idea that goes back to Manton \cite{Manton:1979}.
On $\CP^1$ in a monopole background such components are tachyonic, so
electroweak breaking comes from the compactification itself.  Several
problems remained: the charges were chosen by hand, tachyonic colour
triplets threaten to break colour, quarks and leptons obtain their masses
from different Higgs doublets, and there is no ${\rm U}(1)$ under which
the fermions carry their Standard Model hypercharges.  We compare their
model with ours later in this Introduction and in Section~\ref{cp1cp2:subsec:DRT}.

\paragraph{Why the canonical bundle.} The main difference with the previous works is that 
in this paper the internal space is not $B=\CP^1\times\CP^2$ but the
total space $K_B$ of its canonical bundle, with Calabi's complete
Ricci-flat metric. In particular, our internal space is non-compact.
As in the compact setting on $\CP^1$ and $\CP^2$, the untwisted Dirac
operator on $K_B$ has no $L^2$ zero modes, but twisting by line bundles
produces normalisable zero modes.

We first discuss what this gives us that is not already available on
$B=\CP^1\times\CP^2$, then the difficulties that it introduces and
possible ways out.
\begin{itemize}
\item \emph{Twelve dimensions.}  The internal space is eight-dimensional,
  so the whole isometry group ${\rm SU}(3)\times{\rm U}(2)$, including
  its ${\rm U}(1)$ factor, acts on the internal space, unlike on $B$.
  Also, the chirality of the zero modes is correlated with
  four-dimensional chirality by \eqref{eq:intro-Weyl-decomposition}. 
\item \emph{Selection by the condition at infinity.}  On $K_B$ every zero
  mode is a cohomology class on the bolt, as on $B$, but a class is
  realised by an $L^2$ zero mode only if a condition at infinity holds,
  and then in exactly one way, which fixes its chirality.  Some classes
  that give zero modes on $B$ are not realised on $K_B$; among the classes
  relevant for one generation, the lost ones are a second copy of the
  lepton doublet.
\item \emph{No tachyons.}  All the twisting connections on $K_B$ have
  $\Lambda F=0$, so no off-diagonal component of the gauge field is
  tachyonic at tree level (Section~\ref{cp1cp2:subsec:higgs-connection}).
  We regard this as an advantage.  When the Higgs mass is a tree-level
  effect of the compactification, as on $B$, it is of the order of the
  inverse size of the internal space, so the electroweak scale is tied
  to the compactification, or unification, scale \cite{DRT:2002}.  With
  no tree-level mass, which is what the construction gives naturally,
  the two scales are decoupled: the Higgs mass, and with it the
  electroweak scale, must come from another source, for instance from
  quantum corrections, as suggested in \cite{DRT:2002}, and can be much
  smaller than the compactification scale.  The colour triplets are not
  tachyonic either, so colour is not broken at tree level.  What sets the
  breaking is then left open; this is the fourth problem of
  Section~\ref{sec:intro-summary}.

\end{itemize}

\paragraph{Non-compactness.}
The obvious objection is that $K_B$ is not compact, so that
four-dimensional gravity, the gauge fields of the isometries and, as
we shall see, the Higgs modes are not normalisable on it.  Our point of view is the following.  The zero modes
of Standard Model type turn out to be controlled by the cohomology of the
bolt: they are classes on $B$, extended along the fibre, and they are
concentrated near the bolt.  The canonical bundle should therefore be
thought of as a local model of one end of a compact space, in the sense of
geometric engineering \cite{KKV:1997}: the physics of the zero modes is
determined locally, near a holomorphic submanifold, and a compact space
is assembled from such local models.  Compact manifolds of special holonomy
are constructed in this way by gluing resolutions of singularities into
orbifolds \cite{Joyce:2000}; in the heterotic resolutions of
$T^6/\Z_3$, for instance, twenty-seven copies of $K_{\CP^2}$ are glued
into a compact Calabi--Yau threefold, and the chiral matter is localised
on the resolved fixed points \cite{GNTW:2007,GNKPTV:2008}.  In M-theory,
chiral fermions are likewise localised at conical singularities of the
internal space \cite{AcharyaWitten:2001}.  We hope that compact
eight-manifolds with several bolts as ends, glued together, will
eventually give a more complete picture, possibly with one generation
per end.  The purpose of this paper is to understand what happens near a
single end, in preparation for such a picture.

\paragraph{Back-reaction.}
Our twisted Dirac operators are modelled on the Eguchi--Hanson case.
There the twisting ${\rm U}(1)$ connection has anti-self-dual curvature,
and in four dimensions an anti-self-dual Maxwell field has vanishing
stress tensor.  Eguchi--Hanson together with this field is therefore an
exact solution of the Einstein--Maxwell equations: the field does not
react back on the geometry.  The connections we use on $K_B$ generalise
this.  Their curvature is primitive of type $(1,1)$, which is the
instanton condition for a geometry of holonomy ${\rm SU}(4)$ and the
eight-dimensional analogue of anti-self-duality; in particular, they
solve the Yang--Mills equations on $K_B$.  The special property of four
dimensions does not survive, however.  In eight dimensions the trace of
the Maxwell stress tensor is $-F_{ab}F^{ab}$, which vanishes only for
$F=0$, so the twisting fields do back-react on the metric.  In this
paper we treat them as probes on the fixed Ricci-flat background.  Our
attitude is the same as for non-compactness: we want to understand what
happens near a single end.  The back-reaction will have to be addressed
when a more complete picture is available, and we hope that it will
then also become clear which field equations the twisting background
satisfies.

The question we address is the following.  On the complete
eight-manifold $K_{\CP^1\times\CP^2}$, whose isometry group is
${\rm SU}(3)\times{\rm U}(2)$, determine the $L^2$ kernel of the Dirac
operator twisted by each equivariant line bundle, as a representation
of the isometry group, and compare the result with the fermions of one
Standard Model generation.  We find that a single twist can never
produce a generation.  A collection of twists, on the other hand,
produces exactly the multiplets of one generation, including a
right-handed neutrino, and their hypercharges are obtained from the
${\rm Spin}(10)$ description of a generation by a dictionary between
cohomology on the bolt and exterior powers.  The fields that couple
different twists provide the Higgs field.  Our construction is also not without
problems, which we list in Section~\ref{sec:intro-summary}.

\subsection{Mathematics motivations}
\label{sec:intro-math-motivation}

There is no guarantee that the computations carried out in this paper are of
relevance to physics.  They are, however, natural from the mathematical
point of view, and we now explain why.  In the rest of this
Introduction we first describe our mathematical results, and then
return to the physics interpretation at the end.

\paragraph{A natural geometric problem.}
The problem we solve is the following: on a complete Ricci-flat Kähler
manifold with a large isometry group, determine the $L^2$ kernel of the
Dirac operator twisted by every equivariant line bundle, as a
representation of the isometry group.  On a compact manifold the index
theorem gives the difference of the dimensions of the two chiral parts
of the kernel, and vanishing theorems often give more.  On a complete
non-compact manifold the index depends on the behaviour at infinity,
and the kernel depends on the connection and not only on the bundle,
so it has to be computed.

\paragraph{The four-dimensional precursor.}
The simplest instance is the Eguchi--Hanson space
\cite{EguchiHanson:1978}, the canonical bundle $K_{\CP^1}$ with its
Ricci-flat metric, twisted by the connection whose curvature is the
$L^2$ harmonic two-form.  Here the spectrum is known
\cite{Franchetti:2018,FranchettiKrasnov:2023}; see also
\cite{Pope:1978zx,Jante:2013kha} for related computations on other
gravitational instantons.  But even in this case there is, as far as
we know, no direct argument at the level of the Dirac operator that the
known zero modes are all of them.  The zero modes are found with a
separation-of-variables ansatz, and the only available argument that
the ansatz captures the whole kernel is the index computation of
\cite{Franchetti:2018}.  The difficulty is that the separated equations
couple different components of the spinor, and a solution of the full
equation need not solve the separated equations component by
component.  In Appendix~\ref{app:sec:EH-termwise} we give a direct
argument, which shows that every $L^2$ zero mode satisfies its separated
equations term by term.  It is this argument, extended, that gives the
completeness of all our eight-dimensional results.

\paragraph{The six-dimensional case.}
For the canonical bundle $K_{\CP^2}$, the zero modes of the Dirac
operator twisted by the analogue of the Eguchi--Hanson connection were
studied in \cite{FranchettiKrasnov:2023}.  That paper found the zero
modes of a particular form, the analogue of the four-dimensional ansatz,
and did not attempt to show that there are no others.  Our methods
settle this (Appendix~\ref{app:subsec:KCP2-kernel} and
Section~\ref{app:subsec:KCP2-completeness}).  For one sign of the twisting
charge every $L^2$ zero mode is of the form found in
\cite{FranchettiKrasnov:2023}, and for the other sign all zero modes are
the charge conjugates of these.  We also find that some of the solutions
of \cite{FranchettiKrasnov:2023}, those whose order of vanishing at the
bolt is not an integer, are not smooth sections on $K_{\CP^2}$, and the
same holds on Eguchi--Hanson.

\paragraph{Eight dimensions.}
Complete Ricci-flat metrics with special holonomy in eight dimensions
are known explicitly only in a few cases, most of them of cohomogeneity
one \cite{Calabi:1979,Cvetic:2001zb}; see
Table~\ref{tab:intro-eight-dimensional-zoo} below.  The canonical bundle
$K_{\CP^1\times\CP^2}$ with Calabi's metric is one of them, and the
twisted Dirac operator on it is the eight-dimensional analogue of the
Eguchi--Hanson problem.  We solve it completely, for every equivariant
line bundle, and identify every zero mode with a cohomology class on the
bolt.  In the accompanying paper \cite{KrasnovCompanion} the same methods
are applied to two other eight-manifolds of special holonomy from the
same list: the cotangent bundle $T^*\CP^2$ with Calabi's hyper-Kähler
metric, and the canonical bundle $K_{F_{1,2}}$ of the flag manifold.

\paragraph{A general conjecture.}
All the kernels we compute, on $K_{\CP^1}$, $K_{\CP^2}$, $K_{\CP^1\times\CP^2}$ and $K_{F_{1,2}}$ (in \cite{KrasnovCompanion}) 
are described by a single rule: the $L^2$ kernel
is a sum of Dolbeault cohomology groups of the zero section, each
realised once when a condition at infinity holds.  We state this rule
for the canonical bundle of any compact homogeneous Kähler--Einstein
manifold as Conjecture~\ref{conj:intro-general} at the end of
Section~\ref{sec:intro-Dolbeault-spectra}.  It is a mathematical
statement in its own right, independent of the physics applications.

\subsection{The four-dimensional model: Eguchi--Hanson}
\label{sec:intro-EH}

The most natural example of a problem of computation of zero modes of the Dirac operator twisted by a line bundle is that in the setting of the
Eguchi-Hanson gravitational instanton \cite{EguchiHanson:1978}.  This space admits two equivalent
descriptions,
\begin{equation}
  M_{\rm EH}=K_{\CP^1}=\mathcal O(-2)\longrightarrow\CP^1,
  \qquad
  M_{\rm EH}=T^*\CP^1,
  \label{eq:intro-EH-two-descriptions}
\end{equation}
as the first member both of Calabi's family of Ricci-flat K\"ahler
metrics on canonical bundles and of his family of hyper-K\"ahler
metrics on cotangent bundles \cite{Calabi:1979}.  In eight dimensions
these two constructions give distinct spaces.  The spaces studied in this paper
are of the first kind, and the Dirac operator on the 8D hyper-K\"ahler geometry is
studied in the accompanying paper \cite{KrasnovCompanion}.

The untwisted Dirac operator on Eguchi--Hanson has no non-zero $L^2$
kernel.  Twisting by the ${\rm U}(1)$ connection whose curvature
spans the $L^2$ harmonic two-forms, with integral degree
$\mathcal N\geq0$ on the bolt, gives
\begin{equation}
 \ker_{L^2}D_{\mathcal N}\cong
 \bigoplus_{d=0}^{\lfloor(\mathcal N-2)/2\rfloor}
 V_{\mathcal N-2-2d},
 \qquad
 \dim\ker_{L^2}D_{\mathcal N}
 =\left\lfloor\frac{\mathcal N^2}{4}\right\rfloor,
 \label{eq:intro-EH-representations}
\end{equation}
where $V_k$ is the ${\rm SU}(2)$ representation of dimension $k+1$.
In particular the kernel vanishes for $\mathcal N=0,1$, and even and
odd twisting degrees select integer and half-integer spins
respectively.  These modes were obtained in \cite{Franchetti:2018} and
revisited in \cite{FranchettiKrasnov:2023}; the parity restriction
agrees with the boundary-holonomy and index analysis of
\cite{Anber:2025}.  The analysis that leads to these results is reviewed in Appendix~\ref{app:sec:EH-termwise}.

The Eguchi--Hanson example already shows the two global points
that recur below: regularity at the bolt and decay at infinity impose
independent conditions, and spinors written as functions on a group
must satisfy the correct global equivariance conditions.  It also shows
that the separated ansatz does not by itself establish completeness,
which is why the direct argument of Appendix~\ref{app:sec:EH-termwise},
described in Section~\ref{sec:intro-math-motivation}, is needed; our
eight-dimensional proofs are modelled on it.

\subsection{The geometry and its twists}
\label{sec:intro-geometries}

\begin{table}[H]
\centering
\small
\renewcommand{\arraystretch}{1.15}
\begin{tabular}{c|c|c|c|c}
principal orbit & isometry group & special orbit & complete space
  & holonomy \\ \hline
$S^7$ & $\operatorname{SO}(5)\times\operatorname{SO}(3)$
  & $S^4$ & $\mathbb R^4\ltimes S^4$ & $\operatorname{Spin}(7)$ \\
$S^7/\mathbb Z_4$ & $\operatorname{U}(4)$
  & $\CP^3$ & $K_{\CP^3}$ & $\operatorname{SU}(4)$ \\
$N^{1,1}$ & $\operatorname{U}(3)$
  & $F_{1,2}$ & $K_{F_{1,2}}$ & $\operatorname{SU}(4)$ \\
$M^{2,3}$ & $\operatorname{SU}(3)\times\operatorname{U}(2)$
  & $S^2\times\CP^2$ & $K_{S^2\times\CP^2}$
  & $\operatorname{SU}(4)$ \\
$Q^{1,1,1}$ & $\operatorname{SU}(2)^3\times\operatorname{U}(1)$
  & $(S^2)^3$ & $K_{(S^2)^3}$ & $\operatorname{SU}(4)$ \\
$Q^{1,1,1}$ & $\operatorname{SU}(2)^3\times\operatorname{U}(1)$
  & $(S^2)^2$ & $\mathbb C^2\ltimes(S^2)^2$
  & $\operatorname{SU}(4)$ \\
$V^{5,2}$ & $\operatorname{SO}(5)\times\operatorname{U}(1)$
  & $S^4$ & $T^*S^4$ & $\operatorname{SU}(4)$ \\
$N^{1,1}$ & $\operatorname{U}(3)$
  & $\CP^2$ & $T^*\CP^2$ & $\operatorname{Sp}(2)$
\end{tabular}
\caption{A selection of complete cohomogeneity-one Ricci-flat
eight-manifolds of special holonomy, adapted from
\cite{Cvetic:2001zb}.  The only entry whose isometry group is the
Standard Model group, up to a finite quotient, is the $M^{2,3}$ entry,
which is the geometry studied in this paper.  Here
$\mathbb R^4\ltimes S^4$ and
$\mathbb C^2\ltimes(S^2)^2$ denote the corresponding vector bundles.}
\label{tab:intro-eight-dimensional-zoo}
\end{table}

Complete irreducible eight-manifolds with parallel spinors have
holonomy ${\rm Spin}(7)$, ${\rm SU}(4)$ or ${\rm Sp}(2)$, with one,
two or three parallel spinors respectively.
Table~\ref{tab:intro-eight-dimensional-zoo} lists the explicit
cohomogeneity-one examples collected in \cite{Cvetic:2001zb}.  We give
it to show that only one of them has the isometry group required by
the motivation of Section~\ref{sec:intro-motivation}.  This is the
canonical bundle
\begin{equation}
 M=K_B,\qquad B=\CP^2\times\CP^1,
 \label{eq:intro-the-space}
\end{equation}
with principal orbit $M^{2,3}$, a circle bundle over $B$, and with the
Ricci-flat K\"ahler metric of Calabi's canonical-bundle construction
(holonomy ${\rm SU}(4)$).  Its isometry group
${\rm SU}(3)\times{\rm U}(2)$ is $G_{\rm SM}$ up to a finite quotient.
The zero section $B$ is the bolt.  Two further entries have isometry
group ${\rm U}(3)$, namely $T^*\CP^2$ with its hyper-K\"ahler metric and
$K_{F_{1,2}}$, but they have no ${\rm SU}(2)$ factor.  Their twisted
Dirac operators are studied in the accompanying paper
\cite{KrasnovCompanion}.

\paragraph{The natural twist.}
On $K_B$ there is, up to normalisation, a unique invariant ${\rm U}(1)$
connection whose curvature is an $L^2$ harmonic two-form.  It is the
direct analogue of the Eguchi--Hanson twist.  Its restriction to the
zero section represents $c_1(B)$, so the twisting bundle restricts to a
power $K_B^n$ of the canonical bundle, with $n\in\Z$.

\paragraph{General twists.}
Since $H^2(K_B;\Z)\cong\Z^2$, every line bundle on $K_B$ restricts to
$\mathcal O(-k,-l)$ on the zero section for a unique pair of integers
$(k,l)$, the degrees on $\CP^2$ and on $\CP^1$.  Here $\mathcal
O(a,b)$ denotes the tensor product of the pullbacks of $\mathcal O(a)$
from $\CP^2$ and $\mathcal O(b)$ from $\CP^1$.  All these bundles are
equivariant, and the natural twist is $K_B^n=\mathcal O(-3n,-2n)$.
Let $\omega_{\CP^2}$ and $\omega_{\CP^1}$ be the Fubini--Study forms of
the two factors, normalised to have integral periods.  The two-form
$\beta=3\omega_{\CP^2}-4\omega_{\CP^1}$, pulled back from the base, is
closed, of type $(1,1)$ and primitive, hence harmonic on the total
space.  Combining it with the natural $L^2$ curvature gives an
invariant connection with harmonic curvature on each of these bundles,
\begin{equation}
 A_{t,s}=t\,\frac{\ell^6}{R^6}\,\eta+s\,b,\qquad db=\beta,
 \qquad
 t=\frac{4k+3l}{18},\qquad s=\frac{2k-3l}{18},
 \label{eq:intro-general-connection}
\end{equation}
in the notation of Section~\ref{main:sec:common-calabi-construction}.
Its curvature restricts on the bolt to
$k\,\omega_{\CP^2}+l\,\omega_{\CP^1}$.  It is square integrable only
when $s=0$, i.e.\ for the natural twist.  The part proportional to $s$
is a connection on the base, so it does not change the radial
operators: these are those of the natural twist with $n$ replaced by
$t$.  It changes only the equivariance conditions imposed on the spinors, see below.

\subsection{Results}
\label{sec:intro-results}

We write $V_k$ for the ${\rm SU}(2)$ representation of highest weight
$k$, and $V_{(p,q)}$ for the ${\rm SU}(3)$ representation of highest
weight $(p,q)$, so that $V_{(1,0)}=\mathbf3$ and
$\dim V_{(p,q)}=\tfrac12(p+1)(q+1)(p+q+2)$.  We write $D_\pm$ for the
two chiral parts of the twisted Dirac operator.  The spinor components
used in the main text are denoted $z,z_1,z_2,z_3,\tilde z,\tilde z_1,
\tilde z_2,\tilde z_3$ in positive chirality and
$w,w_1,w_2,w_3,\tilde w,\tilde w_1,\tilde w_2,\tilde w_3$ in negative
chirality.

\begin{theorem}[Natural twist]\label{thm:intro-cp1cp2}
For the Calabi--Yau metric on $K_{\CP^1\times\CP^2}$ and the twist
$K_B^n$ with $L^2$ harmonic curvature, the negative-chirality kernel
vanishes for every $n\in\Z$, and
\begin{equation}\label{eq:intro-cp1cp2-kernel}
 \ker_{L^2}D_+^{(n)}\cong
 \begin{cases}
 \displaystyle\bigoplus_{j=0}^{n-1}
       V_{2j}\otimes V_{(3j,0)},&n>0,\\[4mm]
 0,&n=0,\\[2mm]
 \displaystyle\bigoplus_{j=0}^{|n|-1}
       V_{2j}\otimes V_{(0,3j)},&n<0,
 \end{cases}
 \qquad
 \dim\ker_{L^2}D_+^{(n)}=\frac{n^2(9n^2-5)}4.
\end{equation}
The modes of positive charge lie in the component $z_3$, and those of
negative charge in $\tilde z_3$.
\end{theorem}

The first mode is a singlet at $|n|=1$.  The kernel lies in a single
eight-dimensional chirality, so by
\eqref{eq:intro-Weyl-decomposition} it gives a chiral
four-dimensional spectrum.  It contains, however, neither an
${\rm SU}(3)$ triplet nor an ${\rm SU}(2)$ doublet.

\begin{theorem}[General twists]\label{thm:intro-general}
For the connection \eqref{eq:intro-general-connection} on the bundle
restricting to $\mathcal O(-k,-l)$, the $L^2$ kernel of the twisted
Dirac operator is the direct sum, over the fibre degree $d\geq0$, of
the following families, each with multiplicity one whenever its
conditions hold, together with their conjugates:
\begin{equation}
\begin{array}{c|c|c|c}
\text{component} & \text{chirality} & {\rm SU}(2)\times{\rm SU}(3)
\text{ representation} & \text{conditions}\\ \hline
z_3 & + & V_{l-2d-2}\otimes V_{(k-3d-3,0)} &
  l\geq2d+2,\ k\geq3d+3\\
z & + & V_{l-2d-2}\otimes V_{(0,3d-k)} &
  l\geq2d+2,\ k\leq3d,\ t-d>\tfrac34\\
\tilde w & - & V_{2d-l}\otimes V_{(k-3d-3,0)} &
  l\leq2d,\ k\geq3d+3,\ t-d>\tfrac12
\end{array}
\label{eq:intro-general-families}
\end{equation}
The conjugate families are obtained by applying
\eqref{eq:intro-general-families} to $(-k,-l)$ and conjugating the
${\rm SU}(3)$ representation.  They lie in the components $\tilde z_3$,
$\tilde z$ and $w$.
\end{theorem}

This is Theorem~\ref{cp1cp2:thm:general-kernel}.  The fibre degree $d$
is the order of vanishing of the mode at the bolt.  For the natural
twist only the $z_3$ family survives, and it reproduces
Theorem~\ref{thm:intro-cp1cp2}.  In contrast with the natural twist, a
general twist can have zero modes of negative chirality; for example,
$(k,l)=(3,0)$ gives a single singlet in $\tilde w$.  

\subsection{Method}
\label{sec:intro-equivariance}

The principal orbits are homogeneous spaces $G/H$ with non-trivial
continuous isotropy.  We describe spinors on them equivariantly.  Let
$\rho:H\to{\rm GL}(S)$ be the lift to the spinor module of the
isotropy representation, and $\chi:H\to{\rm U}(1)$ the character of
the homogeneous twisting line bundle.  The twisted spinor bundle over
an orbit is
\begin{equation}
 \mathcal S_\chi=G\times_H(S\otimes\C_\chi),
 \label{eq:intro-associated-spinor-bundle}
\end{equation}
and its sections are functions $\Psi:G\to S$ with
\begin{equation}
 \Psi(gh)=\rho(h)^{-1}\chi(h)^{-1}\Psi(g),
 \qquad
 R_X\Psi=-\bigl(\rho_*(X)+\chi_*(X)\bigr)\Psi
 \quad (X\in\mathfrak h).
 \label{eq:intro-finite-equivariance}
\end{equation}
This is the standard homogeneous-bundle method, used for spinor
spectra on spheres in \cite{CamporesiHiguchi:1996} and for twisted
Dirac operators on coset spaces, including $\CP^2$, in
\cite{Dolan:2003}.  We illustrate it on $\CP^1$ and $\CP^2$ in
Appendices~\ref{app:sec:s2} and~\ref{app:sec:cp2-coordinate-equivariant},
where it is also compared with a direct coordinate calculation.  The
horizontal part of the Dirac operator is expressed through root
operators of $\mathfrak{su}(2)\oplus\mathfrak{su}(3)$, while the
equivariance conditions fix the allowed weights.  The twisting
connection enters twice: it shifts the equivariance weights through
$\chi$, and it modifies the radial part of the operator.

With this set-up, each chiral equation becomes a matrix of radial
operators and root operators acting on eight component functions.
Imposing that each component is annihilated separately by its radial
operator and by the relevant root operators gives the
\emph{separated extremal-weight ansatz}.  Its solutions are
extremal-weight vectors with explicit radial profiles, and a two-sided
radial test decides square integrability at the bolt and at infinity.

The main analytic task is to prove that the separated families
exhaust the $L^2$ kernel, i.e.\ that no cancellations between
components produce further zero modes.  The mechanism is shown in its
simplest form for Eguchi--Hanson in Appendix~\ref{app:sec:EH-termwise}.
One squares the Dirac operator, adds a multiple of the first-order
equation chosen to cancel the couplings to the extremal components,
and integrates by parts with respect to a modified radial measure,
obtaining a sum of non-negative terms.  The radial geometry of the
canonical bundle is universal
(Section~\ref{main:sec:common-calabi-construction}).  A two-stage
argument first isolates the extremal components, using an auxiliary
radial measure, and then returns to the physical Weitzenb\"ock
identity for the remaining components.  For the general twists the
auxiliary measure is justified by a localisation argument
(Lemma~\ref{cp1cp2:lem:localisation}), which requires only physical
square integrability.

\subsection{An interpretation: cohomology of the zero section}
\label{sec:intro-Dolbeault-spectra}

The spectra in Theorems~\ref{thm:intro-cp1cp2}
and~\ref{thm:intro-general} have a simple description in terms of
holomorphic geometry on the bolt.  It is not used in the proofs, which
are direct computations with the twisted Dirac operator, but it is the
language in which the comparison with the Standard Model in
Section~\ref{sec:intro-general-twists} is formulated.

\paragraph{Spinors as forms.}
Since $M$ is Ricci-flat K\"ahler, its canonical bundle is trivial, and
the spinor bundle can be identified with the bundle of $(0,q)$-forms,
$S\cong\Lambda^{0,*}$.  The Dirac operator twisted by a holomorphic
line bundle $L$ becomes
\begin{equation}
 D=\sqrt2\,\bigl(\bar\partial_L+\bar\partial_L^{\,*}\bigr),
 \label{eq:intro-Dolbeault-Dirac}
\end{equation}
acting on $L$-valued $(0,q)$-forms, and the two chiralities are the
two parities of the form degree.  Each of the spinor components used
in the main text corresponds to a definite form, built from the
$(0,1)$-forms $\bar\vartheta^1,\bar\vartheta^2$ along $\CP^2$,
$\bar\vartheta^3$ along $\CP^1$ and $\bar\vartheta^0$ along the fibre;
see Section~\ref{main:subsec:common-Dolbeault-dictionary}.  For example
$z_3=\bar\vartheta^{123}$ is a horizontal $(0,3)$-form, and
$\tilde z_3=\bar\vartheta^0$ is a vertical $(0,1)$-form.

\paragraph{The zero section and Serre duality.}
The normal bundle of the zero section $B\subset K_B$ is $K_B$ itself.
Near $B$ a holomorphic object can be expanded in powers of the fibre
coordinate, and a mode of fibre degree $d$ vanishes to order $d$ at the
bolt.  On $\CP^a$, $\mathcal O(j)$ denotes the $j$th power of the
hyperplane bundle.  For $j\geq0$ its holomorphic sections are the
homogeneous polynomials of degree $j$ in $a+1$ variables, and for $j<0$
there are none.  The canonical bundle is $K_{\CP^a}=\mathcal O(-a-1)$,
so $K_B=\mathcal O(-3,-2)$.  If $X$ is a compact complex manifold of
dimension $r$ and $F$ a holomorphic vector bundle on $X$, Serre duality
states
\begin{equation}\label{eq:intro-Serre-duality}
 H^{r}(X,F)\simeq H^0(X,K_X\otimes F^*)^*,
\end{equation}
where $H^r$ is the top Dolbeault cohomology and the outer $*$ is the
dual vector space \cite{Wells:2008}.  The duality is invariant under
the symmetries of $F$, so the left-hand side carries the dual of the
representation on holomorphic sections.

\paragraph{The natural twist.}
For positive charge the modes lie in the horizontal $(0,3)$-form
component $z_3$, and the coefficient of fibre degree $d$ is a
$(0,3)$-form on $B$ with values in $K_B^n\otimes K_B^{-d}$.  By
\eqref{eq:intro-Serre-duality},
\begin{equation}
 \ker_{L^2}D_+^{(n)}\cong
 \bigoplus_{d\geq0}H^{3}\bigl(B,K_B^{n-d}\bigr)
 \cong\bigoplus_{d\geq0}H^0\bigl(B,K_B^{1-n+d}\bigr)^*
 =\bigoplus_{j=0}^{n-1}H^0\bigl(B,\mathcal O(3j,2j)\bigr)^*,
 \label{eq:intro-Dolbeault-formula}
\end{equation}
with $j=n-1-d$.  The sections of $\mathcal O(3j,2j)$ are products of
homogeneous polynomials of degrees $3j$ and $2j$, which carry
$V_{(3j,0)}\otimes V_{2j}$.  This reproduces
\eqref{eq:intro-cp1cp2-kernel}.  The linked degrees $(3j,2j)$ explain
both the absence of an ${\rm SU}(3)$ triplet and the absence of an
${\rm SU}(2)$ doublet.

\paragraph{General twists.}
For a general twist the form degree can be distributed between the two
factors of the bolt and the fibre.  Write $L=\mathcal O(-k,-l)$ and
$N=K_B=\mathcal O(-3,-2)$ for the normal bundle.  A mode of fibre degree
$d$ with no fibre factor is holomorphic along the fibres, and its
coefficient is a form on $B$ with values in $L\otimes N^{-d}$.  A mode
with the fibre factor $\bar\vartheta^0$ is antiholomorphic along the
fibres, and since $\bar\vartheta^0$ takes values in $N$, its coefficient
has values in $L\otimes N^{d+1}$.  The analogue of
\eqref{eq:intro-Dolbeault-formula} for every twist is then
(Theorem~\ref{cp1cp2:thm:general-dolbeault})
\begin{equation}
 \ker_{L^2}D\;\cong\;
 \bigoplus_{\substack{h\in\{1,2,3\},\ d\geq0:\\ t-d>1-h/4}}
 H^h\bigl(B,\mathcal O(3d-k,\,2d-l)\bigr)
 \;\oplus\;
 \bigoplus_{\substack{h\in\{0,1,2\},\ d\geq0:\\ -t-d>(1+h)/4}}
 H^h\bigl(B,\mathcal O(-k-3d-3,\,-l-2d-2)\bigr),
 \label{eq:intro-general-dolbeault}
\end{equation}
with $t=(4k+3l)/18$.  Each summand is a single family of
Theorem~\ref{thm:intro-general}.  By the Künneth formula, and since
$\CP^2$ has no cohomology of degree one, each group is a product of a
group on $\CP^2$ and a group on $\CP^1$, and Bott's theorem and Serre
duality \eqref{eq:intro-Serre-duality} give its representation:
\begin{equation}
{\renewcommand{\arraystretch}{1.3}
\begin{array}{c|c|c|c}
\text{component} & \text{class on the bolt} & \text{representation} &
\text{condition}\\ \hline
z_3 & H^2(\CP^2,\mathcal O(3d-k))\otimes H^1(\CP^1,\mathcal O(2d-l)) &
 V_{l-2d-2}\otimes V_{(k-3d-3,0)} & -\\
z & H^0(\CP^2,\mathcal O(3d-k))\otimes H^1(\CP^1,\mathcal O(2d-l)) &
 V_{l-2d-2}\otimes V_{(0,3d-k)} & t-d>\tfrac34\\
\tilde w & H^2(\CP^2,\mathcal O(3d-k))\otimes H^0(\CP^1,\mathcal O(2d-l)) &
 V_{2d-l}\otimes V_{(k-3d-3,0)} & t-d>\tfrac12\\ \hline
\tilde z_3 & H^0(\CP^2,\mathcal O(-k'))\otimes H^0(\CP^1,\mathcal O(-l')) &
 V_{-l'}\otimes V_{(0,-k')} & -\\
w & H^0(\CP^2,\mathcal O(-k'))\otimes H^1(\CP^1,\mathcal O(-l')) &
 V_{l'-2}\otimes V_{(0,-k')} & -t-d>\tfrac12\\
\tilde z & H^2(\CP^2,\mathcal O(-k'))\otimes H^0(\CP^1,\mathcal O(-l')) &
 V_{-l'}\otimes V_{(k'-3,0)} & -t-d>\tfrac34
\end{array}}
\label{eq:intro-general-dolbeault-table}
\end{equation}
where in the last three rows $k'=k+3d+3$ and $l'=l+2d+2$.  The upper
half is the list \eqref{eq:intro-general-families}, the lower half its
conjugate, and the representations are exactly those of
Theorem~\ref{thm:intro-general}.  So every part of the kernel, for every
twist, is a cohomology class on the bolt.  The natural twist is the case
$(k,l)=(3n,2n)$, where only the $z_3$ row survives and
\eqref{eq:intro-general-dolbeault} reduces to
\eqref{eq:intro-Dolbeault-formula}.  For $z_3$ and $\tilde z_3$ the
condition at infinity holds whenever the group is non-zero; for the
other four components it is a genuine condition, which removes classes
allowed by holomorphic geometry.  For example, for $(k,l)=(0,2)$ the
class $H^0(\CP^2,\mathcal O)\otimes H^1(\CP^1,\mathcal O(-2))$ is non-zero,
but $t=\tfrac13$ violates $t>\tfrac34$, so the $z$ family is empty.
Holomorphic sections of the twisting bundle, i.e.\ the groups with
$h=0$ and no fibre factor, never give zero modes: whenever such a group is non-zero, the condition at infinity $t-d>1$ fails.

At fibre degree $d=0$, the case used in the comparison with the Standard
Model, a mode with form degrees $(i,i',f)$ along $\CP^2$, $\CP^1$ and the
fibre therefore carries the representation
\begin{equation}
 H^{i}\bigl(\CP^2,\mathcal O(-k-3f)\bigr)\otimes
 H^{i'}\bigl(\CP^1,\mathcal O(-l-2f)\bigr)
 \label{eq:intro-bolt-cohomology}
\end{equation}
(Proposition~\ref{cp1cp2:prop:bolt-cohomology}).

\paragraph{A conjecture for a general base.}
The description \eqref{eq:intro-general-dolbeault} does not use any
special property of $\CP^1\times\CP^2$, and the same description holds
on $K_{\CP^1}$ (Eguchi--Hanson) and on $K_{\CP^2}$, where we have also
determined the complete kernel (Appendices~\ref{app:sec:KCP2}
and~\ref{app:sec:EH-termwise}).  In all three cases the $L^2$ kernel is
a sum of Dolbeault cohomology groups of the bolt, each realised exactly
once if a condition at infinity holds.  The radial part of this
statement is proved for every base in Section~\ref{main:sec:common-calabi-construction};
only the identification of the angular functions with classes on the
bolt depends on the base.  We therefore conjecture:

\begin{conjecture}\label{conj:intro-general}\label{app:thm:general-n-kernel}
Let $B$ be a compact homogeneous K\"ahler--Einstein manifold of complex
dimension $r$, and let $K_B$ carry Calabi's complete Ricci-flat metric.
Let $L$ be a homogeneous line bundle on $K_B$ with an invariant
connection whose curvature is $t$ times the $L^2$ harmonic two-form of
Section~\ref{main:sec:common-calabi-construction}, plus the pull-back of
a primitive harmonic form on $B$.  Then, as representations of the
isometry group, the $L^2$ kernel of the twisted Dirac operator is
\begin{equation}
 \ker_{L^2}D\;\cong\;
 \bigoplus_{\substack{h,d:\\ t-d>1-h/(r+1)}}H^h\bigl(B,L\otimes N^{-d}\bigr)
 \;\oplus\;
 \bigoplus_{\substack{h,d:\\ -t-d>(1+h)/(r+1)}}H^h\bigl(B,L\otimes N^{d+1}\bigr),
 \label{eq:intro-conjecture}
\end{equation}
where $N=K_B$ is the normal bundle of the bolt, $h\in\{0,\dots,r\}$ is
the form degree along $B$, and $d\in\Z_{\geq0}$ is the fibre degree.
\end{conjecture}

\noindent For $B=\CP^1\times\CP^2$, $r=3$, this is
\eqref{eq:intro-general-dolbeault}, which we prove for every twist.  For
$B=\CP^1$ and $B=\CP^2$ it is proved in Appendices~\ref{app:sec:KCP2}
and~\ref{app:sec:EH-termwise}.  It also agrees with the kernel on the
canonical bundle of the flag manifold $F_{1,2}$, $r=3$, computed for the
natural twists $K_B^n$, $n\in\tfrac12\Z$, in \cite{KrasnovCompanion}.
There $K_B=\mathcal O(-2,-2)$, the bundles $K_B^{n-d}$ have cohomology
only in degree $0$ or $3$, and \eqref{eq:intro-conjecture} gives
$H^3(B,K_B^{n-d})\cong V_{(2j,2j)}$ with $j=n-1-d\geq0$ for $n>0$, and
the conjugate classes $H^0(B,K_B^{n+d+1})$ for $n<0$; this is the
kernel found there, including the absence of modes at $|n|=\tfrac12$ and
of negative chirality.  The conjecture is a statement about
complete Ricci-flat Kähler manifolds that is independent of the physics
applications, and it is well tested: in every case in which we have
computed the kernel, including the conditions at infinity that remove
classes allowed by holomorphic geometry, it gives the right answer.  We
expect that it can be proved by the methods of this paper, but we do not
attempt this here.

\subsection{Why a single twist cannot give a generation}
\label{sec:intro-physics}

We now come back to the physics interpretation.
The natural twist produces no triplets and no doublets.  This is not
an accident of the particular twist.  Recall the centres of the two
groups.  The centre of ${\rm SU}(3)$ consists of the three scalar
matrices $\omega^j\mathrm{Id}$, $j=0,1,2$, with $\omega=e^{2\pi\im/3}$.
On the irreducible representation $V_{(p,q)}$ the element
$\omega\mathrm{Id}$ acts as the scalar $\omega^{p+2q}$, and the residue
of $p+2q$ modulo three is called the \emph{triality} of $V_{(p,q)}$.
The centre of ${\rm SU}(2)$ is $\{\pm\mathrm{Id}\}$, and $-\mathrm{Id}$
acts on $V_k$ as $(-1)^k$, i.e.\ by $-1$ on doublets and by $+1$ on
odd-dimensional representations.  The centre acts trivially on $K_B$:
scalar matrices act trivially on projective spaces, and also on the
fibres of the canonical bundle.

\begin{proposition}[Central-character selection rule]
\label{prop:intro-central-character}
Suppose that ${\rm SU}(3)\times{\rm SU}(2)$ acts on the twisting line
bundle, preserving its connection.  Then each element $z$ of the centre
acts on all twisted spinor fields, and in particular on all zero modes,
as multiplication by one and the same phase $\chi(z)$, which depends
only on the twisting bundle.  Consequently all irreducible
representations in the kernel have the same triality and the same
${\rm SU}(2)$ centre parity.
\end{proposition}

The proof is simple. A central element $z$ moves no point of the manifold, so it acts on
each fibre of the twisted spinor bundle by a linear map.  On the
spinor factor this map lifts the identity rotation of the tangent
space, so it is $\pm1$, and the sign is the same everywhere by
continuity.  On the line bundle it is multiplication by a phase
$c(x)$.  Since $z$ preserves the connection, $c$ is covariantly
constant, hence constant.  Thus $z$ acts on every twisted spinor field
as the constant $\chi(z)=\pm c$.

The proposition uses neither the metric, the particular connection,
the $L^2$ condition nor the completeness of the separated families.
For the bundle restricting to $\mathcal O(-k,-l)$, every zero mode has
triality $\equiv k\pmod3$ and ${\rm SU}(2)$ highest weight $\equiv
l\pmod2$.  The natural twist $K_B^n=\mathcal O(-3n,-2n)$ therefore
gives only modes of triality $0$ and odd ${\rm SU}(2)$ dimension.

A Standard Model generation, written in terms of left-handed Weyl
fermions, consists of multiplets with four different combinations of
triality and ${\rm SU}(2)$ centre parity:
\begin{center}
\renewcommand{\arraystretch}{1.15}
\begin{tabular}{c|c|c|c}
multiplet & ${\rm SU}(3)\times{\rm SU}(2)$ & triality &
action of $-\mathrm{Id}\in{\rm SU}(2)$\\ \hline
$Q$ & $(\mathbf3,\mathbf2)$ & $1$ & $-1$\\
$u^c,\ d^c$ & $(\overline{\mathbf3},\mathbf1)$ & $2$ & $+1$\\
$L$ & $(\mathbf1,\mathbf2)$ & $0$ & $-1$\\
$e^c\ (\nu^c)$ & $(\mathbf1,\mathbf1)$ & $0$ & $+1$
\end{tabular}
\end{center}

\begin{corollary}\label{cor:intro-no-generation}
For a fixed equivariant line-bundle twist, with any invariant
connection, all zero modes belong to a single row of the table above.
A given twist can therefore produce at most one of the four types of
multiplets $Q$, $(u^c,d^c)$, $L$, $e^c$, and never a complete
Standard Model generation, whatever hypercharge assignment is chosen.
\end{corollary}

The reason is simple.  A single twisted Weyl field is acted on by the
centre of ${\rm SU}(3)\times{\rm SU}(2)$ through one phase, whereas the
fields of a generation carry four different central characters.  The
row is fixed by the residues of $(k,l)$: $Q$ requires
$k\equiv1\pmod3$ and $l$ odd, $u^c$ and $d^c$ require $k\equiv2\pmod3$
and $l$ even, $L$ requires $k\equiv0\pmod3$ and $l$ odd, and $e^c$
requires $k\equiv0\pmod3$ and $l$ even.  A generation can therefore
arise only from several twisted fields, i.e.\ from several twists.

\subsection{One generation from several twists}
\label{sec:intro-general-twists}

Corollary~\ref{cor:intro-no-generation} says that a generation needs
several twisted fields.  We now ask whether a suitable collection of
line-bundle twists can produce exactly the multiplets of one Standard
Model generation, with the correct hypercharges.  It can, provided three
choices are made by hand: which twists are present, how the hypercharge
is assigned, and which half of a vector-like set of modes is kept.  We
describe the result and then say plainly what is put in.

\paragraph{The target.}
In ${\rm SO}(10)$ grand unification one writes $\C^5=\C^3\oplus\C^2$,
with ${\rm SU}(3)$ and ${\rm SU}(2)$ acting on the two summands.  The
Dirac spinor of ${\rm Spin}(10)$ is the exterior algebra
\begin{equation}
 \Lambda^\bullet\C^5=\bigoplus_{\hat p=0}^3\bigoplus_{\hat q=0}^2
 \Lambda^{\hat p}\C^3\otimes\Lambda^{\hat q}\C^2,
\end{equation}
and the hypercharge
$Y={\rm diag}(-\tfrac13,-\tfrac13,-\tfrac13,\tfrac12,\tfrac12)$ acts on
the cell $(\hat p,\hat q)$ as
\begin{equation}
 Y=-\frac{\hat p}3+\frac{\hat q}2 .
 \label{eq:intro-spin10-Y}
\end{equation}
The even cells form the $\mathbf{16}$, the left-handed multiplets
$\nu^c$, $Q$, $u^c$, $d^c$, $L$, $e^c$ at $(\hat p,\hat q)=(0,0)$,
$(1,1)$, $(2,0)$, $(2,2)$, $(3,1)$, $(0,2)$, and the odd cells their
right-handed conjugates.

\paragraph{Exterior powers as cohomology of the bolt.}
The bolt is $B=\mathbb P(\C^3)\times\mathbb P(\C^2)$.  By the Borel--Weil
theorem and Serre duality (Lemma~\ref{cp1cp2:lem:exterior-cohomology}),
every exterior power of $\C^3$ and of $\C^2$ is the cohomology of a line
bundle on the corresponding factor:
\begin{equation}
\begin{array}{ll}
 \Lambda^0\C^3\cong H^2(\CP^2,\mathcal O(-3)), &
 \Lambda^1\C^3\cong H^2(\CP^2,\mathcal O(-4)),\\
 \Lambda^2\C^3\cong H^0(\CP^2,\mathcal O(1)), &
 \Lambda^3\C^3\cong H^0(\CP^2,\mathcal O),\\
 \Lambda^0\C^2\cong H^1(\CP^1,\mathcal O(-2)), &
 \Lambda^2\C^2\cong H^0(\CP^1,\mathcal O),\\
 \multicolumn{2}{l}{\Lambda^1\C^2\cong H^1(\CP^1,\mathcal O(-3))
 \cong H^0(\CP^1,\mathcal O(1)).}
\end{array}
\label{eq:intro-exterior-list}
\end{equation}
This uses the small rank of the Standard Model groups: for
$\dim V\geq4$ the representation $\Lambda^2V$ is not the cohomology of
any line bundle on $\mathbb P(V)$.  There are sixteen products of these
classes.  By \eqref{eq:intro-bolt-cohomology} and the conditions at
infinity of Theorem~\ref{cp1cp2:thm:general-dolbeault}, exactly fourteen
of them are realised by $L^2$ zero modes that do not vanish on the bolt,
each once, for the twists
\begin{equation}
 \pm(4,3),\ \pm(4,-1),\ \pm(4,0),\ \pm(4,2),\ \pm(3,3),\ \pm(3,0),\
 \pm(3,2)
 \label{eq:intro-exterior-twists}
\end{equation}
(Corollary~\ref{cp1cp2:cor:exterior-modes}).  Every cell of
$\Lambda^\bullet\C^5$ is realised, the cells of $Q$ and $\overline Q$
twice, and these twists carry nothing else
(Lemma~\ref{cp1cp2:lem:SM-twists}).  The two missing classes lie
exactly on the bound for square integrability, and are duplicates of the
lepton doublet cells.  The fourteen twists are
\emph{singled out} because their kernels are of Standard Model type; the
zero-mode problem does not prefer them to any other twists.

\paragraph{Hypercharge.}
A mode realising the cell $(\hat p,\hat q)$ is assigned the hypercharge
\eqref{eq:intro-spin10-Y} of the cell.  In terms of the twist and the
form degrees $(i,i')$ of the mode along $\CP^2$ and $\CP^1$,
\begin{equation}
 Y=Y_0+i-2i',\qquad Y_0=-\frac k3+\frac l2 .
 \label{eq:intro-spin10-hypercharge}
\end{equation}
The twist charge $Y_0$ is the charge of the twisting bundle; it measures
the flux of the primitive form $\beta=3\omega_{\CP^2}-4\omega_{\CP^1}$,
and its fractional part is fixed by the central character of
Proposition~\ref{prop:intro-central-character}, which is how the global
structure $({\rm SU}(3)\times{\rm SU}(2)\times{\rm U}(1))/\Z_6$ of the
Standard Model group arises.  But $Y_0$ is not the hypercharge.  The
integer $i-2i'$ vanishes for four of the seven multiplets and is $\pm2$
for the other three. The integer comes from a determinant factor in the
identification of cohomology with exterior powers, and it is not the
charge of any symmetry of the twisted Dirac operators
(Section~\ref{cp1cp2:subsec:hypercharge-quotient}).  The hypercharge is
therefore imposed through the dictionary \eqref{eq:intro-spin10-Y}, which means by hand.

\paragraph{One generation.}
The fourteen modes come in seven pairs $\pm(k,l)$, exchanged by complex
conjugation, which is a symmetry of the whole problem and preserves the
eight-dimensional chirality.  They form a generation and a mirror generation, together with a
second copy of $Q$ and of $\overline Q$.  Keeping one member of each pair
gives a generation and the second copy of $Q$; we do this by a rule.

\begin{theorem}[One generation]\label{thm:intro-generation}
Among the fourteen zero modes of the twists
\eqref{eq:intro-exterior-twists}, the seven whose eight-dimensional
chirality equals the ${\rm Spin}(10)$ chirality of their cell give,
with the four-dimensional chirality of
\eqref{eq:intro-Weyl-decomposition} and the hypercharge
\eqref{eq:intro-spin10-hypercharge}, the left-handed multiplets of one
Standard Model generation, including a right-handed neutrino, with
their Standard Model hypercharges, together with a second copy of $Q$.
They are listed in Table~\ref{tab:intro-generation}.  The other seven
modes give the conjugate multiplets.
\end{theorem}

\begin{table}[H]
\centering
\renewcommand{\arraystretch}{1.2}
\begin{tabular}{c|c|c|c|c|c}
left-handed multiplet & $Y$ & twist $(k,l)$ & component &
8D chirality & $(\hat p,\hat q)$\\ \hline
$Q=(\mathbf3,\mathbf2)$ & $\tfrac16$ & $(4,3)$ & $z_3$ & $+$ & $(1,1)$\\
 & $\tfrac16$ & $(-4,1)$ & $w$ & $-$ & $(2,1)$\\
$u^c=(\overline{\mathbf3},\mathbf1)$ & $-\tfrac23$ & $(4,0)$ & $\tilde w$
 & $-$ & $(1,2)$\\
$d^c=(\overline{\mathbf3},\mathbf1)$ & $\tfrac13$ & $(-4,-2)$ &
 $\tilde z_3$ & $+$ & $(2,2)$\\
$L=(\mathbf1,\mathbf2)$ & $-\tfrac12$ & $(-3,-3)$ & $\tilde z_3$ & $+$ &
 $(3,1)$\\
$e^c=(\mathbf1,\mathbf1)$ & $1$ & $(-3,0)$ & $w$ & $-$ & $(3,0)$\\
$\nu^c=(\mathbf1,\mathbf1)$ & $0$ & $(3,2)$ & $z_3$ & $+$ & $(0,0)$
\end{tabular}
\caption{One generation from the twists of $K_{\CP^1\times\CP^2}$
(Theorem~\ref{cp1cp2:thm:one-generation}).  A mode of negative
eight-dimensional chirality is a right-handed fermion; it lies in an
odd cell and is listed through its left-handed conjugate, which lies
in the even cell $(3-\hat p,2-\hat q)$.  The rule keeps both sources
$(4,3)$ and $(-4,1)$ of $Q$ and discards their conjugates $(-4,-3)$ and
$(4,-1)$; of these, we use only $(-4,1)$, for the reason given in
Section~\ref{sec:intro-higgs}.}
\label{tab:intro-generation}
\end{table}

The rule of the theorem is equivalent to requiring that every mode
realise a Standard Model field with its Standard Model hypercharge: the
modes it discards realise the mirror fields.  It states the answer
rather than deriving it.  With the source $(-4,1)$ of $Q$ the
generation has a simple organisation: the $\mathbf{10}$ of ${\rm SU}(5)$,
containing $Q$, $u^c$ and $e^c$, comes from negative and
$\overline{\mathbf5}\oplus\mathbf1$ from positive eight-dimensional
chirality.  

\subsection{The Higgs field and the masses}
\label{sec:intro-higgs}

The fourteen modes of Theorem~\ref{thm:intro-generation} are separate
twisted fields, and nothing so far couples one to another.  The field
that does is the Higgs field (Section~\ref{cp1cp2:sec:higgs}).  The
mechanism is the standard one, already mentioned in
Section~\ref{sec:intro-motivation}: the Higgs doublet is the component
of a higher-dimensional gauge field along the internal space
\cite{Manton:1979,Fairlie:1979,ForgacsManton:1980}, the idea now known
as gauge--Higgs unification \cite{Hosotani:1983}.  In a monopole
background on $S^2$ the components between blocks of different monopole
charge are tachyonic \cite{RSS:1983inst}, and Dvali, Randjbar-Daemi and
Tabbash used exactly such components, between twists differing by three
units on $\CP^1$, as the Higgs doublet on $\CP^1\times\CP^2$
\cite{DRT:2002}.  What is specific to our setting is the holomorphic
description below and the scalar partner of the doublet.

\paragraph{The Higgs as an off-diagonal connection.}
Two spinor fields twisted by $L_1$ and $L_2$ are one field twisted by
$L_1\oplus L_2$ with a diagonal connection.  The off-diagonal
$(0,1)$-part $\gamma$ of a connection on this sum is a class in the
Dolbeault cohomology of $L_1\otimes L_2^{-1}$, and to first order it
couples the zero modes through the overlap
$\int\langle\psi_1,\gamma\wedge\psi_2\rangle$.  For the twists of
Theorem~\ref{thm:intro-generation} the only class with the
representation of the Standard Model Higgs is
$H^0(\CP^2,\mathcal O)\otimes H^1(\CP^1,\mathcal O(-3))$.  In homogeneous
coordinates $y$ on $\CP^1$ it is
\begin{equation}
 \gamma_c=\frac{(c_1\bar y_1+c_2\bar y_2)\,
 (\bar y_1\,d\bar y_2-\bar y_2\,d\bar y_1)}{|y|^6},
 \qquad c\in\C^2 ,
\end{equation}
and the doublet $c$ has hypercharge $-\tfrac12$: it is a Higgs doublet
$H_d$, in the form of a one-form.  

\paragraph{What the one-form does.}
The overlap $\int\langle\psi_1,\gamma\wedge\psi_2\rangle$ is non-zero
only if, on the bolt, the class of $\psi_1$ is the product of the
classes of $\gamma$ and $\psi_2$
(Section~\ref{cp1cp2:subsec:higgs-pairs}).  The $\CP^2$ factor of
$\gamma$ is $H^0(\CP^2,\mathcal O)$, so the $\CP^2$ class does not
change.  On $\CP^1$, multiplication by the class of $\gamma$ acts on the
classes \eqref{eq:intro-exterior-list} as
\begin{equation}
 H^0(\CP^1,\mathcal O(1))\to H^1(\CP^1,\mathcal O(-2)),\qquad
 H^0(\CP^1,\mathcal O)\to H^1(\CP^1,\mathcal O(-3)),
\end{equation}
that is, $\Lambda^1\C^2\to\Lambda^0\C^2$ and
$\Lambda^2\C^2\to\Lambda^1\C^2$, which is how a doublet acts on exterior
powers.  It raises the form degree on $\CP^1$ from $0$ to $1$.  In terms
of twists, a mode at $(k,l)$ is joined to a mode at $(k,l+3)$.  Among
the fourteen twists \eqref{eq:intro-exterior-twists} this gives six
pairs,
\begin{equation}
 \{(-3,-3),(-3,0)\},\qquad \{(-4,-2),(-4,1)\},\qquad
 \{(-4,-3),(-4,0)\},
\end{equation}
and their conjugates.  The two members of each pair have opposite
eight-dimensional chirality, so each coupling is Hermitian.  Read
with Table~\ref{tab:intro-generation}, three of the six pairs are
couplings of the generation,
\begin{equation}\label{Higgs-couplings}
 L\,e^c:\ (-3,-3)\to(-3,0),\qquad
 d^c\,Q:\ (-4,-2)\to(-4,1),\qquad
 u^c\,Q:\ (4,0)\to(4,3),
\end{equation}
and the other three join modes of the mirror generation.  The down- and
up-type couplings use different sources of $Q$; we return to this after
the leptons.

\emph{Leptons.}  There is a single lepton coupling because there is a
single $L^2$ lepton doublet.  Since $\Lambda^1\C^2$ is both
$H^0(\CP^1,\mathcal O(1))$ and $H^1(\CP^1,\mathcal O(-3))$, the cell of
$L$ has two candidate classes on the bolt,
$H^0(\CP^2,\mathcal O)\otimes H^0(\CP^1,\mathcal O(1))$ and
$H^0(\CP^2,\mathcal O)\otimes H^1(\CP^1,\mathcal O(-3))$.  Only the first
is realised by an $L^2$ zero mode, at $(-3,-3)$; the second lies on the
bound of square integrability and is one of the two classes missing
from the fourteen (Corollary~\ref{cp1cp2:cor:exterior-modes}).
Pulled back to $K_B$, an $L_1\otimes L_2^{-1}$-valued $(0,1)$-form is a
twisted spinor, and $\gamma$ is annihilated by the Dirac operator
twisted by $\mathcal O(0,-3)$.  So, the field $\gamma$ representing the Higgs is a zero mode
of the $(0,3)$ twisted Dirac operator, but not an $L^2$ one. This explains why the Higgs one-form has the quantum
numbers of a lepton doublet, as $H_d$ should. 

\emph{Quarks.}  The chirality rule of
Theorem~\ref{thm:intro-generation} leaves two sources of $Q$, $(4,3)$
and $(-4,1)$; it cannot choose between them, since both lie on the
generation side.  Both have the $\CP^1$ class $H^1(\CP^1,\mathcal
O(-3))$, of form degree one, so each is reached by $\gamma$ from exactly
one partner of form degree zero: the source $(-4,1)$ from $d^c$ at
$(-4,-2)$, and the source $(4,3)$ from the up-type mode at $(4,0)$.  A
single $Q$ coupled to both $d^c$ and $u^c$ needs in addition a doublet of
form degree zero, a holomorphic section of $\mathcal O(0,1)$.  This is
the Serre dual of the class of $\gamma$.

\paragraph{The scalar.}
We therefore add a scalar doublet with zero modes
$\varsigma_a=a_1y_1+a_2y_2$, in the way that $\tilde H=\im\sigma_2H^*$ is
dual to $H$; its coefficient is a second doublet $H_u^*$.  It couples
modes of the same chirality through the holomorphic pairing
$\int\Upsilon\wedge\psi_a\wedge\varsigma\,\psi_b$.  We take all Yukawa
couplings to be holomorphic, i.e.\ cup products of classes, which
excludes couplings through $\bar\varsigma$.  With the scalar, each
source of $Q$ couples to both $d^c$ and $u^c$, but through opposite
doublets: $(-4,1)$ couples to $d^c$ through $\gamma$ and to $u^c$ through
$\varsigma$, while $(4,3)$ does the reverse.

\paragraph{The choice of twists.}
We do not derive the generation from the eight-dimensional theory; we
realise it by zero modes, and the twists are chosen by hand so that the
Standard Model is matched (the first problem of
Section~\ref{sec:intro-summary}).  A twisted field comes together with
its conjugate, so what is chosen is a conjugate pair $\pm(k,l)$.  For
the quark doublet there are two candidates, $\pm(4,-1)$ and $\pm(4,3)$.
With $\pm(4,-1)$ the quark doublet couples to $d^c$ through the same
doublet $\gamma$ as the lepton doublet couples to $e^c$, as in the
Standard Model; with $\pm(4,3)$ the roles of the two Higgs doublets in
the quark sector would be reversed.  We therefore use the twelve twists
\begin{equation}
 \pm(4,-1),\ \pm(4,0),\ \pm(4,2),\ \pm(3,3),\ \pm(3,0),\ \pm(3,2),
 \label{eq:intro-twelve-twists}
\end{equation}
and not $\pm(4,3)$.  The pair $\pm(4,3)$ has zero modes, but we do not
include its field, so these modes and their couplings are absent.

\begin{theorem}[Theorem~\ref{cp1cp2:thm:higgs-identification}]
\label{thm:intro-higgs}
For the twelve twists \eqref{eq:intro-twelve-twists}, with holomorphic
couplings to $\gamma$ and $\varsigma$, the Yukawa couplings of the
generation of Theorem~\ref{thm:intro-generation} are exactly
\begin{equation}
 L\,e^c\,H_d,\qquad Q\,d^c\,H_d,\qquad Q\,u^c\,H_u ,
\end{equation}
where $H_d$ is the coefficient $c$ of $\gamma$ and $H_u^*$ the coefficient
$a$ of $\varsigma$.  The right-handed neutrino has no Dirac Yukawa
coupling, and the mirror generation has no up-type coupling.
\end{theorem}

\noindent The pattern is that of a model with two Higgs doublets; with
$H_u=H_d^*$ it is the Standard Model pattern.  Both the scalar and the
holomorphy of the couplings have a natural origin in one more complex
dimension: on $K_{\CP^2}\times K_{\CP^1}$, of which $K_B$ is a Kähler
reduction near its bolt, $\gamma$ and $\varsigma$ are the two parts of
one gauge field, and holomorphy is the choice of one ten-dimensional
chirality (Remark~\ref{cp1cp2:rem:10D}).  We do not develop this lift to 10D further in this paper. 

\paragraph{Masses.}
The Yukawa couplings are overlap integrals of explicit radial profiles
on $K_B$, finite at the bolt and at infinity although the Higgs modes
are not square integrable (Section~\ref{cp1cp2:subsec:masses}).  The
ratio $m_e/m_d$ is independent of all normalisations.  The ratio
$m_u/m_d$ needs the normalisation of $\varsigma$ relative to $\gamma$,
which we fix by taking $\varsigma$ to be the metric dual of $\gamma$.
With a single Higgs doublet, $H_u=H_d^*$, the geometry gives
\begin{equation}
 m_e:m_d:m_u=0.892:1:0.900
\end{equation}
at the compactification scale.  The geometry thus gives
near-universal Yukawa couplings and no hierarchy.  We compute them to
show that they are well defined and computable, not because we expect
the numbers to be of phenomenological significance.

\subsection{What is derived, four problems, and comparison with earlier work}
\label{sec:intro-summary}

\paragraph{Derived.}
The following are properties of the twisted Dirac operators on $K_B$
and of the connections that couple them.
\begin{enumerate}
\item Exactly fourteen twists have a zero mode of Standard Model type
  that does not vanish on the bolt.  They realise every cell of
  $\Lambda^\bullet\C^5$, those of $Q$ and $\overline Q$ twice, and carry
  nothing else.
\item The fractional part of the hypercharge is fixed by the
  representation, through the central character.
\item The off-diagonal part of a connection on two twisting bundles is
  a Higgs doublet, a one-form; its Serre dual is a scalar doublet.
\item With holomorphic couplings, the Standard Model Yukawa pattern is
  realised for one of the two choices of the quark-doublet twist, and
  not for the other.
\item The Yukawa couplings are finite overlap integrals, with
  $m_e:m_d:m_u=0.892:1:0.900$.
\end{enumerate}

\paragraph{The four problems.}
\begin{enumerate}
\item \emph{The twists are chosen by hand.}  Each multiplet comes from
  its own twisted field, and the twelve twists
  \eqref{eq:intro-twelve-twists} are selected because they give the
  answer we want.  Nothing in the construction explains
  why these twists, and not others, are present.
\item \emph{The hypercharge is not geometric.}  It is assigned by the
  dictionary between cohomology on the bolt and exterior powers, and
  differs from the charge $Y_0$ of the twisting bundle by $\pm2$ on three
  multiplets.  The difference has a clear origin, but it is not the
  charge of any symmetry of the twisted Dirac operators.  In particular,
  it is not the charge of the ${\rm U}(1)$ isometry, and there is no
  gauge field that couples to it.
\item \emph{The generation comes with its mirror.}  The modes of the
  twelve twists form a generation and a mirror generation, exchanged by a symmetry of
  the problem.  The chirality rule of Theorem~\ref{thm:intro-generation}
  selects the generation, but it states the answer rather than deriving
  it.  The holomorphic Higgs couplings distinguish the generation from
  the mirror, but they do not remove the mirror.
\item \emph{Symmetry breaking is not determined.}  The Higgs one-form
  $\gamma$ is not square integrable, the term of its energy quadratic in
  $\gamma$ vanishes, and its vacuum expectation value is a parameter.
  The off-diagonal fields that are colour triplets
  \eqref{cp1cp2:eq:other-scalars} are on the same footing as the
  doublet, so nothing in the construction lets the doublet condense
  while keeping colour unbroken.
\end{enumerate}

\paragraph{Comparison with the model of \cite{DRT:2002}.}
The closest earlier construction is that of \cite{DRT:2002}, and the two are
close also in detail: in terms of line bundles on the bolt, their quark
fields and their quark Higgs carry the same classes as our
$\overline Q_R$, $d^c$ and $\gamma$.  Measured against the problems
above, the comparison is as follows.  Problem~1 is shared: their
charges are also chosen by hand, although here the twists with kernels
of Standard Model type are at least classified.  Problem~2 is milder
here: their fermions carry no Standard Model hypercharges at all, while
here every mode carries the hypercharge of its cell, even though this
is not the charge of a symmetry.  Problem~3 is ours alone: their single
ten-dimensional fermion gives a chiral spectrum directly.  Problem~4 is
shared in part.  In both constructions the colour triplets are on the
same footing as the doublets; there they are tachyonic together with
the doublets, here neither is.  Their tree-level tachyonic mass fixes the
electroweak scale at the compactification scale, which the absence of a
tree-level mass here avoids.  Beyond the list, the construction here
gives the Standard Model Yukawa pattern, with leptons and down quarks
coupled to the same doublet, where theirs couples quarks and leptons to
different doublets; it needs the scalar $\varsigma$ in addition to the
gauge field; and $K_B$ is non-compact.  The details are in
Section~\ref{cp1cp2:subsec:DRT}.

\paragraph{Outlook.}
We believe that all these problems can be addressed in a different
construction, a non-abelian twist, in which a single bundle contains a
whole generation; this is the subject of a paper in preparation.  That
construction grew out of the story
told here: the identification of exterior powers with cohomology on the
bolt, the structure of the fourteen modes, the Higgs as an off-diagonal
connection and the problems listed above are what led to it.  This is
why we describe the line-bundle construction in full, as a precursor to what we believe will be
a better geometric construction.

\subsection{Organisation of the paper}
\label{sec:intro-organisation}

Section~\ref{main:sec:common-calabi-construction} presents Calabi's
construction of Ricci-flat metrics on canonical bundles over
K\"ahler--Einstein bases of any complex dimension: the metric, its spin
connection, the twisting connection with $L^2$ harmonic curvature, the
twisted Dirac operator, the universal radial equation with its
conditions for square integrability, the identification of spinors with
forms, and the action of charge conjugation.
Section~\ref{cp1cp2:sec:geometry} specialises it to $B=\CP^1\times\CP^2$:
it describes the base through invariant forms on ${\rm SU}(2)$ and
${\rm SU}(3)$, gives the explicit metric, connection and twisted Dirac
operator, the equivariance conditions, and the dictionary between spinor
components and forms.  Section~\ref{cp1cp2:sec:zero-modes} determines
the $L^2$ kernel for every equivariant line bundle, proves completeness
of the separated families, treats the natural twist as a special case,
and identifies every zero mode with a cohomology class on the bolt.
Section~\ref{cp1cp2:sec:SM} compares the zero modes with one generation:
the fourteen modes of Standard Model type, their hypercharge and its
mismatch with the twist charge, and the chirality rule that gives
Theorem~\ref{thm:intro-generation}.  Section~\ref{cp1cp2:sec:higgs}
introduces the Higgs field as an off-diagonal connection and its scalar
Serre dual, derives the Yukawa couplings and the identification of the
generation, computes the masses, discusses the other off-diagonal
fields, including colour triplets, and compares the construction with
that of \cite{DRT:2002}; Remark~\ref{cp1cp2:rem:10D} describes the
ten-dimensional lift.

The appendices collect the Clifford and ${\rm SU}(3)$ conventions, the
twisted Dirac problems on $\CP^1$ and $\CP^2$, the kernels on the
canonical bundles of $\CP^r$, in particular on $K_{\CP^2}$ and on
Eguchi--Hanson, with the proof of completeness on $K_{\CP^2}$
(Section~\ref{app:subsec:KCP2-completeness}), and the Eguchi--Hanson
completeness argument.

\section{The Calabi construction}
\label{main:sec:common-calabi-construction}

In this section we construct the geometry on which the Dirac operator
acts: the Ricci-flat K\"ahler metric of Calabi on the total space of the
canonical bundle of a K\"ahler--Einstein manifold, the square-integrable
harmonic two-form that defines the natural twist, and the twisted Dirac
operator.  None of this depends on the dimension of the base, and we
develop it for a base of arbitrary complex dimension $r$.  The paper
uses three cases: $r=3$ with $B=\CP^1\times\CP^2$, which is the main
example; $r=1$ with $B=\CP^1$, which is Eguchi--Hanson; and $r=2$ with
$B=\CP^2$.  The main example is worked out in
Section~\ref{cp1cp2:sec:geometry}, and the case $B=\CP^r$, where the
method can be seen in its simplest form, in Appendices~\ref{app:sec:KCP2}
and~\ref{app:sec:EH-termwise}.

We use the following index conventions.  Indices $a,b=1,\dots,2r$ label
an orthonormal frame along the base, and $j=1,\dots,r$ labels the
complex directions along the base, spanned by the pairs $(2j-1,2j)$.
The two directions along the fibre are labelled by letters rather than
numbers: $\varphi$ for the angular direction and $R$ for the radial
one.  Indices $A,B$ run over all $2r+2$ directions.  In the main example
$r=3$, and the fibre directions are numbered $7$ and $8$, as in
Sections~\ref{cp1cp2:sec:geometry} and~\ref{cp1cp2:sec:zero-modes} and in
Appendix~\ref{app:sec:clifford}.

\subsection{The base and its canonical bundle}
\label{main:subsec:common-canonical-circle}

We follow the presentation of Calabi's construction in
\cite[Section~4.1 and Appendix~B]{FranchettiKrasnov:2023}, which is
based on \cite{Calabi:1979}, and use the same notation where this
causes no conflict with the rest of the paper.  The differences are:
the base is denoted $B$ and its K\"ahler form $\Omega_B$, since $M$
denotes the total space; the complex dimension of the base is $r$,
since $n$ denotes the twisting charge; the angle along the fibre is
$\varphi$; and the holomorphic volume form is $\Upsilon$.

\paragraph{The base.}
Let $(B,g_B,\Omega_B)$ be a compact K\"ahler--Einstein manifold of
complex dimension $r$ with positive scalar curvature, and let
$w^1,\dots,w^r$ be local holomorphic coordinates on $B$.  We normalise
the metric so that
\begin{equation}
    \operatorname{Ric}(g_B)=2g_B,
    \qquad
    \rho_B=2\Omega_B,
    \label{main:eq:common-KE-normalization}
\end{equation}
where $\rho_B$ is the Ricci form.  The scalar curvature is then $4r$.
Choose a local orthonormal coframe $\beta^1,\dots,\beta^{2r}$ of $g_B$
adapted to the complex structure, so that $\beta^{2j-1}+\im\beta^{2j}$,
$j=1,\dots,r$, are $(1,0)$-forms and
\begin{equation}
    g_B=\sum_{a=1}^{2r}(\beta^a)^2,
    \qquad
    \Omega_B=\sum_{j=1}^r\beta^{2j-1}\wedge\beta^{2j},
    \label{main:eq:common-base-frame}
\end{equation}
and let $J_{ab}$ be the components of the complex structure,
\begin{equation}
    J_{2j-1,2j}=1,
    \qquad
    J_{ba}=-J_{ab},
    \qquad
    \Omega_B=\tfrac12J_{ab}\beta^a\wedge\beta^b .
    \label{main:eq:common-J-components}
\end{equation}

\paragraph{The Chern connection on the canonical bundle.}
Let $K_B=\Lambda^{r,0}T^*B$ be the canonical bundle, with projection
$\pi:K_B\to B$.  The metric $g_B$ induces a Hermitian product on $K_B$,
and $K_B$ carries the Chern connection $\nabla$, the unique connection
compatible with both the Hermitian product and the holomorphic
structure.  Let $\sigma$ be a local unitary section of $K_B$, for
example a constant multiple of
$(\beta^1+\im\beta^2)\wedge\dots\wedge(\beta^{2r-1}+\im\beta^{2r})$,
and write
\begin{equation}
    \nabla\sigma=\mathfrak a\otimes\sigma .
\end{equation}
Since $\sigma$ is unitary, $\mathfrak a$ is purely imaginary.  The
Chern connection on the anticanonical bundle is the trace of the
Levi--Civita connection, so its curvature is $-\im\rho_B$, and
$d\mathfrak a=\im\rho_B$.  As in \cite{FranchettiKrasnov:2023} we write
$\mathfrak a=2\im a$, with $a$ a real one-form; then, by
\eqref{main:eq:common-KE-normalization},
\begin{equation}
    da=\tfrac12\rho_B=\Omega_B .
    \label{main:eq:common-base-connection}
\end{equation}
Since $\sigma$ is an $(r,0)$-form, $\partial\sigma=0$, and compatibility
with the holomorphic structure, $\nabla^{0,1}=\bar\partial$, gives
\begin{equation}
    d\sigma=\bar\partial\sigma=\mathfrak a\wedge\sigma .
    \label{main:eq:gen-dsigma}
\end{equation}

\paragraph{The fibre coordinate.}
A point of $K_B$ over the domain of $\sigma$ is $\zeta\sigma$ with
$\zeta\in\C$.  Since $\sigma$ is unitary, $|\zeta|$ is the norm of the
point, and we write
\begin{equation}
    \zeta=|\zeta|\,e^{\im\varphi}.
\end{equation}
The angle $\varphi$, of period $2\pi$, is the angular coordinate along
the fibre; it is defined up to the shift that accompanies a change of
unitary section.  The one-form
\begin{equation}
    \theta=d\zeta+\zeta\,\mathfrak a
    \label{main:eq:gen-theta}
\end{equation}
is the $(1,0)$-form along the fibre: it is the covariant differential
of the tautological section, and it is independent of the choice of
$\sigma$ up to the factor by which $\zeta$ changes.  The symbol
$\theta$ without an index is used only in this section and should not
be confused with the coframe $\theta^1,\dots,\theta^6$ of
Section~\ref{cp1cp2:sec:geometry}.  Its modulus and phase give
\begin{equation}
    \frac{\theta}{\zeta}
       =\tfrac12\,d\log|\zeta|^2+\im\eta,
    \qquad
    \eta=d\varphi+2a,
    \label{main:eq:gen-eta-def}
\end{equation}
and $\eta$ is a global connection form on the circle bundle of $K_B$.
Its curvature is
\begin{equation}
    d\eta=2\Omega_B,
    \qquad
    \left[\frac{d\eta}{2\pi}\right]
      =\left[\frac{\rho_B}{2\pi}\right]
      =c_1(B).
    \label{main:eq:common-eta-class}
\end{equation}
For later use we record
\begin{equation}
    d|\zeta|^2=\zeta\bar\theta+\bar\zeta\theta,
    \qquad
    d\theta=\zeta\,d\mathfrak a+d\zeta\wedge\mathfrak a
           =\im\zeta\,\rho_B+\theta\wedge\mathfrak a .
    \label{main:eq:gen-dtheta}
\end{equation}
The explicit form of $\eta$ for $B=\CP^1\times\CP^2$ is given in
Section~\ref{cp1cp2:sec:geometry}, and that of $a$ for $B=\CP^r$ in
the coordinates $w^j$ in Appendix~\ref{app:subsec:CPr}.

\subsection{Calabi's ansatz and the Ricci-flat metric}
\label{main:subsec:common-Calabi-metric}

\paragraph{The ansatz.}
Following Calabi, we look for a K\"ahler form on the total space of
$K_B$ of the form
\begin{equation}
    \omega_M=\lambda\Bigl[u\,\Omega_B+\frac{\im}{2}\,u'\,\theta\wedge\bar\theta\Bigr],
    \label{main:eq:gen-ansatz}
\end{equation}
where $\lambda>0$ is a constant, $u$ is a positive function of
$|\zeta|^2$, and the prime denotes $d/d|\zeta|^2$.  In the conventions
of \cite{FranchettiKrasnov:2023} the coefficient of the fibre term is
$2\im r/s$, with $s$ the scalar curvature of the base, which equals
$\im/2$ with our normalisation.  Together with $\omega_M$ we consider
the $(r+1,0)$-form
\begin{equation}
    \Upsilon=\theta\wedge\sigma=d(\zeta\sigma),
    \label{main:eq:gen-Upsilon}
\end{equation}
where the second equality follows from \eqref{main:eq:gen-dsigma}.

\paragraph{The complex structure and closure.}
The form $\Upsilon$ is closed, decomposable and nowhere zero.  It
therefore defines an integrable complex structure on the total space,
in which the $(1,0)$-forms are spanned by $\theta$ and the pull-backs
of the $(1,0)$-forms of $B$; this is the holomorphic structure of
$K_B$, and $\Upsilon$ is a holomorphic volume form, the one called
$\Omega$ in \cite{FranchettiKrasnov:2023}.  The form $\omega_M$ is of
type $(1,1)$, so $\omega_M\wedge\Upsilon=0$.  It is closed:
by \eqref{main:eq:gen-dtheta}, $d|\zeta|^2\wedge\theta\wedge\bar\theta=0$
and
\begin{equation}
    d(\theta\wedge\bar\theta)
      =\im\rho_B\wedge(\zeta\bar\theta+\bar\zeta\theta)
      =2\im\,\Omega_B\wedge d|\zeta|^2,
\end{equation}
so that
$d\omega_M=\lambda\bigl[u'\,d|\zeta|^2\wedge\Omega_B-u'\,\Omega_B\wedge d|\zeta|^2\bigr]=0$.
This is where the coefficient $\im/2$, i.e.\ the normalisation
$\rho_B=2\Omega_B$, enters.  Hence $\omega_M$ is a K\"ahler form
wherever it is positive, that is for $u'>0$.

\paragraph{The Ricci-flat condition.}
A K\"ahler metric with a holomorphic volume form $\Upsilon$ has Ricci
form $\rho_M=\im\partial\bar\partial\log|\Upsilon|^2$, so it is
Ricci-flat if $|\Upsilon|$ is constant, i.e.\ if
$\Upsilon\wedge\bar\Upsilon$ is a constant multiple of $\omega_M^{r+1}$.
From \eqref{main:eq:gen-ansatz},
\begin{equation}
    \omega_M^{r+1}=(r+1)\,\lambda^{r+1}u^r\,\frac{\im}{2}u'\;
    \Omega_B^r\wedge\theta\wedge\bar\theta ,
\end{equation}
while $\Upsilon\wedge\bar\Upsilon=(-1)^r\theta\wedge\bar\theta\wedge\sigma\wedge\bar\sigma$
and $\sigma\wedge\bar\sigma$ is a constant multiple of $\Omega_B^r$,
because $\sigma$ is unitary.  The condition is therefore
\begin{equation}
    u^r\,u'=\text{const},
    \qquad\text{i.e.}\qquad
    u=\bigl(c\,|\zeta|^2+c_0\bigr)^{\frac1{r+1}},
    \label{main:eq:gen-u-solution}
\end{equation}
with constants $c>0$ and $c_0$.  Normalising $\Upsilon$ to unit
length, as in \cite{FranchettiKrasnov:2023}, fixes
$c=2(r+1)^2/\lambda^{r+1}$; any other choice amounts to rescaling
$\zeta$.  For $c_0=0$ the metric is a cone.  For $c_0>0$, $u$
tends to the positive value $c_0^{1/(r+1)}$ on the zero section
$\zeta=0$, which therefore has finite size: it is the bolt.

\paragraph{The radial variable.}
Introduce $R$ and the bolt parameter $\ell$ by
\begin{equation}
    R^2=\lambda u,
    \qquad
    \ell^{2r+2}=\lambda^{r+1}c_0,
    \qquad
    f^2(R)=1-\frac{\ell^{2r+2}}{R^{2r+2}},
    \qquad
    R\geq\ell .
    \label{main:eq:gen-f}
\end{equation}
With the normalisation of $c$, \eqref{main:eq:gen-u-solution} becomes
\begin{equation}
    |\zeta|^2=\frac{R^{2r+2}-\ell^{2r+2}}{2(r+1)^2},
    \qquad
    \frac{d|\zeta|^2}{|\zeta|^2}=\frac{2(r+1)\,dR}{R f^2},
    \qquad
    \lambda\,u'\,|\zeta|^2=\frac{R^2f^2}{r+1}.
    \label{main:eq:gen-us}
\end{equation}
The bolt is at $R=\ell$, and far from it the fibre coordinate grows like
$|\zeta|\sim R^{r+1}$.  By \eqref{main:eq:gen-eta-def},
$\im\,\theta\wedge\bar\theta=|\zeta|^2\,d\log|\zeta|^2\wedge\eta
=d|\zeta|^2\wedge\eta$, so the fibre term of \eqref{main:eq:gen-ansatz}
is $\frac\lambda2u'\,d|\zeta|^2\wedge\eta=\frac12d(R^2)\wedge\eta$, and
\begin{equation}
    \omega_M=R^2\,\Omega_B+R\,dR\wedge\eta .
    \label{main:eq:gen-omega-R}
\end{equation}
The constants $c$ and $\lambda$ have disappeared: in terms of $R$, the
only parameter is $\ell$.

\paragraph{The metric.}
The metric of the K\"ahler form \eqref{main:eq:gen-ansatz} is
\begin{equation}
    g_M=\lambda u\,g_B+\lambda u'\,|\theta|^2,
    \qquad
    |\theta|^2=|\zeta|^2\Bigl(\tfrac14\bigl(d\log|\zeta|^2\bigr)^2+\eta^2\Bigr),
\end{equation}
which in \cite{FranchettiKrasnov:2023}, with the normalisation of $c$,
reads $\lambda u\,g_B+2(r+1)(\lambda u)^{-r}|\theta|^2$.  Using
\eqref{main:eq:gen-us},
\begin{equation}
    ds_M^2=\frac{(r+1)\,dR^2}{f^2}+\frac{R^2f^2}{r+1}\,\eta^2+R^2g_B .
    \label{main:eq:gen-metric}
\end{equation}
This is the Calabi metric \cite{Calabi:1979}.  For $r=1$ and $B=\CP^1$
it is the Eguchi--Hanson metric in the form of
\cite[Section~2.1]{FranchettiKrasnov:2023}; see
Appendix~\ref{app:subsec:CPr}.

\paragraph{Regularity at the bolt.}
Near $R=\ell$, $f^2\simeq(2r+2)(R-\ell)/\ell$.  The geodesic distance
from the bolt is
$\rho=\int_\ell^R\sqrt{r+1}\,dR/f\simeq\sqrt{2\ell(R-\ell)}$, and
$R^2f^2/(r+1)\simeq\rho^2$.  The metric \eqref{main:eq:gen-metric}
therefore approaches
\begin{equation}
 d\rho^2+\rho^2\eta^2+\ell^2g_B ,
\end{equation}
which is smooth because $\varphi$ has period $2\pi$.  This is what fixes
the relative coefficients $r+1$ and $1/(r+1)$ in
\eqref{main:eq:gen-metric}; with other values the bolt would carry a
conical singularity.

\paragraph{Asymptotics.}
For $R\to\infty$, $f\to1$, and with $\tilde R=\sqrt{r+1}\,R$ the metric
approaches the cone
\begin{equation}
 d\tilde R^2+\tilde R^2\Bigl(\frac{g_B}{r+1}+\frac{\eta^2}{(r+1)^2}\Bigr)
\end{equation}
over the circle bundle of $K_B$, whose metric in brackets is the
regular Sasaki--Einstein metric associated with $B$.  For $B=\CP^r$ the
cone is the flat orbifold $\C^{r+1}/\Z_{r+1}$.  The volume form is
\begin{equation}
 d{\rm vol}_M=R^{2r+1}\,dR\wedge\eta\wedge d{\rm vol}_B ,
 \label{main:eq:gen-volume}
\end{equation}
so square integrability at infinity is a condition on the decay of a
field relative to $R^{-(r+1)}$.

\subsection{The orthonormal coframe and the spin connection}
\label{main:subsec:common-spin-connection}

\paragraph{Coframe.}
The metric \eqref{main:eq:gen-metric} has the
orthonormal coframe
\begin{equation}
 e^a=R\beta^a\quad(a=1,\dots,2r),
 \qquad
 e^\varphi=\frac{Rf}{\sqrt{r+1}}\,\eta,
 \qquad
 e^R=\frac{\sqrt{r+1}}{f}\,dR .
 \label{main:eq:gen-frame}
\end{equation}
If $\widetilde{\mathcal E}_a$ is the frame dual to $\beta^a$, the dual
orthonormal frame is
\begin{equation}
 \mathcal E_a=\frac1R\widetilde{\mathcal E}_a,
 \qquad
 \mathcal E_\varphi=\frac{\sqrt{r+1}}{Rf}\,\partial_\varphi,
 \qquad
 \mathcal E_R=\frac{f}{\sqrt{r+1}}\,\partial_R ,
 \label{main:eq:gen-dual-frame}
\end{equation}
where $\widetilde{\mathcal E}_a$ is understood as its horizontal lift.
In a homogeneous realisation of the base, $\widetilde{\mathcal E}_a$ is
expressed through invariant vector fields on the relevant group; these
expressions depend on the base.  The forms on the base convert as
\begin{equation}
 \Omega_B=\frac1{R^2}\sum_je^{2j-1}\wedge e^{2j},
 \qquad
 dR\wedge\eta=\frac1R\,e^R\wedge e^\varphi ,
 \qquad
 \omega_M=\sum_je^{2j-1}\wedge e^{2j}+e^R\wedge e^\varphi .
 \label{main:eq:gen-conversions}
\end{equation}

\paragraph{Exterior derivatives.}
Let $\widetilde\omega_{ab}$ be the Levi--Civita connection of $g_B$,
\begin{equation}
    d\beta^a+\widetilde\omega_{ab}\wedge\beta^b=0.
    \label{main:eq:common-base-Cartan}
\end{equation}
Using $dR=(f/\sqrt{r+1}\,)\,e^R$ and $d\eta=2\Omega_B=R^{-2}J_{ab}\,e^a\wedge e^b$,
one finds
\begin{equation}
\begin{aligned}
 de^a&=\frac{f}{\sqrt{r+1}\,R}\,e^R\wedge e^a-\widetilde\omega_{ab}\wedge e^b,\\
 de^\varphi&=\frac{(Rf)'}{\sqrt{r+1}\,R}\,e^R\wedge e^\varphi
 +\frac{f}{\sqrt{r+1}\,R}\,J_{ab}\,e^a\wedge e^b,\\
 de^R&=0,
\end{aligned}
 \label{main:eq:gen-de}
\end{equation}
where the prime is $d/dR$.  From the definition of $f$,
\begin{equation}
 f\,(Rf)'=f^2+\tfrac12R\,(f^2)'=(r+1)-r f^2 .
 \label{main:eq:gen-fRf}
\end{equation}

\paragraph{Spin connection.}
The Levi--Civita connection of \eqref{main:eq:gen-metric} is the unique
solution of
\begin{equation}
    de^A+\omega_{AB}\wedge e^B=0,
    \qquad
    \omega_{AB}=-\omega_{BA}.
    \label{main:eq:common-eight-Cartan}
\end{equation}
It is
\begin{equation}
\begin{aligned}
 \omega_{ab}&=\widetilde\omega_{ab}-\frac{f^2}{r+1}\,J_{ab}\,\eta,
 &
 \omega_{aR}&=\frac{f}{\sqrt{r+1}\,R}\,e^a,\\
 \omega_{a\varphi}&=-\frac{f}{\sqrt{r+1}\,R}\,J_{ab}\,e^b,
 &
 \omega_{\varphi R}&=\Bigl(1-\frac{r}{r+1}f^2\Bigr)\eta .
\end{aligned}
 \label{main:eq:gen-spin}
\end{equation}
To check this, consider the three equations
\eqref{main:eq:common-eight-Cartan} in turn.  For $A=R$, both
$\omega_{Ra}\wedge e^a\propto e^a\wedge e^a$ and
$\omega_{R\varphi}\wedge e^\varphi\propto\eta\wedge e^\varphi$ vanish,
in agreement with $de^R=0$.  For $A=\varphi$, the term
$\omega_{\varphi a}\wedge e^a=-\frac{f}{\sqrt{r+1}\,R}J_{ab}e^a\wedge e^b$
cancels the second term of $de^\varphi$, and
$\omega_{\varphi R}\wedge e^R=-\frac{(Rf)'}{\sqrt{r+1}\,R}e^R\wedge e^\varphi$,
by \eqref{main:eq:gen-fRf} and $\eta=\sqrt{r+1}\, e^\varphi/(Rf)$, cancels the
first.  For $A=a$, the terms $\omega_{aR}\wedge e^R$ and the first term
of $de^a$ cancel, $\widetilde\omega_{ab}$ cancels the second term of
$de^a$, and the remaining two terms,
$-\frac{f^2}{r+1}J_{ab}\eta\wedge e^b$ and
$-\frac{f}{\sqrt{r+1}\,R}J_{ab}e^b\wedge e^\varphi$, cancel each other since
$\frac{f^2}{r+1}\eta=\frac{f}{\sqrt{r+1}\,R}e^\varphi$.  All dependence on the
base is contained in $\widetilde\omega_{ab}$; every component of
$\omega_{ab}$ with $J_{ab}=0$ is inherited from the base.

\subsection{The harmonic two-form and the twisting connection}
\label{main:subsec:common-twisting}

\paragraph{Harmonic two-forms.}
We look for an invariant harmonic two-form of the form
\begin{equation}
    G_h=d\bigl(h(R)\eta\bigr)
       =2h\,\Omega_B+h'\,dR\wedge\eta .
    \label{main:eq:common-G-ansatz}
\end{equation}
It is closed by construction.  Introduce
\begin{equation}
    \omega=\sum_je^{2j-1}\wedge e^{2j},
    \qquad
    \omega_0=\frac{\omega}{R^2}=\Omega_B,
    \label{main:eq:common-omega}
\end{equation}
so that, by \eqref{main:eq:gen-conversions},
\begin{equation}
    G_h=\frac{2h}{R^2}\,\omega+\frac{h'}{R}\,e^R\wedge e^\varphi .
    \label{main:eq:common-G-frame}
\end{equation}
We orient $M$ by $d{\rm vol}_M=\frac{\omega^r}{r!}\wedge e^\varphi\wedge e^R$,
the ordering of the real frame used throughout the paper.  Then
$\star\,\omega=\frac{\omega^{r-1}}{(r-1)!}\wedge e^\varphi\wedge e^R$ and
$\star\,(e^\varphi\wedge e^R)=\frac{\omega^r}{r!}$, so that
\begin{equation}
    \star G_h
       =-\frac{h'}{R}\,\frac{\omega^r}{r!}
        +\frac{2h}{R^2}\,\frac{\omega^{r-1}}{(r-1)!}\wedge e^\varphi\wedge e^R
       =-h'R^{2r-1}\,\frac{\omega_0^r}{r!}
        +2hR^{2r-3}\,\frac{\omega_0^{r-1}}{(r-1)!}\wedge\eta\wedge dR ,
    \label{main:eq:common-star-G}
\end{equation}
where we used $e^\varphi\wedge e^R=R\,\eta\wedge dR$.  Since
$d\omega_0=0$ and $d(\eta\wedge dR)=2\omega_0\wedge dR$,
\begin{equation}
    d(\star G_h)
      =\Bigl[4r\,hR^{2r-3}-\bigl(R^{2r-1}h'\bigr)'\Bigr]
       \frac{\omega_0^r}{r!}\wedge dR .
    \label{main:eq:common-harmonic-equation}
\end{equation}
The equation $(R^{2r-1}h')'=4r\,hR^{2r-3}$ has the power solutions
$h=R^p$ with $p^2+(2r-2)p-4r=0$, i.e.
\begin{equation}
    h(R)=R^2,
    \qquad
    h(R)=R^{-2r}.
    \label{main:eq:common-h-solutions}
\end{equation}
The first gives $G_{R^2}=2\omega_M$, the K\"ahler form, by
\eqref{main:eq:gen-omega-R}.  The second is square integrable.

\paragraph{The twisting connection.}
We normalise the potential of the second solution as
\begin{equation}
 \mathcal A_{\rm tw}=\frac{\ell^{2r}}{R^{2r}}\,\eta ,
 \qquad
 G=d\mathcal A_{\rm tw}
 =\frac{2\ell^{2r}}{R^{2r}}\,\Omega_B-\frac{2r\,\ell^{2r}}{R^{2r+1}}\,dR\wedge\eta .
 \label{main:eq:gen-twisting}
\end{equation}
Its orthonormal components are of order $R^{-2r-2}$, so, by
\eqref{main:eq:gen-volume},
$\int^\infty|G|^2d{\rm vol}\sim\int^\infty R^{-4r-4}R^{2r+1}dR<\infty$.  At
the bolt the radial term vanishes upon restriction, and
\begin{equation}
    G\big|_{B}=2\Omega_B=\rho_B .
    \label{main:eq:common-bolt-curvature}
\end{equation}
Consequently
\begin{equation}
    \left[\frac{G|_B}{2\pi}\right]=c_1(B),
    \label{main:eq:common-bolt-class}
\end{equation}
and, since the total space of $K_B$ retracts onto its zero section, the
twist by $n\,G$ is the curvature of a connection on a line bundle exactly
when
\begin{equation}
    n\,c_1(B)\in H^2(B,\mathbb Z).
    \label{main:eq:common-charge-quantisation}
\end{equation}
The allowed values of $n$ depend on the divisibility of $c_1(B)$, not
merely on its integrality.  The line bundle is the pull-back of
$K_B^n$, and we call this twist the natural twist.  The twisted
derivative is
\begin{equation}
 \nabla^{(n)}=\nabla+\im n\,\mathcal A_{\rm tw}.
 \label{main:eq:gen-twisted-derivative}
\end{equation}

\subsection{The twisted Dirac operator}
\label{main:subsec:common-universal-Dirac}

The twisted Dirac operator is
\begin{equation}
 D^{(n)}=\Gamma^A\Bigl(\mathcal E_A
 +\tfrac14\,\omega_{BC}(\mathcal E_A)\,\Gamma^B\Gamma^C
 +\im n\,\mathcal A_{\rm tw}(\mathcal E_A)\Bigr),
 \label{main:eq:gen-Dirac-definition}
\end{equation}
with Hermitian gamma matrices, $\{\Gamma^A,\Gamma^B\}=2\delta^{AB}$; for
$r=3$ this is \eqref{main:eq:common-Dirac-definition}.  We evaluate it
with the connection \eqref{main:eq:gen-spin}, collecting the
contributions of the different components.
\begin{itemize}
\item The base components $\widetilde\omega_{ab}$ and the horizontal
  derivatives combine into $\frac1RD_B^{\,{\rm hor}}$, the
  horizontal Dirac operator determined by $\widetilde{\mathcal E}_a$
  and $\widetilde\omega_{ab}$, written on the homogeneous total space
  and supplemented by the vertical equivariance conditions.
\item Each of the $2r$ components $\omega_{aR}(\mathcal E_a)=f/(\sqrt{r+1}\,R)$
  contributes $\frac12\frac{f}{\sqrt{r+1}\,R}\Gamma^a\Gamma^a\Gamma^R$, together
  $\frac{rf}{\sqrt{r+1}\,R}\Gamma^R$.  The component
  $\omega_{\varphi R}(\mathcal E_\varphi)=\frac{\sqrt{r+1}}{Rf}\bigl(1-\frac{r}{r+1}f^2\bigr)$
  contributes half of this times $\Gamma^R$.  Together,
  $\frac{(r+1)+rf^2}{2\sqrt{r+1}\,Rf}\,\Gamma^R$.
\item The $\eta$-part of $\omega_{ab}$, evaluated on $\mathcal E_\varphi$,
  gives $-\frac{f}{2\sqrt{r+1}\,R}\Gamma^\varphi\sum_j\Gamma^{2j-1}\Gamma^{2j}$,
  and the components $\omega_{a\varphi}(\mathcal E_b)$ give
  $\frac{f}{\sqrt{r+1}\,R}\sum_j\Gamma^{2j-1}\Gamma^{2j}\Gamma^\varphi$.  Together,
  $\frac{f}{2\sqrt{r+1}\,R}\sum_j\Gamma^{2j-1}\Gamma^{2j}\Gamma^\varphi$.
\item The twist contributes
  $\im n\,\mathcal A_{\rm tw}(\mathcal E_\varphi)\Gamma^\varphi
  =\im n\,\frac{\sqrt{r+1}\,\ell^{2r}}{R^{2r+1}f}\Gamma^\varphi$.
\end{itemize}
Hence
\begin{align}
 D^{(n)}={}&
 \frac1RD_B^{\,{\rm hor}}
 +\frac{\sqrt{r+1}}{Rf}\,\Gamma^\varphi\partial_\varphi
 +\frac{f}{\sqrt{r+1}}\,\Gamma^R\partial_R
 +\frac{(r+1)+rf^2}{2\sqrt{r+1}\,Rf}\,\Gamma^R
 \nonumber\\
 &+\frac{f}{2\sqrt{r+1}\,R}\Bigl(\sum_{j=1}^r\Gamma^{2j-1}\Gamma^{2j}\Bigr)\Gamma^\varphi
 +\im n\,\frac{\sqrt{r+1}\,\ell^{2r}}{R^{2r+1}f}\,\Gamma^\varphi .
 \label{main:eq:gen-universal-Dirac}
\end{align}
All radial, circle and twisting terms are universal; only
$D_B^{\,{\rm hor}}$ depends on the base.  We expand the dependence
on the fibre angle into Fourier modes,
\begin{equation}
    \partial_\varphi\longrightarrow\im m .
    \label{main:eq:common-Fourier-mode}
\end{equation}
The allowed values of $m$ are fixed by the equivariance conditions of
the particular base.  The component equations are obtained by applying
the projectors $P_\pm$ onto the eigenspaces of $L_7$ (in eight
dimensions, see Appendix~\ref{app:sec:clifford}) to the chiral equations,
\begin{equation}
    P_\pm D_\pm^{(n)}(\psi_++\psi_-)=0.
    \label{main:eq:common-projected-equations}
\end{equation}
Their angular parts depend on the base, while their radial parts are
universal, as we now show.

\subsection{Spinors as forms and the radial equation}
\label{main:subsec:common-radial-equation}

\paragraph{Spinors as forms.}
A unitary coframe for the complex structure of $M$ is
\begin{equation}
 \vartheta^0=e^R+\im e^\varphi,
 \qquad
 \vartheta^j=e^{2j-1}+\im e^{2j},\quad j=1,\dots,r,
 \qquad
 \omega_M=\frac\im2\Bigl(\vartheta^0\wedge\bar\vartheta^0
 +\sum_j\vartheta^j\wedge\bar\vartheta^j\Bigr).
 \label{main:eq:common-Dolbeault-coframe}
\end{equation}
The index $0$ denotes the complex fibre direction.  Since $M$ has trivial
canonical bundle, the spinor bundle is identified with
$\Lambda^{0,\bullet}T^*M$ once a parallel vacuum spinor is chosen.  We
define the contraction operators
\begin{equation}
 a_0=\tfrac12\bigl(\Gamma^R+\im\Gamma^\varphi\bigr),
 \qquad
 a_j=\tfrac12\bigl(\Gamma^{2j-1}+\im\Gamma^{2j}\bigr),
 \label{main:eq:common-Dolbeault-oscillators}
\end{equation}
which satisfy $\{a_I,a_J^\dagger\}=\delta_{IJ}$ and $\{a_I,a_J\}=0$, and
a vacuum $v_{\rm vac}$ with $a_Iv_{\rm vac}=0$ for $I=0,1,\dots,r$.  The
creation operators $a_I^\dagger$ generate the factors $\bar\vartheta^I$.
A spinor component therefore has a definite \emph{type} $(h,f)$: the
number $h\in\{0,\dots,r\}$ of horizontal factors
$\bar\vartheta^1,\dots,\bar\vartheta^r$ and the number $f\in\{0,1\}$ of
vertical factors $\bar\vartheta^0$.  Correspondingly
\begin{equation}
 \Lambda^{0,\bullet}T^*M=\Lambda^{0,\bullet}H^*\oplus\bar\vartheta^0\wedge\Lambda^{0,\bullet}H^*,
\end{equation}
where $H\subset TM$ is the horizontal bundle of $\pi:K_B\to B$ for the
Chern connection, i.e.\ the orthogonal complement of the fibres.  With
the number operators $N_I=a_I^\dagger a_I$, a short computation gives
$\Gamma^R\Gamma^\varphi=-\im(2N_0-1)$ and
$\Gamma^{2j-1}\Gamma^{2j}=-\im(2N_j-1)$.  On a component of type $(h,f)$,
therefore,
\begin{equation}
 \Gamma^R\Gamma^\varphi=\im\,(1-2f),
 \qquad
 \sum_{j=1}^r\Gamma^{2j-1}\Gamma^{2j}=\im\,(r-2h).
 \label{main:eq:gen-type-eigenvalues}
\end{equation}

\paragraph{The radial operator.}
Since $(\Gamma^R)^2=1$ and $\Gamma^\varphi$ commutes with the products
$\Gamma^{2j-1}\Gamma^{2j}$, the operator \eqref{main:eq:gen-universal-Dirac}
can be written as
\begin{align}
 D^{(n)}={}&\frac1RD_B^{\,{\rm hor}}+\Gamma^R\Bigl[\frac{f}{\sqrt{r+1}}\partial_R
 +\frac{(r+1)+rf^2}{2\sqrt{r+1}\,Rf}
 \nonumber\\
 &+\Gamma^R\Gamma^\varphi\Bigl(\frac{\sqrt{r+1}}{Rf}\partial_\varphi
 +\frac{f}{2\sqrt{r+1}\,R}\sum_j\Gamma^{2j-1}\Gamma^{2j}
 +\im n\frac{\sqrt{r+1}\,\ell^{2r}}{R^{2r+1}f}\Bigr)\Bigr].
\end{align}
The bracket acts diagonally on the components.  Introduce the radial
differential operator
\begin{equation}
    \mathcal D_{(A,B,C)}
       :=\frac12\left[
          f\partial_R+
          \frac1{fR}\left(
             A+B\frac{\ell^{2r}}{R^{2r}}
              +C\frac{\ell^{2r+2}}{R^{2r+2}}
          \right)
       \right].
    \label{main:eq:gen-radial-operator}
\end{equation}
On a component of type $(h,f)$ and Fourier weight $m$, using
\eqref{main:eq:gen-type-eigenvalues},
$f^2=1-\ell^{2r+2}/R^{2r+2}$, the bracket is
$\frac{2}{\sqrt{r+1}}\,\mathcal D_{(A,B,C)}$ with
\begin{equation}
\begin{aligned}
 f=0:&\quad (A,B,C)=\Bigl(\tfrac{r+1}2+h-(r+1)m,\ -(r+1)n,\ -h\Bigr),\\
 f=1:&\quad (A,B,C)=\Bigl(\tfrac{3r+1}2-h+(r+1)m,\ (r+1)n,\ h-r\Bigr).
\end{aligned}
 \label{main:eq:gen-radial-ABC}
\end{equation}
For example, for $f=0$ the constant terms are
$\tfrac{(r+1)+r}{2}-(r+1)m-\tfrac{r-2h}2$, and the coefficient of
$\ell^{2r+2}/R^{2r+2}$ is $-\tfrac r2+\tfrac{r-2h}2=-h$.  The radial
equation of a component is $\mathcal D_{(A,B,C)}u=0$, and all dependence
on the base enters through the accompanying angular equations, which
decide which components and Fourier weights can carry zero modes.

\paragraph{Solution and square integrability.}
The equation $\mathcal D_{(A,B,C)}u=0$ has the solution, unique up to a
constant,
\begin{equation}
 u(R)=\exp\left[-\int^R
 \frac{A\,\rho^{2r+2}+B\,\ell^{2r}\rho^2+C\,\ell^{2r+2}}
 {\rho\,\bigl(\rho^{2r+2}-\ell^{2r+2}\bigr)}\,d\rho\right].
 \label{main:eq:gen-radial-solution}
\end{equation}
At infinity $u\sim R^{-A}$.  Near the bolt the integrand is
$\simeq(A+B+C)/\bigl((2r+2)(R-\ell)\bigr)$, so
$u\sim(R-\ell)^{-(A+B+C)/(2r+2)}\sim\rho^{-(A+B+C)/(r+1)}$ in terms of the
geodesic distance.  With the volume form \eqref{main:eq:gen-volume},
square integrability at infinity and at the bolt requires
\begin{equation}
 A>r+1,\qquad\qquad A+B+C<r+1 .
 \label{main:eq:gen-L2-conditions}
\end{equation}
A mode that is smooth at the bolt and vanishes there to order $d$ has
$A+B+C=-(r+1)d$, with $d\geq0$ an integer, which is fixed in each example
by the equivariance conditions.  We call $d$ the fibre degree.  By
\eqref{main:eq:gen-radial-ABC} this means
\begin{equation}
 m+n=d+\tfrac12\quad(f=0),\qquad m+n=-d-\tfrac12\quad(f=1),
 \label{main:eq:gen-fibre-degree}
\end{equation}
and the condition at infinity becomes
\begin{equation}
 f=0:\quad n-d>1-\frac{h}{r+1},\qquad\qquad
 f=1:\quad -n-d>\frac{1+h}{r+1} .
 \label{main:eq:gen-L2-hfd}
\end{equation}
These two conditions depend only on the type $(h,f)$ of the component,
and not on the base.

\paragraph{Charge conjugation.}
The two conditions \eqref{main:eq:gen-L2-hfd} are exchanged by charge
conjugation.  Since the canonical bundle of $M$ is trivialised by
$\Upsilon$, complex conjugation followed by the metric identification
$\Lambda^{q,0}\cong(\Lambda^{0,q})^*\cong\Lambda^{0,r+1-q}\otimes K_M$
maps $L$-valued $(0,q)$-forms to $L^{-1}$-valued $(0,r+1-q)$-forms.  This
antilinear map commutes with the Dirac operator, up to the replacement
of the twisting connection by its conjugate.  It preserves the splitting
into horizontal and vertical factors, so it maps a component of type
$(h,f)$ to one of type $(r-h,1-f)$, and it reverses the Fourier weight
and the charge, $(m,n)\mapsto(-m,-n)$.  One checks from
\eqref{main:eq:gen-radial-ABC} that the radial parameters $(A,B,C)$ are
unchanged by this substitution, and \eqref{main:eq:gen-L2-hfd} for $f=0$
becomes \eqref{main:eq:gen-L2-hfd} for $f=1$.  Hence the $L^2$ kernels for
the charges $n$ and $-n$ are complex conjugate.  For $r$ odd the
conjugation preserves the parity of the form degree, and so the
chirality; for $r$ even it reverses it.

\section{The Calabi metric and twisted Dirac operator on
$K_{\CP^1\times\CP^2}$}
\label{cp1cp2:sec:geometry}

We now specialise the construction of
Section~\ref{main:sec:common-calabi-construction} to $r=3$ and
$B=\CP^1\times\CP^2$.  The base is described as a homogeneous space,
through invariant forms on ${\rm SU}(2)$ and ${\rm SU}(3)$, and the spinor
fields as equivariant functions on the corresponding group manifolds.
This section collects the explicit metric, connection and Dirac operator
used in the rest of the paper, the equivariance conditions, and the
dictionary between the spinor components and differential forms.

\subsection{Notation}
\label{main:subsec:notation}

Several geometric structures appear simultaneously, and we use different
symbols for the associated forms and vector fields to distinguish their
origin.
\begin{itemize}
\item The orthonormal coframe of the Calabi metric is $e^1,\dots,e^8$,
  with dual frame $\mathcal E_1,\dots,\mathcal E_8$.  The indices
  $a,b=1,\dots,6$ label the directions along the base and
  $A,B=1,\dots,8$ all directions.  The fibre directions $\varphi$ and
  $R$ of Section~\ref{main:sec:common-calabi-construction} are numbered
  $7$ and $8$:
  \begin{equation}
   e^7:=e^\varphi,\qquad e^8:=e^R,\qquad
   \Gamma^7:=\Gamma^\varphi,\qquad \Gamma^8:=\Gamma^R .
   \label{main:eq:78-numbering}
  \end{equation}
\item The invariant one-forms on ${\rm SU}(2)$ are $\theta^5,\theta^6,\alpha$,
  and those on ${\rm SU}(3)$ are
  $\theta^1,\theta^2,\theta^3,\theta^4,\Sigma^1,\Sigma^2,\lambda,Q$; they
  are defined in Section~\ref{main:subsec:base}.  The dual invariant
  vector fields are $Y^1,Y^2,Y^3$ on ${\rm SU}(2)$ and $X^1,\dots,X^8$ on
  ${\rm SU}(3)$, in the same order.
\item The symbols $H,E,F$ and $H_{1,2},E_{1,2,12},F_{1,2,12}$ denote the
  Cartan and root generators of $\mathfrak{su}(2)$ and
  $\mathfrak{su}(3)$, used in the representation theory.  They are
  linear combinations of $Y^{1,2,3}$ and $X^{1,\dots,8}$ respectively, and
  should not be confused with the frame $\mathcal E_A$.
\end{itemize}

\subsection{The base $\CP^1\times\CP^2$}
\label{main:subsec:base}

\paragraph{$\CP^1$.}
Let $Y=dg_2\,g_2^{-1}$ with $g_2\in{\rm SU}(2)$, so that $dY=Y\wedge Y$,
and parametrise
\begin{equation}
 Y=\begin{pmatrix}\im\alpha&\sigma\\-\bar\sigma&-\im\alpha\end{pmatrix},
 \qquad
 \sigma=\theta^5+\im\theta^6 .
\end{equation}
The Maurer--Cartan equations are
\begin{equation}
 d\alpha=2\theta^5\wedge\theta^6,\qquad
 d\theta^5=-2\alpha\wedge\theta^6,\qquad
 d\theta^6=2\alpha\wedge\theta^5 .
 \label{main:MC-CP1}
\end{equation}
The metric $(\theta^5)^2+(\theta^6)^2+\alpha^2$ on ${\rm SU}(2)$ descends
along the fibration ${\rm SU}(2)\to\CP^1={\rm SU}(2)/{\rm U}(1)$ to
\begin{equation}
 g_{\CP^1}=(\theta^5)^2+(\theta^6)^2 ,
\end{equation}
the round sphere of radius $\tfrac12$, with
$\operatorname{Ric}(g_{\CP^1})=4g_{\CP^1}$.  Its Levi--Civita connection
is $\widetilde\omega_{56}=2\alpha$, and we write
\begin{equation}
 \omega_{\CP^1}=2\theta^5\wedge\theta^6=d\alpha ,
\end{equation}
which is twice the K\"ahler form of $g_{\CP^1}$ and has
$\frac1{2\pi}\int_{\CP^1}\omega_{\CP^1}=1$.

\paragraph{$\CP^2$.}
Similarly let $Y=dg_3\,g_3^{-1}$ with $g_3\in{\rm SU}(3)$, and parametrise
\begin{equation}\label{main:Y}
Y = \begin{pmatrix} \im \alpha_1 & \nu & \mu \\ -\bar{\nu} & \im \alpha_2 & \Sigma \\ -\bar{\mu} & -\bar{\Sigma} & -\im(\alpha_1 +\alpha_2) \end{pmatrix}.
\end{equation}
With $Q=\alpha_1+\alpha_2$ and $\lambda=\alpha_1-\alpha_2$, the
Maurer--Cartan equations $dY=Y\wedge Y$ read
\begin{equation}\label{main:MC-1}
\im d\lambda = - 2\nu\wedge \bar{\nu} - \mu\wedge \bar{\mu} + \Sigma\wedge \bar{\Sigma}, \qquad
 \im dQ= - \mu\wedge \bar{\mu}- \Sigma\wedge \bar{\Sigma},
\end{equation}
and
\begin{align}\label{main:MC-2}
d\nu &= \im \lambda \wedge \nu - \mu \wedge \bar{\Sigma}, \nonumber\\
d\mu &= \frac{\im}{2} (3Q+\lambda)\wedge\mu+\nu\wedge\Sigma, \\
d\Sigma &= \frac{\im}{2} (3Q-\lambda)\wedge\Sigma-\bar{\nu}\wedge\mu .\nonumber
\end{align}
We introduce the real forms
\begin{equation}
 \mu=\theta^1+\im\theta^2,\qquad
 \nu=\theta^3+\im\theta^4,\qquad
 \Sigma=\Sigma^1+\im\Sigma^2 .
\end{equation}
The metric
$\sum_{a=1}^4(\theta^a)^2+(\Sigma^1)^2+(\Sigma^2)^2+\tfrac14\lambda^2+\tfrac34Q^2$
on ${\rm SU}(3)$ descends along ${\rm SU}(3)\to\CP^2$ to
\begin{equation}
 g_{\CP^2}=\sum_{a=1}^4(\theta^a)^2 ,
\end{equation}
with $\operatorname{Ric}(g_{\CP^2})=6g_{\CP^2}$, so that projective lines
are round spheres of radius $\tfrac12$.  Its Levi--Civita connection,
defined by $d\theta^a+\widetilde\omega_{ab}\wedge\theta^b=0$, is
\begin{equation}
\begin{aligned}
 \widetilde\omega_{12}&=\tfrac12(3Q+\lambda),&
 \widetilde\omega_{13}&=\Sigma^1,&
 \widetilde\omega_{14}&=-\Sigma^2,\\
 \widetilde\omega_{23}&=\Sigma^2,&
 \widetilde\omega_{24}&=\Sigma^1,&
 \widetilde\omega_{34}&=\lambda ,
\end{aligned}
 \label{main:eq:CP2-spin}
\end{equation}
and we write
\begin{equation}
 \omega_{\CP^2}=2(\theta^1\wedge\theta^2+\theta^3\wedge\theta^4)
 =\tfrac12\,d(Q+\lambda),
\end{equation}
twice the K\"ahler form of $g_{\CP^2}$, with
$\frac1{2\pi}\int_{\CP^1\subset\CP^2}\omega_{\CP^2}=1$.

\paragraph{The K\"ahler--Einstein base.}
The normalisation \eqref{main:eq:common-KE-normalization},
$\operatorname{Ric}(g_B)=2g_B$, requires
\begin{equation}
    g_B=2g_{\CP^1}+3g_{\CP^2},
    \qquad
    \Omega_B=\omega_{\CP^1}+\frac32\omega_{\CP^2}.
    \label{main:eq:common-product-normalization}
\end{equation}
The orthonormal coframe \eqref{main:eq:common-base-frame} of $g_B$ is
\begin{equation}
 \beta^a=\sqrt3\,\theta^a\quad(a=1,\dots,4),
 \qquad
 \beta^5=\sqrt2\,\theta^5,\qquad \beta^6=\sqrt2\,\theta^6 ,
\end{equation}
with complex structure $J_{12}=J_{34}=J_{56}=1$, i.e.\ with $(1,0)$-forms
$\mu,\nu,\sigma$.  Since connection forms are invariant under constant
rescalings of the coframe, the Levi--Civita connection of $g_B$ consists
of \eqref{main:eq:CP2-spin} and $\widetilde\omega_{56}=2\alpha$.

\subsection{The canonical bundle and the Calabi metric}
\label{main:subsec:eight-dimensions}

\paragraph{The connection form.}
In the homogeneous description the connection $a$ of
Section~\ref{main:subsec:common-canonical-circle} becomes a global
one-form on ${\rm SU}(2)\times{\rm SU}(3)$,
\begin{equation}
 a=\alpha+\tfrac34(Q+\lambda),
 \qquad
 da=\omega_{\CP^1}+\tfrac32\omega_{\CP^2}=\Omega_B ,
\end{equation}
in agreement with \eqref{main:eq:common-base-connection}, and the
connection form \eqref{main:eq:gen-eta-def} is
\begin{equation}\label{main:eta}
 \eta = d\varphi + 2 \alpha + \frac{3}{2}(Q+\lambda),
 \qquad
 d\eta = 2 \omega_{\CP^1} + 3\omega_{\CP^2}=2\Omega_B .
\end{equation}

\paragraph{Metric and coframe.}
For $r=3$, with
\begin{equation}
    f^2(R)=1-\frac{\ell^8}{R^8},
    \qquad
    R\geq\ell,
    \label{main:eq:common-f}
\end{equation}
the Calabi metric \eqref{main:eq:gen-metric} is
\begin{equation}
    ds_8^2
      =\frac{4\,dR^2}{f^2}
       +\frac{R^2f^2}{4}\eta^2
       +R^2\bigl(2g_{\CP^1}+3g_{\CP^2}\bigr),
    \label{main:eq:common-Calabi-metric}
\end{equation}
and the coframe \eqref{main:eq:gen-frame} is
\begin{equation}
\begin{aligned}
e^a &= \sqrt{3}\, R \theta^a\quad(a=1,\dots,4), &
e^5 &= \sqrt{2}\, R\theta^5, &
e^6 &= \sqrt{2}\, R \theta^6,\\
e^7 &= \frac{R f}{2}\, \eta, &
e^8 &= \frac{2\, dR}{f}. & &
\end{aligned}
    \label{main:eq:common-eight-frame}
\end{equation}
In particular
\begin{equation}
    \Omega_B=\frac1{R^2}
      \left(e^{12}+e^{34}+e^{56}\right),
    \qquad
    dR\wedge\eta=-\frac1R e^{78}.
    \label{main:eq:common-form-conversions}
\end{equation}

\paragraph{Dual frame.}
The dual frame is expressed through the invariant vector fields:
\begin{equation}
\begin{aligned}\label{main:frame}
\mathcal E_a &= \frac{1}{\sqrt{3}\, R} X^a\quad(a=1,\dots,4), &
\mathcal E_5 &= \frac{1}{\sqrt{2}\, R} Y^1, &
\mathcal E_6 &= \frac{1}{\sqrt{2}\, R} Y^2,\\
\mathcal E_7 &= \frac{2}{fR} \partial_\varphi, &
\mathcal E_8 &= \frac{f}{2} \partial_R . & &
\end{aligned}
\end{equation}
Here $X^{1,\dots,4}$ and $Y^{1,2}$ are the horizontal invariant vector
fields, while $X^{5,\dots,8}$ and $Y^3$ are vertical for the fibrations
over $\CP^2$ and $\CP^1$.  They act on equivariant functions, and the
vertical ones are fixed by the equivariance conditions of
Section~\ref{main:subsec:equivariance}.

\paragraph{Spin connection.}
The general connection \eqref{main:eq:gen-spin} becomes
\begin{align}
    \omega_{ab}
       &=\widetilde\omega_{ab}
         -\frac{f^2}{4}J_{ab}\eta,
         \label{main:eq:common-spin-base}\\
    \omega_{a8}
       &=\frac{f}{2R}e^a,
         \label{main:eq:common-spin-radial}\\
    \omega_{a7}
       &=-\frac{f}{2R}J_{ab}e^b,
         \label{main:eq:common-spin-circle}\\
    \omega_{78}
       &=\frac14\left(
          1+\frac{3\ell^8}{R^8}
         \right)\eta,
         \label{main:eq:common-spin-78}
\end{align}
where $\widetilde\omega_{ab}$ is the base connection of
Section~\ref{main:subsec:base}.  Explicitly, the components with
$J_{ab}\ne0$ are
\begin{equation}
    \omega_{12}=\tfrac12(3Q+\lambda)-\frac{f^2}{4}\eta,\qquad
    \omega_{34}=\lambda-\frac{f^2}{4}\eta,\qquad
    \omega_{56}=2\alpha-\frac{f^2}{4}\eta,
    \label{main:eq:common-spin-diagonal}
\end{equation}
and the remaining base components are those of
\eqref{main:eq:CP2-spin}, built from $\Sigma^{1,2}$.

\subsection{The twisting connection}
\label{main:subsec:cp1cp2-twisting}

By \eqref{main:eq:gen-twisting} the potential and curvature of the
natural twist are
\begin{equation}
    \mathcal A_{\rm tw}
       =\frac{\ell^6}{R^6}\eta,
    \qquad
    G=\frac{\ell^6}{R^6}\bigl(2\omega_{\CP^1}+3\omega_{\CP^2}\bigr)
        -\frac{6\ell^6}{R^7}dR\wedge\eta,
    \label{main:eq:common-twisting-potential}
\end{equation}
whose orthonormal components decay as $R^{-8}$, so that
\begin{equation}
    \int_{R\gg1}|G|^2\,d{\rm vol}
       \sim\int_{R\gg1}R^{-9}\,dR<\infty .
    \label{main:eq:common-G-L2}
\end{equation}
On the bolt $G|_B=2\omega_{\CP^1}+3\omega_{\CP^2}$.  In the integral basis
of $H_2(B)$ given by a line in each factor, $[G|_B/2\pi]=(2,3)=c_1(B)$.
This class is primitive, since $\gcd(2,3)=1$, so the quantisation
condition \eqref{main:eq:common-charge-quantisation} is $n\in\Z$, and the
twisted derivative is
\begin{equation}
    \nabla^{(n)}
       =\nabla+\im n\frac{\ell^6}{R^6}\eta,
    \qquad n\in\Z .
    \label{main:eq:common-twisted-derivative}
\end{equation}

\subsection{The Dirac operator and the radial equation}
\label{main:subsec:cp1cp2-Dirac}

We use the Clifford conventions of Appendix~\ref{app:sec:clifford}.  The
general operator \eqref{main:eq:gen-universal-Dirac} becomes
\begin{align}
    D^{(n)}={}&
       \frac1RD_B^{\,{\rm hor}}
       +\frac{2}{fR}\Gamma^7\partial_\varphi
       +\frac f2\Gamma^8\partial_R
       +\left(\frac{3f}{4R}+\frac1{fR}\right)\Gamma^8
       \nonumber\\
      &+\frac{f}{4R}
        \left(\Gamma^{12}+\Gamma^{34}+\Gamma^{56}\right)\Gamma^7
       +2\im n\frac{\ell^6}{fR^7}\Gamma^7,
    \label{main:eq:common-universal-Dirac}
\end{align}
and its only base-dependent term is
\begin{equation}
 D_B^{\,\mathrm{hor}}
 =\frac1{\sqrt3}(X^1\Gamma^1+X^2\Gamma^2+X^3\Gamma^3+X^4\Gamma^4)
  +\frac1{\sqrt2}(Y^1\Gamma^5+Y^2\Gamma^6).
 \label{main:horizontal-Dirac}
\end{equation}
In the chiral basis of Appendix~\ref{app:sec:clifford} the two chiral
operators are
\begin{align}\label{main:chiral-Diracs}
D_- ={}& -\frac{1}{\sqrt{3} R} (X^1 L_1 + X^2 L_2 + X^3 L_3 + X^4 L_4) -  \frac{1}{\sqrt{2} R} (Y^1 L_5 + Y^2 L_6)- \frac{2}{f R} L_7 \partial_\varphi + \frac{f}{2}\, \mathrm{Id}\, \partial_R
\nonumber\\
&+ \left( \frac{3f}{4R} + \frac{1}{fR}\right)\mathrm{Id} + \frac{f}{4R}(L_{12} + L_{34}+L_{56})L_7
- 2\im n \frac{\ell^6}{fR^7}  L_7 ,
\\
D_+ ={}& \frac{1}{\sqrt{3} R} (X^1 L_1 + X^2 L_2 + X^3 L_3 + X^4 L_4) +  \frac{1}{\sqrt{2} R} (Y^1 L_5 + Y^2 L_6)+ \frac{2}{f R} L_7 \partial_\varphi + \frac{f}{2}\, \mathrm{Id}\, \partial_R
\nonumber\\
&+ \left( \frac{3f}{4R} + \frac{1}{fR}\right)\mathrm{Id} - \frac{f}{4R} (L_{12} + L_{34}+L_{56})L_7 + 2\im n \frac{\ell^6}{fR^7}  L_7 .\nonumber
\end{align}

\paragraph{Radial equation.}
For $r=3$ the radial operator \eqref{main:eq:gen-radial-operator} is
\begin{equation}
    \mathcal D_{(A,B,C)}
       =\frac12\left[
          f\partial_R+
          \frac1{fR}\left(
             A+B\frac{\ell^6}{R^6}
              +C\frac{\ell^8}{R^8}
          \right)
       \right],
    \label{main:eq:common-radial-operator}
\end{equation}
and, since $2/\sqrt{r+1}=1$, it enters the Dirac operator without a
prefactor.  The parameters \eqref{main:eq:gen-radial-ABC} are
$(A,B,C)=(2+h-4m,-4n,-h)$ for $f=0$ and $(5-h+4m,4n,h-3)$ for $f=1$.
For $r=3$ the integral \eqref{main:eq:gen-radial-solution} can be done in
closed form: the equation
\begin{equation}
    \mathcal D_{(A,B,C)}u=0
    \label{main:eq:common-radial-equation}
\end{equation}
has the solution, up to an overall constant,
\begin{equation}
    u(R)=
      \left(\frac{\ell}{R}\right)^A
      \left(1-\frac{\ell^8}{R^8}\right)^{-(A+C)/8}
      \left(
        \frac{1+\ell^2/R^2}{1-\ell^2/R^2}
      \right)^{B/8}
      \exp\left[
        -\frac B4\arctan\left(\frac{\ell^2}{R^2}\right)
      \right].
    \label{main:eq:common-radial-solution}
\end{equation}
It behaves as $R^{-A}$ at infinity and as $(R-\ell)^{-(A+B+C)/8}$ at the
bolt, and the conditions \eqref{main:eq:gen-L2-conditions} for square
integrability at infinity and at the bolt are
\begin{equation}
    A>4,
    \label{main:eq:common-infinity-condition}
\end{equation}
\begin{equation}
    A+B+C<4.
    \label{main:eq:common-bolt-condition}
\end{equation}
These will be used repeatedly in the sector-by-sector analyses.

\subsection{Equivariance conditions}
\label{main:subsec:equivariance}

As explained in Section~\ref{sec:intro-equivariance}, writing the
operator on ${\rm SU}(3)\times {\rm SU}(2)\times S^1\times\mathbb R$
requires equivariance under the stabiliser directions.  The vector
fields $Y^3,X^5,X^6,X^7,X^8$ are dual to $\alpha,\Sigma^1,\Sigma^2,\lambda,Q$.
Because the first, fourth and fifth of them do not annihilate the
connection form $\eta$ in \eqref{main:eta}, the vertical generators on
the total space are
\begin{align}
Y^3 - 2 \partial_\varphi, \qquad
X^5, \qquad X^6, \qquad
X^7 - \frac{3}{2} \partial_\varphi , \qquad X^8 - \frac{3}{2} \partial_\varphi.
\end{align}
Their spin lifts give the three diagonal equivariance conditions
\begin{align}\label{main:equivariance-1}
(Y^3 - 2 \partial_\varphi) \Psi = -\Gamma^{56} \Psi, \quad
(X^7 - \tfrac{3}{2} \partial_\varphi)  \Psi = - \tfrac{1}{4}( \Gamma^{12} + 2\Gamma^{34}) \Psi,\quad
 (X^8 - \tfrac{3}{2} \partial_\varphi)  \Psi =-  \tfrac{3}{4} \Gamma^{12} \Psi,
\end{align}
while the remaining two conditions are
\begin{align}\label{main:equivariance-2}
 X^5 \Psi =- \frac{1}{2} (\Gamma^{13}+\Gamma^{24}) \Psi, \quad  X^6 \Psi =- \frac{1}{2} (\Gamma^{23}-\Gamma^{14}) \Psi.
\end{align}

\subsection{The Dolbeault dictionary in eight dimensions}
\label{main:subsec:common-Dolbeault-dictionary}

We make the identification of spinors with forms of
Section~\ref{main:subsec:common-radial-equation} explicit in the spinor
basis of Appendix~\ref{app:sec:clifford}, which is used in the
computations.  The complex coframe
\eqref{main:eq:common-Dolbeault-coframe} is
$\vartheta^0=e^8+\im e^7$ and $\vartheta^j=e^{2j-1}+\im e^{2j}$, $j=1,2,3$,
and the K\"ahler form is
$\omega_M=e^{12}+e^{34}+e^{56}+e^{87}$.  The three forms
$\bar\vartheta^1,\bar\vartheta^2,\bar\vartheta^3$ span
$H^{0,1*}$, and $\Lambda^{0,\bullet}H^*=\bigoplus_{q=0}^3\Lambda^qH^{0,1*}$
consists of the antiholomorphic forms in the three horizontal complex
directions.  An angular degree on the base alone does not determine the
degree of the eight-dimensional spinor, which also depends on the factor
$\bar\vartheta^0$.

We fix the vacuum explicitly.  With the Hermitian gamma matrices of
Appendix~\ref{app:sec:clifford}, the operators
\eqref{main:eq:common-Dolbeault-oscillators} are
$a_0=\tfrac12(\Gamma^8+\im\Gamma^7)$ and
$a_j=\tfrac12(\Gamma^{2j-1}+\im\Gamma^{2j})$, and in the ordering
$S_+\oplus S_-$
\begin{equation}\label{main:eq:common-Dolbeault-vacuum}
 v_{\rm vac}=
 \begin{pmatrix}0_8\\(0,0,0,0,0,1,\im,0)^T\end{pmatrix},
 \qquad
 a_Iv_{\rm vac}=0\quad(I=0,1,2,3),
\end{equation}
up to normalisation.  We parametrise a negative-chirality spinor in the
same way as a positive one in \eqref{main:eq:common-spinor-components},
with components
\begin{equation}\label{main:eq:negative-components}
 (w,w_1,\im w_1,w_2,\im w_2,w_3,-\im w_3,-\im w)
 \quad\text{and}\quad
 (\tilde w,\tilde w_1,-\im\tilde w_1,\tilde w_2,-\im\tilde w_2,
  \tilde w_3,\im\tilde w_3,\im\tilde w)
\end{equation}
in the two $L_7$-eigenspaces.  The vacuum is then the component $\tilde
w_3$, the constant $(0,0)$-form $1$, and every other component is
obtained from it by creation operators, $a_I^\dagger$ corresponding to
exterior multiplication by $\bar\vartheta^I$.

For the positive block, the number operators are
\begin{equation}\label{main:eq:common-Dolbeault-number-operators}
 N_0=\frac{1+\im L_7}{2},\qquad
 N_j=\frac{1-\im L_{2j-1,2j}}2,\quad j=1,2,3.
\end{equation}
Using the component vectors in
\eqref{main:eq:common-spinor-components}, they give the following
dictionary, where equalities of polarisations are understood up to
constant phases of the basis spinors:
\begin{equation}\label{main:eq:common-positive-Dolbeault-dictionary}
 \begin{array}{c|c@{\qquad}c|c}
 \text{component}&\text{form}&\text{component}&\text{form}\\ \hline
 z&\bar\vartheta^3&
 \tilde z&\bar\vartheta^{012}\\
 z_1&\bar\vartheta^2&
 \tilde z_1&\bar\vartheta^{013}\\
 z_2&\bar\vartheta^1&
 \tilde z_2&\bar\vartheta^{023}\\
 z_3&\bar\vartheta^{123}&
 \tilde z_3&\bar\vartheta^0
 \end{array}
\end{equation}
Here $\bar\vartheta^{IJK}$ denotes the wedge product of the three
indicated forms.  For the negative-block components
\eqref{main:eq:negative-components} the dictionary is
\begin{equation}\label{main:eq:common-negative-Dolbeault-dictionary}
 \begin{array}{c|c@{\qquad}c|c}
 \text{component}&\text{form}&\text{component}&\text{form}\\ \hline
 w&\bar\vartheta^{03}&\tilde w&\bar\vartheta^{12}\\
 w_1&\bar\vartheta^{02}&\tilde w_1&\bar\vartheta^{13}\\
 w_2&\bar\vartheta^{01}&\tilde w_2&\bar\vartheta^{23}\\
 w_3&\bar\vartheta^{0123}&\tilde w_3&1
 \end{array}
\end{equation}
Consequently, with the block labels used in this paper,
\begin{equation}\label{main:eq:common-Dolbeault-parity}
 S_+\simeq\Lambda^{0,\mathrm{odd}},\qquad
 S_-\simeq\Lambda^{0,\mathrm{even}}.
\end{equation}
The complex orientation determined by $\omega_M$ is opposite to the
ordered real-frame orientation, since the vertical K\"ahler plane is
$e^{87}$.  This explains the parity reversal relative to the frequently
used convention that calls even forms positive.  It changes neither the
component equations nor their kernels.  In terms of the types of
Section~\ref{main:subsec:common-radial-equation}, $z_3$ has type
$(3,0)$ and $\tilde z_3$ type $(0,1)$, and the radial parameters
\eqref{main:eq:gen-radial-ABC} reproduce those found sector by sector in
Section~\ref{cp1cp2:sec:zero-modes}.

For the natural twist, the zero modes found in
Section~\ref{cp1cp2:sec:zero-modes} lie in the two components $z_3$ and
$\tilde z_3$.  As an example of how the tables are obtained, these two
entries follow from
\begin{equation}\label{main:eq:common-extremal-Dolbeault-creation}
 a_0^\dagger v_{\rm vac}=v_{\tilde z_3},\qquad
 a_1^\dagger a_2^\dagger a_3^\dagger v_{\rm vac}
       =-\im v_{z_3},
\end{equation}
where $v_{z_3}$ and $v_{\tilde z_3}$ denote the spinors
\eqref{main:eq:common-spinor-components} with $z_3=1$, respectively
$\tilde z_3=1$, and all other components zero.  The first identity says
that $\tilde z_3$ is the $(0,1)$-form $\bar\vartheta^0$, which points
along the fibre; the second, that $z_3$ is the $(0,3)$-form
$\bar\vartheta^{123}$, which is horizontal, i.e.\ has all its factors
along the base.  Both are of odd degree, in agreement with
\eqref{main:eq:common-Dolbeault-parity}.  For a twisted spinor the same
statements hold with forms taking values in the twisting line bundle
$L$: the identification of components with $\bar\vartheta^I$ factors does
not involve the twist, which only changes the bundle in which the
coefficients take values.

\section{Dirac zero modes on $K_{\CP^1\times\CP^2}$}
\label{cp1cp2:sec:zero-modes}
\label{cp1cp2:sec:general-twists}

In this section we determine the $L^2$ kernel of the twisted Dirac
operator on $K_{\CP^1\times\CP^2}$ for every equivariant line bundle
(Theorem~\ref{cp1cp2:thm:general-kernel}), and show that every zero mode
is a cohomology class on the bolt
(Theorem~\ref{cp1cp2:thm:general-dolbeault}).  The natural twist of
Section~\ref{main:subsec:cp1cp2-twisting} is a special case
(Section~\ref{cp1cp2:subsec:natural}).  The argument has three parts.
For a general twist only the equivariance conditions change, and the
operator is written down in Sections~\ref{cp1cp2:subsec:general-connections}
and~\ref{cp1cp2:subsec:general-dirac}.  We then prove that in every
$L^2$ zero mode each spinor component satisfies its radial and angular
equations separately (Sections~\ref{cp1cp2:subsec:termwise}
and~\ref{cp1cp2:subsec:negative-termwise}).  Finally the separated
equations are solved sector by sector
(Sections~\ref{cp1cp2:subsec:general-sectors}
and~\ref{cp1cp2:subsec:general-proof}).  Throughout, the twisting
bundle is labelled by its degrees $(k,l)$ on $\CP^2$ and $\CP^1$, and we
write $\kappa$ for the ${\rm SU}(2)$ highest weight of an angular state.

\subsection{Twisting bundles and invariant connections}
\label{cp1cp2:subsec:general-connections}

Since the total space retracts onto $B=\CP^2\times\CP^1$,
$H^2(K_B;\Z)\cong\Z^2$.  Every line bundle on $K_B$ is the pullback of
$\mathcal O(-k,-l)$ for a unique pair of integers $(k,l)$, and all of
these bundles are equivariant under ${\rm SU}(3)\times{\rm SU}(2)$.  The
natural twist of Section~\ref{main:subsec:cp1cp2-twisting} is
$K_B^n=\mathcal O(-3n,-2n)$.

In the conventions of Section~\ref{main:subsec:base} and the preceding
subsections, $\omega_{\CP^1}=d\alpha$ and
$\omega_{\CP^2}=\tfrac12d(Q+\lambda)$, both with unit period on a
projective line.  The connection form \eqref{main:eta} is
$\eta=d\varphi+2\alpha+\tfrac32(Q+\lambda)$, with
$d\eta=2\omega_{\CP^1}+3\omega_{\CP^2}$.  Introduce
\begin{equation}
 b=\tfrac32(Q+\lambda)-4\alpha,
 \qquad
 \beta=db=3\omega_{\CP^2}-4\omega_{\CP^1}.
 \label{cp1cp2:eq:general-b}
\end{equation}
The two-form $\beta$ is pulled back from the base.  It is closed and of
type $(1,1)$.  It is also primitive.  With respect to the base K\"ahler
form $\Omega_B=\omega_{\CP^1}+\tfrac32\omega_{\CP^2}$ of
\eqref{main:eq:common-product-normalization} we have
$\beta=2\cdot\tfrac32\omega_{\CP^2}-4\omega_{\CP^1}$, whose trace is
$2\cdot2-4\cdot1=0$.  Since $\beta$ is horizontal, it remains
primitive with respect to the K\"ahler form of the Calabi metric.  A
closed primitive $(1,1)$-form on a K\"ahler manifold is co-closed, by
the K\"ahler identity $\bar\partial^*=-\im[\Lambda,\partial]$ and its
conjugate.  Hence $\beta$ is harmonic.  Its pointwise norm is
$O(R^{-2})$, so it is not square integrable:
$\int^\infty R^{-4}R^7\,dR$ diverges.

For $(k,l)\in\Z^2$ we use the invariant connection
\begin{equation}
 \mathcal A_{(k,l)}=t\,\frac{\ell^6}{R^6}\,\eta+s\,b,
 \qquad
 t=\frac{4k+3l}{18},\qquad s=\frac{2k-3l}{18},
 \label{cp1cp2:eq:general-connection}
\end{equation}
with twisted derivative $\nabla+\im\mathcal A_{(k,l)}$.  Its curvature
$t\,d(\ell^6R^{-6}\eta)+s\,\beta$ is harmonic, and on the bolt it
restricts to
\begin{equation}
 t\bigl(2\omega_{\CP^1}+3\omega_{\CP^2}\bigr)
 +s\bigl(3\omega_{\CP^2}-4\omega_{\CP^1}\bigr)
 =k\,\omega_{\CP^2}+l\,\omega_{\CP^1}.
\end{equation}
Thus $\mathcal A_{(k,l)}$ is a connection on $\mathcal O(-k,-l)$.
Locally near the bolt one uses the regular potential
$t(\ell^6R^{-6}\eta-d\varphi)+s\,b$.  Only the integrality of $(k,l)$
is needed; the individual coefficients $t,s$ may be fractional.  The
curvature is square integrable precisely when $s=0$, i.e.\ for
$(k,l)=(3n,2n)$, where $t=n$ and \eqref{cp1cp2:eq:general-connection}
reduces to the natural twist.

\subsection{The Dirac operator and the equivariance conditions}
\label{cp1cp2:subsec:general-dirac}

The term $t\ell^6R^{-6}\eta$ enters the Dirac operator exactly as the
natural twist does, with $n$ replaced by $t$.  The term $s\,b$ has
components only along the isotropy forms $\alpha,Q,\lambda$.  It
therefore contributes no horizontal Clifford term, since
$b(\mathcal E_a)=0$ for $a=1,\dots,8$, and enters only through the
equivariance conditions.  We use the
$L_7$-eigenspace decomposition \eqref{main:eq:common-spinor-components}
and expand along the canonical circle, $\partial_\varphi\to\im m$.

The vertical generators $Y^3-2\partial_\varphi$,
$X^7-\tfrac32\partial_\varphi$ and $X^8-\tfrac32\partial_\varphi$ of
Section~\ref{cp1cp2:sec:geometry} annihilate $\eta$, but not $b$:
\begin{equation}
 b\bigl(Y^3-2\partial_\varphi\bigr)=-4,\qquad
 b\bigl(X^7-\tfrac32\partial_\varphi\bigr)=
 b\bigl(X^8-\tfrac32\partial_\varphi\bigr)=\tfrac32,\qquad
 b(X^5)=b(X^6)=0.
\end{equation}
On equivariant spinors each vertical generator $V$ acts by its spin
lift minus $\im s\,b(V)$.  After the substitution
$\partial_\varphi\to\im m$, the three diagonal conditions
\eqref{main:equivariance-1} are modified by
\begin{equation}
 H+2m\longmapsto H+2(m+2s),\qquad
 H_1+\tfrac32m\longmapsto H_1+\tfrac32(m-s),\qquad
 \sqrt3H_2+\tfrac32m\longmapsto\sqrt3H_2+\tfrac32(m-s),
 \label{cp1cp2:eq:general-equivariance-shift}
\end{equation}
while the off-diagonal conditions \eqref{main:equivariance-2}
are unchanged.  We write
\begin{equation}
 \nu=m+2s,\qquad \mu=m-s,\qquad\text{so that}\qquad
 m=\tfrac13\nu+\tfrac23\mu .
 \label{cp1cp2:eq:general-nu-mu}
\end{equation}

\paragraph{Positive chirality.}
On a positive-chirality spinor $\Gamma^{78}\to-L_7$ and
$\Gamma^{ij}=-L_{ij}$.  To express the equivariance conditions componentwise, introduce
\[
H=\im Y^3, \qquad H_1 = \im X^7, \qquad H_2 = \frac{\im}{\sqrt{3}} X^8,
\]
and the diagonal conditions become
\begin{align}
(H+2\nu) (z, z_1, z_2, z_3) = (-z, z_1, z_2, -z_3), \quad (H+2\nu) (\tilde{z}, \tilde{z}_1, \tilde{z}_2, \tilde{z}_3)= (\tilde{z}, -\tilde{z}_1, -\tilde{z}_2, \tilde{z}_3), 
\end{align}
and
\begin{align}
(H_1+\frac32\mu) (z, z_1, z_2, z_3) = \frac{1}{4}(3z, -z_1, z_2, -3z_3), \\ \nonumber 
(H_1+\frac32\mu)  (\tilde{z}, \tilde{z}_1, \tilde{z}_2, \tilde{z}_3)= \frac{1}{4}(-3\tilde{z}, \tilde{z}_1, -\tilde{z}_2, 3\tilde{z}_3), 
\\ \nonumber
(\sqrt{3}H_2+\frac32\mu)  (z, z_1, z_2, z_3) = \frac{3}{4}(z, z_1, -z_2, -z_3), \\ \nonumber 
(\sqrt{3}H_2+\frac32\mu)   (\tilde{z}, \tilde{z}_1, \tilde{z}_2, \tilde{z}_3)= \frac{3}{4}(-\tilde{z}, -\tilde{z}_1, \tilde{z}_2, \tilde{z}_3).
\end{align}
For the second simple root, set as in
Appendix~\ref{app:sec:su3}
\[
F_2 = - X^5 + \im X^6, \quad E_2 = X^5+\im X^6,
\]
so that the off-diagonal conditions are
\begin{align}\label{main:eq:cp1cp2-equiv-F2E2}
F_2 (z, z_1, z_2, z_3) = (0, 0,- 2z_1, 0), \qquad F_2(\tilde{z}, \tilde{z}_1, \tilde{z}_2, \tilde{z}_3) = (0, 2\tilde{z}_2, 0,0), \\ \nonumber
E_2 (z, z_1, z_2, z_3) = (0, - 2z_2,0, 0), \qquad E_2(\tilde{z}, \tilde{z}_1, \tilde{z}_2, \tilde{z}_3) = (0, 0, 2\tilde{z}_1,0).
\end{align}

Having imposed equivariance, we turn to the Dirac equation.
The operator $D_+$ mixes the two $L_7$ eigenspaces.  Projecting its
zero-mode equation gives
\[
P_+ D_+ (\psi_+ +\psi_-) =0 , \quad \text{and} \quad P_- D_+ (\psi_+ +\psi_-) =0.
\]
Introduce the columns
\begin{equation}
 \mathbf z=(z,z_1,z_2,z_3)^T,
 \qquad
 \widetilde{\mathbf z}=(\tilde z,\tilde z_1,\tilde z_2,\tilde z_3)^T.
\end{equation}
Then the two projected equations can be written together as
\begin{equation}\label{main:eq:cp1cp2-Dplus-block}
 \begin{pmatrix}
  \mathbf R& R^{-1}\widetilde{\mathbf A}\\
  R^{-1}\mathbf A&\widetilde{\mathbf R}
 \end{pmatrix}
 \begin{pmatrix}\mathbf z\\ \widetilde{\mathbf z}\end{pmatrix}=0,
\end{equation}
where
\begin{align}
 \mathbf R&=\operatorname{diag}\left(
  \mathcal D_{(3-4m,-4t,-1)},
  \mathcal D_{(3-4m,-4t,-1)},
  \mathcal D_{(3-4m,-4t,-1)},
  \mathcal D_{(5-4m,-4t,-3)}\right),\nonumber\\
 \widetilde{\mathbf R}&=\operatorname{diag}\left(
  \mathcal D_{(3+4m,4t,-1)},
  \mathcal D_{(3+4m,4t,-1)},
  \mathcal D_{(3+4m,4t,-1)},
  \mathcal D_{(5+4m,4t,-3)}\right),
 \label{main:eq:cp1cp2-Dplus-radial-blocks}
\end{align}
and the angular blocks are
\begin{align}
 \widetilde{\mathbf A}&=
 \begin{pmatrix}
 0&F_{12}/\sqrt3&F_1/\sqrt3&-E/\sqrt2\\
 -F_{12}/\sqrt3&0&\im F/\sqrt2&\im E_1/\sqrt3\\
 -F_1/\sqrt3&-\im F/\sqrt2&0&-\im E_{12}/\sqrt3\\
 E/\sqrt2&-\im E_1/\sqrt3&\im E_{12}/\sqrt3&0
 \end{pmatrix},\nonumber\\[2mm]
 \mathbf A&=
 \begin{pmatrix}
 0&-E_{12}/\sqrt3&-E_1/\sqrt3&F/\sqrt2\\
 E_{12}/\sqrt3&0&\im E/\sqrt2&\im F_1/\sqrt3\\
 E_1/\sqrt3&-\im E/\sqrt2&0&-\im F_{12}/\sqrt3\\
 -F/\sqrt2&-\im F_1/\sqrt3&\im F_{12}/\sqrt3&0
 \end{pmatrix}.
 \label{main:eq:cp1cp2-angular-blocks}
\end{align}
Using $F^\dagger=E$, $F_i^\dagger=E_i$ and
$F_{12}^\dagger=E_{12}$, one has
$\widetilde{\mathbf A}=\mathbf A^\dagger$.

\paragraph{Negative chirality.}
For negative chirality we write the components in the two $L_7$
eigenspaces as in \eqref{main:eq:negative-components}, and arrange them
in the columns $\mathbf w=(w,w_1,w_2,w_3)^T$ and
$\widetilde{\mathbf w}=(\tilde w,\tilde w_1,\tilde w_2,\tilde w_3)^T$.
On a negative-chirality spinor $\Gamma^{78}\to L_7$ and
$\Gamma^{ij}=-L_{ij}$, so the equivariance conditions for
$(\mathbf w,\widetilde{\mathbf w})$ are those displayed above for
$(\mathbf z,\widetilde{\mathbf z})$.  The projected equation
$D_-(\mathbf w,\widetilde{\mathbf w})^T=0$ reads, with the same angular
blocks,
\begin{equation}\label{main:eq:cp1cp2-Dminus-block}
 \begin{pmatrix}
  \mathbf S&-R^{-1}\widetilde{\mathbf A}\\
  -R^{-1}\mathbf A&\widetilde{\mathbf S}
 \end{pmatrix}
 \begin{pmatrix}\mathbf w\\ \widetilde{\mathbf w}\end{pmatrix}=0,
\end{equation}
where
\begin{align}
 \mathbf S&=\operatorname{diag}\left(
  \mathcal D_{(4+4m,4t,-2)},
  \mathcal D_{(4+4m,4t,-2)},
  \mathcal D_{(4+4m,4t,-2)},
  \mathcal D_{(2+4m,4t,0)}\right),\nonumber\\
 \widetilde{\mathbf S}&=\operatorname{diag}\left(
  \mathcal D_{(4-4m,-4t,-2)},
  \mathcal D_{(4-4m,-4t,-2)},
  \mathcal D_{(4-4m,-4t,-2)},
  \mathcal D_{(2-4m,-4t,0)}\right).
 \label{main:eq:cp1cp2-Dminus-radial-blocks}
\end{align}

This form can be checked directly by formal adjunction.  The radial
measure is proportional to $R^7dR$, and

\begin{equation}
 f'(R)+\frac{7f(R)}R
 =\frac1{fR}\left(7-3\frac{\ell^8}{R^8}\right).
\end{equation}
Consequently
\begin{equation}\label{main:eq:cp1cp2-radial-adjoint}
 -\mathcal D_{(A,B,C)}^\dagger
 =\mathcal D_{(7-A,-B,-3-C)}.
\end{equation}
For example,
\begin{equation}
 -\mathcal D_{(3-4m,-4t,-1)}^\dagger
 =\mathcal D_{(4+4m,4t,-2)},
 \qquad
 -\mathcal D_{(5-4m,-4t,-3)}^\dagger
 =\mathcal D_{(2+4m,4t,0)},
\end{equation}
and similarly for the tilded blocks.  Together with
$\widetilde{\mathbf A}=\mathbf A^\dagger$, this verifies
\begin{equation}
 D_-=-D_+^\dagger.
\end{equation}
\subsection{Term-by-term vanishing in positive chirality}
\label{cp1cp2:subsec:termwise}

It remains to justify a point which is essential for the sector
analysis below.  A solution of the matrix equation
\eqref{main:eq:cp1cp2-Dplus-block} need not, merely by inspection, be
annihilated separately by its radial and angular entries: cancellations
between different components are a priori possible.  We now exclude
such cancellations.  The proof has two stages.  A modified
Weitzenb\"ock identity first isolates the two extremal components
$z_3$ and $\tilde z_3$.  Their resulting first-order equations then
remove the troublesome terms from the ordinary, physical
Weitzenb\"ock identity, which proves the assertion for all remaining
components.

Put $\Psi=(\mathbf z,\widetilde{\mathbf z})^T$.  In the same block
decomposition as in \eqref{main:eq:cp1cp2-Dplus-block}, the
opposite-chirality operator is
\begin{equation}\label{main:eq:cp1cp2-Dminus-block-positive-proof}
 D_-=
 \begin{pmatrix}
  \mathbf S&-R^{-1}\widetilde{\mathbf A}\\
  -R^{-1}\mathbf A&\widetilde{\mathbf S}
 \end{pmatrix}.
\end{equation}
With respect to the physical radial measure $R^7dR$, its radial blocks
satisfy
\begin{equation}\label{main:eq:cp1cp2-physical-radial-adjoint-proof}
 \mathbf S=-\mathbf R^{\dagger_7},\qquad
 \widetilde{\mathbf S}=-\widetilde{\mathbf R}^{\dagger_7}.
\end{equation}
Here and below the angular integration is also understood.  Direct
block multiplication gives
\begin{equation}\label{main:eq:cp1cp2-DminusDplus}
 D_-D_+=
 \begin{pmatrix}
  \mathbf S\mathbf R-R^{-2}\widetilde{\mathbf A}\mathbf A&
  \mathbf S(R^{-1}\widetilde{\mathbf A})
       -R^{-1}\widetilde{\mathbf A}\widetilde{\mathbf R}\\
  \widetilde{\mathbf S}(R^{-1}\mathbf A)
       -R^{-1}\mathbf A\mathbf R&
  \widetilde{\mathbf S}\widetilde{\mathbf R}
       -R^{-2}\mathbf A\widetilde{\mathbf A}
 \end{pmatrix}.
\end{equation}
The radial operators obey the following useful commutator identity.
After allowing them to act on the factor $R^{-1}$ and using their
explicit diagonal entries in
\eqref{main:eq:cp1cp2-Dplus-radial-blocks}, the two off-diagonal blocks
in \eqref{main:eq:cp1cp2-DminusDplus} reduce to
\begin{equation}\label{main:eq:cp1cp2-offdiagonal-product}
 (D_-D_+)_{12}=-\frac{f}{R^2}\widetilde{\mathbf A}_{\rm e},
 \qquad
 (D_-D_+)_{21}=-\frac{f}{R^2}\mathbf A_{\rm e}.
\end{equation}
To describe this formula, split
\begin{equation}\label{main:eq:cp1cp2-angular-split}
 \widetilde{\mathbf A}=\widetilde{\mathbf A}_0+
 \widetilde{\mathbf A}_{\rm e},\qquad
 \mathbf A=\mathbf A_0+\mathbf A_{\rm e},
\end{equation}
where
\begin{equation}\label{main:eq:cp1cp2-angular-internal-blocks}
 \widetilde{\mathbf A}_0=
 \begin{pmatrix}
 0&F_{12}/\sqrt3&F_1/\sqrt3&0\\
 -F_{12}/\sqrt3&0&\im F/\sqrt2&0\\
 -F_1/\sqrt3&-\im F/\sqrt2&0&0\\
 0&0&0&0
 \end{pmatrix},\qquad
 \mathbf A_0=
 \begin{pmatrix}
 0&-E_{12}/\sqrt3&-E_1/\sqrt3&0\\
 E_{12}/\sqrt3&0&\im E/\sqrt2&0\\
 E_1/\sqrt3&-\im E/\sqrt2&0&0\\
 0&0&0&0
 \end{pmatrix}.
\end{equation}
Thus $\mathbf A_{\rm e}$ and
$\widetilde{\mathbf A}_{\rm e}$ consist exactly of the entries joining
the fourth component to the first three.  Equation
\eqref{main:eq:cp1cp2-offdiagonal-product} may also be checked entry by
entry; it is important that its coefficient is the same for every
edge entry.

We can consequently cancel all edge terms, without trying to cancel
the internal $3\times3$ block, by adding the scalar multiple
$(f/R)D_+$.  The result is
\begin{equation}\label{main:eq:cp1cp2-modified-product}
 \left(D_-+\frac fR\right)D_+=
 \begin{pmatrix}
 -\mathbf R^{\dagger_9}\mathbf R
       -R^{-2}\mathbf A^\dagger\mathbf A&
  fR^{-2}\widetilde{\mathbf A}_0\\
  fR^{-2}\mathbf A_0&
 -\widetilde{\mathbf R}^{\dagger_9}\widetilde{\mathbf R}
       -R^{-2}\mathbf A\mathbf A^\dagger
 \end{pmatrix}.
\end{equation}
The subscript $9$ denotes the adjoint for the auxiliary radial measure
$R^9dR$.  Indeed, changing $R^7dR$ to $R^9dR$ changes the formal
adjoint of $(f/2)\partial_R$ by $-f/R$, and hence
\begin{equation}\label{main:eq:cp1cp2-auxiliary-adjoint}
 -\mathbf R^{\dagger_9}=\mathbf S+\frac fR,
 \qquad
 -\widetilde{\mathbf R}^{\dagger_9}
       =\widetilde{\mathbf S}+\frac fR.
\end{equation}

This is the multiplier mechanism of the Eguchi--Hanson argument of
Appendix~\ref{app:sec:EH-termwise}, eq.~\eqref{app:eq:EH-adjoint-relations},
with the difference that here it cancels only the couplings to the
fourth components; this is enough to start a two-stage argument.

The auxiliary integration by parts is justified by the following
lemma, which uses only physical square integrability.  Near the bolt
the measures $R^7dR$ and $R^9dR$ are equivalent, so only the behaviour
at infinity matters.

\begin{lemma}\label{cp1cp2:lem:localisation}
Let $u$ be a smooth component of a physical $L^2$ zero mode satisfying
a closed equation
\begin{equation}
 \bigl(P^{\dagger_9}P+R^{-2}Q^\dagger Q\bigr)u=0,
\end{equation}
where $P=\tfrac12\bigl[f\partial_R+V(R)/(fR)\bigr]$ is one of the radial
operators \eqref{main:eq:common-radial-operator}, $\dagger_9$ is the
adjoint for $R^9dR$, and $Q$ is an angular operator.  Then $Pu=0$ and
$Qu=0$.  The same conclusion holds for the full block identities, such
as \eqref{main:eq:cp1cp2-negative-modified-product}, once the edge
terms have been removed.
\end{lemma}

\begin{proof}
Let $\chi_T$ be a radial cutoff equal to $1$ for $R\leq T$ and to $0$
for $R\geq2T$, with $|\chi_T'|\leq C/T$.  Since $\chi_T$ is
real and $[P,\chi_T]=\tfrac f2\chi_T'$, the standard localisation
identity gives
\begin{equation}
 \|P(\chi_Tu)\|_9^2+\|R^{-1}Q(\chi_Tu)\|_9^2
 =\operatorname{Re}\bigl\langle\chi_T^2u,
   (P^{\dagger_9}P+R^{-2}Q^\dagger Q)u\bigr\rangle_9
  +\bigl\|\tfrac f2\chi_T'u\bigr\|_9^2
 =\bigl\|\tfrac f2\chi_T'u\bigr\|_9^2.
\end{equation}
The right-hand side is bounded by
$C^2T^{-2}\int_T^{2T}R^9|u|^2dR\leq4C^2\int_T^{2T}R^7|u|^2dR$, which
tends to zero because $u$ is physically square integrable.  At the inner
endpoint there is no boundary term, since the radial Green formula has
the coefficient $f$, which vanishes at $R=\ell$.  By
Fatou's lemma $Pu=0$ and $Qu=0$.
\end{proof}

Now suppose that $D_+\Psi=0$.  Take in
\eqref{main:eq:cp1cp2-modified-product} first the fourth component of
the upper block and then the fourth component of the lower block, and
pair each equation with that same component in the auxiliary inner
product.  The fourth row and column of both matrices in
\eqref{main:eq:cp1cp2-angular-internal-blocks} vanish, so no mixed term
survives, and each of the two equations is of the form of
Lemma~\ref{cp1cp2:lem:localisation}.  Positivity gives
\begin{align}
 &\|\mathbf R_{z_3}z_3\|_9^2
 +\bigl(
   \tfrac12\| R^{-1} Fz_3\|_9^2+\tfrac13\| R^{-1}F_1z_3\|_9^2
                    +\tfrac13\|R^{-1}F_{12}z_3\|_9^2\bigr)=0,
 \label{main:eq:cp1cp2-z3-positive-identity}\\
 &\|\widetilde{\mathbf R}_{\tilde z_3}\tilde z_3\|_9^2
 +\bigl(
   \tfrac12\|R^{-1}E\tilde z_3\|_9^2+\tfrac13\|R^{-1}E_1\tilde z_3\|_9^2
                    +\tfrac13\|R^{-1}E_{12}\tilde z_3\|_9^2\bigr)=0.
 \label{main:eq:cp1cp2-zt3-positive-identity}
\end{align}
Thus
\begin{align}
 &\mathbf R_{z_3}z_3=0,\qquad
 Fz_3=F_1z_3=F_{12}z_3=0,
 \label{main:eq:cp1cp2-z3-termwise}\\
 &\widetilde{\mathbf R}_{\tilde z_3}\tilde z_3=0,\qquad
 E\tilde z_3=E_1\tilde z_3=E_{12}\tilde z_3=0.
 \label{main:eq:cp1cp2-zt3-termwise}
\end{align}

We next return to the physical measure.  Since
$D_-=-D_+^\dagger$ in the conventions used here,
\begin{equation}\label{main:eq:cp1cp2-physical-Weitzenbock}
 -\langle\Psi,D_-D_+\Psi\rangle_7
       =\|D_+\Psi\|_7^2=0.
\end{equation}
Every mixed term joining a fourth component to one of the first three
vanishes in this quadratic form by
\eqref{main:eq:cp1cp2-z3-termwise}--
\eqref{main:eq:cp1cp2-zt3-termwise} and angular integration by parts.
For example,
$\langle z_3,E_1\tilde z_1\rangle
=\langle F_1z_3,\tilde z_1\rangle=0$, and all the other edge terms are
identical in form.

It remains only to examine the internal components.  Direct
multiplication of the matrices in
\eqref{main:eq:cp1cp2-angular-blocks}, followed by use of the root
commutators, gives the complete expression
\begin{equation}\label{main:eq:cp1cp2-AdaggerA-explicit}
 \mathbf A^\dagger\mathbf A=
 \begin{pmatrix}
  \Omega_z&0&0&0\\
  0&\Omega_{z_1}&-\dfrac23F_2&0\\
  0&-\dfrac23E_2&\Omega_{z_2}&0\\
  0&0&0&\Omega_{z_3}
 \end{pmatrix},
\end{equation}
where
\begin{align}
 \Omega_z&=\tfrac13E_1^\dagger E_1
          +\tfrac13E_{12}^\dagger E_{12}
          +\tfrac12F^\dagger F,\nonumber\\
 \Omega_{z_1}&=\tfrac13E_{12}^\dagger E_{12}
          +\tfrac12E^\dagger E+\tfrac13F_1^\dagger F_1,\nonumber\\
 \Omega_{z_2}&=\tfrac13E_1^\dagger E_1
          +\tfrac12E^\dagger E+\tfrac13F_{12}^\dagger F_{12},
 \label{main:eq:cp1cp2-diagonal-angular-potentials}\\
 \Omega_{z_3}&=\tfrac12F^\dagger F
          +\tfrac13F_1^\dagger F_1
          +\tfrac13F_{12}^\dagger F_{12},\nonumber
\end{align}
The diagonal entries are manifest sums of non-negative operators.  In
obtaining the off-diagonal entries in
\eqref{main:eq:cp1cp2-AdaggerA-explicit}, all products containing one
${\rm SU}(2)$ and one ${\rm SU}(3)$ generator cancel because the two
actions commute.  The only nonzero commutator is, with the
normalisations of Appendix~\ref{app:sec:su3},
\begin{equation}
 [F_{12},E_1]=-2F_2.
\end{equation}
Its adjoint gives the $(z_2,z_1)$ entry.  Notice in particular that
$z_3$ is already an isolated diagonal entry of
$\mathbf A^\dagger\mathbf A$.

For completeness, the other angular product is
\begin{equation}\label{main:eq:cp1cp2-AAdagger-explicit}
 \mathbf A\mathbf A^\dagger=
 \begin{pmatrix}
  \widetilde\Omega_z&0&0&0\\
  0&\widetilde\Omega_{z_1}&\dfrac23E_2&0\\
  0&\dfrac23F_2&\widetilde\Omega_{z_2}&0\\
  0&0&0&\widetilde\Omega_{z_3}
 \end{pmatrix},
\end{equation}
where the tilded diagonal operators are obtained from the corresponding
$\Omega$'s by interchanging $E$ and $F$, and likewise $E_i$ and
$F_i$.  Thus $\tilde z_3$ is also isolated, and the only off-diagonal
entries in the two diagonal blocks of $D_-D_+$ are
\begin{equation}\label{main:eq:cp1cp2-internal-offdiagonal-entries}
 (D_-D_+)_{z_1z_2}=\frac{2F_2}{3R^2},\qquad
 (D_-D_+)_{z_2z_1}=\frac{2E_2}{3R^2},
\end{equation}
and, in the tilded block, $-2E_2/(3R^2)$ and
$-2F_2/(3R^2)$.  These terms have a favourable sign once the
equivariance relations \eqref{main:eq:cp1cp2-equiv-F2E2} are used:
\begin{equation}\label{main:eq:cp1cp2-internal-positive-mass}
 -\langle(z_1,z_2),D_-D_+(z_1,z_2)\rangle_{\rm off}
 =\frac4{3R^2}(|z_1|^2+|z_2|^2),
\end{equation}
with the identical expression for $(\tilde z_1,\tilde z_2)$.

Consequently \eqref{main:eq:cp1cp2-physical-Weitzenbock} is a sum of
the physical radial norms, the angular squares displayed in
\eqref{main:eq:cp1cp2-diagonal-angular-potentials}, and the strictly
positive mass terms
\eqref{main:eq:cp1cp2-internal-positive-mass}.  Every summand must
vanish.  In particular,
\begin{equation}\label{main:eq:cp1cp2-middle-components-vanish}
 z_1=z_2=\tilde z_1=\tilde z_2=0,
\end{equation}
while the four remaining components satisfy their radial and angular
equations separately.  Explicitly, besides
\eqref{main:eq:cp1cp2-z3-termwise}--
\eqref{main:eq:cp1cp2-zt3-termwise},
\begin{align}
 &\mathbf R_z z=0,\qquad E_1z=E_{12}z=Fz=0,\nonumber\\
 &\widetilde{\mathbf R}_{\tilde z}\tilde z=0,\qquad
 E\tilde z=F_1\tilde z=F_{12}\tilde z=0.
 \label{main:eq:cp1cp2-z-zt-termwise}
\end{align}
This proves the term-by-term vanishing used in the sector analysis.

\subsection{Term-by-term vanishing in negative chirality}
\label{cp1cp2:subsec:negative-termwise}

The negative-chirality equation also vanishes term by term.  The proof
uses the
same two ingredients as the positive-chirality argument of
Section~\ref{cp1cp2:subsec:termwise}, but in the reverse order.  The
unmodified product $D_+D_-$ first isolates $w_3$ and $\tilde w_3$ in
the physical inner product.  A multiplier then removes the remaining
internal couplings, leaving only edge terms, which vanish by the
equations already proved for the fourth components.

Let $\Psi_-=(\mathbf w,\widetilde{\mathbf w})^T$.  Multiplication of
\eqref{main:eq:cp1cp2-Dplus-block} and
\eqref{main:eq:cp1cp2-Dminus-block} gives
\begin{equation}\label{main:eq:cp1cp2-DplusDminus}
 D_+D_-=
 \begin{pmatrix}
 \mathbf R\mathbf S-R^{-2}\widetilde{\mathbf A}\mathbf A&
 -\mathbf R(R^{-1}\widetilde{\mathbf A})
       +R^{-1}\widetilde{\mathbf A}\widetilde{\mathbf S}\\
 R^{-1}\mathbf A\mathbf S
       -\widetilde{\mathbf R}(R^{-1}\mathbf A)&
 \widetilde{\mathbf R}\widetilde{\mathbf S}
       -R^{-2}\mathbf A\widetilde{\mathbf A}
 \end{pmatrix}.
\end{equation}
The radial operators in the off-diagonal blocks act on the displayed
factor $R^{-1}$.  Substituting their diagonal entries from
\eqref{main:eq:cp1cp2-Dplus-radial-blocks} and
\eqref{main:eq:cp1cp2-Dminus-radial-blocks}, one finds
\begin{equation}\label{main:eq:cp1cp2-negative-offdiagonal-product}
 (D_+D_-)_{12}=\frac f{R^2}\widetilde{\mathbf A}_0,
 \qquad
 (D_+D_-)_{21}=\frac f{R^2}\mathbf A_0.
\end{equation}
For clarity, the cancellation behind this formula is the following.
If the row and column both belong to the first three components, the
difference of the two radial operators in
\eqref{main:eq:cp1cp2-DplusDminus} is $f/R$; if exactly one of them is
the fourth component, the two radial operators agree.  Thus the edge
entries cancel and only the internal matrices
$\mathbf A_0,\widetilde{\mathbf A}_0$ of
\eqref{main:eq:cp1cp2-angular-internal-blocks} remain.  Using
\eqref{main:eq:cp1cp2-radial-adjoint}, we may therefore write
\begin{equation}\label{main:eq:cp1cp2-negative-physical-product}
 D_+D_-=
 \begin{pmatrix}
 -\mathbf S^{\dagger_7}\mathbf S
       -R^{-2}\mathbf A^\dagger\mathbf A&
 fR^{-2}\widetilde{\mathbf A}_0\\
 fR^{-2}\mathbf A_0&
 -\widetilde{\mathbf S}^{\dagger_7}\widetilde{\mathbf S}
       -R^{-2}\mathbf A\mathbf A^\dagger
 \end{pmatrix}.
\end{equation}

The fourth rows and columns of $\mathbf A_0$ and
$\widetilde{\mathbf A}_0$ vanish.  Moreover, the explicit angular
products \eqref{main:eq:cp1cp2-AdaggerA-explicit} and
\eqref{main:eq:cp1cp2-AAdagger-explicit} show that their fourth
components are also diagonal.  The fourth component of each block in
$D_+D_-\Psi_-=0$ is consequently a closed equation.  Pairing these
two equations with $w_3$ and $\tilde w_3$, respectively, in the
physical $R^7dR$ inner product gives
\begin{align}
 0={}&\|\mathbf S_{w_3}w_3\|_7^2
 +\tfrac12\|R^{-1}Fw_3\|_7^2
 +\tfrac13\|R^{-1}F_1w_3\|_7^2
 +\tfrac13\|R^{-1}F_{12}w_3\|_7^2,
 \label{main:eq:cp1cp2-negative-z3-positive}\\
 0={}&\|\widetilde{\mathbf S}_{\tilde w_3}\tilde w_3\|_7^2
 +\tfrac12\|R^{-1}E\tilde w_3\|_7^2
 +\tfrac13\|R^{-1}E_1\tilde w_3\|_7^2
 +\tfrac13\|R^{-1}E_{12}\tilde w_3\|_7^2.
 \label{main:eq:cp1cp2-negative-zt3-positive}
\end{align}
It follows that
\begin{align}
 &\mathbf S_{w_3}w_3=0,\qquad
 Fw_3=F_1w_3=F_{12}w_3=0,
 \label{main:eq:cp1cp2-negative-z3-termwise}\\
 &\widetilde{\mathbf S}_{\tilde w_3}\tilde w_3=0,\qquad
 E\tilde w_3=E_1\tilde w_3=E_{12}\tilde w_3=0.
 \label{main:eq:cp1cp2-negative-zt3-termwise}
\end{align}

We now remove the internal off-diagonal blocks in
\eqref{main:eq:cp1cp2-negative-physical-product}.  Since
$D_-\Psi_-=0$, we may add $(f/R)D_-$ and use
\eqref{main:eq:cp1cp2-angular-split} to obtain
\begin{equation}\label{main:eq:cp1cp2-negative-modified-product}
 \left(D_++\frac fR\right)D_-=
 \begin{pmatrix}
 -\mathbf S^{\dagger_9}\mathbf S
       -R^{-2}\mathbf A^\dagger\mathbf A&
 -fR^{-2}\widetilde{\mathbf A}_{\rm e}\\
 -fR^{-2}\mathbf A_{\rm e}&
 -\widetilde{\mathbf S}^{\dagger_9}\widetilde{\mathbf S}
       -R^{-2}\mathbf A\mathbf A^\dagger
 \end{pmatrix}.
\end{equation}
Here $\dagger_9$ is the adjoint for the auxiliary measure $R^9dR$.
Indeed, changing the measure by two radial powers gives
\begin{equation}\label{main:eq:cp1cp2-negative-auxiliary-adjoint}
 -\mathbf S^{\dagger_9}=\mathbf R+\frac fR,
 \qquad
 -\widetilde{\mathbf S}^{\dagger_9}
       =\widetilde{\mathbf R}+\frac fR.
\end{equation}
This is the negative-chirality counterpart of
\eqref{main:eq:cp1cp2-auxiliary-adjoint}, and the use of the auxiliary
measure is again justified by Lemma~\ref{cp1cp2:lem:localisation}.

The matrices $\mathbf A_{\rm e}$ and
$\widetilde{\mathbf A}_{\rm e}$ contain only couplings to the fourth
components.  Their contribution to the auxiliary quadratic form in
\eqref{main:eq:cp1cp2-negative-modified-product} vanishes by
\eqref{main:eq:cp1cp2-negative-z3-termwise}--
\eqref{main:eq:cp1cp2-negative-zt3-termwise} and angular integration
by parts.  For example,
\begin{equation}
 \langle w_3,E_1\tilde w_1\rangle_9
 =\langle F_1w_3,\tilde w_1\rangle_9=0,
\end{equation}
and the remaining edge terms have the same form.  Pairing
\eqref{main:eq:cp1cp2-negative-modified-product} with $-\Psi_-$ now
gives the positive identity
\begin{align}
 0={}&\|\mathbf S\mathbf w\|_9^2
 +\|R^{-1}\mathbf A\mathbf w\|_9^2
 +\|\widetilde{\mathbf S}\widetilde{\mathbf w}\|_9^2
 +\|R^{-1}\mathbf A^\dagger\widetilde{\mathbf w}\|_9^2.
 \label{main:eq:cp1cp2-negative-full-positive-identity}
\end{align}
Thus
\begin{equation}\label{main:eq:cp1cp2-negative-blockwise}
 \mathbf S\mathbf w=0,\qquad \mathbf A\mathbf w=0,
 \qquad
 \widetilde{\mathbf S}\widetilde{\mathbf w}=0,\qquad
 \mathbf A^\dagger\widetilde{\mathbf w}=0.
\end{equation}

Finally, the explicit products
\eqref{main:eq:cp1cp2-AdaggerA-explicit} and
\eqref{main:eq:cp1cp2-AAdagger-explicit}, together with the
equivariance relations \eqref{main:eq:cp1cp2-equiv-F2E2}, show that
the middle components contribute
\begin{equation}
 \frac43\left(
 |w_1|^2+|w_2|^2+|\tilde w_1|^2+|\tilde w_2|^2
 \right)
\end{equation}
to the angular part of
\eqref{main:eq:cp1cp2-negative-full-positive-identity}.  Therefore
\begin{equation}\label{main:eq:cp1cp2-negative-middle-vanish}
 w_1=w_2=\tilde w_1=\tilde w_2=0.
\end{equation}
The surviving components obey their radial and angular equations
separately:
\begin{align}
 &\mathbf S_w w=0,\qquad E_1w=E_{12}w=Fw=0,
 \nonumber\\
 &\mathbf S_{w_3}w_3=0,\qquad Fw_3=F_1w_3=F_{12}w_3=0,
 \nonumber\\
 &\widetilde{\mathbf S}_{\tilde w}\tilde w=0,\qquad
 E\tilde w=F_1\tilde w=F_{12}\tilde w=0,
 \nonumber\\
 &\widetilde{\mathbf S}_{\tilde w_3}\tilde w_3=0,\qquad
 E\tilde w_3=E_1\tilde w_3=E_{12}\tilde w_3=0.
 \label{main:eq:cp1cp2-negative-componentwise}
\end{align}
This establishes the term-by-term equations in negative chirality.
Together with Section~\ref{cp1cp2:subsec:termwise}: every $L^2$ zero mode
has $z_1=z_2=\tilde z_1=\tilde z_2=0$ and $w_1=w_2=\tilde w_1=\tilde
w_2=0$, and each remaining component satisfies its radial and angular
equations separately.  None of the identities used depends on $t$ or
$s$: the twist enters the radial blocks only through the coefficient
$B=\pm4t$, which is the same for all components and cancels in the
differences of radial operators.

\subsection{The kernel for a general twist}
\label{cp1cp2:subsec:general-sectors}

We now state the solution of the separated equations.  The proof is
given in Section~\ref{cp1cp2:subsec:general-proof}, the natural twist is
discussed in Section~\ref{cp1cp2:subsec:natural}, and the interpretation
of the result in terms of the cohomology of the bolt is given in
Section~\ref{cp1cp2:subsec:general-dolbeault}.

\begin{theorem}\label{cp1cp2:thm:general-kernel}
For the connection \eqref{cp1cp2:eq:general-connection} on
$\mathcal O(-k,-l)$, the $L^2$ kernel of the twisted Dirac operator on
$K_{\CP^1\times\CP^2}$ is the direct sum, over $d\geq0$, of the
following six families, each occurring with multiplicity one whenever
its conditions hold:
\begin{equation}
{\renewcommand{\arraystretch}{1.25}
\begin{array}{c|c|c|c|c}
\text{component} & (h,f) & \text{chirality} & {\rm SU}(2)\times{\rm SU}(3) &
\text{conditions}\\ \hline
z & (1,0) & + & V_{l-2d-2}\otimes V_{(0,3d-k)} &
  l\geq2d+2,\ k\leq3d,\ t-d>\tfrac34\\
\tilde w & (2,0) & - & V_{2d-l}\otimes V_{(k-3d-3,0)} &
  l\leq2d,\ k\geq3d+3,\ t-d>\tfrac12\\
z_3 & (3,0) & + & V_{l-2d-2}\otimes V_{(k-3d-3,0)} &
  l\geq2d+2,\ k\geq3d+3\\ \hline
\tilde z_3 & (0,1) & + & V_{-l-2d-2}\otimes V_{(0,-k-3d-3)} &
  l\leq-2d-2,\ k\leq-3d-3\\
w & (1,1) & - & V_{l+2d}\otimes V_{(0,-k-3d-3)} &
  l\geq-2d,\ k\leq-3d-3,\ -t-d>\tfrac12\\
\tilde z & (2,1) & + & V_{-l-2d-2}\otimes V_{(k+3d,0)} &
  l\leq-2d-2,\ k\geq-3d,\ -t-d>\tfrac34
\end{array}}
\label{cp1cp2:eq:general-families}
\end{equation}
Here $(h,f)$ are the form degrees of the component along the bolt and
along the fibre, \eqref{cp1cp2:eq:all-form-degrees}.  The two remaining
components $\tilde w_3$ and $w_3$, with $(h,f)=(0,0)$ and $(3,1)$, carry
no zero modes for any twist.  The three families with $f=1$ are the
conjugates of the three with $f=0$: they are obtained by
$(k,l,t)\mapsto(-k,-l,-t)$ together with $V_{(p,q)}\mapsto V_{(q,p)}$,
which exchanges $z\leftrightarrow\tilde z$, $z_3\leftrightarrow\tilde z_3$
and $\tilde w\leftrightarrow w$.  The integer $d$ is the order of
vanishing of the mode at the bolt, and the ${\rm U}(1)_\varphi$ charge of
a mode of fibre degree $d$ is
\begin{equation}
 m=d+\tfrac12-t\quad(f=0:\ z,\ \tilde w,\ z_3),
 \qquad
 m=-d-\tfrac12-t\quad(f=1:\ \tilde z_3,\ w,\ \tilde z).
 \label{cp1cp2:eq:general-m}
\end{equation}
The radial profile of a mode is the solution of
$\mathcal D_{(A,B,C)}u=0$, \eqref{main:eq:common-radial-equation}, with
\begin{equation}
 (A,B,C)=(2+h-4m,\,-4t,\,-h)\quad(f=0),\qquad
 (A,B,C)=(5-h+4m,\,4t,\,h-3)\quad(f=1).
 \label{cp1cp2:eq:general-ABC}
\end{equation}
\end{theorem}

For the families $z_3$ and $\tilde z_3$ the conditions at infinity,
$t-d>\tfrac14$ and $-t-d>\tfrac14$, are automatic and are therefore not
listed: the angular inequalities give
$t\geq\tfrac{4(3d+3)+3(2d+2)}{18}=d+1$, respectively $-t\geq d+1$.  For
the other four families the conditions involving $t$ are genuine.  They remove holomorphically
allowed classes: for $(k,l)=(0,2)$ the $z$ family is allowed by its
angular conditions at $d=0$, but $t=\tfrac13$ violates $t-d>\tfrac34$.
In contrast with the natural
twist, a general twist can have negative-chirality zero modes.  For
example, $(k,l)=(3,0)$ gives a single singlet in negative chirality.

\subsection{Proof of Theorem~\ref{cp1cp2:thm:general-kernel}}
\label{cp1cp2:subsec:general-proof}
\label{cp1cp2:subsec:sectors}

We proceed in six steps.  Steps~1
to~3 collect the equations satisfied by each component.  Step~4 shows
that the ${\rm U}(1)_\varphi$ charge is fixed by a non-negative integer
$d$.  Step~5 solves the eight sectors, and Step~6 counts
multiplicities.

\paragraph{Step 1: the eight sectors.}
By Sections~\ref{cp1cp2:subsec:termwise}
and~\ref{cp1cp2:subsec:negative-termwise}, every $L^2$ zero mode has $z_1=z_2=\tilde z_1=\tilde z_2=0$ in positive chirality and
$w_1=w_2=\tilde w_1=\tilde w_2=0$ in negative chirality, and each of
the remaining components satisfies its radial and angular equations
separately.  The kernel is therefore the direct sum of the solution
spaces of the eight sectors
\begin{equation}
 z,\ z_3,\ \tilde z,\ \tilde z_3\quad(\text{positive chirality}),
 \qquad
 w,\ w_3,\ \tilde w,\ \tilde w_3\quad(\text{negative chirality}),
\end{equation}
and each sector can be analysed on its own.  Since $\partial_\varphi$
commutes with all the equations, we may also fix the
${\rm U}(1)_\varphi$ charge $m$.  A solution in a given sector is then
a radial profile $u(R)$, times $e^{\im m\varphi}$, times an angular
function on ${\rm SU}(3)\times{\rm SU}(2)$.

\paragraph{Step 2: angular equations and weights.}
The angular equations of each sector are the angular parts of the
term-by-term equations \eqref{main:eq:cp1cp2-z3-termwise},
\eqref{main:eq:cp1cp2-zt3-termwise}, \eqref{main:eq:cp1cp2-z-zt-termwise}
and \eqref{main:eq:cp1cp2-negative-componentwise}, together with the
off-diagonal equivariance conditions \eqref{main:eq:cp1cp2-equiv-F2E2}.
They do not involve the twist.  They say that the angular function is
an extremal weight vector for both groups: for ${\rm SU}(2)$ a highest
weight vector if it is annihilated by $F$ and a lowest weight vector if
it is annihilated by $E$, and for ${\rm SU}(3)$ a highest weight vector
if it is annihilated by $F_1,F_2,F_{12}$ and a lowest weight vector if it
is annihilated by $E_1,E_2,E_{12}$.  The types are
\begin{equation}
\begin{array}{c|c|c}
\text{sectors} & {\rm SU}(2) & {\rm SU}(3)\\ \hline
z,\ w & \text{highest} & \text{lowest}\\
z_3,\ w_3 & \text{highest} & \text{highest}\\
\tilde z,\ \tilde w & \text{lowest} & \text{highest}\\
\tilde z_3,\ \tilde w_3 & \text{lowest} & \text{lowest}
\end{array}
\end{equation}
The weights are fixed by the three diagonal equivariance conditions of
Section~\ref{cp1cp2:subsec:general-dirac}, in which $m$ enters through
$\nu=m+2s$ in the ${\rm SU}(2)$ condition and through $\mu=m-s$ in the
two ${\rm SU}(3)$ conditions.  We write $c$ for the eigenvalue of $H$ and
$(a,b)$ for the Dynkin labels of the angular state, so that
$H_1=\tfrac a2$ and $\sqrt3H_2=\tfrac{a+2b}2$
(Appendix~\ref{app:sec:su3}); the highest weight of $V_{(p,q)}$ has
labels $(p,q)$ and the lowest weight $(-q,-p)$.  For example, in the
sector $z$ the conditions read $c_z+2\nu=-1$,
$\tfrac12a_z+\tfrac32\mu=\tfrac34$ and
$\tfrac12(a_z+2b_z)+\tfrac32\mu=\tfrac34$.  Since $Fz=0$, the
${\rm SU}(2)$ highest weight is $-1-2\nu$.  Since
$E_1z=E_2z=E_{12}z=0$, the ${\rm SU}(3)$ state is a lowest weight
vector, with Dynkin labels $(\tfrac32-3\mu,0)$, which is the lowest
weight of $V_{(0,3\mu-3/2)}$.  Proceeding in the same way in the other sectors
gives the representations
\begin{equation}
\begin{array}{c|c|c}
\text{sectors} & {\rm SU}(2)\text{ label }\kappa &
{\rm SU}(3)\text{ representation}\\ \hline
z,\ w & -1-2\nu & V_{(0,\,3\mu-3/2)}\\
z_3,\ w_3 & -1-2\nu & V_{(-3\mu-3/2,\,0)}\\
\tilde z,\ \tilde w & 2\nu-1 & V_{(-3\mu-3/2,\,0)}\\
\tilde z_3,\ \tilde w_3 & 2\nu-1 & V_{(0,\,3\mu-3/2)}
\end{array}
\label{cp1cp2:eq:general-sector-table}
\end{equation}
A mode requires all labels to be non-negative integers.

\paragraph{Step 3: radial equations.}
The radial operators are the diagonal entries of
\eqref{main:eq:cp1cp2-Dplus-radial-blocks} and
\eqref{main:eq:cp1cp2-Dminus-radial-blocks}.
In each sector the radial equation has the form
$\mathcal D_{(A,B,C)}u=0$ of \eqref{main:eq:common-radial-equation}.  Its
solution is square integrable at infinity if $A>4$, by
\eqref{main:eq:common-infinity-condition}, and at the bolt if
$A+B+C<4$, by \eqref{main:eq:common-bolt-condition}.  The parameters
and the two conditions are
\begin{equation}
\begin{array}{c|c|c|c}
\text{sector} & (A,B,C) & \text{infinity} & \text{bolt}\\ \hline
z & (3-4m,\,-4t,\,-1) & m<-\tfrac14 & m+t>-\tfrac12\\
z_3 & (5-4m,\,-4t,\,-3) & m<\tfrac14 & m+t>-\tfrac12\\
\tilde w & (4-4m,\,-4t,\,-2) & m<0 & m+t>-\tfrac12\\
\tilde w_3 & (2-4m,\,-4t,\,0) & m<-\tfrac12 & m+t>-\tfrac12\\ \hline
\tilde z & (3+4m,\,4t,\,-1) & m>\tfrac14 & m+t<\tfrac12\\
\tilde z_3 & (5+4m,\,4t,\,-3) & m>-\tfrac14 & m+t<\tfrac12\\
w & (4+4m,\,4t,\,-2) & m>0 & m+t<\tfrac12\\
w_3 & (2+4m,\,4t,\,0) & m>\tfrac12 & m+t<\tfrac12
\end{array}
\label{cp1cp2:eq:general-radial-table}
\end{equation}
The sectors fall into two groups of four.  In the first group $B=-4t$
and the bolt condition reads $m+t>-\tfrac12$; in the second $B=4t$ and
it reads $m+t<\tfrac12$.

\paragraph{Step 4: integrality and the fibre degree.}
Since $t-2s=\tfrac l2$ and $t+s=\tfrac k3$, we have
\begin{equation}
 m+t=\nu+\tfrac l2=\mu+\tfrac k3 .
\end{equation}
The ${\rm SU}(2)$ label in \eqref{cp1cp2:eq:general-sector-table} is an
integer, so $2\nu\in\Z$ and hence $2(m+t)\in\Z$.  The non-trivial
${\rm SU}(3)$ label is an integer, so $3\mu\in\Z+\tfrac12$ and hence
$6(m+t)=6\mu+2k$ is an odd integer.  Since $6(m+t)=3\cdot2(m+t)$ is odd,
$2(m+t)$ is odd, i.e.\ $m+t\in\Z+\tfrac12$.  Combined with the bolt
condition of Step~3, this gives
\begin{equation}
 m+t=d+\tfrac12\quad(\text{first group}),\qquad
 m+t=-d-\tfrac12\quad(\text{second group}),\qquad d\in\Z_{\geq0}.
 \label{cp1cp2:eq:general-m-all}
\end{equation}
For the six sectors that will turn out to be non-empty this is
\eqref{cp1cp2:eq:general-m}.  In every sector $A+B+C=-4d$.  The radial
profile \eqref{main:eq:common-radial-solution} therefore behaves as
$(R-\ell)^{d/2}$, i.e.\ as $\rho^d$ in the geodesic distance $\rho$
from the bolt.  All modes are regular at the bolt, and $d$ is the order
of vanishing there, the fibre degree of
Section~\ref{sec:intro-Dolbeault-spectra}.

\paragraph{Step 5: the eight sectors.}
By \eqref{cp1cp2:eq:general-m-all},
$\nu=\pm(d+\tfrac12)-\tfrac l2$ and $\mu=\pm(d+\tfrac12)-\tfrac k3$,
with the upper sign in the first group and the lower sign in the
second.  Substituting into \eqref{cp1cp2:eq:general-sector-table} gives
the representations, and substituting $m=\pm(d+\tfrac12)-t$ into the
infinity condition of \eqref{cp1cp2:eq:general-radial-table} gives a
condition on $t-d$ or $-t-d$:
\begin{equation}
\begin{array}{c|c|c|c}
\text{sector} & {\rm SU}(2)\times{\rm SU}(3) & \text{labels}\geq0 &
\text{infinity}\\ \hline
z & V_{l-2d-2}\otimes V_{(0,3d-k)} & l\geq2d+2,\ k\leq3d &
  t-d>\tfrac34\\
z_3 & V_{l-2d-2}\otimes V_{(k-3d-3,0)} & l\geq2d+2,\ k\geq3d+3 &
  t-d>\tfrac14\\
\tilde w & V_{2d-l}\otimes V_{(k-3d-3,0)} & l\leq2d,\ k\geq3d+3 &
  t-d>\tfrac12\\
\tilde w_3 & V_{2d-l}\otimes V_{(0,3d-k)} & l\leq2d,\ k\leq3d &
  t-d>1\\ \hline
\tilde z & V_{-l-2d-2}\otimes V_{(k+3d,0)} & l\leq-2d-2,\ k\geq-3d &
  -t-d>\tfrac34\\
\tilde z_3 & V_{-l-2d-2}\otimes V_{(0,-k-3d-3)} &
  l\leq-2d-2,\ k\leq-3d-3 & -t-d>\tfrac14\\
w & V_{l+2d}\otimes V_{(0,-k-3d-3)} & l\geq-2d,\ k\leq-3d-3 &
  -t-d>\tfrac12\\
w_3 & V_{l+2d}\otimes V_{(k+3d,0)} & l\geq-2d,\ k\geq-3d &
  -t-d>1
\end{array}
\label{cp1cp2:eq:general-eight-sectors}
\end{equation}
For example, in the sector $z$ we have $\kappa=-1-2\nu=l-2d-2$ and
$3\mu-\tfrac32=3d-k$, while the infinity condition $m<-\tfrac14$ becomes
$d+\tfrac12-t<-\tfrac14$, i.e.\ $t-d>\tfrac34$.  We now compare the two
kinds of conditions, using $t=(4k+3l)/18$.
\begin{itemize}
\item \emph{$z_3$ and $\tilde z_3$: the infinity condition is
  automatic.}  The labels of $z_3$ give
  $t\geq\tfrac{4(3d+3)+3(2d+2)}{18}=d+1$, so $t-d\geq1>\tfrac14$.
  Similarly the labels of $\tilde z_3$ give $-t-d\geq1$.
\item \emph{$\tilde w_3$ and $w_3$: the sectors are empty.}  The labels
  of $\tilde w_3$ give $t\leq\tfrac{12d+6d}{18}=d$, so $t-d\leq0$,
  which contradicts $t-d>1$.  Similarly the labels of $w_3$ give
  $-t-d\leq0$.
\item \emph{$z,\tilde w,\tilde z,w$: the infinity condition is
  genuine.}  Here the labels bound $k$ and $l$ in opposite directions,
  so $t$ is not controlled by them, and the condition at infinity is an
  independent constraint.
\end{itemize}
Thus the rows $\tilde w_3$ and $w_3$ do not survive, and the remaining
six rows, with the conditions at infinity of $z_3$ and $\tilde z_3$
dropped because they are automatic, are the six families
\eqref{cp1cp2:eq:general-families}.  The radial parameters there are
those of \eqref{cp1cp2:eq:general-radial-table} with $m=\pm(d+\tfrac12)-t$.
The rows with $f=1$ are obtained from those with $f=0$ by
$(k,l,t)\mapsto(-k,-l,-t)$ together with $V_{(p,q)}\mapsto V_{(q,p)}$.

\paragraph{Step 6: multiplicities.}
Fix a non-empty sector and a fibre degree $d$.  Then $m$ is fixed by
\eqref{cp1cp2:eq:general-m-all}.  The radial equation is a first-order
ordinary differential equation, so its solution
\eqref{main:eq:common-radial-solution} is unique up to scale.  It is
square integrable whenever the conditions in
\eqref{cp1cp2:eq:general-eight-sectors} hold.  The angular function is
an extremal weight vector of prescribed weights for the right action of
${\rm SU}(3)\times{\rm SU}(2)$.  By the Peter--Weyl theorem, the
functions with this property form, under the left action, one copy of
the irreducible representation with the labels of
\eqref{cp1cp2:eq:general-eight-sectors}, because an irreducible
representation contains exactly one line of extremal weight vectors of
a given weight.  Different values of $d$ give
different values of $m$, and different sectors are different
components, so the solution spaces form a direct sum.  This completes
the proof of Theorem~\ref{cp1cp2:thm:general-kernel}.

\subsection{The natural twist}
\label{cp1cp2:subsec:natural}

For the natural twist $K_B^n$, $(k,l)=(3n,2n)$, we have $s=0$ and $t=n$.
For $n>0$ the families $z$ and $\tilde w$ of
Theorem~\ref{cp1cp2:thm:general-kernel} are empty, because their
inequalities contradict each other, and the three families with $f=1$
are empty as well.  The $z_3$ family gives $V_{2j}\otimes V_{(3j,0)}$
with $j=n-1-d$.  For $n<0$ the conjugate family $\tilde z_3$ gives the
conjugate representations, and for $n=0$ all families are empty.  Hence
the negative-chirality kernel vanishes for every $n$, and
\begin{equation}
\ker_{L^2}D_+^{(n)}\cong
\begin{cases}
\displaystyle\bigoplus_{j=0}^{n-1}
 V_{2j}\otimes V_{(3j,0)},&n>0,\\[6pt]
0,&n=0,\\[4pt]
\displaystyle\bigoplus_{j=0}^{|n|-1}
 V_{2j}\otimes V_{(0,3j)},&n<0.
\end{cases}
\label{main:eq:cp1cp2-positive-kernel}
\end{equation}
The dimension is
$\sum_{j=0}^{|n|-1}\tfrac12(2j+1)(3j+1)(3j+2)=\tfrac{n^2}4(9n^2-5)$.
For the first few positive charges,
\begin{equation}\label{main:eq:cp1cp2-low-charge-examples}
\begin{array}{c|c|c}
n&\ker_{L^2}D_+^{(n)}&\dim\ker_{L^2}D_+^{(n)}\\ \hline
1&V_0\otimes V_{(0,0)}&1\\[1mm]
2&V_0\otimes V_{(0,0)}\oplus V_2\otimes V_{(3,0)}&31\\[1mm]
3&V_0\otimes V_{(0,0)}\oplus V_2\otimes V_{(3,0)}
  \oplus V_4\otimes V_{(6,0)}&171\\[1mm]
4&V_0\otimes V_{(0,0)}\oplus V_2\otimes V_{(3,0)}
  \oplus V_4\otimes V_{(6,0)}\oplus V_6\otimes V_{(9,0)}&556
\end{array}
\end{equation}
Here $V_0\otimes V_{(0,0)}$ is the trivial representation, and for
negative charge $V_{(3j,0)}$ is replaced by $V_{(0,3j)}$.  This proves
Theorem~\ref{thm:intro-cp1cp2}.

\subsection{Dolbeault interpretation of the general kernel}
\label{cp1cp2:subsec:general-dolbeault}

For the natural twist the kernel has a description in terms of the
cohomology of the bolt, \eqref{eq:intro-Dolbeault-formula}: the modes
of fibre degree $d$ lie in $z_3$ and form $H^3(B,K_B^{n-d})$.  We now
show that the same is true for every zero mode of every twist, and we
determine which classes on the bolt are realised.  The result is a
reformulation of Theorem~\ref{cp1cp2:thm:general-kernel}, and it is not
used in its proof.

\paragraph{Form degrees.}
By the dictionary
\eqref{main:eq:common-positive-Dolbeault-dictionary}--\eqref{main:eq:common-negative-Dolbeault-dictionary},
each spinor component is a definite form built from the $(0,1)$-forms
$\bar\vartheta^1,\bar\vartheta^2$ along $\CP^2$, $\bar\vartheta^3$ along
$\CP^1$ and $\bar\vartheta^0$ along the canonical fibre.  We write
$(i,i',f)$ for its degrees in these three groups of directions and
$h=i+i'$ for its degree along the bolt (the letter $h$ stands for horizontal).  The eight components of Step~1
of Section~\ref{cp1cp2:subsec:general-proof} are
\begin{equation}
\begin{array}{c|c|c|c|c}
\text{component} & \text{form} & (i,i',f) & h & \text{chirality}\\
\hline
\tilde w_3 & 1 & (0,0,0) & 0 & -\\
z & \bar\vartheta^{3} & (0,1,0) & 1 & +\\
\tilde w & \bar\vartheta^{12} & (2,0,0) & 2 & -\\
z_3 & \bar\vartheta^{123} & (2,1,0) & 3 & +\\ \hline
\tilde z_3 & \bar\vartheta^{0} & (0,0,1) & 0 & +\\
w & \bar\vartheta^{03} & (0,1,1) & 1 & -\\
\tilde z & \bar\vartheta^{012} & (2,0,1) & 2 & +\\
w_3 & \bar\vartheta^{0123} & (2,1,1) & 3 & -
\end{array}
\label{cp1cp2:eq:all-form-degrees}
\end{equation}
The chirality is positive for odd total degree $h+f$, by
\eqref{main:eq:common-Dolbeault-parity}.  The first group of Step~3 is
$f=0$ and the second group is $f=1$.  The eight components are exactly
those with $i\in\{0,2\}$.  The components excluded in Step~1, namely
$z_1,z_2,\tilde z_1,\tilde z_2$ and $w_1,w_2,\tilde w_1,\tilde w_2$, are
the ones with $i=1$, i.e.\ with a single factor $\bar\vartheta^1$ or
$\bar\vartheta^2$.  Since $i'\in\{0,1\}$, for each $f$ the degree $h$
determines $(i,i')$.

In the same normalisation, the radial data of Step~3 depend only on
$h$ and $f$:
\begin{equation}
 (A,B,C)=(2+h-4m,\,-4t,\,-h)\quad(f=0),\qquad
 (A,B,C)=(5-h+4m,\,4t,\,h-3)\quad(f=1).
 \label{cp1cp2:eq:radial-from-degrees}
\end{equation}

\paragraph{Line bundles on projective spaces.}
The bolt is $B=\CP^2\times\CP^1=\mathbb P(\C^3)\times\mathbb P(\C^2)$,
where $\mathbb P(V)$ is the space of lines in $V$.  Let $V=\C^{n+1}$.  On
$\mathbb P(V)$, $\mathcal O(-1)$ is the tautological line bundle, whose
fibre over $[v]$ is the line $\C v$, and $\mathcal O(j)$ is its $(-j)$th
tensor power.  We use three standard facts \cite{Wells:2008,Bott:1957}.
The holomorphic sections of $\mathcal O(j)$, $j\geq0$, are the
homogeneous polynomials of degree $j$ on $V$,
\begin{equation}
 H^0\bigl(\mathbb P(V),\mathcal O(j)\bigr)={\rm Sym}^jV^*,
 \qquad j\geq0;
 \label{cp1cp2:eq:BW-sections}
\end{equation}
this is the simplest case of the Borel--Weil theorem.  The canonical
bundle is $\mathcal O(-n-1)$, and Serre duality
\eqref{eq:intro-Serre-duality}, which holds as an isomorphism of
representations, gives
\begin{equation}
 H^n\bigl(\mathbb P(V),\mathcal O(j)\bigr)\cong
 H^0\bigl(\mathbb P(V),\mathcal O(-j-n-1)\bigr)^*
 \cong{\rm Sym}^{-j-n-1}V,
 \qquad j\leq-n-1.
 \label{cp1cp2:eq:Serre-top}
\end{equation}
All other cohomology groups of $\mathcal O(j)$ vanish (Bott's theorem),
so the cohomology of $\mathcal O(j)$ is non-zero in at most one degree.
In the notation used here, $V_{(p,0)}={\rm Sym}^p\C^3$,
$V_{(0,q)}={\rm Sym}^q(\C^3)^*$ and $V_\kappa={\rm Sym}^\kappa\C^2$, so
\begin{equation}
\begin{aligned}
 H^0(\CP^2,\mathcal O(j))&=V_{(0,j)}, &
 H^2(\CP^2,\mathcal O(j))&=V_{(-j-3,0)}, &
 H^1(\CP^2,\mathcal O(j))&=0,\\
 H^0(\CP^1,\mathcal O(j))&=V_j, &
 H^1(\CP^1,\mathcal O(j))&=V_{-j-2}, &&
\end{aligned}
\label{cp1cp2:eq:projective-cohomology}
\end{equation}
where a representation with a negative label means zero.  By the
K\"unneth formula, $H^h(B,\mathcal O(a,b))$ is the sum of
$H^i(\CP^2,\mathcal O(a))\otimes H^{i'}(\CP^1,\mathcal O(b))$ over
$i+i'=h$.  Since $H^1(\CP^2,\cdot)=0$, only one term contributes for each
$h$, namely the one with $(i,i')$ as in
\eqref{cp1cp2:eq:all-form-degrees}.

\paragraph{The theorem.}
Write $L=\mathcal O(-k,-l)$ for the twisting bundle on $B$ and
$N=K_B=\mathcal O(-3,-2)$ for the normal bundle of the bolt.

\begin{theorem}\label{cp1cp2:thm:general-dolbeault}
For every twist $(k,l)$, as representations of
${\rm SU}(3)\times{\rm SU}(2)$,
\begin{equation}
 \ker_{L^2}D\;\cong\;
 \bigoplus_{\substack{h\in\{1,2,3\},\ d\geq0:\\ t-d>1-h/4}}
 H^h\bigl(B,L\otimes N^{-d}\bigr)
 \;\oplus\;
 \bigoplus_{\substack{h\in\{0,1,2\},\ d\geq0:\\ -t-d>(1+h)/4}}
 H^h\bigl(B,L\otimes N^{d+1}\bigr).
 \label{cp1cp2:eq:general-dolbeault}
\end{equation}
The first sum consists of the modes with $f=0$ and the second of the
modes with $f=1$.  The summand labelled by $(h,d)$ is carried by the
component of \eqref{cp1cp2:eq:all-form-degrees} with degrees $(h,f)$,
i.e.\ by one of the six families of
Theorem~\ref{cp1cp2:thm:general-kernel}: $z,\tilde w,z_3$ for
$h=1,2,3$ and $f=0$, and $\tilde z_3,w,\tilde z$ for $h=0,1,2$ and
$f=1$.  It consists of modes of fibre degree $d$ and
${\rm U}(1)_\varphi$ charge
\begin{equation}
 m=c+\tfrac12-t,\qquad c=d\ \ (f=0),\qquad c=-(d+1)\ \ (f=1).
 \label{cp1cp2:eq:fibre-charge}
\end{equation}
The groups with $(h,f)=(0,0)$ and $(3,1)$, which would be carried by
$\tilde w_3$ and $w_3$, do not occur: whenever such a group is non-zero,
the inequality fails.  For $(h,f)=(3,0)$ and $(0,1)$, carried by $z_3$
and $\tilde z_3$, the inequality holds whenever the group is non-zero.
\end{theorem}

\begin{proof}
For each $(h,f)$ the bundle is $L\otimes N^{-d}=\mathcal O(3d-k,2d-l)$
if $f=0$ and $L\otimes N^{d+1}=\mathcal O(-k-3d-3,-l-2d-2)$ if $f=1$.
By \eqref{cp1cp2:eq:projective-cohomology} and the K\"unneth formula its
cohomology in degree $h$ is the single term with $(i,i')$ as in
\eqref{cp1cp2:eq:all-form-degrees}.  We list all eight components,
including the two that will not survive, together with the condition
at infinity for a mode of that component at fibre degree $d$:
\begin{equation}
{\renewcommand{\arraystretch}{1.25}
\begin{array}{c|c|c|c|c}
 \text{component} & (h,f) & \text{group} & \text{representation} &
 \text{infinity}\\ \hline
 \tilde w_3 & (0,0) & H^0(3d-k)\otimes H^0(2d-l) &
   V_{2d-l}\otimes V_{(0,3d-k)} & t-d>1\\
 z & (1,0) & H^0(3d-k)\otimes H^1(2d-l) &
   V_{l-2d-2}\otimes V_{(0,3d-k)} & t-d>\tfrac34\\
 \tilde w & (2,0) & H^2(3d-k)\otimes H^0(2d-l) &
   V_{2d-l}\otimes V_{(k-3d-3,0)} & t-d>\tfrac12\\
 z_3 & (3,0) & H^2(3d-k)\otimes H^1(2d-l) &
   V_{l-2d-2}\otimes V_{(k-3d-3,0)} & t-d>\tfrac14\\ \hline
 \tilde z_3 & (0,1) & H^0(-k-3d-3)\otimes H^0(-l-2d-2) &
   V_{-l-2d-2}\otimes V_{(0,-k-3d-3)} & -t-d>\tfrac14\\
 w & (1,1) & H^0(-k-3d-3)\otimes H^1(-l-2d-2) &
   V_{l+2d}\otimes V_{(0,-k-3d-3)} & -t-d>\tfrac12\\
 \tilde z & (2,1) & H^2(-k-3d-3)\otimes H^0(-l-2d-2) &
   V_{-l-2d-2}\otimes V_{(k+3d,0)} & -t-d>\tfrac34\\
 w_3 & (3,1) & H^2(-k-3d-3)\otimes H^1(-l-2d-2) &
   V_{l+2d}\otimes V_{(k+3d,0)} & -t-d>1
\end{array}}
\label{cp1cp2:eq:dolbeault-eight}
\end{equation}
where $H^i(a)\otimes H^{i'}(b)$ stands for
$H^i(\CP^2,\mathcal O(a))\otimes H^{i'}(\CP^1,\mathcal O(b))$.  The
representation is that of \eqref{cp1cp2:eq:general-eight-sectors}, and
each group is non-zero exactly when the labels there are non-negative.
The conditions at infinity are those of
\eqref{cp1cp2:eq:general-eight-sectors}.  In terms of $(h,f)$ they read
$t-d>1-h/4$ for $f=0$ and $-t-d>(1+h)/4$ for $f=1$.  Equivalently, they
follow from \eqref{cp1cp2:eq:radial-from-degrees}: $A>4$ with
$m=d+\tfrac12-t$, respectively $m=-d-\tfrac12-t$, gives these
inequalities.  Comparing the two columns row by row, with
$t=(4k+3l)/18$:
\begin{itemize}
\item \emph{$\tilde w_3$ and $w_3$ do not survive.}  The group of
  $\tilde w_3$ is non-zero only if $k\leq3d$ and $l\leq2d$, which gives
  $t\leq d$ and contradicts $t-d>1$.  The group of $w_3$ is non-zero
  only if $k\geq-3d$ and $l\geq-2d$, which gives $-t\leq d$ and
  contradicts $-t-d>1$.  These two rows are therefore omitted from
  \eqref{cp1cp2:eq:general-dolbeault}.
\item \emph{$z_3$ and $\tilde z_3$ always survive.}  The group of $z_3$
  is non-zero only if $k\geq3d+3$ and $l\geq2d+2$, which gives
  $t\geq d+1$, so $t-d>\tfrac14$ holds.  Similarly for $\tilde z_3$.
\item \emph{$z,\tilde w,\tilde z,w$ survive conditionally.}  Here the
  group bounds $k$ and $l$ in opposite directions, and the inequality is
  an independent condition, which removes some non-zero groups.
\end{itemize}
The charge \eqref{cp1cp2:eq:fibre-charge} is
\eqref{cp1cp2:eq:general-m-all}.  By
Theorem~\ref{cp1cp2:thm:general-kernel} each class satisfying the
conditions is realised exactly once.
\end{proof}

For the natural twist $L=N^n$ with $n>0$ only $h=3$ and $f=0$
contribute, and the theorem gives $H^3(B,N^{n-d})$ for $d<n$.  This is
\eqref{eq:intro-Dolbeault-formula}.  For $n<0$ only $h=0$ and $f=1$
contribute, giving $H^0(B,N^{n+d+1})$ for $d<|n|$.

\paragraph{Two ways of seeing the bolt.}
Every zero mode, of any fibre degree and of either chirality, is a
Dolbeault class on $B$.  The components with $i=1$, which vanish by the
analytic argument of Sections~\ref{cp1cp2:subsec:termwise}
and~\ref{cp1cp2:subsec:negative-termwise}, would carry
$H^1(\CP^2,\cdot)=0$.  The two sums in \eqref{cp1cp2:eq:general-dolbeault}
see the bolt in different ways.  For $f=0$ the bundle is
$L\otimes N^{-d}=L\otimes{\rm Sym}^dN^*$, and the modes are holomorphic
in the fibre: near the bolt they are $\zeta^d$ times a class on $B$.
Since $K_B\to B$ is affine, the Dolbeault cohomology of the total space
decomposes as
\begin{equation}
 H^h(K_B,L)\cong\bigoplus_{d\geq0}H^h\bigl(B,L\otimes{\rm Sym}^dN^*\bigr),
\end{equation}
so the $f=0$ modes are pieces of $H^h(K_B,L)$.  For $f=1$ the bundle is
$L\otimes N^{d+1}$, and the modes are antiholomorphic in the fibre, with
the charge of $\bar\zeta^d\,d\bar\zeta$.  They are pieces of the compactly
supported cohomology: by Serre duality on $K_B$, whose canonical bundle
is trivial, and then on $B$,
\begin{equation}
 H^{h+1}_c(K_B,L)\cong H^{3-h}(K_B,L^*)^*
 \cong\bigoplus_{d\geq0}H^{h}\bigl(B,L\otimes N^{d+1}\bigr).
\end{equation}
Charge conjugation exchanges the two kinds.  An analysis based only on
the holomorphic expansion at the bolt would miss all modes with $f=1$,
among them all modes of the natural twist with $n<0$.  The holomorphic
sections of the twisting bundle, the groups with $(h,f)=(0,0)$, are
non-zero for all large $d$, but none of them is square integrable.

\paragraph{The cut-off in the fibre degree.}
In the six surviving sectors the condition at infinity bounds the fibre
degree, $d<t-1+\tfrac h4$ for $f=0$ and $d<-t-\tfrac{1+h}4$ for $f=1$, so
the infinite-dimensional cohomology of $K_B$ is cut down to a
finite-dimensional kernel.  The bound involves $t$, the flux of the
twisting curvature through the fibre, which is not visible on the bolt.
For $h=0$ it has the form of the Aharonov--Casher count for a plane
threaded by the flux $t$, whose zero modes $\zeta^d|\zeta|^{-t}$ are
normalisable exactly for $d<t-1$.  In the sectors $z$, $\tilde w$,
$\tilde z$ and $w$ the bound removes classes: for $(0,2)$ the class
$H^0(\CP^2,\mathcal O)\otimes H^1(\CP^1,\mathcal O(-2))$ in $z$ at $d=0$
is removed because $t=\tfrac13<\tfrac34$, and for $(3,-1)$ the class
$H^2(\CP^2,\mathcal O(-3))\otimes H^0(\CP^1,\mathcal O(1))$ in $\tilde w$
is removed because $t=\tfrac12$ lies exactly on the bound.

\section{From zero modes to one generation}
\label{cp1cp2:sec:SM}

Section~\ref{cp1cp2:sec:general-twists} showed that every $L^2$ zero
mode on $K_B$ is a cohomology class on the bolt
(Theorem~\ref{cp1cp2:thm:general-dolbeault}).  On the other hand, the
exterior powers of $\C^2$ and $\C^3$, which are the representations of
${\rm SU}(2)$ and ${\rm SU}(3)$ that occur in the Standard Model, also
arise as cohomology on the bolt: on $\CP^1$ and $\CP^2$ they are the
cohomology of a few line bundles.  This suggests that the fermions of
the Standard Model can be realised as twisted Dirac zero modes on $K_B$,
and the purpose of this section is to work this out.

We use the description of one generation as the exterior algebra
$\Lambda^\bullet(\C^3\oplus\C^2)$.  On the bolt, exterior powers of
$\C^3$ and $\C^2$ are the cohomology of only four line bundles on each
factor, which gives sixteen classes.  Fourteen of them are realised by
$L^2$ zero modes, and together they realise every cell of
$\Lambda^\bullet\C^5$; this is derived.  The hypercharge and the
selection of one generation from the resulting vector-like set are
imposed, and we say where.  The introduction summarises the conclusions
in Section~\ref{sec:intro-general-twists}.

\subsection{The \texorpdfstring{${\rm Spin}(10)$}{Spin(10)} description of a generation}
\label{cp1cp2:subsec:spin10}

We recall the description of one generation used in ${\rm SO}(10)$
grand unification, in the form in which it will be compared with the
zero modes.  Let
\begin{equation}
 \C^5=\C^3\oplus\C^2,
\end{equation}
with ${\rm SU}(3)$ acting on the first summand and ${\rm SU}(2)$ on the
second.  The Dirac spinor of ${\rm Spin}(10)$ is the exterior algebra
$\Lambda^\bullet\C^5$, and its two Weyl halves are
$\mathbf{16}=\Lambda^{\rm even}\C^5$ and
$\overline{\mathbf{16}}=\Lambda^{\rm odd}\C^5$.  Under
${\rm SU}(3)\times{\rm SU}(2)$ the exterior algebra splits into twelve
cells, which we label by the pair of degrees $(\hat p,\hat q)$,
\begin{equation}
 \Lambda^\bullet\C^5=\bigoplus_{\hat p=0}^{3}\bigoplus_{\hat q=0}^{2}
 \Lambda^{\hat p}\C^3\otimes\Lambda^{\hat q}\C^2 .
 \label{cp1cp2:eq:spin10-cells}
\end{equation}
The hats distinguish these degrees from the highest weights $(p,q)$ of
the ${\rm SU}(3)$ representations $V_{(p,q)}$ used elsewhere in the
paper.
The hypercharge is the element
$Y={\rm diag}(-\tfrac13,-\tfrac13,-\tfrac13,\tfrac12,\tfrac12)$ of
$\mathfrak{su}(5)$.  It acts on $\Lambda^\bullet\C^5$ as a derivation,
so that on the cell $(\hat p,\hat q)$
\begin{equation}
 Y=-\frac{\hat p}3+\frac{\hat q}2 .
 \label{cp1cp2:eq:spin10-Y}
\end{equation}
The cells and the fields they describe are
\begin{equation}
\begin{array}{c|c|c@{\qquad}c|c|c}
\multicolumn{3}{c}{\mathbf{16}=\Lambda^{\rm even}\C^5}&
\multicolumn{3}{c}{\overline{\mathbf{16}}=\Lambda^{\rm odd}\C^5}\\
(\hat p,\hat q) & \text{representation} & \text{field} &
(\hat p,\hat q) & \text{representation} & \text{field}\\ \hline
(0,0) & (\mathbf1,\mathbf1)_0 & \nu^c &
(3,2) & (\mathbf1,\mathbf1)_0 & \nu_R\\
(1,1) & (\mathbf3,\mathbf2)_{1/6} & Q &
(2,1) & (\overline{\mathbf3},\mathbf2)_{-1/6} & \overline Q\\
(2,0) & (\overline{\mathbf3},\mathbf1)_{-2/3} & u^c &
(1,2) & (\mathbf3,\mathbf1)_{2/3} & u_R\\
(2,2) & (\overline{\mathbf3},\mathbf1)_{1/3} & d^c &
(1,0) & (\mathbf3,\mathbf1)_{-1/3} & d_R\\
(3,1) & (\mathbf1,\mathbf2)_{-1/2} & L &
(0,1) & (\mathbf1,\mathbf2)_{1/2} & \overline L\\
(0,2) & (\mathbf1,\mathbf1)_{1} & e^c &
(3,0) & (\mathbf1,\mathbf1)_{-1} & e_R
\end{array}
\label{cp1cp2:eq:spin10-table}
\end{equation}
Here $\Lambda^1\C^3=\mathbf3$ and $\Lambda^2\C^3\cong\overline{\mathbf3}$.
Complex conjugation maps the cell $(\hat p,\hat q)$ to $(3-\hat p,2-\hat q)$, because
$\Lambda^j V^*\cong\Lambda^{\dim V-j}V\otimes\det V^*$ and
$\det\C^5$ has $Y=0$.  It exchanges $\mathbf{16}$ and
$\overline{\mathbf{16}}$ and reverses the hypercharge.  The left-handed
fields of a generation form the $\mathbf{16}$; their conjugates, which
are right-handed, form the $\overline{\mathbf{16}}$.  Thus a generation
written in terms of left- and right-handed Weyl fields is the whole of
$\Lambda^\bullet\C^5$, with
\begin{equation}
 \text{four-dimensional chirality}=\text{${\rm Spin}(10)$ chirality}
 =(-1)^{\hat p+\hat q}.
 \label{cp1cp2:eq:spin10-chirality}
\end{equation}
This is the form we shall compare with the zero modes.  By
\eqref{eq:intro-Weyl-decomposition}, a single twelve-dimensional Weyl
spinor gives left-handed fermions from positive and right-handed
fermions from negative eight-dimensional chirality.

\subsection{Exterior powers as cohomology of the bolt}
\label{cp1cp2:subsec:exterior-cohomology}

By Theorem~\ref{cp1cp2:thm:general-dolbeault}, every zero mode on $K_B$
is a cohomology class on the bolt.  The representations that occur are
in general symmetric powers, and most of them have nothing to do with
the Standard Model.  The representations needed for a generation are
the exterior powers of $\C^3$ and $\C^2$.  In this subsection we
determine which line bundles on the bolt have exterior powers as their
cohomology.  This is algebra on projective spaces and contains no
information about zero modes.  We use the conventions of
Section~\ref{cp1cp2:subsec:general-dolbeault} for line bundles on
projective spaces.  For the two smallest values of $j$ the
representations in \eqref{cp1cp2:eq:BW-sections} and
\eqref{cp1cp2:eq:Serre-top} are exterior powers.

\begin{lemma}\label{cp1cp2:lem:exterior-cohomology}
Let $V=\C^{n+1}$ and $j\in\{0,1\}$.  As representations of
${\rm SU}(n+1)$,
\begin{equation}
 \Lambda^{n+1-j}V\cong H^0\bigl(\mathbb P(V),\mathcal O(j)\bigr),
 \qquad
 \Lambda^{j}V\cong H^n\bigl(\mathbb P(V),\mathcal O(-n-1-j)\bigr).
 \label{cp1cp2:eq:exterior-BW}
\end{equation}
\end{lemma}

\begin{proof}
The wedge product gives a non-degenerate pairing
$\Lambda^jV\otimes\Lambda^{n+1-j}V\to\Lambda^{n+1}V=\det V$.  Hence
$\Lambda^jV^*\cong\Lambda^{n+1-j}V\otimes(\det V)^{-1}$, and for
${\rm SU}(n+1)$, which acts trivially on $\det V$,
$\Lambda^jV^*\cong\Lambda^{n+1-j}V$.  For $j\leq1$ symmetric and
exterior powers coincide: ${\rm Sym}^0V^*=\Lambda^0V^*=\C$ and
${\rm Sym}^1V^*=\Lambda^1V^*=V^*$.  Combined with
\eqref{cp1cp2:eq:BW-sections} this gives the first isomorphism.  For
example, on $\CP^2$ the linear forms $H^0(\mathcal O(1))=(\C^3)^*$ form
the antitriplet, which is $\Lambda^2\C^3$, and the constants
$H^0(\mathcal O)$ form the trivial representation $\Lambda^3\C^3$.  By
\eqref{cp1cp2:eq:Serre-top} with $-j-n-1$ in place of $j$,
$H^n(\mathcal O(-n-1-j))\cong{\rm Sym}^jV=\Lambda^jV$ for $j\leq1$, which
is the second isomorphism.
\end{proof}

\paragraph{Remarks on the lemma.}
Serre duality exchanges $H^0(\mathcal O(j))$ with
$H^n(\mathcal O(-n-1-j))$; on the exterior-power side it exchanges
$\Lambda^{n+1-j}V$ and $\Lambda^jV$, i.e.\ it acts as the Hodge star
$p\mapsto n+1-p$.  Degree-zero cohomology realises the high exterior
powers and top-degree cohomology the low ones.  The lemma covers only
$j\in\{0,1\}$: for $j\geq2$, ${\rm Sym}^jV^*$ is not an exterior power,
and for $\dim V\geq4$ the representation $\Lambda^2V$ is not the
cohomology of any line bundle, so the statement would fail for a single
$\mathbb P(\C^5)$.  Finally, the isomorphisms are of
${\rm SU}(n+1)$-representations; as representations of ${\rm U}(n+1)$
the two sides differ by powers of $\det V$, which carry hypercharge
(Section~\ref{cp1cp2:subsec:integer-part}).

\paragraph{The case of $\C^3$ and $\C^2$.}
Setting $n=2$ and $n=1$, with $j\in\{0,1\}$, in
Lemma~\ref{cp1cp2:lem:exterior-cohomology} shows that every exterior
power of $\C^3$ and of $\C^2$ is the cohomology of a line bundle on the
corresponding factor of the bolt:
\begin{equation}
\begin{array}{ll}
 \Lambda^0\C^3\cong H^2(\CP^2,\mathcal O(-3)), &
 \Lambda^1\C^3\cong H^2(\CP^2,\mathcal O(-4)),\\
 \Lambda^2\C^3\cong H^0(\CP^2,\mathcal O(1)), &
 \Lambda^3\C^3\cong H^0(\CP^2,\mathcal O),\\
 \Lambda^0\C^2\cong H^1(\CP^1,\mathcal O(-2)), &
 \Lambda^2\C^2\cong H^0(\CP^1,\mathcal O),\\
 \multicolumn{2}{l}{\Lambda^1\C^2\cong H^1(\CP^1,\mathcal O(-3))\cong H^0(\CP^1,\mathcal O(1)).}
\end{array}
\label{cp1cp2:eq:exterior-list}
\end{equation}
Every exterior power of $\C^3$ occurs exactly once, and every exterior
power of $\C^2$ occurs, $\Lambda^1\C^2$ twice, as $H^0(\mathcal O(1))$
and as $H^1(\mathcal O(-3))$.

\paragraph{Classes at fibre degree zero.}
A zero mode of fibre degree zero does not vanish on $B$.  Its spinor
component is a form with definite degrees $(i,i',f)$ along $\CP^2$,
$\CP^1$ and the fibre, as in \eqref{cp1cp2:eq:all-form-degrees}.  Along
the bolt the fibre factor $\bar\vartheta^0$ is the $(0,1)$-form dual to
the normal direction, and it takes values in
$\bar N^*\cong N=K_B=\mathcal O(-3,-2)$.  So a mode of the twist
$L=\mathcal O(-k,-l)$ restricts to the bolt as a form of type $(0,i)$
on $\CP^2$ and $(0,i')$ on $\CP^1$, with values in
$L\otimes N^f=\mathcal O(-k-3f,-l-2f)$.  The case $d=0$ of
Theorem~\ref{cp1cp2:thm:general-dolbeault} says that it represents a
cohomology class of exactly this kind.

\begin{proposition}\label{cp1cp2:prop:bolt-cohomology}
For every twist, a zero mode of fibre degree zero in a component with
form degrees $(i,i',f)$ carries the representation
\begin{equation}
 H^{i}\bigl(\CP^2,\mathcal O(-k-3f)\bigr)\otimes
 H^{i'}\bigl(\CP^1,\mathcal O(-l-2f)\bigr).
 \label{cp1cp2:eq:bolt-cohomology}
\end{equation}
\end{proposition}

\begin{proof}
This is the case $d=0$ of Theorem~\ref{cp1cp2:thm:general-dolbeault},
together with the K\"unneth formula.
\end{proof}

As explained after Theorem~\ref{cp1cp2:thm:general-dolbeault}, modes
with $f=0$ are \emph{ordinary}: they restrict to classes in
$H^h(B,L)$, $h=i+i'$, and are holomorphic along the fibre.  Modes with
$f=1$ are \emph{compactly supported}: their classes lie in
$H^h(B,L\otimes N)$ and they are antiholomorphic along the fibre.  A
mode of fibre degree zero carries a product of exterior powers exactly
when both factors in \eqref{cp1cp2:eq:bolt-cohomology} are among the
classes \eqref{cp1cp2:eq:exterior-list}; there are sixteen such
products.

\subsection{Zero modes of Standard Model type}
\label{cp1cp2:subsec:product-spin10}
\label{cp1cp2:subsec:general-SM-twists}

We call a zero mode of \emph{Standard Model type} if both factors of its
class on the bolt are exterior powers, i.e.\ if its representation is
one of the cells \eqref{cp1cp2:eq:spin10-cells}.  At fibre degree zero
the question which of the sixteen classes are realised is answered
directly by Theorem~\ref{cp1cp2:thm:general-dolbeault}.

\paragraph{Which twists.}
We first determine, using the whole kernel of
Theorem~\ref{cp1cp2:thm:general-kernel}, the twists whose zero modes are
all of Standard Model type.

\begin{lemma}\label{cp1cp2:lem:SM-twists}
The twists whose $L^2$ kernel contains only the representations
$V_\kappa\otimes V_{(p,q)}$ with $\kappa\in\{0,1\}$ and
$(p,q)\in\{(0,0),(1,0),(0,1)\}$ are exactly the sixteen twists
$\pm(3,2)$, $\pm(3,3)$, $\pm(4,2)$, $\pm(4,3)$, $\pm(3,0)$, $\pm(4,0)$,
$\pm(4,-1)$ and $\pm(7,1)$.  The kernel of each is a single irreducible
representation, with multiplicity one, carried by a single spinor
component.  For $k>0$ these are
\begin{equation}
\begin{array}{c|c|c|c|c|c}
(k,l) & \text{component} & \text{8D chirality} & d & {\rm SU}(2)\times{\rm SU}(3) & \text{4D field}\\ \hline
(3,2) & z_3 & + & 0 & V_0\otimes V_{(0,0)} & (\mathbf1,\mathbf{1})_{L}\\
(3,3) & z_3 & + & 0 & V_1\otimes V_{(0,0)} & (\mathbf1,\mathbf{2})_{L}\\
(4,2) & z_3 & + & 0 & V_0\otimes V_{(1,0)} & (\mathbf3,\mathbf{1})_{L}\\
(4,3) & z_3 & + & 0 & V_1\otimes V_{(1,0)} & (\mathbf3,\mathbf{2})_{L}\\
(3,0) & \tilde w & - & 0 & V_0\otimes V_{(0,0)} & (\mathbf1,\mathbf{1})_{R}\\
(4,0) & \tilde w & - & 0 & V_0\otimes V_{(1,0)} & (\mathbf3,\mathbf{1})_{R}\\
(4,-1) & \tilde w & - & 0 & V_1\otimes V_{(1,0)} & (\mathbf3,\mathbf{2})_{R}\\
(7,1) & \tilde w & - & 1 & V_1\otimes V_{(1,0)} & (\mathbf3,\mathbf{2})_{R}
\end{array}
 \label{cp1cp2:eq:SM-twists}
\end{equation}
The twist $(-k,-l)$ gives the conjugate representation, in the
component $\tilde z_3$ or $w$ respectively, with the same
eight-dimensional chirality.
\end{lemma}

Here $d$ is the fibre degree.  The last column gives the
four-dimensional field, with representations in the order
${\rm SU}(3)\times{\rm SU}(2)$ and $V_{(1,0)}=\mathbf3$.  By
\eqref{eq:intro-Weyl-decomposition}, positive eight-dimensional
chirality gives a left-handed fermion and negative chirality a
right-handed one.

\begin{proof}
By the symmetry $(k,l)\mapsto(-k,-l)$ it suffices to consider the
families \eqref{cp1cp2:eq:general-families} themselves.  The $z$ family
never gives such representations.  With $l=2d+2+\delta$ and
$k=3d-\epsilon$, where $\delta,\epsilon\in\{0,1\}$, one finds
$t-d=(6-4\epsilon+3\delta)/18\leq\tfrac12$, which violates
$t-d>\tfrac34$.  For the $z_3$ family the allowed labels require
$(k,l)=(3d+3+\epsilon,2d+2+\delta)$.  If $d\geq1$, the same twist also
satisfies the conditions at $d=0$, which give the representation
$V_{l-2}\otimes V_{(k-3,0)}$ with $l-2\geq2$.  Hence $d=0$ and
$(k,l)\in\{3,4\}\times\{2,3\}$.  For the $\tilde w$ family the allowed
labels require $(k,l)=(3d+3+\epsilon,2d-\delta)$, and the infinity
condition excludes $\epsilon=0,\delta=1$.  If $l\geq2$, the $z_3$
family at $d=0$ is also present with $V_{(k-3,0)}$, $k-3\geq3$.  The
remaining possibilities are $d=0$, giving $(3,0)$, $(4,0)$ and
$(4,-1)$, and $d=1$ with $l=1$, giving $(7,1)$.  For each of the eight
twists so obtained a direct check of the conditions in
\eqref{cp1cp2:eq:general-families}, applied to $(k,l)$ and to
$(-k,-l)$, shows that no other family contributes.
\end{proof}

\paragraph{Which classes are realised.}
Write a class on the bolt as $H^h(B,\mathcal O(a,b))$, and let
\begin{equation}
 t_b=-\frac{4a+3b}{18}
 \label{cp1cp2:eq:tb}
\end{equation}
be the value of $t$ for the twist $\mathcal O(a,b)$, i.e.\ for
$(k,l)=(-a,-b)$.  At $d=0$, Theorem~\ref{cp1cp2:thm:general-dolbeault}
says that the class is realised by an $L^2$ zero mode
\begin{itemize}
\item with $f=0$ (holomorphic along the fibre), at the twist
  $(k,l)=(-a,-b)$, if and only if $t_b>1-\tfrac h4$;
\item with $f=1$ (antiholomorphic along the fibre), at the twist
  $(k,l)=(-a-3,-b-2)$, if and only if $t_b<\tfrac{3-h}4$.
\end{itemize}
For the second case note that $L\otimes N=\mathcal O(a,b)$ requires
$L=\mathcal O(a+3,b+2)$, whose value of $t$ is $t_b-1$.  The two
conditions exclude each other, so every class is realised at most once
at fibre degree zero, and the realisation fixes the component and the
chirality.  For the classes with $(i,i')=(2,1)$ or $(0,0)$, carried by
$z_3$ and $\tilde z_3$, the condition holds whenever the class is
non-zero.  For the mixed classes, with $(i,i')=(2,0)$ or $(0,1)$, it is
a genuine condition.

\begin{corollary}\label{cp1cp2:cor:exterior-modes}
Of the sixteen products of the classes \eqref{cp1cp2:eq:exterior-list},
fourteen are realised by $L^2$ zero modes on $K_B$ at fibre degree zero,
each exactly once.  They occur for the twists
\begin{equation}
 \pm(4,3),\ \pm(4,-1),\ \pm(4,0),\ \pm(4,2),\ \pm(3,3),\ \pm(3,0),\
 \pm(3,2),
 \label{cp1cp2:eq:exterior-twists}
\end{equation}
which are the twists of Lemma~\ref{cp1cp2:lem:SM-twists} other than
$\pm(7,1)$.  By the lemma, each of these twists has exactly one zero
mode, and it lies in one of the four components
\begin{equation}
\begin{array}{c|c|c|c|c|c|c}
\text{component} & \text{form} & (i,i',f) & h & \text{chirality} &
\text{kind} & \text{twists}\\ \hline
z_3 & \bar\vartheta^{123} & (2,1,0) & 3 & + & \text{ordinary} & t>0\\
\tilde w & \bar\vartheta^{12} & (2,0,0) & 2 & - & \text{ordinary} & t>0\\
\tilde z_3 & \bar\vartheta^{0} & (0,0,1) & 0 & + &
  \text{compactly supported} & t<0\\
w & \bar\vartheta^{03} & (0,1,1) & 1 & - &
  \text{compactly supported} & t<0
\end{array}
\label{cp1cp2:eq:form-degrees}
\end{equation}
By Lemma~\ref{cp1cp2:lem:exterior-cohomology}, the mode lies in the cell
$\Lambda^{\hat p}\C^3\otimes\Lambda^{\hat q}\C^2$ with
\begin{equation}
 \hat p=3+k+3f-3i,\qquad \hat q=2+l+2f-4i'.
 \label{cp1cp2:eq:pq-hat}
\end{equation}
Every one of the twelve cells \eqref{cp1cp2:eq:spin10-cells} is
realised.  The cells $(1,1)$ and $(2,1)$ are realised twice, at
$\pm(4,3)$ and at $\pm(4,-1)$, and every other cell once.
\end{corollary}

\begin{proof}
The sixteen classes are $H^{i+i'}(B,\mathcal O(a,b))$ with
$a\in\{0,1,-3,-4\}$ and $b\in\{0,1,-2,-3\}$, where $i=0$ for $a\geq0$,
$i=2$ for $a<0$, $i'=0$ for $b\geq0$ and $i'=1$ for $b<0$.  The eight
classes with $(i,i')=(2,1)$ or $(0,0)$ are always realised: those with
$a,b<0$ with $f=0$ in $z_3$, at the twists $(3,2)$, $(3,3)$, $(4,2)$,
$(4,3)$, and those with $a,b\geq0$ with $f=1$ in $\tilde z_3$, at the
conjugate twists.  For the eight mixed classes the values of $t_b$ are
\begin{equation}
{\renewcommand{\arraystretch}{1.3}
\begin{array}{c|cccc|cccc}
 \mathcal O(a,b) & (-3,0) & (-3,1) & (-4,0) & (-4,1) &
   (0,-2) & (0,-3) & (1,-2) & (1,-3)\\ \hline
 h & 2&2&2&2 & 1&1&1&1\\
 t_b & \tfrac23 & \tfrac12 & \tfrac89 & \tfrac{13}{18} &
   \tfrac13 & \tfrac12 & \tfrac19 & \tfrac5{18}\\
 \text{realised} & f=0 & \text{no} & f=0 & f=0 & f=1 & \text{no} & f=1 & f=1
\end{array}}
\label{cp1cp2:eq:mixed-tb}
\end{equation}
For $h=2$ the conditions are $t_b>\tfrac12$ ($f=0$, component $\tilde
w$) or $t_b<\tfrac14$ ($f=1$, component $\tilde z$); for $h=1$ they are
$t_b>\tfrac34$ ($f=0$, component $z$) or $t_b<\tfrac12$ ($f=1$,
component $w$).  So the classes with $h=2$ and $t_b>\tfrac12$ give the
modes of $\tilde w$ at $(3,0)$, $(4,0)$, $(4,-1)$, those with $h=1$ and
$t_b<\tfrac12$ give the modes of $w$ at $(-3,0)$, $(-4,0)$, $(-4,1)$,
and the two classes with $t_b=\tfrac12$ are not realised.  This gives the
fourteen twists \eqref{cp1cp2:eq:exterior-twists} and the components
\eqref{cp1cp2:eq:form-degrees}.  That no other mode occurs at these
twists is Lemma~\ref{cp1cp2:lem:SM-twists}.  The cells
\eqref{cp1cp2:eq:pq-hat} follow from \eqref{cp1cp2:eq:exterior-BW}: a
class in $H^0(\CP^2,\mathcal O(j))$ lies in $\Lambda^{3-j}\C^3$ and a
class in $H^2(\CP^2,\mathcal O(j))$ in $\Lambda^{-3-j}\C^3$, with
$j=-k-3f$; similarly on $\CP^1$.  The last statement follows from
\eqref{cp1cp2:eq:pq-hat}, applied to the twists $\pm(4,3)$ and
$\pm(4,-1)$.
\end{proof}

The ordinary modes have $i=2$, so their factor on $\CP^2$ is top-degree
cohomology, and by Lemma~\ref{cp1cp2:lem:exterior-cohomology} they
realise the low exterior powers $\Lambda^0\C^3$ and $\Lambda^1\C^3$,
i.e.\ the cells with $\hat p\in\{0,1\}$.  The compactly supported modes
have $i=0$, and they realise the high exterior powers $\Lambda^2\C^3$
and $\Lambda^3\C^3$, i.e.\ the cells with $\hat p\in\{2,3\}$.  At fibre
degree zero the kind of a mode is fixed by the sign of $t$.  Complex
conjugation exchanges the two kinds, so each pair $\pm(k,l)$ contributes
one mode of each kind.  On the exterior-power side this exchange is the
Hodge star $\hat p\mapsto3-\hat p$ of the remarks on
Lemma~\ref{cp1cp2:lem:exterior-cohomology}.

The fourteen modes come in seven conjugate pairs $\pm(k,l)$.  The two
members of a pair lie in conjugate components ($z_3\leftrightarrow\tilde
z_3$, $\tilde w\leftrightarrow w$), have the same eight-dimensional
chirality, and lie in conjugate cells $(\hat p,\hat q)$ and
$(3-\hat p,2-\hat q)$, one even and one odd.  For example, $(4,3)$ gives
$Q$ in $z_3$ and $(-4,-3)$ gives $\overline Q$ in $\tilde z_3$.  The
even members, in $\mathbf{16}$, are $Q$ (twice), $e^c$ and $\nu^c$ of
the ordinary kind and $u^c$, $d^c$ and $L$ of the compactly supported
kind, so both kinds are needed to realise a generation.

\paragraph{The two missing classes.}
Exactly two of the sixteen classes are not realised, the conjugate pair
\begin{equation}
 H^2(\CP^2,\mathcal O(-3))\otimes H^0(\CP^1,\mathcal O(1)),\qquad
 H^0(\CP^2,\mathcal O)\otimes H^1(\CP^1,\mathcal O(-3)).
\end{equation}
Both have $t_b=\tfrac12$, which lies exactly on the bound of
\eqref{cp1cp2:eq:mixed-tb} in both directions, so neither of the two
possible realisations is square integrable.  Both are second realisations of the cells
$(0,1)$ and $(3,1)$ of $\overline L$ and $L$, which are also realised at
$\pm(3,3)$.  So only duplicates are lost, and every cell survives.  This
was not guaranteed in advance: whether a class on the bolt is realised
on the non-compact space $K_B$ is decided by the condition at infinity.

The second missing class is exactly the class \eqref{cp1cp2:eq:higgs-class}
of the Higgs one-form $\gamma$ of Section~\ref{cp1cp2:sec:higgs}, and the
first is the class of its complex conjugate.  These classes are realised
on $K_B$, by $\gamma$ at the twist $(0,3)$ in the component $z$ and by its
conjugate at $(0,-3)$ in $\tilde z$, but not by square-integrable modes.
So the classes that the condition at infinity removes from the fermion
spectrum are those that reappear as the Higgs.  

\paragraph{The second copy of $Q$.}
The four cells with $\hat q=1$ have two candidate classes each, because
the doublet $\Lambda^1\C^2$ is both $H^0(\CP^1,\mathcal O(1))$ and
$H^1(\CP^1,\mathcal O(-3))$.  For the quark cells $(1,1)$ and $(2,1)$ the
mixed class has $t_b=\tfrac{13}{18}$ or $\tfrac5{18}$ and is realised; for
the lepton cells it has $t_b=\tfrac12$ and is lost.  Hence $Q$ and
$\overline Q$ are realised twice on $K_B$, at $\pm(4,3)$ and at
$\pm(4,-1)$.  The two copies come from different twists and from
components of opposite eight-dimensional chirality.  We return to them
in Section~\ref{cp1cp2:subsec:one-generation}, and the choice between
them is made in Section~\ref{cp1cp2:subsec:higgs-ident}.

\paragraph{Fibre degree one.}
The twist $(7,1)$ is the only one in the lemma whose mode has fibre
degree one.  It also realises a class on the bolt, of type
$\Lambda^1\C^3\otimes\Lambda^1\C^2$.  Since every cell we need is
already realised by zero modes of fibre degree zero, it is natural to
restrict to these from now on.  This removes the twist $\pm(7,1)$ and
its class.

\subsection{The hypercharge}
\label{cp1cp2:subsec:hypercharge-quotient}

A mode of Standard Model type lies in a cell of $\Lambda^\bullet\C^5$,
and we assign to it the hypercharge \eqref{cp1cp2:eq:spin10-Y} of its
cell.  By \eqref{cp1cp2:eq:pq-hat},
\begin{equation}
 Y=-\frac{\hat p}{3}+\frac{\hat q}{2}
 =Y_0+i-2i',\qquad Y_0=-\frac k3+\frac l2 .
 \label{cp1cp2:eq:spin10-twist-hypercharge}
\end{equation}
The fibre degree $f$ drops out, because the factor $\bar\vartheta^0$
shifts the coefficient bundle by $K_B=\mathcal O(-3,-2)$, which
corresponds to the top cell $\det\C^5$, of hypercharge zero.  This
assignment is a dictionary, not a derivation.  The hypercharge has two
parts of different nature, and we regard the mismatch between them as
one of the main problems of the construction.

\paragraph{The twist charge.}
The first part, $Y_0$, depends only on the twist.  Every twist
decomposes along the two harmonic forms of
\eqref{cp1cp2:eq:general-connection} as
$(k,l)=t\,(3,2)+s\,(3,-4)$, and $Y_0=-3s$.  So $Y_0$ measures the flux of
the primitive form $\beta=3\omega_{\CP^2}-4\omega_{\CP^1}$, whose
curvature is not square integrable, while the natural part $t$, with
square-integrable curvature, does not contribute.  One may read a
general twist as a background hypercharge field with field strength
proportional to $\beta$, to which each multiplet couples in proportion
to its charge, as charged fields do in a monopole background
\cite{RandjbarDaemi:1983}.  The fractional part of $Y_0$ is the central
character of the twisting bundle, which by
Proposition~\ref{prop:intro-central-character} is fixed by the
representation; the six irreducible representations of Standard Model
type have the six different central characters
$\chi=3l-2k\bmod6$.  This is how the global structure
$({\rm SU}(3)\times{\rm SU}(2)\times{\rm U}(1))/\Z_6$ of the Standard
Model group arises.  The twist charge is the charge of the gauge
symmetry of the twisting bundle, but it is not the hypercharge: it is
wrong for the three multiplets carried by $\tilde w$ and $w$.

\paragraph{The mismatch.}
\label{cp1cp2:subsec:integer-part}
The second part, $i-2i'$, depends only on the component carrying the
mode.  It vanishes on $z_3$ and $\tilde z_3$ and equals $+2$ on $\tilde
w$ and $-2$ on $w$.  For the cells of $Q$, $d^c$, $L$ and $\nu^c$, which
are realised in $z_3$ and $\tilde z_3$, the twist charge is the
hypercharge.  The cells of $u$ and $e$ are realised only in $\tilde w$
and $w$, where the two factors of the class on the bolt lie at opposite
ends of the cohomology, and there $Y_0=Y\mp2$.  For $e$ the shift
exchanges $\pm1$, both of which occur in the Standard Model.  For $u$ it
gives $\mp\tfrac43$, which do not occur, and this cannot be repaired by
another choice of twist:

\begin{proposition}\label{cp1cp2:prop:no-u}
No twist has a zero mode that is an ${\rm SU}(2)$ singlet and an
${\rm SU}(3)$ triplet or antitriplet with $|Y_0|=\tfrac23$.
\end{proposition}

\begin{proof}
By Theorem~\ref{cp1cp2:thm:general-kernel} a triplet or antitriplet
singlet of ${\rm SU}(2)$ at fibre degree $d$ occurs in $z_3$ or
$\tilde z_3$ at $(k,l)=\pm(3d+4,2d+2)$, where $Y_0=\mp\tfrac13$, in $\tilde
w$ or $w$ at $\pm(3d+4,2d)$, where $Y_0=\mp\tfrac43$, and in $z$ or $\tilde
z$ at $\pm(3d-1,2d+2)$, where $Y_0=\pm\tfrac43$.
\end{proof}

\paragraph{Where the mismatch comes from.}
The integer $i-2i'$ has a simple origin, but this does not remove it.
Lemma~\ref{cp1cp2:lem:exterior-cohomology} identifies cohomology with
exterior powers as representations of ${\rm SU}(n+1)$.  As
representations of ${\rm U}(n+1)$, with $\mathcal O(-1)$ linearised as
the tautological line, the two sides differ by a determinant:
$H^0(\mathbb P(V),\mathcal O(j))\cong\Lambda^{n+1-j}V\otimes(\det V)^{-1}$
and $H^n(\mathbb P(V),\mathcal O(-n-1-j))\cong\Lambda^jV\otimes\det V$,
the second by Serre duality with the equivariant canonical bundle
$\mathcal O(-n-1)\otimes(\det V)^{-1}$.  Since $\det\C^3$ and $\det\C^2$
have hypercharge $-1$ and $1$, the determinant factors of a mode carry
hypercharge $-(i-2i')$.  When both factors of the class lie at the same
end of the cohomology the determinants combine into a power of
$\det\C^5$ and cancel; when they lie at opposite ends they leave $\pm2$.
Equivalently, $i-2i'$ is the charge of the mode under the ${\rm U}(1)$ of
the structure group of the bolt that rotates the two $(0,1)$-directions
of $\CP^2$ with weight $1$ and that of $\CP^1$ with weight $-2$.  This
${\rm U}(1)$ is not induced by an isometry, since the centres of ${\rm
U}(3)$ and ${\rm U}(2)$ act trivially on the projective spaces, and it
acts differently on the different spinor components, so it is not a
symmetry of the twisted Dirac operators.
So within line-bundle twists the hypercharge
\eqref{cp1cp2:eq:spin10-twist-hypercharge} is not the charge of any
symmetry of the twisted Dirac operators.  It is fixed by the dictionary
between cohomology and exterior powers, which plays the role of the
Hodge star on $\Lambda^\bullet\C^5$, and has to be imposed.

\subsection{One generation}
\label{cp1cp2:subsec:one-generation}

The fourteen modes of Corollary~\ref{cp1cp2:cor:exterior-modes} realise
every cell of $\Lambda^\bullet\C^5$, with the hypercharge
\eqref{cp1cp2:eq:spin10-twist-hypercharge}.  They do not yet form a
generation.  They come in seven conjugate pairs $\pm(k,l)$, and the two
members of a pair have the same eight-dimensional chirality and
conjugate representations.  As four-dimensional fields, by
\eqref{eq:intro-Weyl-decomposition}, the two members of a pair are
therefore a field and the conjugate of a field of the same chirality:
the fourteen modes form a vector-like set, a generation together with a
mirror generation.  A chiral generation is obtained by keeping one
member of each pair.  Nothing in the zero-mode problem does this: the
map $(k,l)\mapsto(-k,-l)$ is a symmetry of the whole problem.  The
selection has to be imposed, and we impose it by the following rule.

\paragraph{The chirality rule.}
A generation consists of left-handed fields in the even cells and
right-handed fields in the odd cells, \eqref{cp1cp2:eq:spin10-chirality}.
So we keep the modes whose eight-dimensional chirality equals the
${\rm Spin}(10)$ chirality of their cell.

\begin{theorem}\label{cp1cp2:thm:one-generation}
Among the fourteen zero modes of
Corollary~\ref{cp1cp2:cor:exterior-modes}, consider the seven whose
eight-dimensional chirality equals the ${\rm Spin}(10)$ chirality of
their cell.  These are the modes of positive chirality with
$\hat p+\hat q$ even and those of negative chirality with
$\hat p+\hat q$ odd.  With the four-dimensional chirality
of \eqref{eq:intro-Weyl-decomposition} and the hypercharge
\eqref{cp1cp2:eq:spin10-twist-hypercharge}, they give exactly the
left-handed multiplets of one Standard Model generation, including a
right-handed neutrino, with their Standard Model hypercharges:
\begin{equation}
\begin{array}{c|c|c|c|c|c}
\text{left-handed multiplet} & Y & \text{twist }(k,l) & \text{component}
 & (\hat p,\hat q) & \text{zero mode}\\ \hline
Q=(\mathbf3,\mathbf2) & \tfrac16 & (4,3) & z_3 & (1,1) &
  (\mathbf3,\mathbf2)_L\\
 & \tfrac16 & (-4,1) & w & (2,1) & (\overline{\mathbf3},\mathbf2)_R\\
u^c=(\overline{\mathbf3},\mathbf1) & -\tfrac23 & (4,0) & \tilde w & (1,2)
 & (\mathbf3,\mathbf1)_R\\
d^c=(\overline{\mathbf3},\mathbf1) & \tfrac13 & (-4,-2) & \tilde z_3 &
 (2,2) & (\overline{\mathbf3},\mathbf1)_L\\
L=(\mathbf1,\mathbf2) & -\tfrac12 & (-3,-3) & \tilde z_3 & (3,1) &
 (\mathbf1,\mathbf2)_L\\
e^c=(\mathbf1,\mathbf1) & 1 & (-3,0) & w & (3,0) &
 (\mathbf1,\mathbf1)_R\\
\nu^c=(\mathbf1,\mathbf1) & 0 & (3,2) & z_3 & (0,0) &
 (\mathbf1,\mathbf1)_L
\end{array}
\label{cp1cp2:eq:one-generation}
\end{equation}
The multiplet $Q$ occurs twice.  The other seven modes are the complex
conjugates of these and give the conjugate multiplets.
\end{theorem}

\begin{proof}
A positive-chirality mode is a left-handed fermion.  If its cell is
even it is the field of \eqref{cp1cp2:eq:spin10-table} in that cell,
with hypercharge \eqref{cp1cp2:eq:spin10-twist-hypercharge}.  A
negative-chirality mode is a right-handed fermion.  If its cell is odd
it is the right-handed field of \eqref{cp1cp2:eq:spin10-table} in that
cell.  Its left-handed conjugate lies in the even cell
$(3-\hat p,2-\hat q)$, with the opposite hypercharge.  The twist
$(-k,-l)$ has the same chirality as $(k,l)$ and the conjugate cell, of
opposite parity, so exactly one member of each pair is selected: the
member in the even cell if the chirality is positive, the member in the
odd cell if it is negative.  For the pairs $\pm(4,-1)$, $\pm(4,0)$ and
$\pm(3,0)$ this gives $(-4,1)$, $(4,0)$ and $(-3,0)$, and
\eqref{cp1cp2:eq:one-generation} follows.
\end{proof}

The neutral singlet is realised at $(3,2)$ and at $(-3,-2)$, with the
same quantum numbers; the rule selects $(3,2)$.

The rule is equivalent to requiring that each mode realise a Standard
Model field with its Standard Model hypercharge: the members of the
conjugate pairs that it discards have conjugate hypercharges and
realise the mirror fields.  It is therefore a way of stating the answer,
not of deriving it.  With the twelve-dimensional reading
\eqref{eq:intro-Weyl-decomposition}, it says that the generation is the
$\mathbf{16}$ in left-handed and the $\overline{\mathbf{16}}$ in
right-handed fields.

\paragraph{The two sources of $Q$.}
Theorem~\ref{cp1cp2:thm:one-generation} lists $Q$ twice, at $(4,3)$ and
at $(-4,1)$, and a generation uses only one of them.  The zero-mode
problem does not decide between the two; the couplings to the Higgs
field decide in favour of $(-4,1)$
(Theorem~\ref{cp1cp2:thm:higgs-identification}).

\section{The Higgs field, the identification and the masses}
\label{cp1cp2:sec:higgs}

Section~\ref{cp1cp2:sec:SM} leaves the fourteen modes unconnected: they
are fourteen separately twisted fields, the multiplet $Q$ has two
sources, and nothing couples one twist to another.  In this section we
add the fields that do.  Two twisted fields are one field twisted by a
sum of line bundles, and the off-diagonal part of a connection on this
sum couples them.  For the twists of Section~\ref{cp1cp2:sec:SM} this
off-diagonal part is an ${\rm SU}(2)$ doublet with hypercharge
$-\tfrac12$: it is the Higgs field, in the form of a one-form.  Its
Serre dual is a second doublet, in the form of a scalar.  Together they
fix the identification of the zero modes with particles, select the
source of $Q$, and distinguish the generation from the mirror by its
couplings.  The Yukawa couplings are then overlap integrals of explicit
radial profiles, and we compute them.  Everything happens on $K_B$.

We use homogeneous coordinates $y=(y_1,y_2)$ on $\CP^1$, so that a
section of $\mathcal O(0,b)$ is a function of degree $b$ in $y$; the
twist $(k,l)$ is the bundle $\mathcal O(-k,-l)$.  The fibre coordinate of $K_B$ is $\zeta$, as in
Section~\ref{main:sec:common-calabi-construction}.

\subsection{The Higgs field as an off-diagonal connection}
\label{cp1cp2:subsec:higgs-connection}

\paragraph{Two twists as one.}
Let $\psi_1$ and $\psi_2$ be spinor fields twisted by line bundles $L_1$
and $L_2$ with the connections of
\eqref{cp1cp2:eq:general-connection}.  Together they are one spinor field
twisted by $E=L_1\oplus L_2$, with the diagonal connection
$\nabla_E={\rm diag}(\nabla_1,\nabla_2)$.  A general unitary connection
on $E$ is
\begin{equation}
 \nabla_E+\begin{pmatrix}0&\gamma\\ -\gamma^\dagger&0\end{pmatrix}\!,
 \label{cp1cp2:eq:offdiagonal}
\end{equation}
where $\gamma$ is a $(0,1)$-form with values in
$L_1\otimes L_2^{-1}={\rm Hom}(L_2,L_1)$ and $\gamma^\dagger$ is the
$(1,0)$-form with values in ${\rm Hom}(L_1,L_2)$ fixed by unitarity.  With spinors written as $(0,\bullet)$-forms
(Section~\ref{main:subsec:common-Dolbeault-dictionary}), the Dirac operator
is $\bar\partial+\bar\partial^*$ up to normalisation, and the
off-diagonal block adds to it the operator $\gamma\wedge$ and its
adjoint.  Diagonal terms are unchanged, so to first order the
off-diagonal block does not change the zero modes but couples them.  For
a zero mode $\psi_2$ of $L_2$ and a zero mode $\psi_1$ of $L_1$ the
four-dimensional coupling is the overlap
\begin{equation}
 \int_{K_B}\bigl\langle\psi_1,\gamma\wedge\psi_2\bigr\rangle\,{\rm vol}.
 \label{cp1cp2:eq:yukawa-overlap}
\end{equation}
The coefficient of $\gamma$ is a four-dimensional scalar field, and
\eqref{cp1cp2:eq:yukawa-overlap} is its Yukawa coupling.

\paragraph{Which $\gamma$.}
Changing the holomorphic structure of $E$ by $\gamma$ requires
$\bar\partial\gamma=0$, and $\gamma$ is defined up to gauge
transformations, so it is a class in the Dolbeault cohomology of
$L_1\otimes L_2^{-1}$ in degree one, and we take its harmonic
representative.  The twists of Section~\ref{cp1cp2:sec:SM} differ by
twists pulled back from the bolt, and the representation of the
Standard Model Higgs is $(\mathbf1,\mathbf2)$.  The only class on the
bolt of degree one with this representation is
\begin{equation}
 H^0(\CP^2,\mathcal O)\otimes H^1(\CP^1,\mathcal O(-3))\cong\C^2 ,
 \label{cp1cp2:eq:higgs-class}
\end{equation}
i.e.\ $L_1\otimes L_2^{-1}=\mathcal O(0,-3)$.  Its harmonic
representatives on $\CP^1$ are
\begin{equation}
 \gamma_c=\frac{(c_1\bar y_1+c_2\bar y_2)\,
 (\bar y_1\,d\bar y_2-\bar y_2\,d\bar y_1)}{|y|^6},
 \qquad c=(c_1,c_2)\in\C^2,
 \label{cp1cp2:eq:higgs-gamma}
\end{equation}
a $(0,1)$-form of homogeneity $-3$ in $y$; in the affine chart
$y=(1,y_2)$ it is $(c_1+c_2\bar y_2)(1+|y_2|^2)^{-3}d\bar y_2$.  The pair
$c$ transforms as a doublet of ${\rm SU}(2)$: it is the Higgs doublet,
which we call $H_d$.  The class \eqref{cp1cp2:eq:higgs-class} is the cell
$\Lambda^3\C^3\otimes\Lambda^1\C^2$, so its hypercharge
\eqref{cp1cp2:eq:spin10-twist-hypercharge} is $-1+\tfrac12=-\tfrac12$.
By Serre duality on $\CP^1$,
\begin{equation}
 H^1(\CP^1,\mathcal O(-3))\cong H^0(\CP^1,\mathcal O(1))^*,
 \label{cp1cp2:eq:higgs-serre}
\end{equation}
so the doublet $c$ is dual to the doublet of linear forms
$\varsigma_a=a_1y_1+a_2y_2$; this is the second Higgs doublet of
Section~\ref{cp1cp2:subsec:higgs-scalar}.

\paragraph{The Higgs on $K_B$.}
Pulled back to $K_B$, with $f=0$ and fibre degree zero, $\gamma_c$ is a
solution of the twisted Dirac equation for the twist $(k,l)=(0,3)$ in
the component $z$, $(h,f)=(1,0)$.  It is not square integrable: $t=\tfrac12$
violates the condition $t>\tfrac34$ of
Theorem~\ref{cp1cp2:thm:general-kernel}.  Its radial profile is
\eqref{main:eq:common-radial-solution} with $(A,B,C)=(3,-2,-1)$.  It is
finite and non-zero on the bolt and decays as $R^{-3}$, so the overlaps
\eqref{cp1cp2:eq:yukawa-overlap} with two $L^2$ zero modes converge
(Section~\ref{cp1cp2:subsec:masses}), but $\gamma$ itself is not a
normalisable four-dimensional field.  We treat it as a background whose
amplitude, the vacuum expectation value, is a parameter.  Every twisting
connection \eqref{cp1cp2:eq:general-connection} has curvature $tG+s\beta$
with $G$ and $\beta$ primitive, so $\Lambda F=0$ for every twist, and the
term of the Yang--Mills energy quadratic in $\gamma$ vanishes.

\subsection{The pairs joined by the Higgs}
\label{cp1cp2:subsec:higgs-pairs}

The connector $\gamma$ couples $\psi_2$ to $\psi_1$ in
\eqref{cp1cp2:eq:yukawa-overlap} only if the product of the classes of
$\gamma$ and $\psi_2$ on the bolt is the class of $\psi_1$, with the same
fibre factor: the classes add, $\mathcal O(a,b)\mapsto\mathcal O(a,b-3)$,
and the degree on $\CP^1$ rises from $0$ to $1$.  Among the fourteen
modes of Corollary~\ref{cp1cp2:cor:exterior-modes} this gives six pairs:
\begin{equation}
{\renewcommand{\arraystretch}{1.25}
\begin{array}{cc|cc|c}
 \psi_2 & (\hat p,\hat q) & \psi_1 & (\hat p,\hat q) & \text{reading in Theorem~\ref{cp1cp2:thm:one-generation}}\\ \hline
 (-3,-3),\ \tilde z_3,\ + & (3,1) & (-3,0),\ w,\ - & (3,0) & L\,e_R\\
 (-4,-2),\ \tilde z_3,\ + & (2,2) & (-4,1),\ w,\ - & (2,1) & d^c\,\overline Q_R\\
 (-4,-3),\ \tilde z_3,\ + & (2,1) & (-4,0),\ w,\ - & (2,0) & \text{mirror}\\ \hline
 (3,0),\ \tilde w,\ - & (0,2) & (3,3),\ z_3,\ + & (0,1) & \text{mirror}\\
 (4,-1),\ \tilde w,\ - & (1,1) & (4,2),\ z_3,\ + & (1,0) & \text{mirror}\\
 (4,0),\ \tilde w,\ - & (1,2) & (4,3),\ z_3,\ + & (1,1) & Q\,u_R
\end{array}}
\label{cp1cp2:eq:higgs-pairs}
\end{equation}
Each entry gives the twist, the component and the eight-dimensional
chirality.  In every row $\gamma$ maps the class of $\psi_2$, of
$\CP^1$-degree zero, to that of $\psi_1$; the last three rows are the
conjugates of the first three, with the roles of the two members
exchanged.  Every pair has opposite
eight-dimensional chirality, so the coupling is Hermitian
(Section~\ref{cp1cp2:subsec:higgs-rules}).

\paragraph{What the connector fixes, and what it does not.}
\begin{itemize}
\item \emph{There is one lepton coupling.}  The only colourless pairs are
  $\{(-3,-3),(-3,0)\}$ and its conjugate.  The lepton doublet of the
  generation is the class $H^0(\CP^1,\mathcal O(1))$, realised at
  $(-3,-3)$, and its Yukawa partner the class $H^1(\CP^1,\mathcal O(-2))$.
\item \emph{One connector does not give both quark couplings with one
  $Q$.}  The down-type coupling uses the source $(-4,1)$ of $Q$, and the
  up-type coupling the source $(4,3)$.  The two sources are different
  zero modes.  The connector has form degree one, and maps
  $H^0(\CP^1)$ classes to $H^1(\CP^1)$ classes only; a doublet that couples
  a single $Q$ to $u^c$ as well would have to be a holomorphic section
  of $\mathcal O(0,1)$, of form degree zero, which is the dual
  \eqref{cp1cp2:eq:higgs-serre}.
\item \emph{The connector does not distinguish the mirror.}  The map
  $(k,l)\mapsto(-k,-l)$ is a symmetry of the whole eight-dimensional
  problem, and it maps the table \eqref{cp1cp2:eq:higgs-pairs} to itself.
\end{itemize}

\subsection{The scalar doublet}
\label{cp1cp2:subsec:higgs-scalar}

\paragraph{The field.}
The previous subsection shows what is missing: a doublet of form degree
zero, i.e.\ a holomorphic section of $\mathcal O(0,1)$.  By
\eqref{cp1cp2:eq:higgs-serre} this is the Serre dual of the class of
$\gamma$, in the same way as $\tilde H=\im\sigma_2H^*$ is dual to $H$ in the
Standard Model.  We therefore add to the twisted spinors a scalar field
$\Phi$ on $K_B$ with values in $\mathcal O(0,1)\otimes\C^2$, whose zero
modes are the pull-backs of the linear forms
\begin{equation}
 \varsigma_a=a_1y_1+a_2y_2,\qquad a=(a_1,a_2)\in\C^2,
 \label{cp1cp2:eq:higgs-sigma}
\end{equation}
i.e.\ the classes $H^0(\CP^2,\mathcal O)\otimes H^0(\CP^1,\mathcal O(1))$.
Its twist is $(k,l)=(0,-1)$, its cell is $\Lambda^3\C^3\otimes\Lambda^1\C^2$
with $(i,i')=(0,0)$, and its hypercharge
\eqref{cp1cp2:eq:spin10-twist-hypercharge} is $-\tfrac12$.  The coefficient
$a$ is a second doublet of hypercharge $-\tfrac12$, which we write as
$H_u^*$, so that $H_u$ has hypercharge $\tfrac12$.  As a solution of the
twisted Dirac equation in the component $\tilde w_3$, the constant
$(0,0)$-form of negative chirality, $\varsigma$ has the
radial profile \eqref{main:eq:common-radial-solution} with
$(A,B,C)=(-\tfrac23,\tfrac23,0)$: it is finite at the bolt and grows as
$R^{2/3}$, so it is not square integrable either.  Its normalisation
relative to $\gamma$ is discussed in Section~\ref{cp1cp2:subsec:masses}.

\begin{remark}\label{cp1cp2:rem:10D}
The scalar has a natural origin in one more complex dimension.  Near
its bolt, $K_B$ is a Kähler reduction of $Z=K_{\CP^2}\times K_{\CP^1}$ by
the circle that rotates the two fibres in opposite directions, and the
fibre coordinate of $K_B$ is the product $\zeta=uv$ of the fibre
coordinates of the two factors.  On $Z$ the off-diagonal block is a
one-form whose $(0,1)$-part descends to $\gamma$, while its
$(1,0)$-part, the complex conjugate of $\varsigma$ times the normal
covector $d\bar v/\bar v$, descends to the scalar $\varsigma$.  On $Z$ the two doublets are therefore the two parts
of one gauge field.  Lifting all fourteen modes to $Z$ with a single
ten-dimensional chirality reproduces the selection of couplings made
below, with the modes of negative chirality described through their
conjugates.  We do not develop this 10D picture further, and use it only as motivation, in
Sections~\ref{cp1cp2:subsec:higgs-rules} and~\ref{cp1cp2:subsec:masses}.
\end{remark}

\subsection{The Yukawa couplings}
\label{cp1cp2:subsec:higgs-rules}

\paragraph{Two kinds of coupling.}
In the twelve-dimensional reading of
Theorem~\ref{cp1cp2:thm:one-generation}, a mode of positive
eight-dimensional chirality is a left-handed and a mode of negative
chirality a right-handed two-component spinor in four dimensions.  A
Yukawa term is the Higgs field times a Lorentz-invariant bilinear in two
such spinors.  In four dimensions the only invariant bilinear pairs two
spinors of the same chirality, $\chi\psi=\epsilon^{\alpha\beta}\chi_\alpha\psi_\beta$
for left-handed and similarly for right-handed spinors, and it involves
no complex conjugation.  Complex conjugation changes the
four-dimensional chirality, so two spinors of opposite chirality are
paired by conjugating one of them and then pairing; this pairing is
Hermitian.  There are therefore two kinds of four-dimensional coupling:
a holomorphic one between spinors of the same chirality, and a
Hermitian one between spinors of opposite chirality.  Complex
conjugation on the internal space, by contrast, does not change the
eight-dimensional chirality.  This is why a mode of negative chirality
is a right-handed spinor, whose conjugate ($e^c$, $u^c$, \dots) is
left-handed.

The internal factors of the couplings correlate with this, because the
four-dimensional and eight-dimensional chiralities are correlated by
\eqref{eq:intro-Weyl-decomposition}.
\begin{itemize}
\item \emph{Hermitian couplings.}  The internal factor is the Hermitian
  overlap $\langle\psi_1,\gamma\wedge\psi_2\rangle$ of
  \eqref{cp1cp2:eq:yukawa-overlap}.  Clifford multiplication by the
  one-form $\gamma$ changes the eight-dimensional chirality, so $\psi_1$
  and $\psi_2$ have opposite eight-dimensional chirality, hence opposite
  four-dimensional chirality, and the four-dimensional pairing is the
  Hermitian one, as the internal one is.  These are the six pairs of
  \eqref{cp1cp2:eq:higgs-pairs}.  For example, $L$ at $(-3,-3)$ is
  left-handed and $e_R$ at $(-3,0)$ is right-handed; conjugating $e_R$
  to the left-handed $e^c$ and pairing gives $L\,e^c\,H_d$.
\item \emph{Holomorphic couplings.}  The internal factor is the
  holomorphic pairing
  \begin{equation}
   \int_{K_B}\Upsilon\wedge\psi_a\wedge\varsigma\,\psi_b ,
   \label{cp1cp2:eq:holomorphic-pairing}
  \end{equation}
  with $\Upsilon$ the holomorphic $(4,0)$-form.  The scalar $\varsigma$
  does not change the form degree, and the form degrees of $\psi_a$ and
  $\psi_b$ must add up to four, so $\psi_a$ and $\psi_b$ have the same
  eight-dimensional, hence the same four-dimensional, chirality, and the
  four-dimensional pairing is the holomorphic one, as the internal one
  is.  For example, $\overline Q_R$ at $(-4,1)$ and $u_R$ at $(4,0)$ are
  both right-handed; their pairing is the conjugate of the left-handed
  term $Q\,u^c\,H_u$.
\end{itemize}

\paragraph{Selection rules.}
The pairing \eqref{cp1cp2:eq:holomorphic-pairing} can be non-zero only
if
\begin{enumerate}
\item together with the twist $(0,-1)$ of $\varsigma$ the twists add up to
  zero, i.e.\ $k_a+k_b=0$ and $l_a+l_b=1$;
\item the form degrees add up to $4$, with exactly one fibre covector
  $d\bar\zeta$;
\item on $\CP^2$ the degrees add up to $2$ and the classes to
  $\mathcal O(-3)$, and on $\CP^1$ the degrees add up to $1$ and the
  classes, with $\varsigma$, to $\mathcal O(-2)$ (Serre duality on the two
  factors of the bolt);
\item the number of ${\rm SU}(2)$ doublets is even.
\end{enumerate}
Among the fourteen modes these conditions allow three pairs:
\begin{equation}
{\renewcommand{\arraystretch}{1.25}
\begin{array}{cc|cc|c}
 \psi_a & (\hat p,\hat q) & \psi_b & (\hat p,\hat q) &
 \text{reading in Theorem~\ref{cp1cp2:thm:one-generation}}\\ \hline
 (-4,1),\ w,\ - & (2,1) & (4,0),\ \tilde w,\ - & (1,2) & \overline Q_R\,u_R\\
 (-4,-2),\ \tilde z_3,\ + & (2,2) & (4,3),\ z_3,\ + & (1,1) & d^c\,Q\\
 (-3,-2),\ \tilde z_3,\ + & (3,2) & (3,3),\ z_3,\ + & (0,1) & \text{mirror}
\end{array}}
\label{cp1cp2:eq:scalar-pairs}
\end{equation}
In each pair the two modes have the same chirality, as they must, and
the hypercharges add up to $\tfrac12$, which the factor $\varsigma$
cancels.

\paragraph{Holomorphy.}
We take the Yukawa couplings to be holomorphic: the Higgs factors enter
through their Dolbeault classes, $\gamma$ through $\gamma\wedge$ and
$\varsigma$ through multiplication, and the couplings are the pairings of
classes \eqref{cp1cp2:eq:yukawa-overlap} and
\eqref{cp1cp2:eq:holomorphic-pairing}.  This is how Yukawa couplings
arise in compactifications in general, as cup products of cohomology
classes.  For the connector the assumption is empty: the adjoint
coupling, through $\bar\gamma$, gives the complex conjugate terms, and
the table \eqref{cp1cp2:eq:higgs-pairs} is symmetric under
$(k,l)\mapsto(-k,-l)$.  For the scalar it is not.  A pairing with
$\bar\varsigma$ in place of $\varsigma$ would require $l_a+l_b=-1$ and
would allow the three conjugate pairs
\begin{equation}
 \{(4,-1),(-4,0)\},\qquad\{(4,2),(-4,-3)\},\qquad\{(3,2),(-3,-3)\},
\end{equation}
the last of which reads $\nu^c\,L$.  Holomorphy excludes them.
So the scalar breaks the symmetry $(k,l)\mapsto(-k,-l)$ of the zero-mode
problem: the couplings through $\varsigma$ are not the conjugates of each
other.  In the language of Remark~\ref{cp1cp2:rem:10D}, excluding
$\bar\varsigma$ is the choice of one ten-dimensional chirality.

\subsection{The identification of one generation}
\label{cp1cp2:subsec:higgs-ident}

By Theorem~\ref{cp1cp2:thm:one-generation}, the chirality rule fixes
the twist of every field of the generation, except that $Q$ has two
sources, $(4,3)$ and $(-4,1)$.  Both sources lie on the generation side, so the rule cannot choose
between them.

\paragraph{The point of view.}
The twisted fields are not derived from a single eight-dimensional
field; each comes with its own twist, and the twists are chosen by hand
so that the zero modes realise the Standard Model.  Since a twisted
field comes with its conjugate, what is chosen is a conjugate pair
$\pm(k,l)$.  Corollary~\ref{cp1cp2:cor:exterior-modes} lists all pairs
whose zero modes are of Standard Model type at fibre degree zero; it
does not oblige us to use all of them.  For the quark doublet two pairs
are available, $\pm(4,-1)$ and $\pm(4,3)$, and we use one of them.  The
pair we do not use is simply absent: its field is not included, so its
zero modes and all their couplings are absent too.  The choice is made
by the Yukawa couplings.  We require the Standard Model pattern:
\begin{enumerate}
\item[(i)] the couplings of $L$ to $e$ and of $Q$ to $d$ go through the
  same Higgs doublet;
\item[(ii)] the same $Q$ couples to $u$ through a doublet of opposite
  hypercharge.
\end{enumerate}

\begin{theorem}\label{cp1cp2:thm:higgs-identification}
With holomorphic Yukawa couplings, conditions (i) and (ii) hold if the
quark doublet comes from the pair $\pm(4,-1)$, i.e.\ from the source
$(-4,1)$, and fail if it comes from $\pm(4,3)$.  With the twelve twists
\begin{equation}
 \pm(4,-1),\ \pm(4,0),\ \pm(4,2),\ \pm(3,3),\ \pm(3,0),\ \pm(3,2)
 \label{cp1cp2:eq:twelve-twists}
\end{equation}
the generation is
\begin{equation}
{\renewcommand{\arraystretch}{1.25}
\begin{array}{c|c|c|c|c|c|c}
 \text{field} & (k,l) & \text{class on }B & \text{comp.} & \text{8D} &
 \text{rep} & Y\\ \hline
 L & (-3,-3) & \mathcal O(0,1) & \tilde z_3 & + & (\mathbf1,\mathbf2) & -\tfrac12\\
 e_R & (-3,0) & \mathcal O(0,-2) & w & - & (\mathbf1,\mathbf1) & -1\\
 \overline Q_R & (-4,1) & \mathcal O(1,-3) & w & - & (\overline{\mathbf3},\mathbf2) & -\tfrac16\\
 d^c & (-4,-2) & \mathcal O(1,0) & \tilde z_3 & + & (\overline{\mathbf3},\mathbf1) & \tfrac13\\
 u_R & (4,0) & \mathcal O(-4,0) & \tilde w & - & (\mathbf3,\mathbf1) & \tfrac23\\
 \nu^c & (3,2) & \mathcal O(-3,-2) & z_3 & + & (\mathbf1,\mathbf1) & 0\\ \hline
 \gamma\ (H_d) & (0,3) & \mathcal O(0,-3) & z & & (\mathbf1,\mathbf2) & -\tfrac12\\
 \varsigma\ (H_u^*) & (0,-1) & \mathcal O(0,1) & \tilde w_3 & & (\mathbf1,\mathbf2) & -\tfrac12
\end{array}}
\label{cp1cp2:eq:higgs-generation}
\end{equation}
The Yukawa couplings are the Hermitian couplings of $L$ to $e_R$ and of
$d^c$ to $\overline Q_R$ through $\gamma$, and the coupling of
$\overline Q_R$ to $u_R$ through $\varsigma$.  In terms of the
left-handed fields $e^c$, $Q$ and $u^c$, the conjugates of $e_R$,
$\overline Q_R$ and $u_R$, they are
\begin{equation}
 L\,e^c\,H_d,\qquad Q\,d^c\,H_d,\qquad Q\,u^c\,H_u .
 \label{cp1cp2:eq:SM-yukawas}
\end{equation}  The right-handed neutrino has no Dirac Yukawa
coupling, for either of its twists.
\end{theorem}

\begin{proof}
By \eqref{cp1cp2:eq:higgs-pairs}, $L$ couples to $e_R$ only through
$\gamma$.  The source $(-4,1)$ of $Q$ couples to $d^c$ through $\gamma$,
while the source $(4,3)$ couples to $d^c$ only through $\varsigma$, by
\eqref{cp1cp2:eq:scalar-pairs}; so (i) holds for $(-4,1)$ and fails for
$(4,3)$.  The source $(-4,1)$
couples to $u_R$ through $\varsigma$, whose doublet $H_u^*$ has the
hypercharge of $H_d$, so that the corresponding left-handed coupling is
through $H_u$, of opposite hypercharge, and (ii) holds.  A Dirac coupling
of $L$, of positive chirality, to $\nu^c$, also of positive chirality, can
only come from the scalar.  For $\nu^c=(3,2)$ it would be the pairing with
$\bar\varsigma$ excluded by holomorphy, and for $\nu^c=(-3,-2)$ the twists
do not add up as required.
\end{proof}

\paragraph{What the theorem adds.}
The source of $Q$ is $(-4,1)$.  With it the negative-chirality modes of
the generation, at $(-4,1)$, $(4,0)$ and $(-3,0)$, are the three cells
of $\Lambda^3\C^5$, the conjugate of the ${\rm SU}(5)$ representation
$\mathbf{10}$ containing $Q$, $u^c$ and $e^c$, while the
positive-chirality modes are $\mathbf1\oplus\overline{\mathbf5}$.  The
up-type coupling of the same $Q$ comes from the scalar; the pattern is
that of a model with two Higgs doublets, and with $H_u=H_d^*$ it is the
Standard Model pattern.  With $\pm(4,3)$ instead, the quark doublet
would couple to $d^c$ through $H_u^*$ and to $u^c$ through $H_d^*$, the
reverse of the leptons.  Keeping both pairs does not help either: the
source $(4,3)$ couples to $u_R$ at $(4,0)$ through $\gamma$ and to $d^c$
at $(-4,-2)$ through $\varsigma$, so $u^c$ and $d^c$ each couple to two
quark doublets and the extra pair $\pm(4,3)$ mixes with the generation.
Since the twists are chosen by hand in any case, we do not use
$\pm(4,3)$.

\paragraph{The mirror.}
The mirror fields are the conjugate modes, at $(-k,-l)$.  Among them
the couplings through $\gamma$ are the conjugates of those of the
generation, $\overline L\,\overline{e}$ and $\overline Q\,\overline d$, by
the symmetry of \eqref{cp1cp2:eq:higgs-pairs}.  The coupling
$\overline Q\,\overline u$ would be the pairing of $(4,-1)$ and
$(-4,0)$, which needs $\bar\varsigma$ and is excluded by holomorphy.  The
mirror instead has the coupling of $\overline L=(3,3)$ to the neutral
singlet $(-3,-2)$, the last row of \eqref{cp1cp2:eq:scalar-pairs}.  So the
holomorphic couplings distinguish the generation from the mirror: only
the generation has the complete Standard Model pattern.  They do not
remove the mirror: with the twelve twists
\eqref{cp1cp2:eq:twelve-twists}, the four-dimensional spectrum is
vector-like.

\subsection{Fermion masses from overlap integrals}
\label{cp1cp2:subsec:masses}

The previous subsections fix which Yukawa couplings exist.  We now
compute how large they are.  A four-dimensional Yukawa coupling is the
overlap integral \eqref{cp1cp2:eq:yukawa-overlap} of the two fermion
zero modes with the Higgs mode.  We compute it on $K_B$ with Calabi's
metric for the three couplings \eqref{cp1cp2:eq:SM-yukawas}.  Since a mode
and its conjugate have the same profile, we may use the modes of
Theorem~\ref{cp1cp2:thm:one-generation}: the down-type couplings are the
first two rows of \eqref{cp1cp2:eq:higgs-pairs}, $L\,e_R$ and
$d^c\,\overline Q_R$, and the up-type coupling is the first row of
\eqref{cp1cp2:eq:scalar-pairs}.  In this subsection $m_e,m_d,m_u$ denote
fermion masses; they should not be confused with the Fourier label $m$
of the ${\rm U}(1)_\varphi$ action used in the earlier sections, from
which the subscripts distinguish them.

\paragraph{The integral.}
For the down-type couplings,
\begin{equation}
 y_{12}=\frac{\displaystyle\int_{K_B}\bigl\langle\psi_1,\ \gamma\wedge\psi_2\bigr\rangle\,{\rm vol}}
 {\|\psi_1\|\,\|\psi_2\|},
 \qquad \|\psi\|^2=\int_{K_B}|\psi|^2\,{\rm vol},
 \label{cp1cp2:eq:yukawa-integral}
\end{equation}
with the pointwise inner product of Calabi's metric and of the Hermitian
metrics of the twists.  The fermions are normalised.  The Higgs mode is
not square integrable, so its normalisation is a convention; it cancels
in ratios of couplings with the same Higgs factor, which are ratios of
masses.

\paragraph{Factorisation.}
Every mode transforms in an irreducible representation of the isometry
group, so the integrand factorises into a factor on $\CP^2$, a factor on
$\CP^1$ and a radial factor.  In the radial variable $R\geq\ell$ the
volume form is proportional to $R^7dR$ times the volume form of $B$, and
each mode has pointwise norm (angular factor)$\times u(R)$, with $u$ the
solution \eqref{main:eq:common-radial-solution} and $(A,B,C)$ given by
\eqref{cp1cp2:eq:general-ABC}.  At fibre degree zero, with
$t=(4k+3l)/18$,
\begin{equation}
 (A,B,C)=(h+4t,\,-4t,\,-h)\quad(f=0),\qquad
 (A,B,C)=(3-h-4t,\,4t,\,h-3)\quad(f=1).
\end{equation}
For the fields that enter:
\begin{equation}
{\renewcommand{\arraystretch}{1.25}
\begin{array}{l|c|c|c|c|c|c|c}
 \text{field} & (k,l) & \text{comp.} & h & t & (A,B,C) & L^2 & u\sim\\ \hline
 L & (-3,-3) & \tilde z_3 & 0 & -\tfrac76 & (\tfrac{23}3,-\tfrac{14}3,-3) & \text{yes} & R^{-23/3}\\
 e_R & (-3,0) & w & 1 & -\tfrac23 & (\tfrac{14}3,-\tfrac83,-2) & \text{yes} & R^{-14/3}\\
 \overline Q_R & (-4,1) & w & 1 & -\tfrac{13}{18} & (\tfrac{44}9,-\tfrac{26}9,-2) & \text{yes} & R^{-44/9}\\
 d^c & (-4,-2) & \tilde z_3 & 0 & -\tfrac{11}9 & (\tfrac{71}9,-\tfrac{44}9,-3) & \text{yes} & R^{-71/9}\\
 u_R & (4,0) & \tilde w & 2 & \tfrac89 & (\tfrac{50}9,-\tfrac{32}9,-2) & \text{yes} & R^{-50/9}\\ \hline
 \gamma\ (H_d) & (0,3) & z & 1 & \tfrac12 & (3,-2,-1) & \text{no} & R^{-3}\\
 \varsigma & (0,-1) & \tilde w_3 & 0 & -\tfrac16 & (-\tfrac23,\tfrac23,0) & \text{no} & R^{2/3}
\end{array}}
\label{cp1cp2:eq:profile-table}
\end{equation}
The Higgs rows are not $L^2$ modes; their profiles solve the same radial
equation.

\paragraph{The overlaps are finite.}
Every row has $A+B+C=0$.  Since
$1-\ell^8/R^8=(1-\ell^2/R^2)(1+\ell^2/R^2)(1+\ell^4/R^4)$, the factors of
\eqref{main:eq:common-radial-solution} that are singular at the bolt then
cancel, and $u(\ell)=8^{B/8}e^{-\pi B/16}$ is finite and non-zero.  So all
integrands are finite at the bolt, including the non-normalisable Higgs.
At large $R$ the radial integrand $u_1u_\Phi u_2R^7$ behaves as
$R^{7-A_1-A_\Phi-A_2}$, so the integral converges if and only if
$A_1+A_\Phi+A_2>8$.  The exponents of the integrand are $-\tfrac{25}3$
for $L\,e_R\,\gamma$, $-\tfrac{79}9$ for $d^c\,\overline Q_R\,\gamma$ and,
with the profile of $\varsigma$ fixed below, $-\tfrac{58}9$ for
$\overline Q_R\,u_R\,\varsigma$.

\paragraph{Charged lepton and down quark.}
The pairs $(L,e_R)$ and $(d^c,\overline Q_R)$ have the same form
structure: in each, the field with no form along $\CP^1$ is joined by
$\gamma$, which supplies the form along $\CP^1$, to the field with one.
The $\CP^1$ factor of the integral is the same for both pairs; with
normalised angular modes it equals $1/\sqrt\pi$ in both cases.  The
$\CP^2$ factor is $1$ for the lepton pair, which is a singlet, and the
normalised inner product of two copies of the same triplet for the quark
pair, also $1$.  So the angular factors cancel in the ratio, and
\begin{equation}
 \frac{m_e}{m_d}=\frac{I_e}{I_d},\qquad
 I_{12}=\frac{\int_\ell^\infty u_1\,u_\gamma\,u_2\,R^7dR}
 {\bigl(\int_\ell^\infty u_1^2R^7dR\int_\ell^\infty u_2^2R^7dR\bigr)^{1/2}} .
 \label{cp1cp2:eq:radial-overlap}
\end{equation}
With $\ell=1$ and $u_\gamma$ as in \eqref{main:eq:common-radial-solution},
\begin{equation}
 I_e=0.3687,\qquad I_d=0.4133,\qquad \frac{m_e}{m_d}=0.892 .
\end{equation}
The ratio depends neither on $\ell$ nor on the normalisation of
$\gamma$.

Although we restrict to fibre degree zero, we note that replacing all
four fermions by their replicas of fibre degree $d\leq4$, at the twists
shifted by $d(3,2)$, changes the ratio only slightly, to $0.873$ at
$d=4$.

\paragraph{The up quark.}
The up-type coupling joins $\overline Q_R$ and $u_R$, both of negative
chirality, through $\varsigma$.  It is the holomorphic pairing
\begin{equation}
 \int_{K_B}\Upsilon\wedge\psi_{\overline Q_R}\wedge\varsigma\,\psi_{u_R},
\end{equation}
with $\Upsilon$ the holomorphic $(4,0)$-form: the form degrees are
$2+0+2=4$, and the bundles $\mathcal O(4,-1)$, $\mathcal O(0,1)$ and
$\mathcal O(-4,0)$ multiply to the trivial bundle.  The map
$\psi\mapsto\overline{\star(\Upsilon\wedge\psi)}$ is a pointwise isometry, so
this is a Hermitian overlap with the conjugate of one of the fermions,
and its radial part has the form \eqref{cp1cp2:eq:radial-overlap} with
$u_\varsigma$ in place of $u_\gamma$.  With a single Standard Model Higgs,
$H_u=H_d^*$, the up and down masses come from the same vacuum expectation
value, and
\begin{equation}
 \frac{m_u}{m_d}=\frac{I_u}{I_d}\times
 \frac{\text{normalisation of }\varsigma}{\text{normalisation of }\gamma}.
\end{equation}
Unlike in $m_e/m_d$, the normalisations do not cancel, and they have to
be related.  On $K_B$ alone this cannot be done: if $\varsigma$ is given
the profile of the $\varsigma$ row of \eqref{cp1cp2:eq:profile-table} and
both Higgs profiles are set equal at a radius $R_0$, the result depends
on $R_0$, because the two profiles behave as $R^{-3}$ and $R^{2/3}$: it
falls from $m_u/m_d=2.81$ at $R_0=\ell$ to $0.059$ at $R_0=3\ell$.
We fix the relation by requiring that the scalar be the metric dual of
the connector.  Conjugating $\gamma$ and raising its index along $\CP^1$
with the metric gives a $(1,0)$-vector along $\CP^1$ with values in
$\mathcal O(0,3)$; since these vectors form $\mathcal O(0,2)$, this is a
section $\tilde\varsigma$ of $\mathcal O(0,1)$ with
$|\tilde\varsigma|=|\gamma|$ at every point.  On the bolt it is the
Serre dual \eqref{cp1cp2:eq:higgs-serre} of $\gamma$, i.e.\ the linear
form $\varsigma_a$ with $a=\bar c$.  Away from the bolt it has the same
dependence on $y$ as $\varsigma$ and differs from it by a radial factor:
\begin{equation}
 \tilde\varsigma=e^{\phi(R)}\varsigma,\qquad
 e^{\phi}=\frac{u_\gamma}{u_\varsigma}
 =\Bigl(\frac{\ell}{R}\Bigr)^{11/3}\bigl[(1+x)^2(1+x^2)\bigr]^{-1/3}
 e^{\frac23\arctan x},\qquad x=\frac{\ell^2}{R^2},
\end{equation}
which is smooth and non-zero at the bolt.  So $\tilde\varsigma$ is a
holomorphic section of $\mathcal O(0,1)$ for the Hermitian metric
multiplied by $e^{2\phi}$, and in the overlap integral it has the profile
$u_\gamma$.  Calabi's metric has holonomy ${\rm SU}(4)$ and no parallel
quaternionic structure, so this prescription is a choice on $K_B$.  In
the lift of Remark~\ref{cp1cp2:rem:10D} it is forced: there $\gamma$ and
$\varsigma$ are the two parts of one real one-form, the $K_{\CP^1}$
factor carries the Eguchi--Hanson metric, whose parallel hyperkähler
structure maps the horizontal mode of the twist $\mathcal O(-3)$
isometrically onto the conjugate of the vertical mode of $\mathcal O(3)$
(Appendix~\ref{app:subsec:EH-sectors}), and the two norms agree at
every point.
With this normalisation $I_u=0.3718$ and $m_u/m_d=0.900$.

\paragraph{Result.}
With this normalisation and $H_u=H_d^*$,
\begin{equation}
 m_e:m_d:m_u=0.892:1:0.900 .
 \label{cp1cp2:eq:mass-ratios}
\end{equation}
The three Yukawa couplings of one generation are nearly equal.  They
differ only through the differences in $t$ between the fermion pairs,
which change the profiles slightly.  The purpose of this computation is
to show that the Yukawa couplings of the construction are well defined
and computable, as finite overlap integrals of explicit profiles; we do
not expect the numbers \eqref{cp1cp2:eq:mass-ratios} to be of
phenomenological significance.

\paragraph{Other off-diagonal fields.}
The doublet $\gamma$ is one off-diagonal block of the connection on the
sum of the twisting bundles of the generation, and once this sum is
formed all the other blocks are present as well.  We therefore ask
which of them, together with sections of the type of $\varsigma$,
couple two fields of the generation.  By a finite computer search we
looked for Dolbeault forms on $K_B$, of any degree, in any twist at
fibre degree $|d|\leq8$, with ${\rm SU}(3)$ representations
$\mathbf1,\mathbf3$ and ${\rm SU}(2)$ representations
$\mathbf1,\mathbf2,\mathbf3$, that couple two fields of the generation
with conserved twists, matching form degrees on $\CP^2$, on $\CP^1$ and
along the fibre, and a Lorentz-invariant pairing.  Besides $\gamma$ and
$\varsigma$, the search finds only
\begin{equation}
{\renewcommand{\arraystretch}{1.2}
\begin{array}{l|l|c|c|c}
 \text{pair} & \text{field (twist)} & \text{rep} & Y & (A,B,C)\\ \hline
 e_R\text{--}u_R & T_1:\ (-1,0) & (\mathbf3,\mathbf1) & \tfrac13 & (-\tfrac89,\tfrac89,0)\\
 \overline Q_R\text{--}L & S_3:\ (-1,4) & (\mathbf3,\mathbf3) & \tfrac13 & (\tfrac{25}9,-\tfrac{16}9,-1)\\
 \nu^c\text{--}u_R & T_2:\ (-1,2) & (\mathbf3,\mathbf1) & -\tfrac23 & (\tfrac{13}9,-\tfrac49,-1)
\end{array}}
\label{cp1cp2:eq:other-scalars}
\end{equation}
The fields $S_3$ and $T_2$ are $(0,1)$-forms, blocks of the same
connection as $\gamma$: $S_3$ joins the twists $(-3,-3)$ of $L$ and
$(-4,1)$ of $\overline Q_R$, and $T_2$ joins $(4,0)$ of $u_R$ and
$(3,2)$ of $\nu^c$.  The field $T_1$ is a section of $\mathcal O(1,0)$,
of the same type as the section $\varsigma$ of $\mathcal O(0,1)$;
together $\varsigma$ and $T_1$ form $\C^2\oplus\C^3$, with hypercharges
$-\tfrac12$ and $\tfrac13$, the content of the $\overline{\mathbf5}_H$ of
${\rm SU}(5)$.  No field of higher form degree couples the generation, so
there is no analogue of the $\mathbf{120}$ or $\mathbf{126}$ Higgs fields
of ${\rm SO}(10)$ models, and there is no field for a Dirac mass
$L\,\nu^c$ or a Majorana mass $\nu^c\nu^c$.

The coloured fields are in no way worse than $\gamma$ and $\varsigma$.
They are harmonic classes of the same kind, they arise in the same way,
and since $\Lambda F=0$ for every twist, the term quadratic in them
vanishes just as it does for $\gamma$.  Nothing in the construction
distinguishes the doublets from the colour triplets: if $\gamma$ and
$\varsigma$ are allowed to acquire vacuum expectation values, so are
$T_1$, $S_3$ and $T_2$, and these would break colour.  This is a problem
of the construction.  It is the same problem as in \cite{DRT:2002}, where
the off-diagonal gauge fields charged under ${\rm SU}(3)$ are tachyonic
together with the doublets, unless the radii of the two factors satisfy
an inequality (Section~\ref{cp1cp2:subsec:DRT}).  

\subsection{Comparison with Dvali, Randjbar-Daemi and Tabbash}
\label{cp1cp2:subsec:DRT}

The closest predecessor of the construction is the model of
\cite{DRT:2002}, recalled in Section~\ref{sec:intro-motivation}: a
ten-dimensional ${\rm U}(6)$ Einstein--Yang--Mills theory on
$\R^{3,1}\times\CP^1\times\CP^2$, with a monopole on $\CP^1$ and an
abelian instanton on $\CP^2$ acting with different charges on the six
components of the fermion.  As here, ${\rm SU}(2)$ and ${\rm SU}(3)$ are
the isometries of the two factors, each component of the fermion is a
spinor twisted by its own line bundle, and the Higgs doublet is the
component of the gauge field along $\CP^1$ between two components whose
monopole charges differ by three.  The overlap is also concrete.  In
terms of line bundles on $\CP^2\times\CP^1$, the quark doublet and the
right-handed quarks of \cite{DRT:2002} carry the classes of our
$\overline Q_R$ and $d^c$, $\mathcal O(1,-3)$ and $\mathcal O(1,0)$, and
their quark Higgs carries the class \eqref{cp1cp2:eq:higgs-class} of
$\gamma$.  Their lepton doublet carries the class
$H^0(\CP^2,\mathcal O)\otimes H^1(\CP^1,\mathcal O(-3))$, which on the
compact space is realised, but on $K_B$ is one of the two missing classes
of Section~\ref{cp1cp2:subsec:product-spin10}.  The two constructions
therefore differ mainly in the geometry, compact and curved by flux in
\cite{DRT:2002}, non-compact and Ricci-flat here, and in what this
difference allows.

\paragraph{What the present construction does better.}
\begin{itemize}
\item \emph{The Yukawa pattern.}  In \cite{DRT:2002} quarks and leptons
  obtain their masses from different Higgs doublets, and there is no
  ${\rm U}(1)$ under which both doublets are charged.  Here $L\,e^c$ and
  $Q\,d^c$ go through the same doublet $\gamma$, and $Q\,u^c$ through its
  Serre dual $\varsigma$, which is the Standard Model pattern
  (Theorem~\ref{cp1cp2:thm:higgs-identification}).
\item \emph{The hypercharge.}  In \cite{DRT:2002} the fermions carry no
  Standard Model hypercharges.  Here every mode lies in a cell of
  $\Lambda^\bullet\C^5$ and carries the hypercharge of its cell, with
  the fractional part fixed by the central character of its twist.  The
  hypercharge is still not the charge of a symmetry
  (Section~\ref{cp1cp2:subsec:hypercharge-quotient}), so this is a
  partial improvement.
\item \emph{The available twists.}  Here the twists whose kernels are
  of Standard Model type are classified
  (Lemma~\ref{cp1cp2:lem:SM-twists}), so the choice of twists is made
  within a known finite list.
\end{itemize}

\paragraph{What the two constructions share.}
\begin{itemize}
\item \emph{Twists chosen by hand.}  In both, the charges of the
  components are chosen to reproduce one generation; nothing explains
  why these twists are present.
\item \emph{Coloured Higgs fields.}  In \cite{DRT:2002} the ${\rm U}(6)$
  gauge field contains off-diagonal colour triplets between quark and
  lepton blocks, tachyonic together with the doublets unless the radii
  of $\CP^1$ and $\CP^2$ satisfy an inequality, which the Einstein
  equations do not allow without further fields.  Here the coloured
  fields $T_1$, $S_3$ and $T_2$ of \eqref{cp1cp2:eq:other-scalars} are
  blocks of the same connection as $\gamma$, or sections of the same type
  as $\varsigma$, and nothing distinguishes them from the doublets.  In
  both constructions, therefore, whatever lets the doublets condense
  also lets colour break.
\item \emph{No hierarchy.}  On the compact homogeneous space of
  \cite{DRT:2002} the Yukawa couplings are fixed by the gauge coupling
  and group theory.  Here the zero modes have non-trivial radial
  profiles and the couplings are integrals that depend on them, but the
  result is still nearly universal.
\end{itemize}

\paragraph{What it does worse.}
\begin{itemize}
\item \emph{Chirality.}  In \cite{DRT:2002} a single ten-dimensional
  fermion gives a chiral spectrum directly.  Here the twelve twists give
  a generation together with its mirror, and the chirality rule of
  Section~\ref{cp1cp2:subsec:one-generation} is imposed.
\item \emph{Symmetry breaking.}  In \cite{DRT:2002} the Higgs is a
  normalisable four-dimensional field, tachyonic in the monopole
  background, and its condensation sets the electroweak scale at the
  compactification scale.  Here $\gamma$ is not square integrable and
  the term of its energy quadratic in $\gamma$ vanishes
  (Section~\ref{cp1cp2:subsec:higgs-connection}).  The absence of a
  tree-level mass decouples the two scales, which we regard as an
  advantage (Section~\ref{sec:intro-motivation}), but nothing on $K_B$
  determines the breaking, and the vacuum expectation value of $\gamma$
  is a parameter.

\item \emph{The second doublet.}  In \cite{DRT:2002} all Higgs fields
  are components of the gauge field.  Here the scalar $\varsigma$ is
  added as the Serre dual of $\gamma$; it has a gauge-field origin only in
  the lift of Remark~\ref{cp1cp2:rem:10D}, and its normalisation
  relative to $\gamma$ is a prescription.
\item \emph{Compactness.}  The internal space of \cite{DRT:2002} is
  compact, with four-dimensional gravity and a mass gap.  $K_B$ is
  non-compact, and is at best a local model of one end of a compact
  space.
\end{itemize}

\section*{Acknowledgements}
\addcontentsline{toc}{section}{Acknowledgements}

I am grateful to Guido Franchetti for collaboration on the initial
stages of this work.  Artificial intelligence, the language model
Claude Opus 5.5 (Anthropic), was used extensively in the preparation of
this paper.  This paper grew out of pre-AI era notes written by the author, which
determined the spectrum of the twisted Dirac operator on $K_B$ for the
natural twist.  The extension to general twists, the proof
of completeness of the separated ansatz, as well as the SM interpretations were derived with the help of
AI, and most of the writing was also done with the help of AI.  The author is
responsible for all the content of the paper.

\appendix

\section{Clifford algebra and chirality conventions}
\label{app:sec:clifford}

We use the following representation of \(\operatorname{Cl}(8)\):
\begin{equation}
    \Gamma^8=
    \begin{pmatrix}
       0&\mathrm{Id}\\
       \mathrm{Id}&0
    \end{pmatrix},
    \qquad
    \Gamma^i=
    \begin{pmatrix}
       0&-L_i\\
       L_i&0
    \end{pmatrix},
    \qquad i=1,\ldots,7.
    \label{main:eq:common-gamma-matrices}
\end{equation}
The real antisymmetric \(8\times8\) matrices \(L_i\) are
\begin{equation}
\begin{aligned}
    L_1&=-E_{01}+E_{27}-E_{36}+E_{45},\\
    L_2&=-E_{02}-E_{17}+E_{35}+E_{46},\\
    L_3&=-E_{03}+E_{16}-E_{25}+E_{47},\\
    L_4&=-E_{04}-E_{15}-E_{26}-E_{37},\\
    L_5&=-E_{05}+E_{14}+E_{23}-E_{67},\\
    L_6&=-E_{06}-E_{13}+E_{24}+E_{57},\\
    L_7&=-E_{07}+E_{12}+E_{34}-E_{56}.
\end{aligned}
    \label{main:eq:common-L-matrices}
\end{equation}
Here \(E_{ij}\) are the standard generators of
\(\mathfrak{so}(8)\), with \(+1\) in row \(i\), column \(j\).
These matrices obey
\begin{equation}
    L_i^T=-L_i,
    \qquad
    L_i^2=-\mathrm{Id},
    \qquad
    L_iL_j+L_jL_i=0\quad(i\ne j).
\end{equation}
The twisted Dirac operator is off-diagonal with respect to
eight-dimensional chirality:
\begin{equation}
    D^{(n)}
      =\Gamma^A\left(
          \mathcal E_A
          +\frac14\omega(\mathcal E_A)^{BC}\Gamma^B\Gamma^C
          +\im A_n(\mathcal E_A)
        \right)
      =
      \begin{pmatrix}
          0&D_-^{(n)}\\
          D_+^{(n)}&0
      \end{pmatrix}.
    \label{main:eq:common-Dirac-definition}
\end{equation}
Here $A_n$ is a real one-form, so that $\im A_n$ is the unitary
twisting connection.  Its explicit expression is given in
Section~\ref{main:sec:common-calabi-construction}.
Our ordering of the chiral spinor space is \(S_+\oplus S_-\).
Consequently,
\[
 D_+^{(n)}:S_+\longrightarrow S_-,
 \qquad
 D_-^{(n)}:S_-\longrightarrow S_+.
\]
Thus a positive-chirality zero mode means an element of
\(\ker D_+^{(n)}\), while a negative-chirality zero mode belongs to
\(\ker D_-^{(n)}\).

It is also useful to decompose each eight-component chiral spinor into
the two eigenspaces of \(L_7\).  Define
\begin{equation}
    P_\pm=\frac12(\mathrm{Id}\mp\im L_7),
    \qquad
    L_7P_\pm=\pm\im P_\pm.
    \label{main:eq:common-L7-projectors}
\end{equation}
We denote the corresponding eigenspaces by
\(E_\pm:=P_\pm S\).
Writing \(\psi=\psi_++\psi_-\), we use
\begin{align}
    \psi_+={}&
      (z,z_1,\im z_1,z_2,\im z_2,z_3,-\im z_3,-\im z),
      \nonumber\\
    \psi_-={}&
      (\tilde z,\tilde z_1,-\im\tilde z_1,
       \tilde z_2,-\im\tilde z_2,
       \tilde z_3,\im\tilde z_3,\im\tilde z).
    \label{main:eq:common-spinor-components}
\end{align}
The diagonal Clifford generators act on the four independent
components in each eigenspace as
\begin{align}
    L_{12}(z,z_1,z_2,z_3)
       &=\im(-z,-z_1,z_2,z_3),\nonumber\\
    L_{34}(z,z_1,z_2,z_3)
       &=\im(-z,z_1,-z_2,z_3),\nonumber\\
    L_{56}(z,z_1,z_2,z_3)
       &=\im(z,-z_1,-z_2,z_3),
    \label{main:eq:common-Lij-action-plus}\\
    L_{12}(\tilde z,\tilde z_1,\tilde z_2,\tilde z_3)
       &=\im(\tilde z,\tilde z_1,-\tilde z_2,-\tilde z_3),
       \nonumber\\
    L_{34}(\tilde z,\tilde z_1,\tilde z_2,\tilde z_3)
       &=\im(\tilde z,-\tilde z_1,\tilde z_2,-\tilde z_3),
       \nonumber\\
    L_{56}(\tilde z,\tilde z_1,\tilde z_2,\tilde z_3)
       &=\im(-\tilde z,\tilde z_1,\tilde z_2,-\tilde z_3).
    \label{main:eq:common-Lij-action-minus}
\end{align}
These conventions are used throughout the paper.

\section{The twisted Dirac problem on $S^2$}
\label{app:sec:s2}

We describe the twisted Dirac operator on
\[
S^2=\CP^1={\rm SU}(2)/{\rm U}(1)
\]
using a complex coordinate on the base and an equivariant lift to
${\rm SU}(2)$. This is the convention used in the main text and is deliberately
parallel to the treatment of $\CP^2={\rm SU}(3)/{\rm U}(2)$ in the following
appendices. We first solve the Dirac equation directly on $S^2$ and then
recover the same kernel from representation theory on ${\rm SU}(2)$.

\subsection{Complex coordinate and invariant forms}

Let $z$ be the standard affine coordinate on $\CP^1$ (not to be
confused with the spinor component $z$ of Appendix~\ref{app:sec:clifford}
and the main text), and parametrise
${\rm SU}(2)$ by
\[
g=h(\psi)s(z)=
\begin{pmatrix}e^{\im\psi/2}&0\\0&e^{-\im\psi/2}\end{pmatrix}
\begin{pmatrix}
(1+|z|^2)^{-1/2}&z(1+|z|^2)^{-1/2}\\
-\bar z(1+|z|^2)^{-1/2}&(1+|z|^2)^{-1/2}
\end{pmatrix}.
\]
Here $\psi$ is the coordinate along the ${\rm U}(1)$ fibre and $s(z)$ is a
local section. The right-invariant Maurer--Cartan form is
\[
dg\,g^{-1}=
\begin{pmatrix}
\im\alpha&\sigma\\
-\bar\sigma&-\im\alpha
\end{pmatrix},
\]
where
\[
\alpha=\frac12d\psi+a,\qquad
\sigma=\frac{e^{\im\psi}dz}{1+|z|^2},\qquad
a=\frac{\bar z\,dz-z\,d\bar z}{2\im(1+|z|^2)}.
\]
Although this appendix concerns $S^2$ in isolation, we write
\[
\sigma=\theta^5+\im\theta^6.
\]
This anticipates the product base $\CP^2\times\CP^1$ in the main text, where
$\theta^1,\ldots,\theta^4$ are the coframe on $\CP^2$ and
$\theta^5,\theta^6$ are the coframe on $\CP^1$. The Maurer--Cartan equations
are
\[
d\theta^5=-2\alpha\wedge\theta^6,\qquad
d\theta^6=2\alpha\wedge\theta^5,\qquad
d\alpha=2\theta^5\wedge\theta^6.
\]

On the section $\psi=0$,
\[
\theta^5+\im\theta^6=\frac{dz}{1+|z|^2},
\qquad
ds^2=(\theta^5)^2+(\theta^6)^2
=\frac{dz\,d\bar z}{(1+|z|^2)^2}.
\]
The dual vector fields on the base are
\[
\hat Y^1=(1+|z|^2)(\partial_z+\partial_{\bar z}),\qquad
\hat Y^2=\im(1+|z|^2)(\partial_z-\partial_{\bar z}),
\]
and the spin connection is $w^{56}=2a$.

\subsection{Direct determination of the zero modes}

Choose
\[
\gamma^5=
\begin{pmatrix}0&1\\1&0\end{pmatrix},
\qquad
\gamma^6=
\begin{pmatrix}0&-\im\\ \im&0\end{pmatrix},
\qquad
\gamma^{56}=\im
\begin{pmatrix}1&0\\0&-1\end{pmatrix}.
\]
We write
\[
\Psi=\begin{pmatrix}\Psi^+\\ \Psi^-\end{pmatrix},
\qquad
\gamma^{56}\Psi^\pm=\pm\im\Psi^\pm.
\]
For a twist of charge $n$, the covariant derivative contains $2\im n a$.
Thus
\[
D=\gamma^I(\hat Y_I)^\mu
\left(\partial_\mu+\frac12w^{56}_\mu\gamma^{56}
+2\im n a_\mu\right)
=\begin{pmatrix}0&D_-\\D_+&0\end{pmatrix},
\]
with
\begin{align}
D_-&=2\left((1+|z|^2)\partial_z+
\left(n-\frac12\right)\bar z\right),\label{direct-D-minus-s2}\\
D_+&=2\left((1+|z|^2)\partial_{\bar z}-
\left(n+\frac12\right)z\right).\label{direct-D-plus-s2}
\end{align}

The equation $D_-\Psi^-=0$ has the local solution
\[
\Psi^-=(1+|z|^2)^{-(n-1/2)}f(\bar z),
\]
where $f$ is antiholomorphic. It extends smoothly across the second affine
chart precisely when $n\geq\frac12$ and $f$ is a polynomial of degree at most
$2n-1$:
\begin{equation}\label{direct-positive-s2}
\Psi^-=(1+|z|^2)^{-(n-1/2)}
\sum_{r=0}^{2n-1}c_r\bar z^r .
\end{equation}
There are therefore $2n$ zero modes for positive $n$.

Similarly, $D_+\Psi^+=0$ gives
\[
\Psi^+=(1+|z|^2)^{n+1/2}g(z).
\]
For $n\leq-\frac12$, smooth extension requires $g$ to be a polynomial of
degree at most $-2n-1$:
\begin{equation}\label{direct-negative-s2}
\Psi^+=(1+|z|^2)^{n+1/2}
\sum_{r=0}^{-2n-1}d_r z^r .
\end{equation}
This gives $-2n$ zero modes for negative $n$. Hence, for either sign,
\[
\dim\ker D=2|n|,
\]
and all zero modes have the same chirality. Notice that the chirality
assignment here is tied to the oriented complex coframe
$\theta^5+\im\theta^6$; this is the convention retained in the
eight-dimensional calculations.

\subsection{Equivariant lift to ${\rm SU}(2)$}

We now derive the same result without solving differential equations on the
base. Let $Y^1,Y^2,Y^3$ be the vector fields dual to
$\theta^5,\theta^6,\alpha$. Explicitly,
\begin{align}
Y^1={}&e^{-\im\psi}(1+|z|^2)\partial_z
+e^{\im\psi}(1+|z|^2)\partial_{\bar z}
-\im(e^{\im\psi}z-e^{-\im\psi}\bar z)\partial_\psi,\nonumber\\
Y^2={}&\im e^{-\im\psi}(1+|z|^2)\partial_z
-\im e^{\im\psi}(1+|z|^2)\partial_{\bar z}
-(e^{\im\psi}z+e^{-\im\psi}\bar z)\partial_\psi,\nonumber\\
Y^3={}&2\partial_\psi .
\end{align}
They satisfy
\[
[Y^3,Y^1]=-2Y^2,\qquad
[Y^3,Y^2]=2Y^1,\qquad
[Y^1,Y^2]=-2Y^3.
\]
In exact parallel with the conventions used below for ${\rm SU}(3)$, define
\begin{equation}\label{su2-generators}
H=\im Y^3,\qquad
F=-Y^1+\im Y^2,\qquad
E=Y^1+\im Y^2.
\end{equation}
Then
\[
[H,F]=2F,\qquad [H,E]=-2E,\qquad [F,E]=4H.
\]
Thus $F$ raises the $H$-weight and $E$ lowers it. Since the $Y^i$ are
anti-Hermitian,
\[
F^\dagger=E.
\]

The horizontal Dirac operator on ${\rm SU}(2)$ is
\[
D_{\rm hor}=\gamma^5Y^1+\gamma^6Y^2
=\begin{pmatrix}0&-F\\E&0\end{pmatrix}.
\]
On the section $\psi=0$ its off-diagonal entries are
\begin{align}
(D_{\rm hor})_-&=
2(1+|z|^2)\partial_z+2\im\bar z\,\partial_\psi,\nonumber\\
(D_{\rm hor})_+&=
2(1+|z|^2)\partial_{\bar z}-2\im z\,\partial_\psi.
\label{horizontal-su2}
\end{align}
Spinors on the base are not arbitrary functions on ${\rm SU}(2)$: they obey
equivariance conditions along the ${\rm U}(1)$ fibre. Since
\[
\frac12(2\alpha)\gamma^{56}+2\im n\alpha
=2\im\alpha\left(n+\frac12\sigma_3\right),
\]
these conditions are
\begin{equation}\label{equiv-s2}
H\Psi^-=2\left(n-\frac12\right)\Psi^-,
\qquad
H\Psi^+=2\left(n+\frac12\right)\Psi^+.
\end{equation}
Substitution into the horizontal operator reproduces
(\ref{direct-D-minus-s2}) and (\ref{direct-D-plus-s2}). This can also be seen
directly by separating the horizontal and vertical parts:
\begin{equation}\label{Y-full}
Y^1=\hat Y^1+\frac{z-\bar z}{2\im}Y^3,\qquad
Y^2=\hat Y^2-\frac{z+\bar z}{2}Y^3.
\end{equation}

\subsection{Zero modes from representation theory}

Let $t^j_{m',m}(g)$ denote a matrix element of the spin-$j$ irreducible
representation of ${\rm SU}(2)$, normalized so that
\[
Ht^j_{m',m}=2m't^j_{m',m}.
\]
The second index $m=-j,-j+1,\ldots,j$ accounts for the multiplicity of a fixed
left weight. The equivariance conditions (\ref{equiv-s2}) fix
\[
m'_-=n-\frac12,\qquad m'_+=n+\frac12.
\]
The zero-mode equations are simply
\[
F\Psi^-=0,\qquad E\Psi^+=0.
\]

For $n\geq\frac12$, the first equation requires the fixed weight
$m'_-=n-\frac12$ to be the highest weight. Thus
\[
j=n-\frac12,\qquad
\Psi^-=\sum_{m=-j}^{j}c_m\,t^j_{j,m}(g).
\]
This space has dimension $2j+1=2n$. For $n\leq-\frac12$, the second equation
requires $m'_+=n+\frac12$ to be the lowest weight. Hence
\[
j=-n-\frac12,\qquad
\Psi^+=\sum_{m=-j}^{j}d_m\,t^j_{-j,m}(g),
\]
and its dimension is $2j+1=-2n$.

Restricting these extremal matrix elements to the section $g=s(z)$ produces a
common factor $(1+|z|^2)^{-j}$ multiplying, respectively, the
antiholomorphic or holomorphic monomials of degrees $0,\ldots,2j$. They are
therefore exactly the modes (\ref{direct-positive-s2}) and
(\ref{direct-negative-s2}). The direct and equivariant calculations give the
same kernel, but the latter obtains it from the two algebraic inputs of fixed
fibre weight and an extremal-weight condition. This is the method that
generalises to $\CP^2$ and is used throughout the main text.

\section{$\operatorname{SU}(3)$ conventions and representation theory}
\label{app:sec:su3}

Let $Y=dg\,g^{-1}$ be the right-invariant Maurer--Cartan form on
$\operatorname{SU}(3)$, parametrised as in \eqref{main:Y}, with
$Q=\alpha_1+\alpha_2$, $\lambda=\alpha_1-\alpha_2$ and the
Maurer--Cartan equations \eqref{main:MC-1}--\eqref{main:MC-2} of
Section~\ref{main:subsec:base}.

Following the conventions used in the body of the paper, we introduce real
one-forms by
\[
\mu=\theta^1+\im\theta^2,\qquad
\nu=\theta^3+\im\theta^4,\qquad
\Sigma=\Sigma^1+\im\Sigma^2.
\]
Thus $\theta^{1,2,3,4}$ are the horizontal coframe on
$\CP^2={\rm SU}(3)/{\rm U}(2)$, while $\Sigma^{1,2},\lambda,Q$ are vertical.
In particular,
\[
ds^2_{\CP^2}=\sum_{a=1}^4(\theta^a)^2.
\]
The associated Fubini--Study K\"ahler form, with the normalisation used
throughout the paper, is
\begin{equation}
 \omega_{\CP^2}
   =2(\theta^1\wedge\theta^2+\theta^3\wedge\theta^4)
   =\frac12d(Q+\lambda),
 \qquad
 \left[\frac{\omega_{\CP^2}}{2\pi}\right]
   =c_1\bigl(\mathcal O(1)\bigr).
 \label{app:eq:cp2-Kahler-form}
\end{equation}
Here $\mathcal O(1)$ is the hyperplane line bundle, dual to the
tautological bundle $\mathcal O(-1)$, and its first Chern class is the
positive generator of $H^2(\CP^2,\mathbb Z)$.

\subsection{Dual vector fields}

We denote by $X^{1},\ldots,X^{8}$ the invariant vector fields dual to
$\theta^1,\ldots,\theta^4,\Sigma^1,\Sigma^2,\lambda,Q$, respectively:
\begin{equation}
\begin{gathered}
X^1 \leftrightarrow \theta^1, \qquad X^2 \leftrightarrow \theta^2,
\qquad X^3 \leftrightarrow \theta^3, \qquad X^4 \leftrightarrow \theta^4, \\
X^5 \leftrightarrow \Sigma^1, \qquad X^6 \leftrightarrow \Sigma^2,
\qquad X^7 \leftrightarrow \lambda, \qquad X^8 \leftrightarrow Q.
\end{gathered}
\end{equation}

From \eqref{main:MC-1} and \eqref{main:MC-2}, taking the real and imaginary parts we get
\begin{equation}
\begin{gathered}
d\theta^1 = - \frac{3Q+\lambda}{2} \wedge \theta^2 + \theta^3 \wedge \Sigma^1 - \theta^4 \wedge \Sigma^2, \qquad
d\theta^2 =   \frac{3Q+\lambda}{2}   \wedge \theta^1 + \theta^3 \wedge \Sigma^2 + \theta^4 \wedge \Sigma^1, \\
d\theta^3 = -  \lambda \wedge \theta^4 - \theta^1 \wedge \Sigma^1 - \theta^2 \wedge \Sigma^2, \qquad
d\theta^4 =   \lambda \wedge \theta^3 + \theta^1 \wedge \Sigma^2 - \theta^2 \wedge \Sigma^1, \\
d\Sigma^1 = -  \frac{3Q-\lambda}{2} \wedge \Sigma^2 - \theta^3 \wedge \theta^1 - \theta^4 \wedge \theta^2, \qquad
d\Sigma^2 =   \frac{3Q-\lambda}{2}  \wedge \Sigma^1 - \theta^3 \wedge \theta^2 + \theta^4 \wedge \theta^1, \\
d\lambda = 4 \theta^3\wedge \theta^4 + 2 \theta^1\wedge \theta^2 - 2\Sigma^1\wedge \Sigma^2, \qquad dQ = 2 \theta^1\wedge \theta^2 + 2\Sigma^1\wedge \Sigma^2.
\end{gathered}
\end{equation}
We then use the standard formula
\begin{equation}
d\theta(X,Y) = X(\theta(Y)) - Y(\theta(X)) - \theta([X,Y])
\end{equation}
to compute the commutators of the dual vector fields. They read
\begin{align}
[X^1, X^5] = [X^2,X^6]=[X^7,X^4]=X^3, \quad -[X^1,X^6]=[X^2,X^5]&=-[X^7,X^3]=X^4
\\ \nonumber
-[X^3,X^5]=[X^4,X^6]=2 [X^7,X^2] = \frac{2}{3} [X^8,X^2]&= X^1, \\ \nonumber
 -[X^3,X^6]=-[X^4,X^5]=-2[X^7,X^1]=-\frac{2}{3}[X^8,X^1]&= X^2, \\ \nonumber
[X^3,X^1]=[X^4,X^2]=-2[X^7,X^6]=\frac{2}{3} [X^8,X^6]&=X^5, \\ \nonumber
 [X^3,X^2]=-[X^4,X^1]=2[X^7,X^5]=-\frac{2}{3} [X^8,X^5]&=X^6,
\\ \nonumber
-(1/2)[X^1,X^2]= X^7 + X^8, \qquad (1/2)[X^5,X^6]=X^7 - X^8,  \qquad &-(1/4)[X^3,X^4] =X^7.
\end{align}

\subsection{Root operators}

We now change the basis to bring the Lie algebra into the standard
$\mathfrak{su}(3)$ form.  The Cartan generators are
\begin{equation}\label{cartan}
H_1:=\im X^7,
\qquad
H_2:=\frac{\im}{\sqrt3}X^8,
\end{equation}
normalised so that all roots have the same length, and the positive-
and negative-root operators are
\begin{equation}
\begin{aligned}
F_1&:=-X^3+\im X^4,&\qquad E_1&:=X^3+\im X^4,\\
F_2&:=-X^5+\im X^6,& E_2&:=X^5+\im X^6,\\
F_{12}&:=-X^1+\im X^2,& E_{12}&:=X^1+\im X^2.
\end{aligned}
\label{app:eq:su3-root-operators}
\end{equation}
Because the $X^a$ are anti-Hermitian, $F_A^\dagger=E_A$.  The subscripts
follow the Dirac-operator calculation: $F_1$ is built from the
horizontal pair $X^{3,4}$, and $F_2$ from the vertical pair $X^{5,6}$.
The commutators that follow from those of the $X^a$ are collected in
Table~\ref{tab:su3-commutators}.  In particular
$[H_i,F_\alpha]=\alpha_iF_\alpha$ with the positive roots
\begin{equation}\label{roots}
\alpha_1 = (1,0), \qquad \alpha_2=\Bigl(-\frac{1}{2}, \frac{\sqrt{3}}{2}\Bigr), \qquad
\alpha_{12}=\alpha_1+\alpha_2 = \Bigl(\frac{1}{2}, \frac{\sqrt{3}}{2}\Bigr)
\end{equation}
of the hexagonal $A_2$ root system, carried by $F_1$, $F_2$ and $F_{12}$;
$E_\alpha$ carries $-\alpha$.

\begin{table}[H]
\centering
\renewcommand{\arraystretch}{1.3}
\begin{tabular}{c|ccc}
$[F_A,E_B]$ & $E_1$ & $E_2$ & $E_{12}$\\ \hline
$F_1$ & $8H_1$ & $0$ & $-2E_2$\\
$F_2$ & $0$ & $-4H_1+4\sqrt3H_2$ & $2E_1$\\
$F_{12}$ & $-2F_2$ & $2F_1$ & $4H_1+4\sqrt3H_2$
\end{tabular}
\qquad
\begin{tabular}{c|cc}
$F_A$ & $[H_1,F_A]$ & $[H_2,F_A]$\\ \hline
$F_1$ & $F_1$ & $0$\\
$F_2$ & $-\frac12F_2$ & $\frac{\sqrt3}2F_2$\\
$F_{12}$ & $\frac12F_{12}$ & $\frac{\sqrt3}2F_{12}$
\end{tabular}
\caption{Commutators of the root operators of $\mathfrak{su}(3)$ in the
normalisation \eqref{cartan}--\eqref{app:eq:su3-root-operators}, which is
the one used in the Dirac-operator calculations.  In addition
$[F_1,F_2]=2F_{12}$ and $[F_1,F_{12}]=[F_2,F_{12}]=0$.  The commutators
among the $E_A$ follow by Hermitian conjugation:
$[E_1,E_2]=-2E_{12}$, $[E_1,E_{12}]=[E_2,E_{12}]=0$, and
$[H_i,E_\alpha]=-\alpha_iE_\alpha$.}
\label{tab:su3-commutators}
\end{table}

\subsection{Weights}

A state $v$ with $H_1v=\mu_1v$, $H_2v=\mu_2v$ has coordinates
$(\mu_1,\mu_2)$ in the orthonormal Cartan basis; $F_\alpha$ maps the
weight $\mu$ to $\mu+\alpha$ and $E_\alpha$ to $\mu-\alpha$.  We label
weights by their Dynkin labels $(a,b)$ with respect to the fundamental
weights $\omega_1=(\frac12,\frac1{2\sqrt3})$ and
$\omega_2=(0,\frac1{\sqrt3})$, so that the Cartan eigenvalues are
\begin{equation}
\mu_1=\frac a2,
\qquad
\mu_2=\frac{a+2b}{2\sqrt3},
\label{app:eq:su3-dynkin-cartan}
\end{equation}
and the raising operators act as
\begin{equation}
F_1:(a,b)\mapsto (a+2, b-1), \qquad F_2: (a,b)\mapsto (a-1, b+2), \qquad
F_{12} :(a,b) \mapsto (a+1, b+1).
\end{equation}
The irreducible representation $V_{(p,q)}$ has highest weight $(p,q)$,
$p,q\geq0$; its highest-weight vector is annihilated by
$F_1,F_2,F_{12}$, and the representation is generated from it by
$E_1,E_2,E_{12}$.  Thus $V_{(1,0)}=\mathbf3$ and $V_{(0,1)}=\overline{\mathbf3}$.

\subsection{Extremal-weight lookup}
\label{app:subsec:su3-extremal-lookup}

Let \(V_{(p,q)}\) be the irreducible \(SU(3)\) representation with
highest weight \(\Lambda=(p,q)\).  In the conventions of this appendix,
\(F_1,F_2,F_{12}\) are the positive-root operators and
\(E_1,E_2,E_{12}\) are their Hermitian conjugates and lower weights.
For an extremal vector of weight \(w\Lambda\), the criterion is
\[
 w^{-1}\alpha>0\ \Longrightarrow\ F_\alpha v=0,
 \qquad
 w^{-1}\alpha<0\ \Longrightarrow\ E_\alpha v=0.
\]
Using
\[
 s_1(a,b)=(-a,a+b),
 \qquad
 s_2(a,b)=(a+b,-b),
\]
one obtains the following complete lookup table for the annihilation
patterns used in the main text:
\begin{equation}
\begin{array}{c|c|c}
\text{annihilation conditions}
 &\text{extremal weight }(a,b)&\text{Weyl element}\\ \hline
F_1v=E_2v=E_{12}v=0
 &(q,-p-q)&s_2s_1\\
F_2v=E_1v=E_{12}v=0
 &(-p-q,p)&s_1s_2\\
E_1v=F_2v=F_{12}v=0
 &(-p,p+q)&s_1\\
E_2v=F_1v=F_{12}v=0
 &(p+q,-q)&s_2\\
F_1v=F_2v=F_{12}v=0
 &(p,q)&1\\
E_1v=E_2v=E_{12}v=0
 &(-q,-p)&w_0\\ \hline
E_1v=E_2v=F_{12}v=0
 &\text{none unless }(p,q)=(0,0)&--\\
F_1v=F_2v=E_{12}v=0
 &\text{none unless }(p,q)=(0,0)&--
\end{array}
\label{app:eq:su3-extremal-lookup}
\end{equation}
The longest Weyl element is
\begin{equation}
 w_0=s_1s_2s_1=s_2s_1s_2,
 \qquad
 w_0(a,b)=(-b,-a),
 \qquad
 w_0^2=1.
\end{equation}
In particular, $w_0(p,q)=(-q,-p)$, as in the sixth row of
\eqref{app:eq:su3-extremal-lookup}.  The last two patterns are
impossible for a nontrivial extremal vector because the required signs
of \(w^{-1}\alpha_1,w^{-1}\alpha_2\) are incompatible with the sign
required for
\(w^{-1}(\alpha_1+\alpha_2)\).  In the trivial representation all root
operators vanish; when this case occurs in the main text, the remaining
coupled radial equations must still be analysed separately.

\section{Coordinate and equivariant Dirac operators on \(\CP^2\)}
\label{app:sec:cp2-coordinate-equivariant}

This appendix gives an explicit check of the equivariant method used in
the main text.  The same twisted Dirac problem on
\(\CP^2=\mathrm{SU}(3)/\mathrm{U}(2)\) will be described in two ways.
First, choosing a local coset representative produces the ordinary
coordinate Dirac operator on \(\CP^2\), including its spin connection.
Second, retaining the full group \(\mathrm{SU}(3)\) gives a much simpler
horizontal operator written in terms of root generators, supplemented
by equivariance under the vertical \(\mathrm{U}(2)\).  We then verify
explicitly that the two operators agree on equivariant spinors and that
they give the same zero modes.

\subsection{Coordinates on \(\mathrm{SU}(3)\) adapted to \(\CP^2\)}

We begin with a parametrisation that separates the coset coordinates
from the \(\mathrm{U}(2)\) fibre coordinates.  Besides supplying the
local coframe on \(\CP^2\), it makes the vertical vector fields entering
the equivariance conditions explicit.

Let 
\[
z= (z_1, z_2) , \qquad z_{1,2}\in \C
\]
be a 2-component row of complex coordinates (not to be confused with
the spinor components $z_1,z_2$ of Appendix~\ref{app:sec:clifford}),
and define
\begin{equation}\label{s-z}
s(z) = \left(\begin{array}{cc} \rho^{-1} & \rho^{-1} z \\ - \rho^{-1} z^\dagger & \mathrm{Id}_2 - \frac{z^\dagger z}{\rho(\rho+1)} \end{array}\right),
\end{equation}
where 
\[
\rho = \sqrt{1+|z_1|^2+|z_2|^2}.
\]
This gives a parametrisation of the ${\rm SU}(3)/{\rm U}(2)= \CP^2$ coset. 

We now parametrise the rest of ${\rm SU}(3)$. Choose
\[
h(U) = \left( \begin{array}{cc} ({\rm det}U)^{-1} & 0 \\ 0 & U\end{array}\right), \qquad U = e^{\im q} S,
\]
with $S\in {\rm SU}(2)$ being parametrised as
\[
S= \left( \begin{array}{cc} e^{\im \eta/2} & 0 \\ 0 & e^{-\im \eta/2}\end{array}\right) \left( \begin{array}{cc} \rho_3^{-1}  & \rho_3^{-1} z_3 \\ -\rho_3^{-1} \bar{z}_3 &  \rho_3^{-1} \end{array}\right), \qquad \rho_3= \sqrt{1+|z_3|^2}.
\]
The final parametrisation is
\[
g= h(U) s(z).
\]

Let us understand the role of the two ${\rm U}(1)$ subgroups here. Setting $z_{1,2,3}=0$ we have
\[
g = \left( \begin{array}{ccc} e^{-2\im q} & 0 & 0 \\ 0 & e^{\im q + \im \eta/2} & 0 \\ 0 & 0 & e^{\im q - \im \eta/2}\end{array}\right).
\]
With $Y=dg g^{-1}$ and $Y$ of the form \eqref{main:Y}, this gives
\[
\alpha_1 = - 2 dq, \qquad \alpha_2 = dq + \frac12 d\eta.
\]
This means that
\[
Q=\alpha_1 +\alpha_2 = \frac12 d\eta- dq, \qquad \lambda= \alpha_1 - \alpha_2 = -\frac12 d\eta- 3dq.
\]
Thus, if we define
\[
q= - \frac{\chi+\xi}{4}, \qquad \eta = \frac{3\xi-\chi}{2}, 
\]
then
\[
Q= d\xi, \qquad \lambda = d\chi.
\]
This means that the final parametrisation of $h$ is
\[
h = \left( \begin{array}{ccc} e^{\im (\xi+\chi)/2} & 0 & 0 \\ 0 & \frac{1}{\rho_3} e^{\im (\xi-\chi)/2}  & \frac{z_3}{\rho_3}e^{\im (\xi-\chi)/2}  \\ 0 & -\frac{\bar{z}_3}{\rho_3} e^{- \im \xi}  &  \frac{1}{\rho_3}  e^{- \im \xi} \end{array}\right).
\]

We now compute 
\begin{equation}\label{Y-tilde}
Y = ds s^{-1} = \left( \begin{array}{ccc} \im \tilde{\alpha}_1 & \tilde{\nu} & \tilde{\mu} \\ -\bar{\tilde{\nu}} & \im \tilde{\alpha}_2 & \tilde{\Sigma}
\\ -\bar{\tilde{\mu}} & -\bar{\tilde{\Sigma}} & - \im (\tilde{\alpha}_1 +\tilde{\alpha}_2) \end{array}\right).
\end{equation}
We get
\begin{align}\label{tilded-forms}
\tilde{\alpha}_1 = \frac{ \bar{z}_1 dz_1 + \bar{z}_2 dz_2- z_1 d\bar{z}_1 - z_2 d\bar{z}_2}{2\im \rho^2}, \\ \nonumber
\tilde{\alpha}_2 = \frac{z_1 d\bar{z}_1 - \bar{z}_1 dz_1}{\im \rho(1+\rho)} + \frac{|z_1|^2}{(1+\rho)^2} \tilde{\alpha}_1, \\ \nonumber
\tilde{\nu} = \frac{(1+\rho) dz_1 + \bar{z}_2 (z_2 dz_1 - z_1 dz_2)}{\rho^2(1+\rho)}, \\ \nonumber
\tilde{\mu} = \frac{(1+\rho) dz_2 - \bar{z}_1 (z_2 dz_1 - z_1 dz_2)}{\rho^2(1+\rho)}, \\ \nonumber
\tilde{\Sigma} =   \frac{\bar{z}_1 z_2 }{(1+\rho)^2} \im \alpha_1+ \frac{z_2 d\bar{z}_1 - \bar{z}_1 dz_2}{\rho(1+\rho)}.
\end{align}

We also need to compute $dh h^{-1}$. This gives
\[
dh h^{-1} = \left( \begin{array}{ccc} \frac{\im}{2}(d\xi+ d\chi) & 0 & 0 \\ 0 & \frac{\im}{2}(d\xi- d\chi) + \im\tilde{\alpha}_3 & e^{\im(3\xi- \chi)/2} \frac{dz_3}{1+|z_3|^2}
\\ 0 & -e^{-\im(3\xi- \chi)/2} \frac{d\bar{z}_3}{1+|z_3|^2} & - \im d\xi -  \im\tilde{\alpha}_3 \end{array}\right),
\]
where we introduced
\[
\tilde{\alpha}_3 = \frac{\bar{z}_3 dz_3 - z_3 d\bar{z}_3}{2\im (1+|z_3|^2)}.
\]

The complete 1-forms are computed as
\[
Y = dh h^{-1} + h \, ds s^{-1} \, h^{-1},
\]
and are given by
\begin{align}\label{coframe-su3}
\alpha_1 = \frac{1}{2}(d\xi+ d\chi)+ \tilde{\alpha}_1, \quad \alpha_2 = \frac{1}{2}(d\xi- d\chi) + \tilde{\alpha}_3  + \frac{\bar{z}_3 \tilde{\Sigma} - z_3 \bar{\tilde{\Sigma}}}{\im (1+|z_3|^2)} + \frac{\tilde{\alpha}_2 - |z_3|^2(\tilde{\alpha}_1+\tilde{\alpha}_2)}{(1+|z_3|^2)}, \\ \nonumber
\nu = e^{\im \chi} \frac{\tilde{\nu} + \bar{z}_3 \tilde{\mu}}{\rho_3}, \quad \mu = e^{\im(3\xi + \chi)/2} \frac{\tilde{\mu} - z_3 \tilde{\nu}}{\rho_3}, \\ \nonumber
\Sigma =e^{\im(3\xi- \chi)/2} \frac{dz_3}{1+|z_3|^2} + e^{\im(3\xi- \chi)/2} \frac{ \tilde{\Sigma} + z_3^2 \bar{\tilde{\Sigma}} - \im z_3 (\tilde{\alpha}_1 + 2\tilde{\alpha}_2)}{1+|z_3|^2}.
\end{align}

\subsection{Direct computation of the twisted Dirac on $\CP^2$}

We first work entirely in the local complex coordinates
\(z_1,z_2\).  This produces the coordinate form of the twisted Dirac
operator against which the equivariant construction will be checked.

For the twisted Dirac operator on $\CP^2$, we adopt the similar strategy as to one we used on $S^2=\CP^1$. We can parametrise $\CP^2={\rm SU}(3)/{\rm U}(2)$ explicitly using the complex coordinates $z_1,z_2$, and the coset representative $s(z)$ as in (\ref{s-z}). Introducing $Y=ds s^{-1}$ and writing it as (\ref{Y-tilde}), we get the complex 1-forms $\nu,\mu$, as well as the 1-forms $\alpha_1, \alpha_2, \Sigma$ that are components of the ${\rm U}(2)$ connection on $\CP^2$. These satisfy the following Maurer-Cartan equations
\[
d\nu = \im (\alpha_1-\alpha_2) \wedge \nu - \mu \wedge \bar{\Sigma}, \quad d \mu = \im ( 2\alpha_1 + \alpha_2)\wedge \mu + \nu \wedge \Sigma.
\]
Writing $\nu=\nu_1+\im\nu_2, \mu=\mu_1 + \im \mu_2, \Sigma=\Sigma_1+\im \Sigma_2$, and numbering the co-frame on $\CP^2$ as
\[
\mu_1 = e^1, \quad \mu_2 = e^2, \quad \nu_1 = e^3, \quad \nu_2 = e^4,
\]
The components of the spin connection are 
\begin{align}
w^{12}= (2\alpha_1+\alpha_2), \quad w^{13} = \Sigma_1, \quad w^{14}= - \Sigma_2, \\ \nonumber
w^{23}= \Sigma_2, \quad w^{24} = \Sigma_1, \quad w^{34}= \alpha_1-\alpha_2.
\end{align}
This gives
\begin{align}\label{twisting-form}
\frac{1}{4} w^{IJ} \gamma_I \gamma_J +\im n \alpha_1 
= \frac{Q}{4} (3\gamma_{12} +2\im n) + \frac{\lambda}{4} (\gamma_{12} +2 \gamma_{34}+2\im n)
+ \frac{\Sigma_1}{2} (\gamma_{13}+\gamma_{24}) + \frac{\Sigma_2}{2}( \gamma_{23}-\gamma_{14}),
\end{align}
where we rewrote the result in the form that will be convenient later. 
We will use the following basis of $\gamma$-matrices
\[
\gamma^4 = \left( \begin{array}{cc} 0 & \mathrm{Id} \\ \mathrm{Id} & 0 \end{array}\right), \quad  \gamma^i = \left( \begin{array}{cc} 0 & \im \sigma^i \\ -\im \sigma^i & 0 \end{array}\right).
\]

Now, we form the twisted Dirac operator on $\CP^2$
\begin{equation}\label{dir-cp2}
\tilde{D}= \gamma^I \hat{X}_I^\mu ( \partial_\mu + \frac{1}{4}\sum_{JK} \omega_\mu{}^{JK} \gamma_J \gamma_K + \im n (\alpha_1)_\mu).
\end{equation}
Computing this using the symbolic manipulation we get
\[
\tilde{D}=\begin{pmatrix}
0&\tilde{D}_-\\
\tilde{D}_+&0
\end{pmatrix}, 
\]
with
\begin{align}
\tilde{D}_- = \frac{1}{\im} \begin{pmatrix}
- \hat{X}^3+\im \hat{X}^4 - (n-\frac32 + \frac{\rho-1}{\rho+1}) \bar{z}_1 & -\hat{X}^1 + \im \hat{X}^2 - (n-\frac32 + \frac{\rho-1}{\rho+1})  \bar{z}_2 \\
-\hat{X}^1 - \im \hat{X}^2 + (n+\frac32 - \frac{\rho-1}{\rho+1})  z_2  &  \hat{X}^3+\im \hat{X}^4 - (n+\frac32 - \frac{\rho-1}{\rho+1})  z_1
\end{pmatrix}, \\ \nonumber
\tilde{D}_+ = \frac{1}{\im} \begin{pmatrix}
 \hat{X}^3+\im \hat{X}^4 - (n+\frac32) z_1 & \hat{X}^1 - \im \hat{X}^2 + (n-\frac32) \bar{z}_2 \\
\hat{X}^1 + \im \hat{X}^2 - (n+\frac32) z_2  &  -\hat{X}^3+\im \hat{X}^4 - (n-\frac32) \bar{z}_1
\end{pmatrix}.
\end{align}
The expected shift $n\pm 3/2$ is manifest, but the $\tilde{D}_-$ operator also has terms $(\rho-1)/(\rho+1)$. 

\subsection{Computation of the horizontal Dirac operator}

We now convert the problem of finding the Dirac zero modes on $\CP^2$ into the problem of analysing the horizontal Dirac operator on ${\rm SU}(3)$ with an equivariance condition along the fibre imposed. 

In this appendix the horizontal vector fields are $X^{1,2,5,6}$ and the
vertical ones $X^{3,4}$, i.e.\ the labels $3,4$ and $5,6$ of
Appendix~\ref{app:sec:su3} are exchanged; the root operators are those
of \eqref{app:eq:su3-root-operators}.
The horizontal Dirac operator on ${\rm SU}(3)$ is given by the same expression as (\ref{dir-cp2}), but with now all vector fields and 1-forms being those of ${\rm SU}(3)$, and $X^I, I=1,2,5,6$ still being the dual vector fields to the co-frames $\mu_{1,2}, \nu_{1,2}$. The first point to be made is that the spin connection 1-forms $\omega^{IJ}$ only have components along the 1-forms $\alpha_{1,2}, \Sigma,\bar{\Sigma}$. But these are orthogonal to the vector fields $X^{1,2,5,6}$. Thus, the horizontal Dirac operator on ${\rm SU}(3)$ is very simple. Using
\[
X_1= \frac{1}{2}(E_{12}-F_{12}), \quad X_2= \frac{1}{2\im}(E_{12}+F_{12}), \quad X_5 = \frac{1}{2}(E_1-F_1), \quad X_6 = \frac{1}{2\im}(E_1+F_1),
\]
we have
\begin{align}\label{D-cp2-hor}
D= \gamma^1 X_1 + \gamma^2 X_2 + \gamma^3 X_5 +\gamma^4 X_6 = \\ \nonumber
\frac{1}{2}(\gamma^1-\im \gamma^2)E_{12} -  \frac{1}{2}(\gamma^1+\im \gamma^2)F_{12} +
 \frac{1}{2}(\gamma^3-\im \gamma^4)E_1-  \frac{1}{2}(\gamma^3+\im \gamma^4)F_1.
\end{align}
Thus, 
\[
D=\begin{pmatrix}
0&D_-\\
D_+&0
\end{pmatrix}, 
\]
with
\begin{equation}\label{Dpm-horizontal}
D_- = \frac{1}{\im} \begin{pmatrix}
F_1 & F_{12}\\
-E_{12} & E_1
\end{pmatrix}, \qquad D_+ = \frac{1}{\im} \begin{pmatrix}
E_1 & -F_{12}\\
E_{12} & F_1
\end{pmatrix}.
\end{equation}

It is a useful exercise to compute this Dirac operator explicitly. The arising operator is quite involved, but if we evaluate it on the zero section $z_3=\chi=\xi=0$, things simplify. Simplification is further achieved by replacing the partial derivatives with respect to $z_1, z_2, \bar{z}_1, \bar{z}_2$ in terms of vector fields $\hat{X}^{1,2,3,4}$ that form the frame for $\CP^2$. Further, partial derivatives with respect to $\chi,\xi, z_3, \bar{z}_3$ can be replaced by the vector fields $X^7,X^8$, and
\[
\frac{\partial}{\partial z_3} =  \frac{1}{2} (X^3-\im X^4) = -\frac{1}{2}F_2, \qquad \frac{\partial}{\partial \bar{z}_3} =  \frac{1}{2} (X^3+\im X^4) = \frac{1}{2}E_2.
\]
With these substitutions each of the vector fields $X^{1,2,5,6}$
becomes the corresponding frame field $\hat X^{1,2,3,4}$ of $\CP^2$ plus a
combination of the vertical fields $X^7,X^8,E_2,F_2$, with coefficients
that are functions of $z_1,z_2$. For the root operators $F_1, E_1, F_{12}, E_{12}$ the result is
\begin{align}\label{FE-operators}
F_1 = - \hat{X}^3 +\im \hat{X}^4 - 2\im X^7 \bar{z}_1 + \frac{1}{2} E_2 \bar{z}_2 + 2\im \bar{z}_1 (X^7-X^8) \frac{|z_2|^2}{2(\rho+1)^2} + \frac{z_2}{2(\rho+1)^2}(\bar{z}_1^2 F_2 - \bar{z}_2^2 E_2), \\ \nonumber
E_1 =  \hat{X}^3 +\im \hat{X}^4 - 2\im X^7 z_1 + \frac{1}{2} F_2 z_2+ 2\im z_1 (X^7-X^8) \frac{|z_2|^2}{2(\rho+1)^2} - \frac{\bar{z}_2}{2(\rho+1)^2}(z_2^2 F_2 - z_1^2 E_2), \\ \nonumber
F_{12}=  - \hat{X}^1 +\im \hat{X}^2 - \im (X^7 +X^8) \bar{z}_2 + \frac{1}{2} F_2 \bar{z}_1-2\im \bar{z}_2 (X^7-X^8) \frac{|z_1|^2}{2(\rho+1)^2} - \frac{z_1}{2(\rho+1)^2}(\bar{z}_1^2 F_2 - \bar{z}_2^2 E_2), \\ \nonumber
E_{12} =  \hat{X}^1 +\im \hat{X}^2 -  \im(X^7 +X^8) z_2 + \frac{1}{2} E_2 z_1-2\im z_2 (X^7-X^8) \frac{|z_1|^2}{2(\rho+1)^2} + \frac{\bar{z}_1}{2(\rho+1)^2}(z_2^2 F_2 - z_1^2 E_2).
\end{align}

\subsection{Agreement of the horizontal and coordinate Dirac operators}

Before turning to zero modes we verify that the horizontal operator
\eqref{Dpm-horizontal} agrees with the coordinate operator
\eqref{dir-cp2}, provided the spinor satisfies the equivariance
conditions along the vertical $\mathrm{U}(2)$ fibre.

It is convenient to package the horizontal operator into a single
matrix of root generators.  Define
\begin{equation}\label{app:cp2-M}
 M=\begin{pmatrix} E_1 & -F_{12}\\ E_{12} & F_1\end{pmatrix}.
\end{equation}
Since the root operators satisfy $F_\alpha^\dagger=E_\alpha$ in the
conventions of Appendix~\ref{app:sec:su3},
\[
 M^\dagger=\begin{pmatrix} E_1^\dagger & E_{12}^\dagger\\
                          -F_{12}^\dagger & F_1^\dagger\end{pmatrix}
          =\begin{pmatrix} F_1 & F_{12}\\ -E_{12} & E_1\end{pmatrix},
\]
so that the two chiral blocks of \eqref{Dpm-horizontal} are simply
\begin{equation}\label{app:cp2-Dpm-M}
 D_+=\frac1\im\,M,
 \qquad
 D_-=\frac1\im\,M^\dagger.
\end{equation}
A single matrix $M$ therefore controls both chiralities.  Throughout
this appendix we write the two chiral spinors as
\[
 \Psi^+=\begin{pmatrix} f_+\\ g_+\end{pmatrix},
 \qquad
 \Psi^-=\begin{pmatrix} f_-\\ g_-\end{pmatrix}.
\]

The equivariance conditions can be read off directly from
\eqref{twisting-form} and are
\begin{align}\label{app:cp2-equivariance-general}
X^8 \Psi = - \frac{1}{4}(3\gamma_{12} +2\im n)\Psi , \quad
X^7 \Psi = - \frac{1}{4}(\gamma_{12} +2\gamma_{34} +2\im n)\Psi, \\ \nonumber
X^3 \Psi = - \frac{1}{2} (\gamma_{13}+\gamma_{24})\Psi, \quad
X^4 \Psi = -  \frac{1}{2}(\gamma_{23}-\gamma_{14})\Psi.
\end{align}
Using the explicit form of the $\gamma$-matrices and decomposing $\Psi$
into its chiral parts $\Psi^\pm$, together with
\[
 X^3=\tfrac12(E_2-F_2),
 \qquad
 X^4=\tfrac1{2\im}(E_2+F_2),
\]
one finds for the $\Psi^+$ sector
\begin{align}
\im X^8 \Psi^+ = \frac{1}{2} (n+ \tfrac{3}{2} \sigma^3 )\Psi^+, \quad
\im X^7 \Psi^+ =  \frac{1}{2} (n+\tfrac{3}{2} \sigma^3 )\Psi^+, \quad
X^3 \Psi^+ =0,  \quad X^4 \Psi^+ =0,
\end{align}
which componentwise are
\begin{align}\label{d-plus-equiv}
F_2 f_+ = E_2 f_+=0, \qquad F_2 g_+ = E_2 g_+ =0,   \\ \nonumber
\im X^7 f_+= \im X^8 f_+=\frac{1}{2} (n+\tfrac32) f_+, \qquad
\im X^7 g_+ = \im X^8 g_+ =\frac{1}{2}(n-\tfrac32) g_+.
\end{align}
On spinors obeying \eqref{d-plus-equiv} the additional terms in the
generators \eqref{FE-operators} either vanish (those proportional to
$E_2,F_2$) or combine into the constant shifts $n\pm\tfrac32$ (those
proportional to $X^7,X^8$).  The horizontal operator $D_+$ then reduces
term by term to the coordinate operator $\tilde D_+$ of
\eqref{dir-cp2}.  Thus $D_+$ and $\tilde D_+$ agree on the equivariant
subspace.

For the $\Psi^-$ sector the isotropy action is non-diagonal.  The same
reduction gives
\begin{align}
\im X^8 \Psi^- = \frac{1}{2} (n+ \tfrac{3}{2} \sigma^3 )\Psi^-, \quad
\im X^7 \Psi^- = \frac{1}{2} (n -\tfrac{1}{2} \sigma^3 )\Psi^-, \\ \nonumber
X^3 \Psi^- = \im \sigma^2 \Psi^-,  \quad X^4 \Psi^- = - \im \sigma^1 \Psi^-,
\end{align}
where $\sigma^{1,2,3}$ are the Pauli matrices.  The last pair of
equations is equivalent to
\begin{equation}\label{E2-F2-equivariance}
E_2 f_- =2 g_-, \qquad E_2 g_-=0, \qquad F_2 f_-=0, \qquad F_2 g_-= 2f_-,
\end{equation}
while the Cartan conditions read
\begin{equation}\label{d-minus-eigenvalue}
\im X^7 f_- = \tfrac12(n-\tfrac12) f_-, \quad
\im X^8 f_- = \tfrac12(n+\tfrac32) f_-, \quad
\im X^7 g_- = \tfrac12(n+\tfrac12)g_-, \quad
\im X^8 g_- = \tfrac12(n-\tfrac32) g_-.
\end{equation}
Imposing \eqref{E2-F2-equivariance}--\eqref{d-minus-eigenvalue},
together with $F_2 f_- = E_2 g_-=0$, in the horizontal operator, the
difference of the two operators becomes purely algebraic,
\[
D_- = \tilde{D}_- + \left( \begin{array}{cc}
- \bar{z}_1( 1- \frac{|z_1|^2}{(\rho+1)^2} ) + \frac{E_2 \bar{z}_2}{2} ( 1- \frac{|z_2|^2}{(\rho+1)^2} ) &
-\bar{z}_2 (1- \frac{|z_2|^2}{(\rho+1)^2} ) + \frac{F_2 \bar{z}_1}{2} ( 1- \frac{|z_1|^2}{(\rho+1)^2} )
\\
- z_2 ( 1- \frac{|z_2|^2}{(\rho+1)^2} ) - \frac{E_2 z_1}{2} ( 1- \frac{|z_1|^2}{(\rho+1)^2} )
&
z_1 (1- \frac{|z_1|^2}{(\rho+1)^2} ) + \frac{F_2 z_2}{2} ( 1- \frac{|z_2|^2}{(\rho+1)^2} ) \end{array}\right).
\]
The action of this correcting matrix on a spinor with
$E_2 f_-= 2g_-$, $F_2 g_- = 2 f_-$ vanishes, so $D_-$ and
$\tilde{D}_-$ also agree on the equivariant subspace.  This verifies
that the horizontal description reproduces the coordinate twisted Dirac
operator of both chiralities.

\subsection{Positive-chirality zero modes}

We now solve the Dirac equation $D_+\Psi^+=0$, that is $M\Psi^+=0$,
subject to the equivariance conditions \eqref{d-plus-equiv}.  In
components the equation reads
\begin{equation}\label{d-plus-eqs}
E_1 f_+ - F_{12} g_+ =0, \qquad E_{12} f_+ + F_1 g_+=0.
\end{equation}

Its consequences are most transparent from the composition
$M^\dagger M$.  A direct multiplication gives
\begin{equation}\label{app:cp2-MdaggerM}
 M^\dagger M
 =\begin{pmatrix}
   F_1E_1+F_{12}E_{12} & [F_{12},F_1]\\[1mm]
   [E_1,E_{12}] & E_1F_1+E_{12}F_{12}
  \end{pmatrix}.
\end{equation}
The off-diagonal entries vanish: $[F_1,F_{12}]=0$ in the conventions of
Appendix~\ref{app:sec:su3}, and its Hermitian conjugate gives
$[E_1,E_{12}]=0$.  The diagonal entries are manifestly non-negative, so
\begin{equation}\label{app:cp2-MdaggerM-diagonal}
 M^\dagger M
 =\begin{pmatrix}
   E_1^\dagger E_1+E_{12}^\dagger E_{12} & 0\\[1mm]
   0 & F_1^\dagger F_1+F_{12}^\dagger F_{12}
  \end{pmatrix}.
\end{equation}
Consequently, for any solution of $M\Psi^+=0$,
\[
 0=\langle\Psi^+,M^\dagger M\,\Psi^+\rangle
 =\|E_1 f_+\|^2+\|E_{12} f_+\|^2+\|F_1 g_+\|^2+\|F_{12} g_+\|^2,
\]
where we used $F_\alpha^\dagger=E_\alpha$.  Hence
\[
 E_1 f_+=E_{12} f_+=0,
 \qquad
 F_1 g_+=F_{12} g_+=0.
\]
Adjoining the angular equivariance conditions
$E_2 f_+=F_2 f_+=0$ and $E_2 g_+=F_2 g_+=0$ from \eqref{d-plus-equiv},
we obtain
\begin{equation}\label{d-plus-fg}
E_1 f_+= E_{12}f_+= E_2 f_+= F_2 f_+=0, \qquad
F_1 g_+ = F_{12} g_+= F_2 g_+ = E_2 g_+=0.
\end{equation}

To analyse this further, we rewrite the $X^{7,8}$ equations in terms of
the Dynkin labels of the state they act on.  With
\[
H_1 = \im X^7 , \qquad H_2  = \frac{\im}{\sqrt{3}} X^8,
\]
the eigenvalues on a state with Dynkin labels $(a,b)$ are
\[
\mu_1 = \frac{a}{2}, \qquad \mu_2 = \frac{a+2b}{2\sqrt{3}}.
\]
Thus, if $f_+$ has labels $(a_f, b_f)$ and $g_+$ has labels
$(a_g, b_g)$, the second and third lines of \eqref{d-plus-equiv} become
\[
a_f = n+\tfrac32, \qquad a_f + 2b_f =  n+\tfrac32, \qquad
a_g = n-\tfrac32, \qquad a_g + 2b_g =  n-\tfrac32,
\]
and hence
\[
a_f = n+\tfrac32, \qquad b_f=0, \qquad a_g = n-\tfrac32, \qquad b_g=0.
\]

The first three conditions on $f_+$ in \eqref{d-plus-fg} say that it is
a lowest-weight vector.  The lowest weight of the representation with
highest weight $(p,q)$ is $(-q,-p)$, and the vanishing of the Dynkin
label $b$ forces $p=0$.  The state $(-q,0)$ in the representation
$(0,q)$ is automatically annihilated by $F_2$ as well, so all
conditions hold.  Thus $f_+$ is the lowest-weight vector of the
irreducible representation of highest weight $(0,-n-\tfrac32)$, which
exists for sufficiently negative $n$,
\[
n = - \tfrac32, -\tfrac52, \ldots.
\]
For $g_+$ the analysis is similar: it is annihilated by all raising
operators, hence a highest-weight vector, and $b_g=0$ makes it the
highest-weight vector of the representation $(n-\tfrac32,0)$, which
exists for sufficiently positive $n$,
\[
n = \tfrac32, \tfrac52, \ldots.
\]
For $-\tfrac32<n <\tfrac32$ there are no zero modes.  The dimension of
the space of zero modes is
\[
\frac{1}{2}\Bigl(n^2 - \tfrac{1}{4}\Bigr),
\]
in agreement with the ${\rm Spin}^c$ index theorem on $\CP^2$.

\subsection{Absence of negative-chirality zero modes}

For the opposite chirality the Dirac equation is $D_-\Psi^-=0$, that is
$M^\dagger\Psi^-=0$, which in components reads
\begin{equation}\label{d-minus-eqs}
F_1 f_- + F_{12} g_-=0, \qquad - E_{12} f_- + E_1 g_-=0.
\end{equation}
The relevant composition is now the opposite ordering $MM^\dagger$:
\begin{equation}\label{app:cp2-MMdagger}
 MM^\dagger
 =\begin{pmatrix}
   E_1F_1+F_{12}E_{12} & [E_1,F_{12}]\\[1mm]
   [E_{12},F_1] & F_1E_1+E_{12}F_{12}
  \end{pmatrix}
 =\begin{pmatrix}
   E_1F_1+F_{12}E_{12} & 2F_2\\[1mm]
   2E_2 & F_1E_1+E_{12}F_{12}
  \end{pmatrix},
\end{equation}
where the off-diagonal entries are the non-vanishing commutators
$[E_1,F_{12}]=2F_2$ and $[E_{12},F_1]=2E_2$ of
Appendix~\ref{app:sec:su3}.  Compared with the diagonal $M^\dagger M$ of
\eqref{app:cp2-MdaggerM-diagonal}, this ordering carries an extra
off-diagonal ``curvature'' term, and it is precisely this term that
obstructs the existence of zero modes.

Applying $M$ to $M^\dagger\Psi^-=0$ gives $MM^\dagger\Psi^-=0$.  Its
first row is
\[
 (E_1F_1+F_{12}E_{12})f_- + 2F_2\,g_- = 0,
\]
and the equivariance condition $F_2 g_-=2f_-$ of
\eqref{E2-F2-equivariance} converts the off-diagonal term into a
positive shift,
\[
 (E_1F_1+F_{12}E_{12}+4)f_-=0.
\]
Taking the Hermitian inner product with $f_-$ and using
$E_1F_1=F_1^\dagger F_1$, $F_{12}E_{12}=E_{12}^\dagger E_{12}$ gives
\[
 \|F_1 f_-\|^2+\|E_{12} f_-\|^2+4\|f_-\|^2=0,
\]
which forces $f_-=0$, and then $g_-=0$ by \eqref{E2-F2-equivariance}.
The second row of $MM^\dagger\Psi^-=0$ leads to the same conclusion for
$g_-$ through $E_2 f_-=2g_-$.  Hence there are no negative-chirality
zero modes.

\section{Twisted Dirac zero modes on \texorpdfstring{$K_{\CP^r}$}{K over CPr}: the separated ansatz}
\label{app:sec:KCP2}

In this appendix and the next we solve the twisted Dirac zero-mode
problem on the canonical bundles $K_{\CP^r}$, with Calabi's Ricci-flat
metric, by the methods of the main text.  The two cases worked out in
full are $r=1$, which is Eguchi--Hanson, and $r=2$.  This appendix
describes the separated ansatz and solves it: we separate the Dirac
equation into angular and radial equations, solve the angular equations
by extremal weight vectors whose weights are fixed by the equivariance
conditions, and impose square integrability and regularity on the
radial profiles.  Appendix~\ref{app:sec:EH-termwise} proves that the
separated ansatz is complete, i.e.\ that it gives every $L^2$ zero mode.
The proofs for $K_B$ in Section~\ref{cp1cp2:sec:zero-modes} are modelled on these two
appendices, where the argument can be seen in its simplest form.

We first describe the method and indicate which of its steps are
independent of the base (Section~\ref{app:subsec:method}), and recall
the geometry of $\CP^r$ (Section~\ref{app:subsec:CPr}).  We then carry
out the analysis for $r=1$ (Section~\ref{app:subsec:EH-sectors}) and
$r=2$ (Section~\ref{app:subsec:KCP2-kernel}), and identify every zero
mode with a cohomology class on the bolt.  In
Section~\ref{app:subsec:FK} we compare the result with
\cite{FranchettiKrasnov:2023}, which found the zero modes of a
particular form; we show that these are all the zero modes, and that
some of the solutions found there are not smooth across the bolt.
Finally, in Section~\ref{app:subsec:general-r} we state a conjecture
for the kernel on the canonical bundle of a general homogeneous
Kähler--Einstein base, which holds in all our examples.

\subsection{The method, and what is independent of the base}
\label{app:subsec:method}

Let $B$ be K\"ahler--Einstein of complex dimension $r$, with the Calabi
metric of Section~\ref{main:sec:common-calabi-construction}, and twist by
the connection $t\,\mathcal A_{\rm tw}$ of \eqref{main:eq:gen-twisting},
with $t$ not necessarily an integer.  The twisted Dirac operator is
\eqref{main:eq:gen-universal-Dirac} with $n$ replaced by $t$.  A spinor is
a sum of components of definite type $(h,f)$
(Section~\ref{main:subsec:common-radial-equation}), and after the
substitution $\partial_\varphi\to\im m$ each component is a radial
profile times $e^{\im m\varphi}$ times a function on the group acting on
$B$.  The analysis of Section~\ref{cp1cp2:subsec:general-proof} consists
of six steps.
\begin{enumerate}
\item \emph{Completeness.}  A term-by-term argument shows that in every
  $L^2$ zero mode each component satisfies its radial and its angular
  equations separately, and that the components which cannot do so
  vanish.  This uses the specific form of the angular operators.
\item \emph{Angular equations and weights.}  The angular equations state
  that the angular function of each surviving component is an extremal
  weight vector, of highest or lowest weight according to the component.
  The weight is fixed by the diagonal equivariance conditions in terms of
  $m$.  This step depends on the base.
\item \emph{Radial equation.}  The radial profile satisfies
  $\mathcal D_{(A,B,C)}u=0$, with $(A,B,C)$ given by
  \eqref{main:eq:gen-radial-ABC} in terms of $(h,f)$, $m$ and $t$ alone.
  Its solution \eqref{main:eq:gen-radial-solution} is unique up to scale,
  and it is square integrable exactly when
  \eqref{main:eq:gen-L2-conditions} holds.
\item \emph{Regularity at the bolt.}  An $L^2$ solution of the Dirac
  equation on the complete manifold is smooth, by elliptic regularity.
  Near the bolt the profile behaves as $\rho^{-(A+B+C)/(r+1)}$ in the
  geodesic distance $\rho$ (Section~\ref{main:subsec:common-radial-equation}),
  and restricting to a geodesic through a point of the bolt shows that
  smoothness requires $-(A+B+C)/(r+1)=d$ to be a non-negative integer.
  By \eqref{main:eq:gen-radial-ABC} this is
  \begin{equation}
   m+t=d+\tfrac12\quad(f=0),\qquad m+t=-d-\tfrac12\quad(f=1),
   \qquad d\in\Z_{\geq0},
   \label{app:eq:regularity}
  \end{equation}
  which is \eqref{main:eq:gen-fibre-degree}.  The condition at infinity
  then becomes \eqref{main:eq:gen-L2-hfd}.
\item \emph{The sectors.}  Substituting \eqref{app:eq:regularity} into
  the weights of Step~2 gives the representation in each sector, and the
  condition that its labels be non-negative integers is compared with
  \eqref{main:eq:gen-L2-hfd}.
\item \emph{Multiplicities.}  For fixed sector and $d$ the radial
  profile is unique, and the extremal weight vectors of a given weight
  span one copy of the corresponding irreducible representation (Step~6
  of Section~\ref{cp1cp2:subsec:general-proof}).
\end{enumerate}
\paragraph{Regularity is more than square integrability.}
Step~4 is a genuine condition, and it is not implied by Step~3.  The
conditions \eqref{main:eq:gen-L2-conditions} only require the profile
to be square integrable near the bolt, $-(A+B+C)/(r+1)>-1$, and they
admit exponents $-(A+B+C)/(r+1)$ that are not integers.  The
corresponding solutions of Steps~1--3 are square integrable and solve
the Dirac equation on the complement of the bolt, but they are not
smooth across the bolt, and they are not sections of the twisted spinor
bundle over $K_{\CP^r}$ (see Section~\ref{app:subsec:FK}).

Steps~3, 4 and~6 are independent of the base: they use only the
universal radial operator of Section~\ref{main:subsec:common-radial-equation}
and the type of the component.  Steps~1 and~2 depend on the base through
the horizontal Dirac operator and the equivariance conditions.  For
$B=\CP^1\times\CP^2$ the integrality of the ${\rm SU}(2)$ and ${\rm SU}(3)$
labels in Step~2 already implies \eqref{app:eq:regularity}
(Step~4 of Section~\ref{cp1cp2:subsec:general-proof}); for a single
projective factor it does not, and the regularity argument above is
needed.

The status of the results is as follows.  For $B=\CP^1\times\CP^2$ all six
steps are carried out in Section~\ref{cp1cp2:sec:zero-modes}, giving
Theorem~\ref{cp1cp2:thm:general-kernel}; its reformulation in terms of
the cohomology of the bolt, Theorem~\ref{cp1cp2:thm:general-dolbeault},
is then proved by comparing the two lists of representations row by row.
For $B=\CP^1$ and $B=\CP^2$, Steps~2 to~6 are carried out in
Sections~\ref{app:subsec:EH-sectors} and~\ref{app:subsec:KCP2-kernel},
and Step~1 is proved in Appendix~\ref{app:sec:EH-termwise}; the results
are complete.
For a general base only Steps~3, 4 and~6 are established, and the
resulting statement is formulated as a conjecture in
Section~\ref{app:subsec:general-r}.

\subsection{The base $\CP^r$}
\label{app:subsec:CPr}

\paragraph{Geometry.}
For $B=\CP^r$ we use, as in \cite[Section~4.1]{FranchettiKrasnov:2023},
inhomogeneous coordinates $w^1,\dots,w^r$, with
$|w|^2=|w^1|^2+\dots+|w^r|^2$ and $\bar w\,dw=\sum_j\bar w^j dw^j$.
The Fubini--Study metric with K\"ahler potential
$\mathcal K=\frac C2\log(1+|w|^2)$ has scalar curvature $4r(r+1)/C$, so
the normalisation \eqref{main:eq:common-KE-normalization} is $C=r+1$:
\begin{equation}
 \Omega_B=\im\partial\bar\partial\mathcal K
 =\frac{r+1}{2}\,\omega_{\CP^r},
 \qquad
 \omega_{\CP^r}=\im\partial\bar\partial\log(1+|w|^2),
 \qquad
 \mathcal K=\frac{r+1}2\log(1+|w|^2).
 \label{app:eq:CPr-potential}
\end{equation}
The form $\omega_{\CP^r}/2\pi$ represents the hyperplane class, and
$g_B=(r+1)\,g_{\CP^r}$, $\Omega_B=\tfrac{r+1}2\,\omega_{\CP^r}$ in the
conventions of \eqref{main:eq:common-product-normalization}.  The
connection form of Section~\ref{main:subsec:common-canonical-circle} is,
up to a closed form,
\begin{equation}
 a=\frac{r+1}{2}\,
 \frac{\operatorname{Im}(\bar w\,dw)}{1+|w|^2},
 \qquad
 \eta=d\varphi+(r+1)\frac{\operatorname{Im}(\bar w\,dw)}{1+|w|^2},
 \label{app:eq:CPr-connection}
\end{equation}
as in \cite[Section~4.1]{FranchettiKrasnov:2023}; indeed
$d\,\frac{\operatorname{Im}(\bar w\,dw)}{1+|w|^2}=\im\partial\bar\partial\log(1+|w|^2)$,
so that $da=\Omega_B$ as in \eqref{main:eq:common-base-connection}.  The
normal bundle is $N=K_{\CP^r}=\mathcal O(-r-1)$, and
$d\eta=(r+1)\,\omega_{\CP^r}$.  The asymptotic cone of the Calabi metric
is the flat orbifold $\C^{r+1}/\Z_{r+1}$, in agreement with the growth
$|\zeta|\sim R^{r+1}$ of the fibre coordinate in \eqref{main:eq:gen-us}.

\paragraph{Twists and the Dirac operator.}
For the twisting bundle $L=\mathcal O(-k)$ the curvature of
$t\,\mathcal A_{\rm tw}$ restricts on the bolt to
$t\rho_B=t(r+1)\,\omega_{\CP^r}$, so
\begin{equation}
 t=\frac{k}{r+1},\qquad k\in\Z .
 \label{app:eq:CPr-t}
\end{equation}
Since $H^2(\CP^r)$ has rank one, every line bundle on $K_{\CP^r}$ carries a
connection with square-integrable harmonic curvature, unlike on
$K_{\CP^1\times\CP^2}$.  The natural twists are $k\in(r+1)\Z$.  The
twisted Dirac operator is \eqref{main:eq:gen-universal-Dirac}, with
$D_B^{\,\rm hor}$ the horizontal Dirac operator of the homogeneous space
$\CP^r={\rm SU}(r+1)/{\rm U}(r)$.  For $r=1$ it is written out in
Appendix~\ref{app:subsec:EH-operator}; for $r=2$ it is the $\CP^2$ part
of \eqref{main:horizontal-Dirac}.  In both cases the connection
$t\mathcal A_{\rm tw}$ is the only twist: since $H^2(\CP^r)$ has rank one,
no analogue of the connection $s\,b$ of
Section~\ref{cp1cp2:subsec:general-connections} is needed, and the
equivariance conditions are those of the untwisted operator.

\subsection{Eguchi--Hanson}
\label{app:subsec:EH-sectors}

\paragraph{Geometry and components.}
For $r=1$ the Calabi metric is the Eguchi--Hanson metric
\eqref{app:eq:EH-metric}, with $g_B=2g_{\CP^1}$, $\eta=d\varphi+2\alpha$
and $f^2=1-\ell^4/R^4$.
Here $N=\mathcal O(-2)$, the twisting bundle is $L=\mathcal O(-\mathcal N)$,
and $t=\mathcal N/2$.  In the comparison with $K_B$ the integer
$\mathcal N$ plays the role of $l$.  The spinor bundle is
$\Lambda^{0,\bullet}=\Lambda^{0,0}\oplus\Lambda^{0,1}\oplus\Lambda^{0,2}$,
with the four components
\begin{equation}
 z=\bar\vartheta^1,\qquad
 \tilde z=\bar\vartheta^0,\qquad
 \tilde w=1,\qquad
 w=\bar\vartheta^{01},
 \label{app:eq:EH-components}
\end{equation}
of types $(h,f)=(1,0)$, $(0,1)$, $(0,0)$ and $(1,1)$.  As in eight
dimensions, the odd forms $z,\tilde z$ have positive chirality and the
even forms $\tilde w,w$ negative chirality.  The Dirac operator in these
components is \eqref{app:eq:EH-Dplus}--\eqref{app:eq:EH-Dminus}.

\paragraph{Step 1: completeness.}
By Appendix~\ref{app:sec:EH-termwise}, every $L^2$ zero mode satisfies
the term-by-term conditions
\begin{equation}
 B_+z=Fz=0,\qquad B_-\tilde z=E\tilde z=0,\qquad
 A_-w=Fw=0,\qquad A_+\tilde w=E\tilde w=0,
 \label{app:eq:EH-separated}
\end{equation}
so the kernel is the direct sum of the solution spaces of the four
sectors.  The angular conditions say that $z$ and $w$ are highest weight
vectors and $\tilde z,\tilde w$ lowest weight vectors for the
${\rm SU}(2)$ generated by $H,E,F$.

\paragraph{Step 2: weights.}
The equivariance condition \eqref{app:eq:EH-equivariance} gives
$H=-(2m+1)$ on $z$ and $w$ and $H=1-2m$ on $\tilde z$ and $\tilde w$.  A
highest weight vector of weight $\kappa$, or a lowest weight vector of
weight $-\kappa$, generates $V_\kappa$.  Hence
\begin{equation}
 \kappa=-1-2m\quad(z,\ w),\qquad \kappa=2m-1\quad(\tilde z,\ \tilde w).
 \label{app:eq:EH-weights}
\end{equation}

\paragraph{Step 3: radial equations.}
For $r=1$ the parameters \eqref{main:eq:gen-radial-ABC} are
$(1+h-2m,-2t,-h)$ for $f=0$ and $(2-h+2m,2t,h-1)$ for $f=1$, and the
conditions \eqref{main:eq:gen-L2-conditions} are $A>2$ at infinity and
$A+B+C<2$ at the bolt:
\begin{equation}
\begin{array}{c|c|c|c}
\text{sector} & (A,B,C) & \text{infinity} & \text{bolt}\\ \hline
z & (2-2m,\,-2t,\,-1) & m<0 & m+t>-\tfrac12\\
\tilde w & (1-2m,\,-2t,\,0) & m<-\tfrac12 & m+t>-\tfrac12\\ \hline
\tilde z & (2+2m,\,2t,\,-1) & m>0 & m+t<\tfrac12\\
w & (1+2m,\,2t,\,0) & m>\tfrac12 & m+t<\tfrac12
\end{array}
\label{app:eq:EH-radial-table}
\end{equation}

\paragraph{Step 4: regularity.}
The labels \eqref{app:eq:EH-weights} are integers, so $2m\in\Z$ and
$2(m+t)=2m+\mathcal N\in\Z$.  This allows $m+t\in\Z$, for which the profile
behaves as $\rho^{\pm(m+t)-1/2}$, a half-integer power, at the bolt.  Such
solutions are excluded by the regularity argument of
Section~\ref{app:subsec:method}, which gives \eqref{app:eq:regularity}:
$m+t=d+\frac12$ for $z,\tilde w$ and $m+t=-d-\frac12$ for $\tilde z,w$.
For example, for $\mathcal N=1$ the sector $z$ would otherwise contain a
singlet with $m=-\frac12$, square integrable but behaving as
$\rho^{-1/2}$ at the bolt.

\paragraph{Step 5: the four sectors.}
Substituting $m=\pm(d+\frac12)-\frac{\mathcal N}2$ into
\eqref{app:eq:EH-weights} and \eqref{app:eq:EH-radial-table} gives
\begin{equation}
\begin{array}{c|c|c|c}
\text{sector} & {\rm SU}(2) & \text{label}\geq0 & \text{infinity}\\ \hline
z & V_{\mathcal N-2d-2} & \mathcal N\geq2d+2 & \mathcal N>2d+1\\
\tilde w & V_{2d-\mathcal N} & \mathcal N\leq2d & \mathcal N>2d+2\\ \hline
\tilde z & V_{-\mathcal N-2d-2} & \mathcal N\leq-2d-2 & \mathcal N<-2d-1\\
w & V_{\mathcal N+2d} & \mathcal N\geq-2d & \mathcal N<-2d-2
\end{array}
\label{app:eq:EH-four-sectors}
\end{equation}
In the sectors $z$ and $\tilde z$ the condition at infinity is implied
by the condition on the label.  In the sectors $\tilde w$ and $w$ the two
conditions contradict each other, so these sectors are empty.  In terms
of the bolt, $\tilde w$ would carry the holomorphic sections
$H^0(\CP^1,\mathcal O(2d-\mathcal N))$, none of which is square integrable.

\paragraph{Step 6 and the result.}
Each non-empty sector and fibre degree contributes one copy of its
representation.  Therefore, for $\mathcal N\geq2$,
\begin{equation}
 \ker_{L^2}D\cong\bigoplus_{d=0}^{\lfloor\mathcal N/2\rfloor-1}
 V_{\mathcal N-2-2d}\quad\text{in } z,
 \label{app:eq:EH-kernel}
\end{equation}
for $\mathcal N\leq-2$ the conjugate representations
$V_{-\mathcal N-2-2d}$ in $\tilde z$, and for $|\mathcal N|\leq1$ the
kernel is zero.  All modes have positive chirality; this is
\eqref{eq:intro-EH-representations}.  The mode of fibre degree $d$ has
${\rm U}(1)_\varphi$ charge $m=d+\frac12-\frac{\mathcal N}2$ in $z$ and
$m=-d-\frac12-\frac{\mathcal N}2$ in $\tilde z$, and its radial profile
is the solution of $\mathcal D_{(A,B,C)}u=0$ with $(A,B,C)=(1+\mathcal N-2d,
-\mathcal N,-1)$, respectively $(1-\mathcal N-2d,\mathcal N,-1)$.  For
$d=0$ it is
\begin{equation}
 u(R)=\frac{1}{R\,(R^2+\ell^2)^{|\mathcal N|/2}} .
 \label{app:eq:EH-profile}
\end{equation}
The agreement with \eqref{eq:intro-EH-representations} also checks the
coefficients of \eqref{main:eq:gen-metric}: had one used those of the
eight-dimensional metric for $r=1$, the scalar sector $\tilde w$ would
have produced spurious zero modes for $\mathcal N\geq4$.

\subsection{The kernel on $K_{\CP^2}$}
\label{app:subsec:KCP2-kernel}

\paragraph{Geometry and components.}
Now $r=2$, $B=\CP^2$, $N=\mathcal O(-3)$, $L=\mathcal O(-k)$ and
$t=k/3$.  The base metric is $g_B=3g_{\CP^2}$ and
$\eta=d\varphi+\tfrac32(Q+\lambda)$, which are the $\CP^2$ parts of the
corresponding objects for $B=\CP^1\times\CP^2$ in
Section~\ref{cp1cp2:sec:geometry}, with the coframe
$e^a=\sqrt3R\theta^a$, $a=1,\dots,4$, $e^\varphi=\frac{Rf}{\sqrt3}\eta$,
$e^R=\frac{\sqrt3}{f}dR$ and $f^2=1-\ell^6/R^6$.  The Dirac operator is
\eqref{main:eq:gen-universal-Dirac} with $r=2$ and
$D_B^{\,\rm hor}=\frac1{\sqrt3}(X^1\Gamma^1+X^2\Gamma^2+X^3\Gamma^3+X^4\Gamma^4)$,
the $\CP^2$ part of \eqref{main:horizontal-Dirac}.  The equivariance
conditions are those of Section~\ref{main:subsec:equivariance} without
the $\CP^1$ condition:
\begin{equation}
\begin{aligned}
 &(X^7-\tfrac32\partial_\varphi)\Psi=-\tfrac14(\Gamma^{12}+2\Gamma^{34})\Psi,
 &&
 (X^8-\tfrac32\partial_\varphi)\Psi=-\tfrac34\Gamma^{12}\Psi,\\
 &X^5\Psi=-\tfrac12(\Gamma^{13}+\Gamma^{24})\Psi,
 &&
 X^6\Psi=-\tfrac12(\Gamma^{23}-\Gamma^{14})\Psi .
\end{aligned}
 \label{app:eq:KCP2-equivariance}
\end{equation}
The spinor bundle is $\Lambda^{0,\bullet}$ of the three directions
$\bar\vartheta^1,\bar\vartheta^2$ along $\CP^2$ and $\bar\vartheta^0$
along the fibre, with eight components.  They are the eight-dimensional
components with the $\CP^1$ factor $\bar\vartheta^3$ removed, and we label
them by their forms.

\paragraph{Step 1: completeness.}
By the term-by-term argument of Section~\ref{app:subsec:KCP2-completeness},
the four components with a single factor $\bar\vartheta^1$ or
$\bar\vartheta^2$ vanish, and each of the remaining four,
\begin{equation}
 1,\qquad \bar\vartheta^{12},\qquad \bar\vartheta^0,\qquad \bar\vartheta^{012},
 \label{app:eq:KCP2-components}
\end{equation}
of types $(0,0)$, $(2,0)$, $(0,1)$ and $(2,1)$, satisfies its radial and
angular equations separately.  On the bolt the excluded components
would carry $H^1(\CP^2,\cdot)=0$.

\paragraph{Step 2: weights.}
The angular equations of the four sectors are the ${\rm SU}(3)$ parts of
those of Section~\ref{cp1cp2:subsec:sectors}.  Together with the
off-diagonal conditions in \eqref{app:eq:KCP2-equivariance}, they state
that the angular function is a lowest weight vector, annihilated by
$E_1,E_2,E_{12}$, for the components without a factor
$\bar\vartheta^{12}$, and a highest weight vector, annihilated by
$F_1,F_2,F_{12}$, for those with it.  The weights are fixed by the
diagonal conditions in \eqref{app:eq:KCP2-equivariance}, which are those
of the eight-dimensional problem; Step~2 of
Section~\ref{cp1cp2:subsec:general-proof}, with $\mu=m$ since there is
no connection $s\,b$, gives
\begin{equation}
\begin{array}{c|c|c}
\text{component} & \text{extremal} & {\rm SU}(3)\text{ representation}\\ \hline
1,\ \bar\vartheta^0 & \text{lowest} & V_{(0,\,3m-3/2)}\\
\bar\vartheta^{12},\ \bar\vartheta^{012} & \text{highest} & V_{(-3m-3/2,\,0)}
\end{array}
\label{app:eq:KCP2-weights}
\end{equation}

\paragraph{Step 3: radial equations.}
For $r=2$ the parameters \eqref{main:eq:gen-radial-ABC} are
$(\frac32+h-3m,-3t,-h)$ for $f=0$ and $(\frac72-h+3m,3t,h-2)$ for $f=1$,
and \eqref{main:eq:gen-L2-conditions} requires $A>3$ and $A+B+C<3$:
\begin{equation}
\begin{array}{c|c|c|c}
\text{component} & (A,B,C) & \text{infinity} & \text{bolt}\\ \hline
1 & (\tfrac32-3m,\,-3t,\,0) & m<-\tfrac12 & m+t>-\tfrac12\\
\bar\vartheta^{12} & (\tfrac72-3m,\,-3t,\,-2) & m<\tfrac16 & m+t>-\tfrac12\\ \hline
\bar\vartheta^0 & (\tfrac72+3m,\,3t,\,-2) & m>-\tfrac16 & m+t<\tfrac12\\
\bar\vartheta^{012} & (\tfrac32+3m,\,3t,\,0) & m>\tfrac12 & m+t<\tfrac12
\end{array}
\label{app:eq:KCP2-radial-table}
\end{equation}

\paragraph{Step 4: regularity.}
The labels in \eqref{app:eq:KCP2-weights} are integers, so
$3m\in\Z+\frac12$ and $3(m+t)=3m+k\in\Z+\frac12$.  This allows, for
example, $m+t=\frac16$, for which the profile behaves as $\rho^{-1/3}$ at
the bolt.  By the regularity argument of
Section~\ref{app:subsec:method}, $m+t=d+\frac12$ for $1,\bar\vartheta^{12}$
and $m+t=-d-\frac12$ for $\bar\vartheta^0,\bar\vartheta^{012}$, and the
profile behaves as $\rho^d$.

\paragraph{Step 5: the four sectors.}
Substituting $m=\pm(d+\frac12)-\frac k3$ gives
\begin{equation}
{\small\begin{array}{c|c|c|c|c}
\text{component} & {\rm SU}(3) & \text{label}\geq0 & \text{infinity} &
 \text{class on the bolt}\\ \hline
1 & V_{(0,3d-k)} & k\leq3d & t-d>1 & H^0(\mathcal O(3d-k))\\
\bar\vartheta^{12} & V_{(k-3d-3,0)} & k\geq3d+3 & t-d>\tfrac13 &
 H^2(\mathcal O(3d-k))\\ \hline
\bar\vartheta^{0} & V_{(0,-k-3d-3)} & k\leq-3d-3 & -t-d>\tfrac13 &
 H^0(\mathcal O(-k-3d-3))\\
\bar\vartheta^{012} & V_{(k+3d,0)} & k\geq-3d & -t-d>1 &
 H^2(\mathcal O(-k-3d-3))
\end{array}}
\label{app:eq:KCP2-sectors}
\end{equation}
For example, for $\bar\vartheta^{12}$ the label is
$-3m-\frac32=k-3d-3$, and the condition at infinity $m<\frac16$ becomes
$t-d>\frac13$.  The last column records the class on the bolt with the
same representation, by \eqref{cp1cp2:eq:projective-cohomology}.  In the
sectors $\bar\vartheta^{12}$ and $\bar\vartheta^0$ the condition at
infinity is implied by the label condition, since $k\geq3d+3$ gives
$t-d\geq1$.  In the sectors $1$ and $\bar\vartheta^{012}$ the two
conditions contradict each other: $k\leq3d$ gives $t-d\leq0$.  These
sectors are empty.

\paragraph{Step 6 and the result.}
\begin{theorem}\label{app:thm:KCP2-kernel}
With the connection
$(k/3)\mathcal A_{\rm tw}$ on $\mathcal O(-k)$, the $L^2$ kernel of the
twisted Dirac operator on $K_{\CP^2}$ is
\begin{equation}
 \ker_{L^2}D^{(k)}\cong
 \begin{cases}
 \displaystyle\bigoplus_{d=0}^{\lfloor k/3\rfloor-1}V_{(k-3-3d,\,0)}, & k\geq3,
  \ \text{in }\bar\vartheta^{12},\\[3mm]
 \displaystyle\bigoplus_{d=0}^{\lfloor-k/3\rfloor-1}V_{(0,\,-k-3-3d)}, & k\leq-3,
  \ \text{in }\bar\vartheta^{0},\\[3mm]
 0, & |k|\leq2 .
 \end{cases}
 \label{app:eq:KCP2-kernel}
\end{equation}
Each summand occurs with multiplicity one; the summand labelled $d$ has
fibre degree $d$ and ${\rm U}(1)_\varphi$ charge $m=d+\frac12-\frac k3$,
respectively $m=-d-\frac12-\frac k3$.  For $k=3n'$ the dimension is
$\sum_{j=0}^{n'-1}\tfrac12(3j+1)(3j+2)$, i.e.\ $1,11,39,\dots$
\end{theorem}

Since $r=2$ is even, the kernels for $k$ and $-k$, which are conjugate,
have opposite six-dimensional chirality: one consists of $(0,2)$-forms
and the other of $(0,1)$-forms.  On $K_B$ and on Eguchi--Hanson, which
have odd $r$, conjugate kernels share a chirality.  As on
Eguchi--Hanson, no condition at infinity is ever active.  The radial
profile of the summand with $d=0$ is the solution of
$\mathcal D_{(A,B,C)}u=0$ with $(A,B,C)=(2+|k|,-|k|,-2)$,
\begin{equation}
 u(R)=\frac{1}{R^2\,(R^4+R^2\ell^2+\ell^4)^{|k|/4}}
 \exp\Bigl[-\frac{|k|}{2\sqrt3}\arctan\frac{2R^2+\ell^2}{\sqrt3\,\ell^2}\Bigr],
 \label{app:eq:KCP2-profile}
\end{equation}
which is finite and non-zero at the bolt and decays as $R^{-2-|k|}$.

\subsection{Comparison with \texorpdfstring{\cite{FranchettiKrasnov:2023}}{[FK]}}
\label{app:subsec:FK}

\paragraph{The ansatz.}
In \cite{FranchettiKrasnov:2023} the zero modes on $K_{\CP^r}$ are
computed in homogeneous coordinates of $\C^{r+1}$, which we denote
$y=(y_1,\dots,y_{r+1})$.  Away from the bolt, $K_{\CP^r}$ is the quotient
of $\C^{r+1}\setminus0$ by $y\sim\omega y$, $\omega=e^{2\pi\im/(r+1)}$.  The
homogeneous coordinates are related to the inhomogeneous coordinates
$w^i$ of $\CP^r$ and to the fibre coordinate $\zeta$, measured in a
unitary frame, by
\begin{equation}
 w^i=\frac{y_i}{y_{r+1}}\ \ (i=1,\dots,r),\qquad
 \zeta=s^{(r+1)/2}\Bigl(\frac{y_{r+1}}{\bar y_{r+1}}\Bigr)^{(r+1)/2},\qquad
 s=|y_1|^2+\dots+|y_{r+1}|^2,
 \label{app:eq:FK-coordinates}
\end{equation}
so that $|\zeta|=s^{(r+1)/2}$ and $\varphi=\arg\zeta=(r+1)\arg y_{r+1}$.
By \eqref{main:eq:gen-us}, $|\zeta|^2$ is proportional to
$R^{2r+2}-\ell^{2r+2}$, and the geodesic distance $\rho$ from the bolt
is proportional to $|\zeta|$ near the bolt.  The modes of
\cite{FranchettiKrasnov:2023} are of the form
\begin{equation}
 \sigma=P\,h(s)\,\bar\partial s,
 \qquad \bar\partial s=y_1d\bar y_1+\dots+y_{r+1}d\bar y_{r+1},
 \label{app:eq:FK-ansatz}
\end{equation}
with $P$ a homogeneous polynomial of degree $\mathfrak d$ and $h$ a
function of $s$.  Since $P$ is holomorphic, the $(0,2)$-part
$\bar\partial\sigma$ of the Dirac equation vanishes automatically, and
the remaining equation is an ordinary differential equation for $h$.
For any function $s=s(R)$ the frame \eqref{main:eq:gen-frame} gives
\begin{equation}
 \bar\partial s=\frac{f\,s'(R)}{2\sqrt{r+1}}\,\bar\vartheta^0 ,
 \label{main:eq:gen-radial-Dolbeault-form}
\end{equation}
since $dR=\frac{f}{\sqrt{r+1}}e^R$ and $e^R=\frac12(\vartheta^0+\bar\vartheta^0)$.
The ansatz is therefore a spinor with a single non-zero component, the
vertical $(0,1)$-form $\bar\vartheta^0$ with no horizontal factor: $\tilde
z$ for $r=1$ and $\bar\vartheta^0$ for $r=2$.  In our conventions this
component carries the modes with $k<0$, so the twisting charge of
\cite{FranchettiKrasnov:2023} is $|k|$.  The polynomials of degree
$\mathfrak d$ span $S_{\mathfrak d}=H^0(\CP^r,\mathcal O(\mathfrak d))$,
and by \eqref{app:eq:EH-weights} and \eqref{app:eq:KCP2-weights} the mode
behaves near the bolt as $\rho^d$ with
\begin{equation}
 d=\frac{|k|-\mathfrak d}{r+1}-1 ,
 \label{app:eq:FK-d}
\end{equation}
in agreement with \eqref{app:eq:regularity}, which for the vertical
component reads $m+t=-d-\frac12$.  (For $r=1$ the radial function given
in \cite{FranchettiKrasnov:2023} contains $f^{|k|}$; the normalisability
analysis there uses $f^{|k|/2}$, and only this exponent solves the Dirac
equation.)

\paragraph{The solutions of \cite{FranchettiKrasnov:2023}.}
The condition of square integrability found in
\cite{FranchettiKrasnov:2023} is $0\leq\mathfrak d\leq|k|-1$, and no
congruence between $\mathfrak d$ and $|k|$ is imposed.  By
\eqref{app:eq:FK-d}, $d$ is an integer exactly when $\mathfrak d\equiv|k|$
modulo $r+1$.  The solutions of \cite{FranchettiKrasnov:2023} are
therefore the kernels \eqref{app:eq:EH-kernel} and
\eqref{app:eq:KCP2-kernel}, for $k<0$, together with the solutions for
which $d$ is not an integer, which Step~4 excludes.  Their total
dimension is $\sum_{\mathfrak d=0}^{|k|-1}\dim S_{\mathfrak d}=\binom{|k|+r}{r+1}$.
For small $|k|$:
\begin{equation}
{\small\begin{array}{c|c|c||c|c}
 & \multicolumn{2}{c||}{r=1} & \multicolumn{2}{c}{r=2}\\
|k| & \mathfrak d\ (d)\ \text{in \cite{FranchettiKrasnov:2023}} & \ker_{L^2}D &
 \mathfrak d\ (d)\ \text{in \cite{FranchettiKrasnov:2023}} & \ker_{L^2}D\\ \hline
1 & 0\,(-\tfrac{1}{2}) & 0 & 0\,(-\tfrac{2}{3}) & 0\\
2 & 0\,(0),\ 1\,(-\tfrac{1}{2}) & S_{0} & 0\,(-\tfrac{1}{3}),\ 1\,(-\tfrac{2}{3}) & 0\\
3 & 0\,(\tfrac{1}{2}),\ 1\,(0),\ 2\,(-\tfrac{1}{2}) & S_{1} & 0\,(0),\ 1\,(-\tfrac{1}{3}),\ 2\,(-\tfrac{2}{3}) & S_{0}\\
4 & 0\,(1),\ 1\,(\tfrac{1}{2}),\ 2\,(0),\ 3\,(-\tfrac{1}{2}) & S_{0}\oplus S_{2} & 0\,(\tfrac{1}{3}),\ 1\,(0),\ 2\,(-\tfrac{1}{3}),\ 3\,(-\tfrac{2}{3}) & S_{1}
\end{array}}
\label{app:eq:FK-table}
\end{equation}
In particular the twists $|k|\leq r$, for which the kernel is zero,
carry solutions if regularity at the bolt is dropped.  The solutions with
non-integer $d$ are multiplied by the non-trivial phase $e^{2\pi\im d}$
when carried once around the circle linking the bolt, so they are not
sections of the twisted spinor bundle.

\paragraph{Completeness of the ansatz.}
For $r=1,2$ and $k\leq-(r+1)$, every $L^2$ zero mode is of the form
\eqref{app:eq:FK-ansatz}.  By Appendix~\ref{app:sec:EH-termwise} every
zero mode satisfies its radial and angular equations component by
component, and by \eqref{app:eq:EH-four-sectors} and
\eqref{app:eq:KCP2-sectors} only the vertical $(0,1)$-component carries
modes for $k<0$.  The summand of fibre degree $d$ is the space of modes
\eqref{app:eq:FK-ansatz} with $P\in S_{\mathfrak d}$,
$\mathfrak d=|k|-(r+1)(d+1)$, and $h$ fixed up to scale by the radial
equation.  For $k\geq r+1$ the kernel lies in the horizontal
$(0,r)$-forms, and no zero mode is of the form \eqref{app:eq:FK-ansatz};
these modes are the charge conjugates of those with $-k$
(Section~\ref{main:subsec:common-radial-equation}).  This settles, for
$r=1,2$, the two questions left open in \cite{FranchettiKrasnov:2023}:
whether the ansatz captures all zero modes, and whether components other
than the vertical $(0,1)$-forms carry zero modes.  For $r=1$ the first
was previously concluded from the index computation of
\cite{Franchetti:2018}; here it follows from the term-by-term argument.

\paragraph{The base $\CP^1\times\CP^2$.}
On $K_{\CP^1\times\CP^2}$ with the natural twist the complement of the
bolt is simply connected, and there are no additional solutions.  By
Theorem~\ref{thm:intro-cp1cp2} and the completeness proof of
Section~\ref{cp1cp2:sec:zero-modes}, the modes with $n<0$ all lie in
$\tilde z_3=\bar\vartheta^0$ and are of the form \eqref{app:eq:FK-ansatz},
with $P$ a polynomial on $\C^3\times\C^2$ of bidegree $(3j,2j)$, which
carries $V_{2j}\otimes V_{(0,3j)}$, while those with $n>0$ lie in
$z_3=\bar\vartheta^{123}$ and are their conjugates.  For a general twist
the ansatz is no longer sufficient even up to conjugation: components of
intermediate type $0<h<r$, such as $z$, $\tilde w$, $\tilde z$ and $w$
in Theorem~\ref{cp1cp2:thm:general-kernel}, also carry zero modes
(Section~\ref{cp1cp2:sec:general-twists}).

\subsection{A general base}
\label{app:subsec:general-r}

The two examples and the main text show the same pattern.  In every
case the components that carry zero modes, and the representations they
carry, are those of the Dolbeault cohomology of the bolt: a mode of type
$(h,f)$ and fibre degree $d$ carries $H^h(B,L\otimes N^{-d})$ if $f=0$
and $H^h(B,L\otimes N^{d+1})$ if $f=1$, and it is realised exactly when
the condition \eqref{main:eq:gen-L2-hfd} at infinity holds.  For
$\CP^1$ this is the last column of \eqref{app:eq:EH-four-sectors}, for
$\CP^2$ that of \eqref{app:eq:KCP2-sectors}, and for $\CP^1\times\CP^2$ it
is Theorem~\ref{cp1cp2:thm:general-dolbeault}.  In each case it was
obtained by comparing the representations found by the explicit
analysis with the cohomology computed from Borel--Weil and Serre duality;
it is not used to derive the kernel.  The radial half of the statement,
the condition \eqref{main:eq:gen-L2-hfd} and the relation
\eqref{app:eq:regularity} between $m$ and $d$, holds for every base, by
Steps~3 and~4 of Section~\ref{app:subsec:method}.  The angular half,
which identifies the extremal weight vectors of Step~2 with classes on
the bolt, is the base-dependent part.  We therefore formulate the
general statement as a conjecture.

This is Conjecture~\ref{conj:intro-general} of the Introduction.  In
the notation of this appendix, a summand $H^h(B,L\otimes N^{-d})$ of
\eqref{eq:intro-conjecture} is carried by the components of type
$(h,0)$ and fibre degree $d$, and a summand $H^h(B,L\otimes N^{d+1})$ by
those of type $(h,1)$.

The conjecture holds for $B=\CP^1$ (Section~\ref{app:subsec:EH-sectors}
and Appendix~\ref{app:sec:EH-termwise}) and for $B=\CP^1\times\CP^2$ with
the natural twist (Theorems~\ref{cp1cp2:thm:general-kernel}
and~\ref{cp1cp2:thm:general-dolbeault}, at $s=0$).  It also holds for $B=\CP^2$
(Sections~\ref{app:subsec:KCP2-kernel}
and~\ref{app:subsec:KCP2-completeness}).
For $B=\CP^1\times\CP^2$ with the connections
\eqref{cp1cp2:eq:general-connection}, which have $s\neq0$, the same
formula holds with $t$ the coefficient of $\ell^6R^{-6}\eta$.

\section{Completeness of the separated ansatz on Eguchi--Hanson and on \texorpdfstring{$K_{\CP^2}$}{K over CP2}}
\label{app:sec:EH-termwise}

In this appendix we prove Step~1 of Section~\ref{app:subsec:method}:
every $L^2$ zero mode on $K_{\CP^1}$ and on $K_{\CP^2}$ satisfies its
radial and angular equations component by component, so that the
separated ansatz of Appendix~\ref{app:sec:KCP2} gives the whole kernel.
For Eguchi--Hanson we treat both chiralities in full.  In positive
chirality one squares the Dirac operator, adds a multiple of the
first-order equation chosen to cancel the couplings between components,
and integrates by parts with respect to an auxiliary radial measure; the
point requiring care is why this measure is available whenever it is
needed.  In negative chirality the opposite ordering of the chiral
blocks is already diagonal in the physical inner product.  In
Section~\ref{app:subsec:KCP2-completeness} we extend the argument to
$K_{\CP^2}$, where the cancellation has to be done in two stages.  This
is the form in which the argument is used for $K_B$ in
Section~\ref{cp1cp2:sec:zero-modes}.
The zero modes on Eguchi--Hanson were also studied in \cite{Anber:2025}.

\subsection{The Dirac operator}
\label{app:subsec:EH-operator}

\paragraph{Geometry.}
For $r=1$ and $B=\CP^1$ the base is described as in
Section~\ref{main:subsec:base}: $g_B=2g_{\CP^1}=2\bigl((\theta^5)^2+(\theta^6)^2\bigr)$,
the connection of Section~\ref{main:subsec:common-canonical-circle} is
$a=\alpha$, and $\eta=d\varphi+2\alpha$.  The Calabi metric and its
coframe \eqref{main:eq:gen-frame} are
\begin{equation}
 ds^2=\frac{2\,dR^2}{f^2}+\frac{R^2f^2}{2}\,\eta^2+R^2g_B,
 \qquad
 f^2=1-\frac{\ell^4}{R^4},
 \qquad R\geq\ell,
 \label{app:eq:EH-metric}
\end{equation}
\begin{equation}
 e^1=\sqrt2\,R\,\theta^5,\qquad
 e^2=\sqrt2\,R\,\theta^6,\qquad
 e^\varphi=\frac{Rf}{\sqrt2}\,\eta,\qquad
 e^R=\frac{\sqrt2}{f}\,dR .
\end{equation}
We twist by $t\,\mathcal A_{\rm tw}=t\,\ell^2R^{-2}\eta$ on
$L=\mathcal O(-\mathcal N)$, with $\mathcal N=2t\in\Z$.

\paragraph{The operator.}
The general operator \eqref{main:eq:gen-universal-Dirac} becomes
\begin{equation}
 D=\frac{1}{\sqrt2\,R}\bigl(Y^1\Gamma^1+Y^2\Gamma^2\bigr)
 +\frac{\sqrt2}{Rf}\Gamma^\varphi\partial_\varphi
 +\frac{f}{\sqrt2}\Gamma^R\partial_R
 +\frac{2+f^2}{2\sqrt2\,Rf}\Gamma^R
 +\frac{f}{2\sqrt2\,R}\Gamma^1\Gamma^2\Gamma^\varphi
 +\im\,\frac{\mathcal N\ell^2}{\sqrt2\,R^3f}\Gamma^\varphi ,
\end{equation}
acting on functions on ${\rm SU}(2)\times S^1\times\R_{>\ell}$ subject to
the equivariance condition
\begin{equation}
 (Y^3-2\partial_\varphi)\Psi=-\Gamma^{12}\Psi,
 \label{app:eq:EH-equivariance}
\end{equation}
the analogue of the first condition in \eqref{main:equivariance-1}.  We
use the components \eqref{app:eq:EH-components}, defined through the
oscillators \eqref{main:eq:common-Dolbeault-oscillators} with the vacuum
$\tilde w$, and the generators $H=\im Y^3$, $F=-Y^1+\im Y^2$, $E=Y^1+\im Y^2$
of Appendix~\ref{app:sec:s2}, which satisfy
\begin{equation}
 [H,F]=2F,\qquad [H,E]=-2E,\qquad [F,E]=4H,\qquad F^\dagger=E .
 \label{app:eq:EH-J-algebra}
\end{equation}
Thus $F$ raises and $E$ lowers the $H$-weight by $2$.  On a Fourier mode
$\partial_\varphi\to\im m$, the condition \eqref{app:eq:EH-equivariance}
gives $H=-(2m+1)$ on $z$ and $w$, and $H=1-2m$ on $\tilde z$ and
$\tilde w$, which we use to eliminate $m$.  Introduce
\begin{equation}
 \delta=f\partial_R,
 \qquad
 \tau=\frac{2+f^2}{fR},
 \qquad
 \varpi=\frac{1}{fR}\Bigl(H-\frac{\mathcal N\ell^2}{R^2}\Bigr).
 \label{app:eq:EH-symbols}
\end{equation}
Then, writing $D$ in chiral form
$\begin{pmatrix}0&D_-\\ D_+&0\end{pmatrix}$, a direct computation gives
\begin{align}
 \sqrt2\,D_+&=
 \begin{pmatrix}
  B_+&-R^{-1}E\\
  -R^{-1}F&B_-
 \end{pmatrix}
 :\begin{pmatrix}z\\ \tilde z\end{pmatrix}\longmapsto
  \begin{pmatrix}w\\ \tilde w\end{pmatrix},
 \label{app:eq:EH-Dplus}\\[2mm]
 \sqrt2\,D_-&=
 \begin{pmatrix}
  A_-&R^{-1}E\\
  R^{-1}F&A_+
 \end{pmatrix}
 :\begin{pmatrix}w\\ \tilde w\end{pmatrix}\longmapsto
  \begin{pmatrix}z\\ \tilde z\end{pmatrix},
 \label{app:eq:EH-Dminus}
\end{align}
where the four diagonal first-order operators are
\begin{equation}
 A_\pm=\delta\pm\varpi,
 \qquad
 B_\pm=\delta+\tau\pm\varpi .
 \label{app:eq:EH-Bpm}
\end{equation}
The diagonal entries are the radial operators
$2\,\mathcal D_{(A,B,C)}$ of
Section~\ref{main:subsec:common-radial-equation}, with the parameters
\eqref{main:eq:gen-radial-ABC} for $r=1$; the off-diagonal entries come
from the horizontal operator.  Thus $D_+(z,\tilde z)^T=0$ reads
\begin{align}
 B_+z-R^{-1}E\tilde z&=0,
 \label{app:eq:EH-first-order-1}\\
 B_-\tilde z-R^{-1}Fz&=0.
 \label{app:eq:EH-first-order-2}
\end{align}
We shall prove that these equations vanish term by term:
\begin{equation}
 B_+z=Fz=0,
 \qquad
 B_-\tilde z=E\tilde z=0.
 \label{app:eq:EH-termwise-goal}
\end{equation}
That is, $z$ is a highest-weight and $\tilde z$ a lowest-weight vector,
which are the extremal families of Appendix~\ref{app:subsec:EH-sectors}.

\subsection{Why angular orthogonality alone is insufficient}
\label{app:subsec:EH-orthogonality-gap}

The discussion in \cite[Appendix~B]{Anber:2025} appeals to
orthogonality of the Wigner functions to conclude that the radial and
ladder-operator terms in
\eqref{app:eq:EH-first-order-1}--\eqref{app:eq:EH-first-order-2} vanish
separately.  But a ladder operator acting on one spinor component can
produce the same angular state as that carried by the other component,
and the corresponding terms can then cancel.  The first example occurs
in $V_1$, with $H$-weights $\pm1$.  Expanding
$z=u_-|{-1}\rangle+u_+|{+1}\rangle$ and
$\tilde z=v_-|{-1}\rangle+v_+|{+1}\rangle$, with
$F|{-1}\rangle=2|{+1}\rangle$ and $E|{+1}\rangle=2|{-1}\rangle$, the
Dirac equation gives the endpoint equations $B_+(1)u_+=0$ and
$B_-(-1)v_-=0$, where $B_\pm(p)$ is $B_\pm$ with $H$ replaced by $p$,
and the coupled system
\begin{equation}
 \begin{pmatrix}
  B_+(-1)&-2/R\\[1mm]
  -2/R&B_-(1)
 \end{pmatrix}
 \begin{pmatrix}u_-\\v_+\end{pmatrix}=0.
 \label{app:eq:EH-jhalf-coupled-system}
\end{equation}
The two terms in each row carry the same angular state, so
orthogonality gives no reason for either to vanish.  Every interior pair
of adjacent weights produces a system of this type.  The missing
statement is that none of them has a solution square integrable at both
the bolt and infinity.  Rather than examining them one at a time, we
derive a positive operator identity that removes all non-extremal
components at once.

\subsection{A diagonal second-order identity}

The product $\sqrt2D_-\cdot\sqrt2D_+$ is not diagonal: its off-diagonal
entries are $2fR^{-2}E$ and $2fR^{-2}F$.  They can be cancelled by
adding a zeroth-order multiple of the original equation.  Using
\begin{equation}
 [\delta,R^{-1}]=-\frac{f}{R^2},
 \qquad
 \varpi E=E\Bigl(\varpi-\frac{2}{fR}\Bigr),
 \qquad
 \varpi F=F\Bigl(\varpi+\frac{2}{fR}\Bigr),
 \label{app:eq:EH-commutators}
\end{equation}
which follow from \eqref{app:eq:EH-J-algebra}, and $\tau-\frac{2}{fR}=\frac fR$,
one finds the exact operator identity
\begin{equation}
 \Bigl(\sqrt2D_-+\frac{2f}{R}\,\Gamma^R\Bigr)\sqrt2D_+
 =
 \begin{pmatrix}
  \bigl(A_-+\frac{2f}{R}\bigr)B_+-R^{-2}EF&0\\[1mm]
  0&\bigl(A_++\frac{2f}{R}\bigr)B_--R^{-2}FE
 \end{pmatrix}.
 \label{app:eq:EH-diagonal-composition}
\end{equation}
Here $\Gamma^R$ maps $w\mapsto z$ and $\tilde w\mapsto\tilde z$.  Since the
added term is $\frac{2f}{R}\Gamma^R\sqrt2D_+$, equation
\eqref{app:eq:EH-diagonal-composition} is a second-order consequence of
$D_+(z,\tilde z)^T=0$.

\subsection{The auxiliary adjoint and positivity}

The volume form \eqref{main:eq:gen-volume} is $R^3dR\wedge\eta\wedge
d{\rm vol}_B$, so the natural radial measure is $R^3dR$.  For the
following multiplier estimate we instead use
\begin{equation}
 \langle u,v\rangle_5
 =\int_\ell^\infty R^5dR\int\overline{u}\,v ,
 \label{app:eq:EH-aux-inner-product}
\end{equation}
where the second integral is over the angular variables, and denote its
formal adjoint by $\dagger_5$.  This does not redefine physical square
integrability; it is only an auxiliary positive identity.  Radial
integration by parts gives
\begin{equation}
 \delta^{\dagger_5}
 =-\delta-f'-\frac{5f}{R}.
 \label{app:eq:EH-delta-adjoint}
\end{equation}
The definition of $f$ implies
\begin{equation}
 f'=\frac2R\Bigl(\frac1f-f\Bigr).
 \label{app:eq:EH-f-identity}
\end{equation}
Using \eqref{app:eq:EH-delta-adjoint}, \eqref{app:eq:EH-f-identity} and
$\varpi^{\dagger_5}=\varpi$, one obtains
\begin{equation}
 A_-+\frac{2f}{R}=-B_+^{\dagger_5},
 \qquad
 A_++\frac{2f}{R}=-B_-^{\dagger_5}.
 \label{app:eq:EH-adjoint-relations}
\end{equation}
Consequently, since $EF=F^\dagger F$ and $FE=E^\dagger E$,
\eqref{app:eq:EH-diagonal-composition} becomes
\begin{equation}
 \Bigl(\sqrt2D_-+\frac{2f}{R}\,\Gamma^R\Bigr)\sqrt2D_+
 =-
 \begin{pmatrix}
 B_+^{\dagger_5}B_++R^{-2}F^\dagger F&0\\[1mm]
 0&B_-^{\dagger_5}B_-+R^{-2}E^\dagger E
 \end{pmatrix}.
 \label{app:eq:EH-positive-operator-identity}
\end{equation}
For a zero mode in the domain of the auxiliary inner product, taking the
inner product of the two diagonal equations yields
\begin{align}
 \|B_+z\|_5^2+\bigl\|R^{-1}Fz\bigr\|_5^2&=0,
 \label{app:eq:EH-positive-identity-1}\\
 \|B_-\tilde z\|_5^2+\bigl\|R^{-1}E\tilde z\bigr\|_5^2&=0.
 \label{app:eq:EH-positive-identity-2}
\end{align}
Both terms in each line are non-negative, and hence
\eqref{app:eq:EH-termwise-goal} follows.  It remains only to justify why
the auxiliary identity applies to every component for which it is
needed.

\subsection{Physical versus auxiliary square integrability}

The physical condition is
\begin{equation}
 \int_\ell^\infty R^3dR\int\bigl(|z|^2+|\tilde z|^2\bigr)<\infty .
 \label{app:eq:EH-physical-L2}
\end{equation}
This does not imply square integrability for $R^5dR$ for an arbitrary
function.  The missing information is supplied by the Dirac equation
itself.  At infinity it takes the regular-singular form
\begin{equation}
 \Bigl[\partial_R+\frac1R\mathcal I+O(R^{-3})\Bigr]
 \begin{pmatrix}z\\ \tilde z\end{pmatrix}=0,
 \label{app:eq:EH-indicial-equation}
\end{equation}
since $\tau=3/R+O(R^{-5})$ and $\varpi=H/R+O(R^{-3})$, where the
self-adjoint angular indicial operator is
\begin{equation}
 \mathcal I=
 \begin{pmatrix}
  3+H&-E\\
  -F&3-H
 \end{pmatrix}.
 \label{app:eq:EH-angular-indicial-operator}
\end{equation}
In terms of the angular momentum operators
\begin{equation}
 J_3=\tfrac12H,\qquad J_+=\tfrac12F,\qquad J_-=\tfrac12E,
\end{equation}
which by \eqref{app:eq:EH-J-algebra} satisfy
$[J_3,J_\pm]=\pm J_\pm$, $[J_+,J_-]=2J_3$, conjugation by
$\operatorname{diag}(1,-1)$ shows that $\mathcal I$ is unitarily
equivalent to
\begin{equation}
 3\,\mathrm{Id}_2+2\,\boldsymbol\sigma\mathbin\cdot\mathbf J .
 \label{app:eq:EH-indicial-unitary-form}
\end{equation}
To compute its spectrum, put $\mathbf S=\frac12\boldsymbol\sigma$ and
$\mathbf K=\mathbf J+\mathbf S$.  On the representation $V_\kappa$, of
spin $\kappa/2$, $\mathbf J^2=\frac\kappa2(\frac\kappa2+1)$ and
$\mathbf S^2=\frac34$, and
\begin{equation}
 \boldsymbol\sigma\mathbin\cdot\mathbf J
 =\mathbf K^2-\mathbf J^2-\mathbf S^2 .
 \label{app:eq:EH-spin-orbit-Casimir}
\end{equation}
By the Clebsch--Gordan decomposition
$V_\kappa\otimes V_1\simeq V_{\kappa+1}\oplus V_{\kappa-1}$, where the
second summand is absent for $\kappa=0$, this gives
$\boldsymbol\sigma\cdot\mathbf J=\frac\kappa2$ on $V_{\kappa+1}$ and
$-\frac\kappa2-1$ on $V_{\kappa-1}$.  Hence
\begin{equation}
 \operatorname{spec}\mathcal I
 =\bigl\{\kappa+3,\ 1-\kappa\bigr\},
 \qquad \kappa=0,1,2,\ldots,
 \label{app:eq:EH-indicial-spectrum}
\end{equation}
with the second branch absent at $\kappa=0$.  An indicial eigenvalue
$\mu$ gives a leading radial behaviour $R^{-\mu}$.  The physical measure
requires $\mu>2$, whereas the auxiliary measure requires $\mu>3$.  The
branch $1-\kappa$ is therefore never physical.  On the branch
$\kappa+3$, every sector with $\kappa\geq1$ has $\mu\geq4$, and is
automatically square integrable for $R^5dR$.

The only physical threshold component which need not be auxiliary
square integrable has $\mu=3$, hence $\kappa=0$.  On this angular
subspace $H$, $E$ and $F$ all vanish.  The angular equations in
\eqref{app:eq:EH-termwise-goal} are then automatic, while
\eqref{app:eq:EH-first-order-1}--\eqref{app:eq:EH-first-order-2}
reduce directly to $B_+z=B_-\tilde z=0$.  Thus the only part not covered
by the auxiliary norm already vanishes term by term.

We finally justify the integrations by parts used in
\eqref{app:eq:EH-positive-identity-1}--\eqref{app:eq:EH-positive-identity-2}.
One may first integrate over a compact interval $[\ell+\varepsilon,R_0]$
and only afterwards take $\varepsilon\to0$ and $R_0\to\infty$.  The
radial boundary terms produced by $\delta=f\partial_R$ contain the
coefficient $R^5f$.  Near the bolt $f\sim{\rm const}\,(R-\ell)^{1/2}$,
so $R^5f\to0$, and smoothness of the spinor at the bolt makes the
boundary contribution at $R=\ell+\varepsilon$ tend to zero.  At
infinity, the part of a physical zero mode to which the auxiliary
identity is applied has $\kappa\geq1$, so its indicial exponent is
$\mu=\kappa+3\geq4$ and
\begin{equation}
 (z,\tilde z)=O(R^{-4})\qquad(R\to\infty)
 \label{app:eq:EH-auxiliary-decay}
\end{equation}
or faster.  At large $R$ the operators $B_\pm$ have the form
$\partial_R+R^{-1}\mathcal B_\pm+O(R^{-3})$, with $\mathcal B_\pm$ angular
operators independent of $R$.  Differentiating a function of order
$R^{-4}$, or multiplying it by any of the $R^{-1}$ terms, gives a function
of order $R^{-5}$, so that
\begin{equation}
 B_\pm(z,\tilde z)=O(R^{-5}),
 \qquad
 R^{-1}E\,\tilde z,\ R^{-1}F z=O(R^{-5}).
 \label{app:eq:EH-derived-decay}
\end{equation}
The boundary term at $R_0$ is a linear combination of expressions
$R_0^5f(R_0)\,\bar u\,B_\pm u$ with $u$ a component of the mode, which by
\eqref{app:eq:EH-auxiliary-decay} and \eqref{app:eq:EH-derived-decay} is
$O(R_0^{-4})$ and tends to zero.  Finally, the remainder $O(R^{-3})$ in
\eqref{app:eq:EH-indicial-equation} does not alter the leading powers:
after setting $x=\log R$ the leading equation has the constant
coefficient $\mathcal I$, whereas the remainder becomes $O(e^{-2x})$,
which is integrable as $x\to\infty$, so the usual variation-of-constants
argument preserves the leading behaviours $R^{-\mu}$.

The conclusion is reached in two steps.  The threshold sector $\kappa=0$
is already extremal, and the equations reduce to $B_+z=B_-\tilde z=0$.
Every sector with $\kappa\geq1$ which is physical is also in the
auxiliary space, so
\eqref{app:eq:EH-positive-identity-1}--\eqref{app:eq:EH-positive-identity-2}
apply and force both its radial and its angular terms to vanish.
Therefore every square-integrable positive-chirality zero mode satisfies
the term-by-term conditions \eqref{app:eq:EH-termwise-goal}.

\subsection{The negative-chirality equation}
\label{app:subsec:EH-negative-chirality}

The opposite ordering of the two chiral blocks is simpler: the
composition $D_+D_-$ is already diagonal, and its radial factors are
adjoint products for the physical measure, so neither a multiplier nor
an auxiliary measure is needed.  By \eqref{app:eq:EH-Dminus}, the
equation $D_-(w,\tilde w)^T=0$ reads
\begin{align}
 A_-w+R^{-1}E\tilde w&=0,
 \label{app:eq:EH-negative-first-order-1}\\
 R^{-1}Fw+A_+\tilde w&=0.
 \label{app:eq:EH-negative-first-order-2}
\end{align}
Applying $\sqrt2D_+$ gives the off-diagonal entries
$B_+R^{-1}E-R^{-1}EA_+$ and $B_-R^{-1}F-R^{-1}FA_-$.  By
\eqref{app:eq:EH-commutators},
\begin{equation}
 B_+R^{-1}E-R^{-1}EA_+
 =R^{-1}E\Bigl(\tau-\frac2{fR}-\frac fR\Bigr)=0,
 \qquad
 B_-R^{-1}F-R^{-1}FA_-
 =R^{-1}F\Bigl(\tau-\frac2{fR}-\frac fR\Bigr)=0,
 \label{app:eq:EH-negative-offdiag-1}
\end{equation}
and we obtain the diagonal identity
\begin{equation}\label{app:eq:EH-DplusDminus-diagonal}
 \sqrt2D_+\,\sqrt2D_-=
 \begin{pmatrix}
 B_+A_--R^{-2}EF&0\\[1mm]
 0&B_-A_+-R^{-2}FE
 \end{pmatrix}.
\end{equation}

\subsection{Physical positivity and term-by-term vanishing}

Let $\dagger_3$ denote the formal adjoint for the physical radial
measure $R^3dR$.  Radial integration by parts gives
$\delta^{\dagger_3}=-\delta-f'-3f/R$, and by \eqref{app:eq:EH-f-identity}
$f'+3f/R=\tau$, so that
\begin{equation}\label{app:eq:EH-negative-physical-adjoints}
 B_+=-A_-^{\dagger_3},
 \qquad
 B_-=-A_+^{\dagger_3}.
\end{equation}
Together with $F^\dagger=E$, \eqref{app:eq:EH-DplusDminus-diagonal}
becomes
\begin{equation}\label{app:eq:EH-negative-positive-operator}
 \sqrt2D_+\,\sqrt2D_-=-
 \begin{pmatrix}
 A_-^{\dagger_3}A_-+R^{-2}F^\dagger F&0\\[1mm]
 0&A_+^{\dagger_3}A_++R^{-2}E^\dagger E
 \end{pmatrix}.
\end{equation}
For a square-integrable solution of $D_-(w,\tilde w)^T=0$, take the
physical inner product of $D_+D_-(w,\tilde w)^T=0$ with $-(w,\tilde w)^T$;
equivalently, insert compact radial cut-offs and remove them in the
graph norm of the Dirac operator.  This yields
\begin{equation}
 0=\|A_-w\|_3^2+\|R^{-1}Fw\|_3^2+\|A_+\tilde w\|_3^2+\|R^{-1}E\tilde w\|_3^2 .
 \label{app:eq:EH-negative-positive-identity}
\end{equation}
All four terms are non-negative, so the negative-chirality equations
also vanish term by term:
\begin{equation}\label{app:eq:EH-negative-termwise}
 A_-w=Fw=0,
 \qquad
 A_+\tilde w=E\tilde w=0.
\end{equation}
In contrast with positive chirality, where $D_-D_+$ required the
multiplier $2f/R$ and the auxiliary measure $R^5dR$, here the
off-diagonal terms cancel without modification and the required
adjoints are those of the physical measure $R^3dR$.

\paragraph{Absence of negative-chirality zero modes.}
By \eqref{app:eq:EH-negative-termwise}, $w$ is a highest weight and
$\tilde w$ a lowest weight vector, each annihilated by its radial
operator.  These are the sectors $w$ and $\tilde w$ of
Section~\ref{app:subsec:EH-sectors}, which are empty by Step~5
(\eqref{app:eq:EH-four-sectors}): the label condition and the condition
at infinity contradict each other.  Hence $\ker_{L^2}D_-=0$.

\subsection{Completeness on $K_{\CP^2}$}
\label{app:subsec:KCP2-completeness}

We now prove Step~1 of Section~\ref{app:subsec:method} for $B=\CP^2$,
i.e.\ that every $L^2$ zero mode on $K_{\CP^2}$ satisfies its radial and
angular equations component by component.  The argument has the same
structure as the Eguchi--Hanson argument above: one squares the Dirac
operator and adds a multiple of the first-order equation chosen to remove
the couplings to the extremal components.  With four components of each
chirality instead of two, the cancellation has to be done in two stages,
as in Section~\ref{cp1cp2:subsec:termwise}, and we present it in the same
matrix form.  We use the notation of Section~\ref{app:subsec:KCP2-kernel}: $m$ is the
eigenvalue of $-\im\partial_\varphi$, $t$ is the twist parameter
\eqref{app:eq:CPr-t}, and the angular dependence is acted on by the root
operators \eqref{app:eq:su3-root-operators} of $\mathfrak{su}(3)$.

\paragraph{Components.}
Write the odd and even parts of a spinor as
\begin{equation}
 \psi=\psi_1\bar\vartheta^1+\psi_2\bar\vartheta^2
      +\psi_{012}\bar\vartheta^{012}+\psi_0\bar\vartheta^0,
 \qquad
 \chi=\chi_{01}\bar\vartheta^{01}+\chi_{02}\bar\vartheta^{02}
      +\chi_{12}\bar\vartheta^{12}+\chi ,
\end{equation}
where $\bar\vartheta^{IJ\cdots}$ stands for $a_I^\dagger a_J^\dagger\cdots v_{\rm vac}$, and
arrange them in the columns
\begin{equation}
 \boldsymbol\psi=(\psi_1,\psi_2,\psi_{012},\psi_0)^T,
 \qquad
 \boldsymbol\chi=(\chi_{01},\chi_{02},\chi_{12},\chi)^T .
\end{equation}
In this order the $i$th entries of the two columns are exchanged by
$\Gamma^R$, i.e.\ by adding or removing the factor $\bar\vartheta^0$.  The
radial operator of each component is $\frac2{\sqrt3}\mathcal D_{(A,B,C)}$,
with the parameters \eqref{main:eq:gen-radial-ABC} for $r=2$:
\begin{equation}
\begin{array}{c|c|c||c|c|c}
\psi & \text{type} & (A,B,C) & \chi & \text{type} & (A,B,C)\\ \hline
\psi_1,\psi_2 & (1,0) & (\tfrac52-3m,\,-3t,\,-1) &
 \chi_{01},\chi_{02} & (1,1) & (\tfrac52+3m,\,3t,\,-1)\\
\psi_{012} & (2,1) & (\tfrac32+3m,\,3t,\,0) &
 \chi_{12} & (2,0) & (\tfrac72-3m,\,-3t,\,-2)\\
\psi_0 & (0,1) & (\tfrac72+3m,\,3t,\,-2) &
 \chi & (0,0) & (\tfrac32-3m,\,-3t,\,0)
\end{array}
\label{app:eq:KCP2-ABC-table}
\end{equation}
We collect them in the diagonal matrices
\begin{equation}
 \mathbf P=\operatorname{diag}(P_1,P_2,P_{012},P_0),
 \qquad
 \mathbf Q=\operatorname{diag}(Q_{01},Q_{02},Q_{12},Q_\emptyset),
\end{equation}
where $P_c$ is the radial operator of $\psi_c$ and $Q_c$ that of
$\chi_c$.  For the physical measure $R^5dR$ one has
$f'+5f/R=(5-2\ell^6/R^6)/(fR)$, and hence
$-\mathcal D_{(A,B,C)}^{\dagger_5}=\mathcal D_{(5-A,-B,-2-C)}$.  The table
shows that this maps each $\psi$ entry to the $\chi$ entry in the same
row:
\begin{equation}
 \mathbf Q=-\mathbf P^{\dagger_5}.
 \label{app:eq:KCP2-QP}
\end{equation}

\paragraph{The Dirac operator.}
Writing $X^a\Gamma^a$ in terms of the root operators
\eqref{app:eq:su3-root-operators}, the operator
\eqref{main:eq:gen-universal-Dirac} with $r=2$ becomes
\begin{equation}
 D\boldsymbol\psi=\Bigl(\mathbf P+\frac1{\sqrt3R}\mathbf A\Bigr)\boldsymbol\psi,
 \qquad
 D\boldsymbol\chi=\Bigl(\mathbf Q-\frac1{\sqrt3R}\mathbf A\Bigr)\boldsymbol\chi,
 \label{app:eq:KCP2-Dirac-matrix}
\end{equation}
with the same angular matrix in both chiralities,
\begin{equation}
 \mathbf A=
 \begin{pmatrix}
 0&0&-F_1&-E_{12}\\
 0&0&F_{12}&-E_1\\
 -E_1&E_{12}&0&0\\
 -F_{12}&-F_1&0&0
 \end{pmatrix}.
 \label{app:eq:KCP2-A}
\end{equation}
Since $F_A^\dagger=E_A$, one has $\mathbf A^\dagger=\mathbf A$.  Together
with \eqref{app:eq:KCP2-QP} this shows that the two chiral operators
are minus each other's adjoints for the physical inner product.  We
split $\mathbf A=\mathbf A_{\rm e}+\mathbf A_0$, where
\begin{equation}
 \mathbf A_{\rm e}=
 \begin{pmatrix}
 0&0&0&-E_{12}\\
 0&0&0&-E_1\\
 0&0&0&0\\
 -F_{12}&-F_1&0&0
 \end{pmatrix},
 \qquad
 \mathbf A_0=
 \begin{pmatrix}
 0&0&-F_1&0\\
 0&0&F_{12}&0\\
 -E_1&E_{12}&0&0\\
 0&0&0&0
 \end{pmatrix}.
 \label{app:eq:KCP2-A-split}
\end{equation}
$\mathbf A_{\rm e}$ contains the entries in the fourth row and column,
and $\mathbf A_0$ those in the third row and column.  The off-diagonal
equivariance conditions in \eqref{app:eq:KCP2-equivariance} give, for
$F_2=-X^5+\im X^6$ and $E_2=X^5+\im X^6$,
\begin{equation}
 F_2\psi_1=2\psi_2,\quad E_2\psi_2=2\psi_1,\quad
 F_2\chi_{01}=2\chi_{02},\quad E_2\chi_{02}=2\chi_{01},
 \label{app:eq:KCP2-F2E2}
\end{equation}
while $E_2\psi_1=F_2\psi_2=E_2\chi_{01}=F_2\chi_{02}=0$ and $F_2,E_2$
annihilate $\psi_{012},\psi_0,\chi_{12},\chi$.

\paragraph{The products.}
Multiplying the two operators in \eqref{app:eq:KCP2-Dirac-matrix} gives
\begin{equation}
 \Bigl(\mathbf Q-\frac{\mathbf A}{\sqrt3R}\Bigr)
 \Bigl(\mathbf P+\frac{\mathbf A}{\sqrt3R}\Bigr)
 =\mathbf Q\mathbf P-\frac{\mathbf A^2}{3R^2}
 +\frac1{\sqrt3}\Bigl(\mathbf Q\,R^{-1}\mathbf A-R^{-1}\mathbf A\,\mathbf P\Bigr).
\end{equation}
The first term is $-\mathbf P^{\dagger_5}\mathbf P$.  For the second, direct
multiplication of \eqref{app:eq:KCP2-A} and the commutators
$[F_1,E_{12}]=-2E_2$, $[F_{12},E_1]=-2F_2$, $[E_1,E_{12}]=[F_1,F_{12}]=0$
of Appendix~\ref{app:sec:su3} give
\begin{equation}
 \mathbf A^2=
 \begin{pmatrix}
 3\Omega_1&2E_2&0&0\\
 2F_2&3\Omega_2&0&0\\
 0&0&3\Omega_{012}&0\\
 0&0&0&3\Omega_0
 \end{pmatrix},
 \label{app:eq:KCP2-A2}
\end{equation}
with the non-negative operators
\begin{equation}
\begin{aligned}
 \Omega_1&=\tfrac13(E_1^\dagger E_1+F_{12}^\dagger F_{12}),&
 \Omega_2&=\tfrac13(E_{12}^\dagger E_{12}+F_1^\dagger F_1),\\
 \Omega_{012}&=\tfrac13(F_1^\dagger F_1+F_{12}^\dagger F_{12}),&
 \Omega_0&=\tfrac13(E_1^\dagger E_1+E_{12}^\dagger E_{12}).
\end{aligned}
 \label{app:eq:KCP2-Omegas}
\end{equation}
In the third term the radial operators act on the factor $R^{-1}$.  Since
every radial operator is $\frac f{\sqrt3}\partial_R$ plus a function,
$Q_iR^{-1}=R^{-1}Q_i-\frac{f}{\sqrt3R^2}$, and the $(i,j)$ entry of the third
term is
\begin{equation}
 \frac{\mathbf A_{ij}}{\sqrt3R}\Bigl(Q_i-P_j-\frac{f}{\sqrt3R}\Bigr).
\end{equation}
Two radial operators differ only in their parameters, and by
\eqref{app:eq:KCP2-ABC-table} the difference $Q_i-P_j$ takes only two
values on the non-zero entries of $\mathbf A$: it is $-\frac{f}{\sqrt3R}$ on
the entries of $\mathbf A_{\rm e}$ and $+\frac f{\sqrt3R}$ on those of
$\mathbf A_0$.  For example, for the entry $(1,4)$ the parameters of
$Q_{01}$ and $P_0$ differ by $(\Delta A,\Delta B,\Delta C)=(-1,0,1)$, so
$Q_{01}-P_0=\frac{1}{\sqrt3fR}(-1+\ell^6/R^6)=-\frac f{\sqrt3R}$.  The third
term is therefore $-\frac{2f}{3R^2}\mathbf A_{\rm e}$, and
\begin{equation}
 D^2\big|_{\boldsymbol\psi}
 =-\mathbf P^{\dagger_5}\mathbf P-\frac{\mathbf A^2}{3R^2}
  -\frac{2f}{3R^2}\mathbf A_{\rm e}.
 \label{app:eq:KCP2-product-odd}
\end{equation}
In the opposite order the same computation, with the roles of
$\mathbf P$ and $\mathbf Q$ exchanged, gives
\begin{equation}
 D^2\big|_{\boldsymbol\chi}
 =-\mathbf Q^{\dagger_5}\mathbf Q-\frac{\mathbf A^2}{3R^2}
  +\frac{2f}{3R^2}\mathbf A_0 .
 \label{app:eq:KCP2-product-even}
\end{equation}
These are the counterparts of \eqref{main:eq:cp1cp2-offdiagonal-product}
and \eqref{main:eq:cp1cp2-negative-offdiagonal-product}.

\paragraph{Stage 1: the extremal components.}
Let $D\boldsymbol\psi=0$.  Adding $\frac{2f}{\sqrt3R}D\boldsymbol\psi$, i.e.\
$\frac{2f}{\sqrt3R}(\mathbf P+\frac{\mathbf A}{\sqrt3R})\boldsymbol\psi$, to
\eqref{app:eq:KCP2-product-odd} gives
\begin{equation}
 \Bigl(D+\frac{2f}{\sqrt3R}\Bigr)D\boldsymbol\psi
 =\Bigl(-\mathbf P^{\dagger_7}\mathbf P-\frac{\mathbf A^2}{3R^2}
  +\frac{2f}{3R^2}\mathbf A_0\Bigr)\boldsymbol\psi=0,
 \label{app:eq:KCP2-modified-odd}
\end{equation}
where we used that changing the measure from $R^5dR$ to $R^7dR$ changes
the adjoint of $\frac f{\sqrt3}\partial_R$ by $-\frac{2f}{\sqrt3R}$, so
that $-\mathbf P^{\dagger_7}=-\mathbf P^{\dagger_5}+\frac{2f}{\sqrt3R}$.  The
fourth row of \eqref{app:eq:KCP2-modified-odd} contains no off-diagonal
entry, by \eqref{app:eq:KCP2-A-split} and \eqref{app:eq:KCP2-A2}, so it is
the closed equation
$\bigl(P_0^{\dagger_7}P_0+R^{-2}\Omega_0\bigr)\psi_0=0$.  By
Lemma~\ref{cp1cp2:lem:localisation}, whose proof applies verbatim with
$R^9dR$ and $R^7dR$ replaced by $R^7dR$ and $R^5dR$,
\begin{equation}
 P_0\psi_0=0,\qquad E_1\psi_0=E_{12}\psi_0=0 .
 \label{app:eq:KCP2-stage1}
\end{equation}

\paragraph{Stage 2: the remaining components.}
Return to the physical inner product.  Since the two chiral operators
are minus each other's adjoints,
\begin{equation}
 0=\|D\boldsymbol\psi\|_5^2
 =\langle\boldsymbol\psi,\mathbf P^{\dagger_5}\mathbf P\boldsymbol\psi\rangle_5
 +\frac13\langle\boldsymbol\psi,R^{-2}\mathbf A^2\boldsymbol\psi\rangle_5
 +\frac{2}{3}\langle\boldsymbol\psi,fR^{-2}\mathbf A_{\rm e}\boldsymbol\psi\rangle_5 .
\end{equation}
The last term vanishes by \eqref{app:eq:KCP2-stage1}: the entries of
$\mathbf A_{\rm e}$ either act on $\psi_0$ with $E_1$ or $E_{12}$, or
produce a term in the fourth component, which pairs with $\psi_0$ and,
after angular integration by parts, gives
$\langle E_{12}\psi_0,\psi_1\rangle=\langle E_1\psi_0,\psi_2\rangle=0$.  In
the middle term, the off-diagonal entries of \eqref{app:eq:KCP2-A2} give,
by \eqref{app:eq:KCP2-F2E2},
\begin{equation}
 \frac23\bigl(\langle\psi_1,E_2\psi_2\rangle+\langle\psi_2,F_2\psi_1\rangle\bigr)
 =\frac43\bigl(|\psi_1|^2+|\psi_2|^2\bigr),
\end{equation}
the same positive mass term as \eqref{main:eq:cp1cp2-internal-positive-mass}.
Hence
\begin{equation}
 0=\sum_c\Bigl(\|P_c\psi_c\|_5^2+\bigl\langle\psi_c,R^{-2}\Omega_c\psi_c\bigr\rangle_5\Bigr)
  +\frac43\bigl\|R^{-1}\psi_1\bigr\|_5^2+\frac43\bigl\|R^{-1}\psi_2\bigr\|_5^2,
\end{equation}
a sum of non-negative terms.  Therefore $\psi_1=\psi_2=0$,
$P_{012}\psi_{012}=0$ and $F_1\psi_{012}=F_{12}\psi_{012}=0$.

\paragraph{The even components.}
For $D\boldsymbol\chi=0$ the two stages are the same, with the third
component in place of the fourth.  Adding
$\frac{2f}{\sqrt3R}D\boldsymbol\chi=\frac{2f}{\sqrt3R}(\mathbf Q-\frac{\mathbf A}{\sqrt3R})\boldsymbol\chi$
to \eqref{app:eq:KCP2-product-even} replaces $\mathbf Q^{\dagger_5}$ by
$\mathbf Q^{\dagger_7}$ and $+\frac{2f}{3R^2}\mathbf A_0$ by
$-\frac{2f}{3R^2}\mathbf A_{\rm e}$.  The third row is then closed and gives
$Q_{12}\chi_{12}=0$ and $F_1\chi_{12}=F_{12}\chi_{12}=0$.  In the physical
identity $\|D\boldsymbol\chi\|_5^2=0$ the term with $\mathbf A_0$ then
vanishes, and the off-diagonal entries of $\mathbf A^2$ give the mass term
$\frac43(|\chi_{01}|^2+|\chi_{02}|^2)$ by \eqref{app:eq:KCP2-F2E2}.  Hence
$\chi_{01}=\chi_{02}=0$, $Q_\emptyset\chi=0$ and $E_1\chi=E_{12}\chi=0$.

\paragraph{Conclusion.}
Every $L^2$ zero mode on $K_{\CP^2}$ has vanishing components along the
forms with a single factor $\bar\vartheta^1$ or $\bar\vartheta^2$, and
each of the four remaining components satisfies its radial equation and
its angular equations: $\psi_0$ and $\chi$ are annihilated by $E_1,E_{12}$,
and $\psi_{012}$ and $\chi_{12}$ by $F_1,F_{12}$.  Together with
\eqref{app:eq:KCP2-F2E2}, which gives $E_2\psi_0=E_2\chi=0$ and
$F_2\psi_{012}=F_2\chi_{12}=0$, these are the lowest and highest weight
conditions of Step~2 in Section~\ref{app:subsec:KCP2-kernel}.  This
completes the proof of Theorem~\ref{app:thm:KCP2-kernel}.


\begin{thebibliography}{99}

\bibitem{AtiyahHirzebruch:1970}
M.~F.~Atiyah and F.~Hirzebruch,
\emph{Spin-manifolds and group actions},
in \emph{Essays on Topology and Related Topics},
Springer, Berlin (1970), pp.~18--28.

\bibitem{Anber:2025}
M.~M.~Anber,
\emph{Gauging the Standard Model \(1\)-form symmetry via gravitational
instantons},
arXiv:2509.22788 [hep-th].

\bibitem{Atiyah:2011fn}
M.~Atiyah, N.~S.~Manton and B.~J.~Schroers,
\emph{Geometric models of matter},
Proc. Roy. Soc. Lond. A \textbf{468}, 1252--1279 (2012),
doi:10.1098/rspa.2011.0616,
arXiv:1108.5151 [hep-th].

\bibitem{Bott:1957}
R.~Bott,
\emph{Homogeneous vector bundles},
Ann. of Math. \textbf{66}, 203--248 (1957).

\bibitem{Brion:2004}
M.~Brion,
\emph{Lectures on the geometry of flag varieties},
arXiv:math/0410240 [math.AG] (2004).

\bibitem{Calabi:1979}
E.~Calabi,
\emph{M\'etriques k\"ahl\'eriennes et fibr\'es holomorphes},
Ann. Sci. \'Ecole Norm. Sup. \textbf{12}, 169--294 (1979).

\bibitem{CamporesiHiguchi:1996}
R.~Camporesi and A.~Higuchi,
\emph{On the eigenfunctions of the Dirac operator on spheres and
real hyperbolic spaces},
J. Geom. Phys. \textbf{20}, 1--18 (1996),
doi:10.1016/0393-0440(95)00042-9,
arXiv:gr-qc/9505009.

\bibitem{Cvetic:2001zb}
M.~Cveti\v{c}, G.~W.~Gibbons, H.~L\"u and C.~N.~Pope,
\emph{Hyper-K\"ahler Calabi metrics, \(L^2\) harmonic forms, resolved
M2-branes, and \(AdS_4/CFT_3\) correspondence},
Nucl. Phys. B \textbf{617}, 151--197 (2001),
doi:10.1016/S0550-3213(01)00449-7,
arXiv:hep-th/0102185.

\bibitem{Dolan:2003}
B.~P.~Dolan,
\emph{The spectrum of the Dirac operator on coset spaces with
homogeneous gauge fields},
JHEP \textbf{05}, 018 (2003),
doi:10.1088/1126-6708/2003/05/018,
arXiv:hep-th/0304037.

\bibitem{EguchiHanson:1978}
T.~Eguchi and A.~J.~Hanson,
\emph{Asymptotically flat self-dual solutions to Euclidean gravity},
Phys. Lett. B \textbf{74}, 249--251 (1978).

\bibitem{Franchetti:2018}
G.~Franchetti,
\emph{Harmonic spinors on a family of Einstein manifolds},
Nonlinearity \textbf{31}, 2419--2452 (2018).

\bibitem{FranchettiKrasnov:2023}
G.~Franchetti and K.~Krasnov,
\emph{Eguchi--Hanson harmonic spinors revisited},
J.\ Geom.\ Phys.\ \textbf{217} (2025) 105640, arXiv:2309.08453 [math.DG].

\bibitem{HitchinKLR:1987}
N.~J.~Hitchin, A.~Karlhede, U.~Lindstr\"om and M.~Ro\v{c}ek,
\emph{Hyperk\"ahler metrics and supersymmetry},
Commun. Math. Phys. \textbf{108}, 535--589 (1987).

\bibitem{Hitchin:2000}
N.~Hitchin,
\emph{$L^2$ cohomology of hyper-K\"ahler quotients},
Commun. Math. Phys. \textbf{211}, 153--165 (2000),
doi:10.1007/s002200050806,
arXiv:math/9909002.

\bibitem{Jante:2013kha}
R.~Jante and B.~J.~Schroers,
\emph{Dirac operators on the Taub--NUT space, monopoles and
\(\mathrm{SU}(2)\) representations},
JHEP \textbf{01}, 114 (2014),
doi:10.1007/JHEP01(2014)114,
arXiv:1312.4879 [hep-th].

\bibitem{Kostant:1999}
B.~Kostant,
\emph{A cubic Dirac operator and the emergence of Euler number
multiplets of representations for equal rank subgroups},
Duke Math. J. \textbf{100}, 447--501 (1999).

\bibitem{LawsonMichelsohn:1989}
H.~B.~Lawson, Jr. and M.-L.~Michelsohn,
\emph{Spin Geometry},
Princeton University Press, Princeton (1989).

\bibitem{Pope:1978zx}
C.~N.~Pope,
\emph{Axial vector anomalies and the index theorem in charged Schwarzschild
and Taub--NUT spaces},
Nucl. Phys. B \textbf{141}, 432--444 (1978),
doi:10.1016/0550-3213(78)90038-X.

\bibitem{Witten:1981}
E.~Witten,
\emph{Search for a realistic Kaluza--Klein theory},
Nucl. Phys. B \textbf{186}, 412--428 (1981).

\bibitem{Wells:2008}
R.~O.~Wells, Jr.,
\emph{Differential Analysis on Complex Manifolds}, third edition,
Springer, New York (2008).

\bibitem{KrasnovCompanion}
K.~Krasnov, \emph{Twisted Dirac zero modes on $T^*\CP^2$ and
$K_{F_{1,2}}$}, in preparation.

\bibitem{RandjbarDaemi:1983}
S.~Randjbar-Daemi, A.~Salam and J.~Strathdee, \emph{Spontaneous
compactification in six-dimensional Einstein--Maxwell theory},
Nucl.\ Phys.\ B \textbf{214} (1983) 491--512.

\bibitem{RSS:1983chir}
S.~Randjbar-Daemi, A.~Salam and J.~Strathdee, \emph{Instanton induced
compactification and fermion chirality}, Phys.\ Lett.\ B \textbf{132}
(1983) 56--60.

\bibitem{Witten:1985kk}
E.~Witten, \emph{Fermion quantum numbers in Kaluza--Klein theory}, in
\emph{Shelter Island II}, eds.\ R.~Jackiw et al., MIT Press (1985),
p.~227.

\bibitem{Watamura:1983}
S.~Watamura, \emph{Spontaneous compactification of $D=10$
Maxwell--Einstein theory leads to ${\rm SU}(3)\times{\rm SU}(2)\times{\rm
U}(1)$ gauge symmetry}, Phys.\ Lett.\ B \textbf{129} (1983) 188--192.

\bibitem{Watamura:1984}
S.~Watamura, \emph{Spontaneous compactification and $\CP^N$:
${\rm SU}(3)\times{\rm SU}(2)\times{\rm U}(1)$, $\sin^2\theta_W$, $g_3/g_2$
and ${\rm SU}(3)$-triplet chiral fermions in four dimensions}, Phys.\
Lett.\ B \textbf{136} (1984) 245.

\bibitem{DRT:2002}
G.~Dvali, S.~Randjbar-Daemi and R.~Tabbash, \emph{The origin of
spontaneous symmetry breaking in theories with large extra dimensions},
Phys.\ Rev.\ D \textbf{65} (2002) 064021, arXiv:hep-ph/0102307.

\bibitem{Manton:1979}
N.~S.~Manton, \emph{A new six-dimensional approach to the
Weinberg--Salam model}, Nucl.\ Phys.\ B \textbf{158} (1979) 141--153.

\bibitem{KKV:1997}
S.~Katz, A.~Klemm and C.~Vafa, \emph{Geometric engineering of quantum
field theories}, Nucl.\ Phys.\ B \textbf{497} (1997) 173--195,
arXiv:hep-th/9609239.

\bibitem{Joyce:2000}
D.~D.~Joyce, \emph{Compact Manifolds with Special Holonomy}, Oxford
University Press, Oxford (2000).

\bibitem{GNTW:2007}
S.~Groot Nibbelink, M.~Trapletti and M.~Walter, \emph{Resolutions of
$\C^n/\Z_n$ orbifolds, their ${\rm U}(1)$ bundles, and applications to
string model building}, JHEP \textbf{03} (2007) 035, arXiv:hep-th/0701227.

\bibitem{GNKPTV:2008}
S.~Groot Nibbelink, D.~Klevers, F.~Pl\"oger, M.~Trapletti and
P.~K.~S.~Vaudrevange, \emph{Compact heterotic orbifolds in blow-up},
JHEP \textbf{04} (2008) 060, arXiv:0802.2809.

\bibitem{AcharyaWitten:2001}
B.~S.~Acharya and E.~Witten, \emph{Chiral fermions from manifolds of
$G_2$ holonomy}, arXiv:hep-th/0109152.

\bibitem{Fairlie:1979}
D.~B.~Fairlie, \emph{Higgs fields and the determination of the Weinberg
angle}, Phys.\ Lett.\ B \textbf{82} (1979) 97--100.

\bibitem{ForgacsManton:1980}
P.~Forg\'acs and N.~S.~Manton, \emph{Space-time symmetries in gauge
theories}, Commun.\ Math.\ Phys.\ \textbf{72} (1980) 15--35.

\bibitem{Hosotani:1983}
Y.~Hosotani, \emph{Dynamical mass generation by compact extra
dimensions}, Phys.\ Lett.\ B \textbf{126} (1983) 309--313.

\bibitem{RSS:1983inst}
S.~Randjbar-Daemi, A.~Salam and J.~Strathdee, \emph{Instability of
higher dimensional Yang--Mills systems}, Phys.\ Lett.\ B \textbf{124}
(1983) 345--348; Erratum ibid.\ \textbf{144} (1984) 455.

\end{thebibliography}
\end{document}